\documentclass[11pt,letterpaper]{article}
\usepackage[T1]{fontenc}
\usepackage[utf8]{inputenc}
\usepackage{lmodern}
\usepackage{amsmath,amssymb,amsthm,mathtools}
\usepackage{float}
\usepackage{mathrsfs}
\usepackage{microtype}
\usepackage{geometry}
\usepackage{booktabs,tabularx,array}
\usepackage{bm}
\newcolumntype{Y}{>{\raggedright\arraybackslash}X}
\newcolumntype{P}[1]{>{\raggedright\arraybackslash}p{#1}}
\usepackage{enumitem}
\usepackage[dvipsnames]{xcolor}
\usepackage{graphicx}
\usepackage{xltabular,array}
\usepackage{tikz,placeins}
\usetikzlibrary{arrows.meta,positioning,fit,calc,decorations.markings}
\usetikzlibrary{positioning}
\usepackage{pgfplots}
\pgfplotsset{compat=1.18}
\usepackage[most]{tcolorbox}

\usepackage{tocloft}
\usepackage{hyperref}
\hypersetup{
  colorlinks=true,
  linkcolor=NavyBlue,
  citecolor=OliveGreen,
  urlcolor=RoyalBlue,
  pdfborder={0 0 0}
}
\newtheorem{theorem}{Theorem}[section]
\newtheorem{lemma}[theorem]{Lemma}
\newtheorem{proposition}[theorem]{Proposition}
\newtheorem{corollary}[theorem]{Corollary}

\theoremstyle{definition}
\newtheorem{definition}[theorem]{Definition}
\theoremstyle{remark}

\newcommand{\SAT}{\mathrm{SAT}}

\newcommand{\SCC}{\mathrm{SCC}}

\newcommand{\od}{\mathbin{\odot}}

\DeclareMathOperator{\Ai}{Ai}

\newcommand{\mirror}{\mathfrak{m}}

\newtcolorbox{headlinebox}[1]{
  enhanced,
  colback=blue!2,
  colframe=NavyBlue!75!black,
  boxrule=0.8pt,
  arc=1.2mm,
  left=2mm,right=2mm,top=1.4mm,bottom=1.4mm,
  title={#1},fonttitle=\bfseries,
  before skip=0.45em,after skip=0.55em
}
\newtcolorbox{barrierbox}[1]{
  enhanced,
  colback=black!1,
  colframe=black!55,
  boxrule=0.55pt,
  arc=1mm,
  left=2mm,right=2mm,top=1.2mm,bottom=1.2mm,
  title={#1},fonttitle=\bfseries,
  before skip=0.35em,after skip=0.45em
}
\newcommand{\prooflink}[2]{\hfill\textit{\small\hyperref[#1]{#2}}}

\AddToHook{env/xltabular/begin}{\renewcommand{\arraystretch}{0.95}}
\begin{document}

\title{Inside the Critical Window of Random 2-SAT}

\author{Vlady Ravelomanana\\
Universit\'e Paris Cit\'e\\
IRIF -- UMR CNRS 8243\\
8 place Aur\'elie Nemours, 75013 Paris, France\\
\texttt{vlad@irif.fr}}
\date{\today\\[1em]
\textit{To the memory of Philippe Flajolet,\\ who encouraged me
to explore the interiors of phase transition windows.}}

\pagenumbering{roman}
\maketitle

\begin{abstract}
Let $F(n,m)$ be the uniform random $2$-SAT formula on $n$ variables
with $m$ distinct clauses, and let $F(n,p)$ include each clause on
two distinct variables independently with probability $p$.
Bollob\'as, Borgs, Chayes, Kim and Wilson~\cite{BBCKW2001}
proved that the scaling window at density $1$ has width $n^{-1/3}$,
giving order-one satisfiability bounds within it.
We determine the limiting satisfiability profile inside this window:
for $p_n(x)=(1+x n^{-1/3})/(2n)$, the satisfiability probability
converges locally uniformly in $x\in\mathbb R$ to an explicit,
continuous function $f:\mathbb R\to(0,1)$.
The same limit holds in the fixed-size model when
$m=n+x n^{2/3}+O(1)$.
The profile admits a convergent Airy representation indexed by
mirror-orbit excess, obtained from exact enumeration of strongly
connected components and uniform control of the excess tails.

We establish limiting laws for the backbone size conditional on
satisfiability and for the spine size without conditioning,
both divided by $n^{2/3}$.
These describe, respectively, forced variables in satisfiable
formulas and literals that imply their own complement in arbitrary
formulas.
Their laws are characterized by Laplace transforms obtained from
coloured implication explorations, while explicit formulas describe
their first two moments.

In the independent-clause model, we also determine the limiting
internal geometry of complex strongly connected components,
conditional on satisfiability.
Their kernels are asymptotically cubic, and their path lengths,
divided by $n^{1/3}$, converge jointly with the kernel configuration.
Conditional on the limiting kernels, the path proportions are
independent Dirichlet vectors with all parameters equal to one,
independent of the entire vector of total lengths.
The joint distribution of these totals is specified by convergent
Airy--Laplace integrals.
\end{abstract}

\clearpage
\setcounter{tocdepth}{2}
\tableofcontents
\listoffigures

\clearpage
\pagenumbering{arabic}

\section{Introduction: The Geometry of the Critical Transition Window}
\label{sec:intro}

Random $2$-SAT lies at a remarkable meeting point of algorithms,
combinatorics,  probability, and statistical physics.  Binary-disjunction formulae form one of the
earliest explicitly tractable classes of satisfiability problems, going back to Krom \cite{Krom1967}.
In the broader language of constraint satisfaction problems (CSPs), in which variables taking
values in finite domains are subject to local constraints, the modern viewpoint grew
out of the theory of constraint networks \cite{Montanari1974} and was given a fundamental
complexity-theoretic form by Schaefer's dichotomy theorem for Boolean
constraint languages \cite{Schaefer1978}.  Among these problems, $2$-SAT is distinguished
by an especially transparent graph representation.
Indeed, a clause $(a\vee b)$ is equivalent to the two implications $\bar a\longrightarrow b$,
 and  $\bar b\longrightarrow a$.
A $2$-SAT formula therefore defines a directed graph on its $2n$ literals.
Tarjan's depth-first-search algorithm finds the strongly connected components (SCCs)
of a directed graph in linear time \cite{Tarjan1972}; Aspvall, Plass and Tarjan
subsequently showed that this graph structure completely decides $2$-SAT \cite{AspvallPlassTarjan1979}:
a formula is unsatisfiable if and only if some variable and its negation lie in the same SCC.
Thus, while a linear-time algorithm easily settles the worst case, the
random structure behind the satisfiability threshold is anything but simple.

The random problem emerged from a different line of questions.  Experiments on combinatorial search
had revealed striking ``easy--hard'' transitions as constraint
density varied \cite{CheesemanKanefskyTaylor1991}, and satisfiability soon became a
canonical model for studying such phenomena \cite{KirkpatrickSelman1994}.
For random $2$-SAT the transition could be treated rigorously.
In 1992, Chv\'atal and Reed \cite{ChvatalReed1992} and Goerdt \cite{Goerdt1992,Goerdt1996} established
the threshold at clause density one: for every fixed $\varepsilon>0$, $F(n,m)$ is satisfiable
with high probability if $m\le(1-\varepsilon)n$, and
unsatisfiable with high probability if $m\ge(1+\varepsilon)n$.

Subsequent work pushed both sides closer to the transition, notably through random-graph and
branching-process arguments \cite{Goerdt1999,Verhoeven1999}; Fernandez de la Vega's survey records
the development and the successive refinements leading to the finite-size problem \cite{deLaVega2001}.
Random $2$-SAT thus became one of the earliest random constraint-satisfaction models whose satisfiability threshold was known exactly.
Beyond the existence of a satisfying assignment, another line
of work studies how many satisfying assignments a random formula
possesses.
Boufkhad and Dubois~\cite{BoufkhadDubois1999} investigated
prime implicants and bounds on the number of solutions of
random CNF formulas.
For random \(2\)-SAT at fixed clause density below one,
Achlioptas, Coja-Oghlan, Hahn-Klimroth, Lee, M\"uller, Penschuck, and Zhou~\cite{AchlioptasEtAl2021} determined the
limiting normalized logarithm of the number of solutions,
while Chatterjee, Coja-Oghlan, M\"uller, Riddlesden, Rolvien, Zakharov and Zhu~\cite{ChatterjeeEtAl2024}
established a central limit theorem for its fluctuations.
These results describe the abundance of solutions below the
threshold; the present work determines the critical-window
satisfiability profile and the associated forcing and geometric laws.
For the parity analogue, Pittel and Yeum~\cite{PittelYeum}
determined critical solvability asymptotics for random
\(2\)-linear Boolean systems and the corresponding critical
bipartiteness probability.
The connection with random graphs is more than an analogy.  Satisfiability is controlled by the formation of directed
implication structures connecting a literal to its complement and back, while near criticality the relevant structures
possess a small complex core decorated by long paths and trees.  In the random graph setting, Molloy and Reed showed
that for prescribed degree sequences the emergence of a giant component is governed by a simple degree criterion \cite{MolloyReed1995}.
The same philosophy was later transported to random $2$-SAT with prescribed literal degrees
by Cooper, Frieze and Sorkin \cite{CooperFriezeSorkin2007}, and embedded by Molloy into a
broader theory of random constraint-satisfaction models and their thresholds \cite{Molloy2003}.
These results do not determine the limiting internal geometry
of complex implication components inside the random $2$-SAT
critical window.

Bollob\'as, Borgs, Chayes, Kim and Wilson made the decisive finite-size step.
They established that the transition window around clause density
one has width $\Theta(n^{-1/3})$, corresponding to a clause-count
scale of $n^{2/3}$, and determined the asymptotic regimes on
its two sides \cite{BBCKW2001}.
In particular, when the window coordinate remains bounded,
the satisfiability probability remains of order one.  The threshold and its width were therefore known with remarkable precision.

What remained missing was the object \emph{inside} the window.
For fixed $x\in\mathbb R$, let $p_n(x)=\frac{1+x n^{-1/3}}{2n}$.
The results of~\cite{BBCKW2001} do not establish whether
$\mathbb P\!\left(F(n,p_n(x))\in\SAT\right)$
converges as $n\to\infty$ for fixed $x$, or identify a
limiting profile.
An analytic determination of the limiting satisfiability profile has been
an open question for many years and provides part of the motivation for
the present work.
The convergence of the satisfiability probability at criticality
is also explicitly recorded as open by Basse-O'Connor and
Skj{\o}tt~\cite{BasseSkjott2025}, who establish $n^{1/3}$
degrees of freedom in a weak sense.
Exact enumeration also yielded explicit formulas for each $n$, together with high-precision
numerical predictions along an entire critical curve, while leaving the required asymptotic analysis
open \cite{DPR2023}.
The unresolved step was therefore the passage
\[
\text{threshold}
\quad\longrightarrow\quad
\text{scaling window}
\quad\longrightarrow\quad
\text{critical law}.
\]
This paper completes that passage and develops a fuller description
of the critical formula. We first prove, locally uniformly in $x$, that
\[
\mathbb P\!\left(F(n,p_n(x))\in\SAT\right)
\longrightarrow f(x),
\]
where $f$ is explicit and continuous, with a convergent expansion over
mirror-orbit excess.
Its derivation sets the rest of the analysis in motion.
Within the same framework, we determine the limiting metric geometry of
complex strongly connected components and establish limiting laws for
the backbone size conditional on satisfiability and for the spine size
without this conditioning, both scaled by $n^{2/3}$.
The framework also identifies the limiting MAX2SAT deficit law,
with finite truncations obtained by exhaustive enumeration
of signed cubic kernels.

Reveal the legal clauses in a uniformly random order, and let
$\tau_n$ be the first clause count at which the formula becomes
unsatisfiable.
Our result identifies the limiting distribution of this threshold:
\[
\mathbb P\!\left(\frac{\tau_n-n}{n^{2/3}}\leq x\right)
\longrightarrow 1-f(x).
\]
Thus $f$ describes not only the satisfiability probability at a
given density, but also the fluctuations of the first occurrence
of unsatisfiability; see Corollary~\ref{cor:first-unsat}.

There are several ways to view this critical object.
A probabilist sees a critical random directed structure.
An algorithms researcher sees mutual implications, forced variables,
and the minimum number of clauses to delete to restore satisfiability.
An analytic combinatorialist sees an exact enumerative decomposition
with coalescing saddle points approaching a critical singularity.
A statistical physicist sees a zero-temperature finite-size scaling
problem whose observables include satisfiability, backbone size,
and repair cost. Each viewpoint captures a different facet
of the mechanism; the proof
combines probabilistic, algorithmic, and analytic methods.

The geometric viewpoint has precedents in both undirected and
directed random graphs.
For undirected graphs, the enumeration of critical components
by Janson, Knuth, {\L}uczak and Pittel~\cite{JKLP93}
and Aldous's probabilistic description~\cite{Aldous1997}
provide complementary perspectives.
For directed graphs, {\L}uczak and Seierstad~\cite{LuczakSeierstad2009}
identified the critical window and established that its complex
strongly connected components occupy \(O_{\mathbb P}(n^{1/3})\)
vertices in total.
Goldschmidt and Stephenson~\cite{GoldschmidtStephenson2023}
subsequently obtained their metric scaling limit, with cubic
directed kernels and rescaled edge lengths.
On the enumerative side, the fixed-excess analysis of strong
digraphs~\cite{WrightStrong1977,DPRRW2024} supplies a complementary
kernel description.
These connections guide our analysis of random \(2\)-SAT, where
the mirror pairing of implication arcs and the satisfiability
constraint require additional enumeration and probabilistic
identification.

\paragraph{Our results in brief.}
Precise statements are given in Section~\ref{sec:main-results}.
\begin{enumerate}[label=(\roman*),leftmargin=*,itemsep=2pt]
\item \emph{The critical satisfiability law.}
For every fixed $x$, the satisfiability probability converges to
an explicit continuous nonincreasing function $f(x)$, in both clause
models (Theorem~\ref{thm:main-scalar}).
It is a convergent series $f=\sum_{q\ge0}\pi_q$ of Airy integrals,
where $\pi_q(x)$ is the limiting probability of satisfiability with
total internal SCC excess $q$.
For instance, $f(0)\approx0.906224$, and
${1-f(x)}\sim1/(16|x|^3)$ as $x\to-\infty$.
Equivalently, if $\tau_n$ is the first unsatisfiable clause count,
then $(\tau_n-n)/n^{2/3}$ converges in distribution to a law with
distribution function $1-f$ (Corollary~\ref{cor:first-unsat}).
\item \emph{Forced variables.}
The $n^{2/3}$ order of the mean spine size was already known.
Here we identify \emph{full limiting laws} for the backbone size
conditional on satisfiability and for the spine size without
conditioning, both divided by $n^{2/3}$
(Theorems~\ref{thm:backbone-full} and~\ref{sp:theorem}).
Their first two moments are explicit; for instance, the conditional
second moment of the rescaled backbone tends to $-4f'(x)/f(x)$
(Corollary~\ref{thm:backbone-two-moments}).
\item \emph{Critical geometry.}
In the independent-clause model, conditional on satisfiability, all complex SCCs have cubic kernels
with probability tending to one, and the kernel configuration has an
explicit limiting law (Theorem~\ref{thm:joint-kernel-law}).
Their path lengths, divided by $n^{1/3}$, converge jointly; given the
kernels, the path proportions are independent uniform Dirichlet
vectors (Theorem~\ref{thm:light-dirichlet}), and the components
converge as metric measure spaces (Theorem~\ref{thm:main-ghp}).
The Dirichlet proportions arise from asymptotically uniform
allocations of subdivision vertices among kernel paths.
The model-specific content is the joint law of kernel
configurations and total path lengths, incorporating
mirror constraints and conditioning on satisfiability.
\item \emph{The cost of restoring satisfiability.}
Without rescaling, the MAX2SAT deficit converges in distribution to an
explicit mixture over uniformly random signed cubic kernels
(Theorem~\ref{thm:max2sat-deficit-law}).
\end{enumerate}

\paragraph{Relation to random $k$-SAT.}
For $k\ge3$, recent work concerns the location of the satisfiability
threshold~\cite{DingSlySun2022} and the width of its scaling
window~\cite{CareniniScalingWindow2026,Carenini2026}; the limiting
law inside the window has not been determined there.
Random $2$-SAT is the case of random $k$-SAT in which the order of
the scaling window is known~\cite{BBCKW2001}.
The results above identify the limiting law inside it, together with
the forcing and geometric structure that produces it.
Section~\ref{sec:results-deferred} discusses this literature further.

\paragraph{Notations.}
Throughout the paper, $F$ denotes a $2$-SAT formula viewed as a set
of distinct legal clauses, each involving two distinct variables.
We write $|F|$ for its number of clauses and $\SAT$ for the class
of satisfiable formulae. Unless stated otherwise, $F(n,p)$ denotes
the binomial random formula in which each legal clause is included
independently with probability $p$, whereas $F(n,m)$ denotes the
uniform random formula with exactly $m$ distinct clauses
among the $4{n\choose 2}$ possible clauses.
Unless stated otherwise, all asymptotic statements are made
in the critical window, parametrized by
\begin{equation}
\label{eq:critical-window-parameters}
p_n(x):=\frac{1+x n^{-1/3}}{2n},
\qquad
m_n(x):=n+x n^{2/3}+O(1),
\end{equation}
with \(x\in\mathbb{R}\) fixed and \(n\to\infty\).
Here $m_n(x)$ is integer valued, with the $O(1)$ term uniform on
compact $x$-intervals; one may take $m_n(x)=\lfloor n+x n^{2/3}\rfloor$.

For a literal $u$, write $\bar u$ for its complement.
The implication digraph $D(F)$ has the $2n$ literals as vertices,
and each clause $(u\lor v)$ contributes the arcs
\begin{equation}
\label{eq:clause-implication-arcs}
(u\lor v)
\quad\longmapsto\quad
\{\bar u\to v,\ \bar v\to u\}.
\end{equation}
We write $u\leadsto v$ when there is a directed path from $u$ to $v$
in $D(F)$. The complement-reversal involution is
\begin{equation}
\label{eq:mirror-involution}
\mirror(u)=\bar u,
\qquad
\mirror(u\to v)=\bar v\to\bar u.
\end{equation}
For a strongly connected component (SCC) $C$, set
\begin{equation}
\label{eq:scc-size-and-excess}
v(C):=|V(C)|,
\qquad
e(C):=|E(C)|,
\qquad
r(C):=(e(C)-v(C))_+,
\end{equation}
where $a_+:=\max\{a,0\}$, and write $\bar C:=\mirror(C)$.
We call $C$ \emph{complex} when $r(C)>0$.

An SCC is \emph{contradictory} if it contains both $u$ and $\bar u$
for some literal $u$; equivalently, $C=\bar C$.
A formula is satisfiable if and only if it has no contradictory SCC.
We group SCCs into mirror orbits and write
\begin{equation}
\label{eq:mirror-scc-orbits}
\mathfrak O(F):=
\bigl\{\{C,\bar C\}:C\in\SCC(D(F))\bigr\},
\qquad
\mathfrak O_{\mathrm c}(F):=
\bigl\{\mathcal O\in\mathfrak O(F):
       r(C)>0 \text{ for } C\in\mathcal O\bigr\}.
\end{equation}
Each orbit consists of two distinct mirror SCCs, except when
$C=\bar C$, in which case it is the singleton $\{C\}$.
The complex subfamily is well defined because
$r(C)=r(\bar C)$.

On a satisfiable formula, all mirror orbits have two elements.
We therefore define the total physical excess by
\begin{equation}
\label{eq:physical-sat-excess}
R(F):=
\frac12\sum_{C\in\SCC(D(F))}r(C),
\qquad F\in\SAT.
\end{equation}
The factor $1/2$ counts the excess once per mirror pair.

For a contradictory SCC, $e(C)-v(C)$ is even, and its physical
excess is
\begin{equation}
\label{eq:physical-contradictory-excess}
q(C):=\frac{e(C)-v(C)}2\in\mathbb Z_{\ge1}.
\end{equation}

For a vertex of an SCC \(C\), its type \((i,j)\) records
its in-degree \(i\) and out-degree \(j\) within \(C\).
For a complex SCC \(C\), we construct its directed kernel \(K(C)\)
by repeatedly cancelling a vertex \(v\) of type \((1,1)\):
replace its incoming edge \(u\to v\) and outgoing edge \(v\to w\)
by a single edge \(u\to w\), until no such vertex remains.
The resulting kernel may have loops and parallel edges;
when cubic, its vertices have types \((1,2)\) or \((2,1)\).
For a contradictory SCC, the involution
\eqref{eq:mirror-involution} descends to the kernel.
We write
\begin{equation}
\label{eq:kernel-edge-orbits}
E_\mirror(K):=
\bigl\{\{e,\mirror(e)\}:e\in E(K)\bigr\}
\end{equation}
for the set of mirror-edge orbits of $K$.
Each orbit is counted once.
\paragraph{Backbone.}
For $F\in\SAT$, its backbone is the set of variables that take
the same value in every satisfying assignment:
\begin{equation}
\label{eq:backbone-set-and-size}
B(F):=
\{i\in[n]:s_i=t_i
\text{ for all satisfying assignments }s,t\text{ of }F\},
\qquad
b(F):=|B(F)|.
\end{equation}
Equivalently, the implication digraph characterizes backbone
membership by
\begin{equation}
\label{eq:backbone-reachability}
i\in B(F)
\quad\Longleftrightarrow\quad
x_i\leadsto\bar x_i
\ \text{ or }\
\bar x_i\leadsto x_i,
\qquad F\in\SAT.
\end{equation}
The first path forces $x_i$ to be false, and the second forces it
to be true; both cannot occur when $F$ is satisfiable.
In the critical window, we study $n^{-2/3}b(F)$ conditional on
$F\in\SAT$, in both random formula models.

\paragraph{Spine.}
For any formula \(F\), its spine is the set of literals that imply
their own complement:
\[
\operatorname{Sp}(F):=
\{\ell\in\{x_i,\bar x_i:i\in[n]\}:
\ell\leadsto\bar\ell\},
\qquad
\operatorname{sp}(F):=|\operatorname{Sp}(F)|.
\]
When \(F\in\SAT\), each backbone variable contributes exactly one
literal to the spine, namely the literal forced to be false, so that
\(\operatorname{sp}(F)=b(F)\).
For an unsatisfiable formula, both literals of a variable may
belong to the spine. Thus the spine extends the reachability
description of the backbone to all formulas.
In the critical window, we study \(n^{-2/3}\operatorname{sp}(F)\)
without conditioning on satisfiability, in both random formula models.

\paragraph{Deficit and MAX2SAT.}
For any formula $F$, its deficit is the minimum number of clauses
whose deletion makes it satisfiable:
\begin{equation}
\label{eq:max2sat-deficit}
\Delta(F):=
\min\{|H|:H\subseteq F,\ F\setminus H\in\SAT\}.
\end{equation}
Writing $\operatorname{MAX2SAT}(F)$ for the maximum number of
clauses simultaneously satisfied by an assignment, we have
\begin{equation}
\label{eq:max2sat-optimum}
\operatorname{MAX2SAT}(F):=
\max_{s\in\{0,1\}^n}
|\{a\in F:s\models a\}|
=|F|-\Delta(F).
\end{equation}
In particular,
\begin{equation}
\label{eq:deficit-satisfiability}
F\in\SAT
\quad\Longleftrightarrow\quad
\Delta(F)=0.
\end{equation}
Unlike the backbone, $\Delta(F)$ is defined for every formula;
its critical-window law is considered without conditioning
on satisfiability.

\section{The key pictures at a glance}
\label{sec:results-at-a-glance}

Before stating the precise theorems, we summarize the limiting picture.
Three facts drive the paper.

\begin{figure}[!htbp]
\centering
\includegraphics[width=0.78\linewidth]{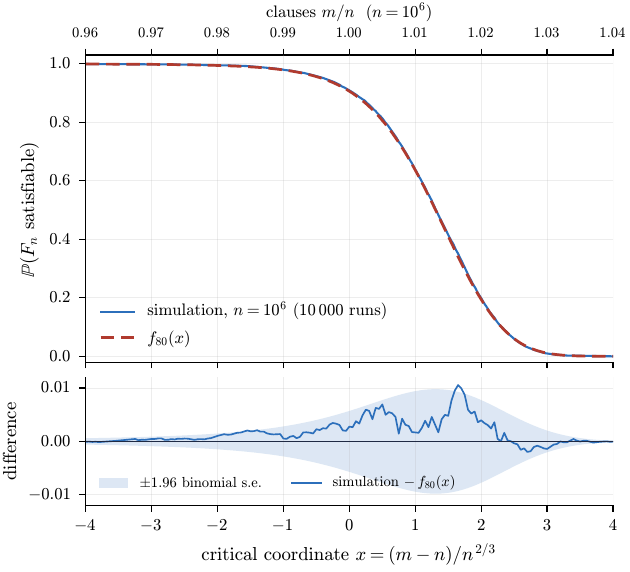}
\caption[The random 2-SAT critical window]{The random $2$-SAT critical window at $n=10^6$.
Upper panel: experimental satisfiability probability and the theoretical
sum through excess $80$. Lower panel: experiment minus theory, with
pointwise $\pm1.96$ binomial standard-error reference bands.}
\label{fig:critical-window}
\end{figure}

First, the transition is visible on two complementary scales.
Figure~\ref{fig:critical-window} shows the clause density $m/n$
on the upper axis and the critical coordinate
$x=(m-n)/n^{2/3}$ on the lower axis.
For $n=10^6$, one unit of $x$ corresponds to $10^4$ clauses.
The upper panel compares direct simulations using $10\,000$ independent
clause-addition processes with
$f_{80}(x):=\sum_{q=0}^{80}\pi_q(x)$, the numerical truncation of the
limiting profile whose convergence is proved by our first theorem.

\noindent
The lower panel displays the discrepancies directly.
The reference bands are computed from $f_{80}(x)$ and $10\,000$ repetitions;
observations at successive clause counts are correlated because they
use the same processes.
On the evaluated grid, the largest absolute discrepancy is
approximately $0.0106$ (1.06 percentage points), and the largest
absolute standardized difference is approximately $2.23$.

\begin{figure}[!htbp]
\centering
\includegraphics[width=\textwidth]{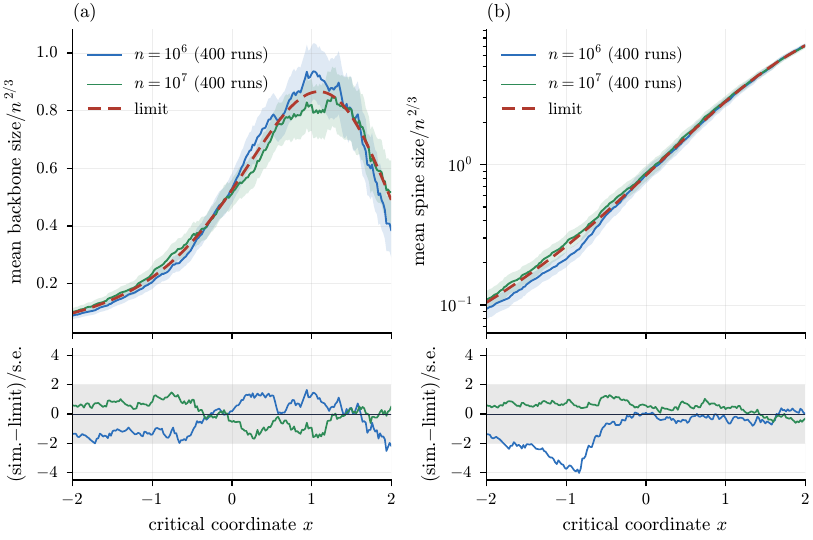}
\caption[Backbone and spine: means and standardized discrepancies]{
Mean backbone size (a) and mean spine size (b), divided by
$n^{2/3}$, against the critical coordinate $x$.
Solid curves: simulations with $n=10^6$ and $n=10^7$,
each from $400$ independent trajectories;
dashed curves: the limiting formulas.
In (a), the backbone of an unsatisfiable formula is counted
as zero. In (b), the vertical axis is logarithmic.
Coloured bands show pointwise $\pm1.96$ estimated standard
errors of the simulated means, computed across trajectories.
Lower panels show (simulation $-$ limit) divided by the
estimated standard error; the grey band marks $\pm1.96$.
Each trajectory is followed across all values of $x$,
so observations at different $x$ are correlated.
The bands are pointwise, not simultaneous.}
\label{fig:backbone-spine}
\end{figure}

Second, the transition also describes how many variables are forced.
For satisfiable formulas, the backbone counts variables whose values
are fixed in every satisfying assignment. The spine extends its
reachability characterization to all formulas: its size equals the
backbone size on satisfiable formulas, while both literals of a
variable may contribute on unsatisfiable formulas.
Figure~\ref{fig:backbone-spine} compares the mean sizes of both,
scaled by $n^{2/3}$, with their limiting profiles.

For the spine at $n=10^6$, the largest discrepancy is about
four estimated standard errors near $x=-0.8$; it is substantially
smaller at $n=10^7$, suggesting a finite-size effect without
establishing its asymptotic order.

Third, the transition has an underlying random geometry.
Unsatisfiability occurs exactly when a contradictory SCC appears.
For such a component $C$, its physical excess is
$q=(e(C)-v(C))/2$. Suppressing its internal vertices of
indegree and outdegree one gives its kernel.
In the critical limit, these kernels are cubic and self-mirror,
with $6q$ directed edges forming $3q$ mirror-edge orbits;
see Theorem~\ref{pc:global}.
Each orbit represents two reversed complementary paths
of equal length, on the scale $n^{1/3}$.

Let $K_j$ count internal literal vertices on one representative
path of orbit $j$, and set $S=\sum_{h=1}^{3q}K_h$.
Conditional on the limiting kernel and its total length,
the proportions have law $\operatorname{Dirichlet}(1^{3q})$;
see Corollary~\ref{cor:contradictory-dirichlet}.
The metric statements use arc lengths $K_j+1$;
their normalized proportions have the same limit.

\begin{figure}[!htbp]
\centering
\includegraphics[width=0.75\textwidth]{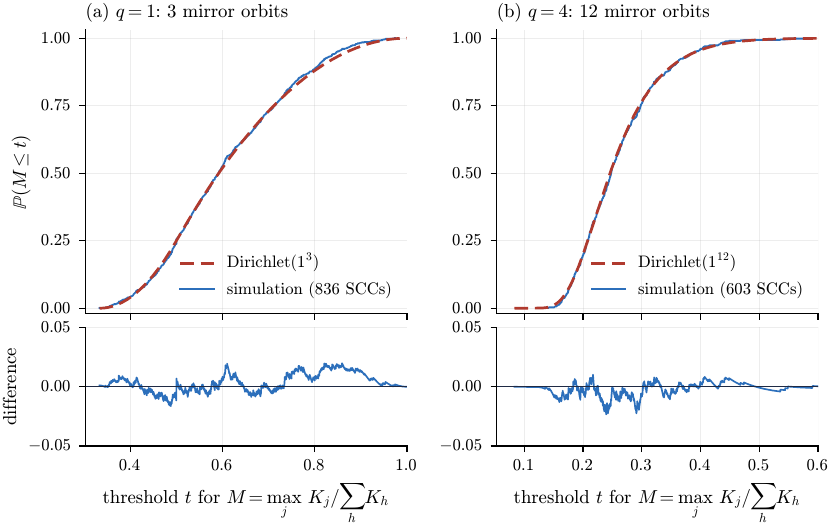}
\caption[Critical contradictory SCC geometry]{
Critical contradictory SCC geometry at $n=10^6$,
pooled over critical coordinates $x\in[-1,2]$.
Panel (a): physical excess $q=1$, three mirror-edge orbits,
$836$ observed components.
Panel (b): physical excess $q=4$, twelve mirror-edge orbits,
$603$ observed components.
For each component, $K_j$ counts internal literal vertices
on one representative path of mirror-edge orbit $j$, and
$M=\max_j K_j/\sum_h K_h$.
Blue curves: empirical cumulative distributions of $M$.
Red dashed curves: the corresponding limiting distributions
under $\operatorname{Dirichlet}(1^{3q})$.
Lower panels: empirical cumulative distribution minus
the limiting prediction.
The horizontal ranges differ between the two panels.}
\label{fig:contradictory-dirichlet}
\end{figure}

Figure~\ref{fig:contradictory-dirichlet} illustrates this law through
\begin{equation}
\label{eq:largest-mirror-path-proportion}
 M=\max_{1\le j\le3q}\frac{K_j}{S}.
\end{equation}
It compares empirical and limiting cumulative distributions
for $q=1$ and $q=4$, using direct random $2$-SAT formulas
at $n=10^6$, pooled over $x\in[-1,2]$.
With twelve mirror-edge orbits rather than three, the largest
share is markedly smaller.
The geometric results below identify jointly how the paths
meet and how their lengths are distributed.
\FloatBarrier
\FloatBarrier

\section{Results}
\subsection{Our main results}
\label{sec:main-results}

\begin{theorem}[Critical window of random 2-SAT]
\label{thm:main-scalar}
For every real $x$, the limit
\[
f(x)=\lim_{n\to\infty}
\mathbb P\!\left(
F\!\left(n, m = \lfloor n+x n^{2/3}\rfloor\right)\in\SAT
\right)
\]
exists and admits an explicit convergent Airy representation.
More precisely,
\[
f(x)=\sum_{q\ge0}\pi_q(x),
\qquad
\pi_0(x)=2^{-1/6}\mathcal Q_{1/2;0}(x;\varnothing),
\]
where the coefficients $\pi_q(x)$ are specified
in~\eqref{eq:critical-Airy-coefficient}.
The function $f:\mathbb R\to(0,1)$ is continuous and
nonincreasing. Convergence is locally uniform in $x$, and
the same limit holds for the independent-clause model with
$p=\frac{1+xn^{-1/3}}{2n}$.
Numerical evaluation gives $f(0)\approx 0.906\,224$.
Moreover,
\[
\begin{aligned}
x\to-\infty:\quad
1-f(x)
 &=\frac{1}{16|x|^3}-\frac{113}{512|x|^6}
   +O(|x|^{-9}),\\
x\to+\infty:\quad
f(x)&\to0,\qquad
-\log f(x)\le\frac{x^3}{6}+O(x).
\end{aligned}
\]
\end{theorem}

The proof of Theorem~\ref{thm:main-scalar} is deferred to
\S~\ref{proof:main-scalar}.
The function $1-f$ also gives the limiting distribution of the
\emph{first occurrence of unsatisfiability} in the clause-addition process;
see Corollary~\ref{cor:first-unsat}.

Our enumeration further decomposes the limiting probability as
$f(x)=\sum_{q\ge0}\pi_q(x)$, where $q$ is the total positive
SCC excess, counted once per mirror pair.
In the independent-clause model, conditional on satisfiability,
this excess has limiting probabilities $\pi_q(x)/f(x)$,
with locally uniform exponential tails and convergence of
every fixed moment; see Theorem~\ref{thm:critical-refined}.

\paragraph{Proof strategy.}
The first difficulty is that the critical formula is not described
by a single finite kernel.
Exact enumeration separates its contribution according to the
physical excess and the kernel configuration.
At each fixed excess, an Airy analysis gives the limiting
contribution, but this alone does not establish a limiting
satisfiability probability: contributions from increasing excess
could escape every fixed truncation.
The key bound compares the internal SCC excess $R$ on satisfiable
formulas with the excess $X$ of the pure literal core
(its number of clauses minus its number of variables): $R\le X$.
The quantity $X$ is monotone under clause addition.
Coupling to a slightly supercritical formula and applying Kim's
core concentration estimates gives an exponential tail for $X$,
uniformly throughout each compact critical window.
This supplies the domination needed to sum the fixed-excess limits
and obtain $f$ and the limiting kernel law.
More precisely, writing $F_n(x)=F(n,p_n(x))$, for each $A>0$
there are constants $C_A,c_A>0$ such that
\[
 \mathbb P(F_n(x)\in\SAT,\ R(F_n(x))>Q)
 \le \mathbb P(X(F_n(x))>Q)
 \le C_Ae^{-c_AQ},
\]
uniformly for $|x|\le A$, $Q\ge0$ and sufficiently large $n$.
We first pass to the limit at fixed $Q$, then let $Q\to\infty$.
Marking the paths within a fixed kernel then gives their joint
length distribution and separates the total lengths from the
Dirichlet proportions.

The second difficulty is that forcing is a reachability property,
not merely a property of the SCC containing a literal.
A literal can imply its complement through paths visiting several
components, so the internal SCC geometry alone does not determine
the backbone or spine.
We therefore explore implication closures from randomly sampled
roots.
For the backbone, roots are imposed as unit literals and we test
whether the resulting formulas remain satisfiable.
For the spine, we test whether the explored closures contain a
complementary pair, without requiring the underlying formula
to be satisfiable.

To recover the distribution of the number of forced literals,
we sample roots sparsely: avoiding a set of $b$ false-forced
literals has probability $\exp(-\lambda b/n^{2/3})$.
Interactions between individually feasible roots prevent a direct
identification with pinning feasibility.
We control them using $r$ independent root sets on one common
formula, each with intensity $\lambda/r$.
For the backbone, joint pinning feasibility approximates the
unnormalised Laplace transform on satisfiable formulas;
for the spine, joint closure consistency approximates the
unconditional Laplace transform.
The error is at most $C_I\lambda^2/r$ on a compact window $I$.
Letting $r$ tend to infinity identifies the full laws.
Marked generating functions give complementary formulas for
their first two moments.

We next describe forcing, first conditional on satisfiability
and then without conditioning.
Write $F_n(x)=F(n,p_n(x))$ and $Y_n=n^{-2/3}b(F_n(x))$.
For unconditioned backbone expectations only, set $b(F)=0$
when $F$ is unsatisfiable.

For $r\ge1$, let $h_r(x,\lambda)$ be the limiting probability
that all $r$ pinned formulas are satisfiable.
They share one base formula; in each experiment, each literal
receives independently a Poisson number of unit-clause insertions
with mean $(\lambda/r)n^{-2/3}$.
The limits $h_r$ are constructed by the Brownian-tree and Poisson
recursion in Definition~\ref{bbl:def:recursion}.
This recursion starts from the already identified scalar
profile $g_0=f$ and uses explicitly specified Brownian
and Poisson objects; it does not assume a limiting backbone law.
Write $H(x,\lambda)=\lim_{r\to\infty}h_r(x,\lambda)$.
\begin{theorem}[Full conditional backbone law]\label{thm:backbone-full}
For every real $x$, there is a unique law $\nu_x$ on $[0,\infty)$
such that
\begin{equation}\label{bbl:eq:law}
 \mathcal L(Y_n\mid F(n,p_n(x))\in\SAT)\Longrightarrow\nu_x.
\end{equation}
Its Laplace transform is given by
\begin{equation}\label{bbl:eq:LT}
 {\displaystyle
   \int e^{-\lambda b}\nu_x(\,\mathrm d b)=\frac{H(x,\lambda)}{f(x)}
                         \qquad(\lambda\ge0).}
\end{equation}
The approximation satisfies~\eqref{bbl:eq:error}.
The unnormalised Laplace transforms converge locally uniformly in
$(x,\lambda)$, and $x\mapsto\nu_x$ is weakly continuous. The same law
holds for the uniform model with $m=n+x n^{2/3}+O(1)$ distinct clauses.
Every moment of order $0<\beta<3$ converges to the corresponding
moment of $\nu_x$, locally uniformly in $x$, in both models.
\end{theorem}
\begin{corollary}[First two backbone moments]
\label{thm:backbone-two-moments}
The function $f$ is continuously differentiable. Let
$\mu(x)=\sum_{q\ge0}\mu_q(x)$ be the locally uniformly convergent
Airy series~\eqref{eq:bbm-mean-series}, with coefficients
\eqref{eq:bbm-mean-coefficient}.
In both clause models, locally uniformly in $x$,
\begin{align*}
 n^{-2/3}\mathbb E[b(F_n(x))\mid F_n(x)\in\SAT]
 &\longrightarrow \frac{\mu(x)}{f(x)},\\
 n^{-4/3}\mathbb E[b(F_n(x))^2\mid F_n(x)\in\SAT]
 &\longrightarrow -4\frac{f'(x)}{f(x)}.
\end{align*}
These limits are respectively the first and second moments
of $\nu_x$ in Theorem~\ref{thm:backbone-full}.
\end{corollary}

The second-moment identity expresses the sensitivity of
satisfiability to one additional clause: a satisfiable formula
becomes unsatisfiable precisely when both literals of the new
clause are forced false.

The proof of Theorem~\ref{thm:backbone-full} and the moment
corollary is deferred to \S~\ref{proof:backbone}.
It also establishes the exploration estimates used for the
unconditional spine law below.

For the spine, retain the notation
\begin{equation}\label{sp:parameters}
 F_n(x)=F(n,p_n(x)),
\end{equation}
and put
\begin{equation}\label{sp:statistic}
 \sigma(F)=\operatorname{sp}(F)=|\operatorname{Sp}(F)|,
 \qquad Z_n(x)=n^{-2/3}\sigma(F_n(x)).
\end{equation}
The spine counts literals, on both satisfiable and unsatisfiable
formulas; on $\SAT$, its size equals the backbone size
\cite[Lemmas~2.3--2.4]{BBCKW2001}.

Here $\widehat h_r(x,\lambda)$ is the limiting probability
that each of $r$ root sets has an implication closure containing
no complementary pair.
The root sets are sampled independently conditional on one common
formula, with Poisson intensity $(\lambda/r)n^{-2/3}$ per literal.
No conditioning on satisfiability is imposed.
Their limiting construction is given in \S~\ref{proof:spine}.
\begin{theorem}[Full unconditional spine law]\label{sp:theorem}\label{thm:spine-full}
For every real $x$ there is a unique law $\xi_x$ on
$[0,\infty)$ such that
\begin{equation}\label{sp:weak-law}
 Z_n(x)\Longrightarrow\mathsf S_x,\qquad\mathcal L(\mathsf S_x)=\xi_x.
\end{equation}
Its Laplace transform is given by
\begin{equation}\label{sp:transform}
 {\quad
 \mathbb E e^{-\lambda\mathsf S_x}
 =\widehat H(x,\lambda)
 :=\lim_{r\to\infty}\widehat h_r(x,\lambda),\qquad\lambda\ge0.
 \quad}
\end{equation}
The approximation satisfies~\eqref{sp:replica-error-limit}.
The finite-size Laplace transforms converge locally uniformly in
$(x,\lambda)$, and $x\mapsto\xi_x$ is weakly continuous.
The same law holds for $F(n,m_n(x))$ whenever
$m_n(x)=n+xn^{2/3}+O(1)$, with the rounding error bounded on compact
intervals. In both models, every moment of order $0<\beta<3$
converges, locally uniformly in $x$.
\end{theorem}

The limiting spine mean also admits an explicit
Brownian-excursion-area integral, with subcritical asymptotic
$\mu_{\rm sp}(x)\sim 1/(2x^2)$ as $x\to-\infty$;
see Corollary~\ref{sp:first-moment-corollary}.
Complementary Airy expressions for the first two moments are given
in Corollary~\ref{thm:spine-two-moments}.

The proofs of Theorem~\ref{sp:theorem} and its corollaries are
 deferred to \S~\ref{proof:spine}. The geometric transfer and
susceptibility inputs are established in the backbone exploration
proof; their use here concerns the auxiliary exploration data,
without conditioning the residual formula on satisfiability.

We next refine the satisfiability law by kernel configuration.
Marking kernel types in the generating functions and applying
the same Airy estimates and excess domination gives their
joint limiting law, the basis for the geometric results below.

Let $\mathfrak K$ denote the cubic kernel types introduced above,
with each type identified with its arc reversal, and write
$r(K)=e(K)-v(K)$.
For a satisfiable formula $F$, let $N_K(F)$ count the unordered
mirror pairs of complex SCCs with kernel type $K$, each pair
being counted once.

A finite kernel configuration is specified by a family
$\boldsymbol m=(m_K)_{K\in\mathfrak K}$ of nonnegative integers,
only finitely many of which are nonzero: $m_K$ is the prescribed
number of unordered mirror pairs of kernel type $K$.
Its total excess is
\[
 r(\boldsymbol m)=\sum_{K\in\mathfrak K}r(K)m_K.
\]

\begin{theorem}[Limiting kernel configurations]
\label{thm:joint-kernel-law}
Let $F_n=F(n,p_n(x))$.
For every real $x$, conditional on satisfiability, the probability
of a finite kernel configuration $\boldsymbol m$ and no other
complex SCCs is
\begin{equation}\label{eq:kernel-configuration-probability}
 \frac{\pi_{\boldsymbol m}(x)}{f(x)}+o(1),
\end{equation}
locally uniformly in $x$ for each fixed $\boldsymbol m$.
The continuous nonnegative weights are given explicitly in
\S~\ref{proof:joint-kernel-law} and satisfy
\begin{equation}\label{eq:kernel-configuration-masses}
 \sum_{r(\boldsymbol m)=q}\pi_{\boldsymbol m}(x)=\pi_q(x),
 \qquad
 \sum_{\boldsymbol m}\pi_{\boldsymbol m}(x)=f(x).
\end{equation}
The limiting configuration is almost surely finite, with an
exponential tail in total excess. Conditional on satisfiability,
all complex SCCs have cubic kernels with probability tending
to one.
\end{theorem}
The proof of Theorem~\ref{thm:joint-kernel-law} is deferred to
\S~\ref{proof:joint-kernel-law}, where we give the explicit
Airy coefficients and an enriched statement establishing
locally uniform convergence in total variation and convergence
of all fixed mixed moments.

Explicit excess-two examples are given in
\S~\ref{cw:example-excess-two}.

The complete pure literal core, including connections between SCCs
and isolated cycle components, is described in Theorem~\ref{pc:global}
and \S~\ref{proof:complete-core}.

We now describe internal SCC path lengths, counted in implication
arcs, conditional on satisfiability.

\begin{theorem}[Dirichlet geometry of complex SCCs]
\label{thm:light-dirichlet}
Let $F_n=F(n,p_n(x))$ be the independent-clause model.
For every fixed real $x$, conditional on satisfiability,
the collection of cubic complex mirror pairs, recorded
by their kernel types and their path lengths divided by
$n^{1/3}$, converges in distribution to an almost surely
finite collection.
Its kernel configuration has the law of
Theorem~\ref{thm:joint-kernel-law}.
Under the same conditioning, the probability of any
noncubic complex kernel tends to zero.

Fix a limiting kernel configuration of positive probability,
with types $K_1,\ldots,K_k$, repetitions retained.
Set $e_j=3r(K_j)$, number fixed kernel representatives, and choose
identifications and orderings within repeated types uniformly.

If $k\ge1$, write $L_{j,h}$ for the limiting rescaled
length of slot $h$ in component $j$, and put
\[
 Y_j=\sum_{h=1}^{e_j}L_{j,h},
 \qquad
 \boldsymbol Y=(Y_1,\ldots,Y_k).
\]
The total lengths $Y_j$ are strictly positive almost surely.
Conditional on the kernel configuration, the path lengths
have the factorization
\begin{equation}\label{eq:dirichlet-length-factorization}
 (L_{j,1},\ldots,L_{j,e_j})
 =Y_j\boldsymbol P_j,
 \qquad
 \boldsymbol P_j\sim
 \operatorname{Dirichlet}
   (\underbrace{1,\ldots,1}_{e_j\text{ entries}}).
\end{equation}
The proportion vectors $\boldsymbol P_1,\ldots,\boldsymbol P_k$
are mutually independent and independent of the entire
vector $\boldsymbol Y$, conditional on the kernel configuration.
The total lengths $Y_1,\ldots,Y_k$ need not be independent.

Write $\boldsymbol m=(\#\{j:K_j=K\})_{K\in\mathfrak K}$.
For $\boldsymbol s=(s_1,\ldots,s_k)\in[0,\infty)^k$,
\begin{equation}\label{eq:dirichlet-conditional-totals}
 \mathbb E\!\left[
   \exp\!\left(-\sum_{j=1}^k s_jY_j\right)
   \,\middle|\,\boldsymbol m
 \right]
 =
 \frac{\Phi_{\boldsymbol m}(x;\boldsymbol s)}
      {\Phi_{\boldsymbol m}(x;\boldsymbol0)}.
\end{equation}
Here $\Phi_{\boldsymbol m}$ is the absolutely convergent
Airy--Laplace integral~\eqref{dl:Laplace-formula},
with $\Phi_{\boldsymbol m}(x;\boldsymbol0)=\pi_{\boldsymbol m}(x)>0$;
the transform uses the auxiliary ordering above.
For $k=0$, the collection is empty.
Finally, forget auxiliary orderings and identify lengths under
kernel symmetries and reversal, retaining multiplicities;
mirror paths have equal lengths.
\end{theorem}

Under the same conditioning on satisfiability, this joint
convergence also yields metric scaling limits.
After forgetting orientation, the complex SCCs, equipped
with graph distance and counting measure both scaled by
$n^{-1/3}$, converge as a finite point measure in the
finite-measure Gromov--Hausdorff--Prokhorov topology;
see Theorem~\ref{thm:main-ghp}.
This records both distances within the components
and the distribution of their mass.

The conditioning retains the internal SCC kernels and averages
over the structure outside them. Rescaled SCC vertex counts have
the same limits as the total lengths, since $e(C)-v(C)=r(K)$.

The proof of Theorem~\ref{thm:light-dirichlet} is deferred to
\S~\ref{proof:light-dirichlet}.

\paragraph{The MAX2SAT deficit.}
Coppersmith, Gamarnik, Hajiaghayi and Sorkin~\cite{CGHS2004}
showed that the expected MAX2SAT deficit is of order one
in the critical scaling window.
Our result complements this estimate by identifying the
entire limiting distribution through an explicit mixture
over finite signed cubic kernels.
The complete-core description also determines the limiting cost
of restoring satisfiability.
In both clause models, without rescaling,
\[
\Delta(F_n(x))\Longrightarrow\mathsf D_x,
\qquad
\mathbb P(\mathsf D_x=k)
=\sum_{r\ge0}w_r(x)a_{r,k}.
\]
Here $w_r(x)$ is the limiting probability that the whole pure
literal core has excess $r$, and $a_{r,k}$ is the probability
that its uniform signed cubic kernel has deficit $k$.
The weights have explicit Airy integral representations;
the coefficients $a_{r,k}$ are rational numbers obtainable
by finite exhaustive enumeration.
Truncating the mixture at excess $R$ incurs an error at most
$\sum_{r>R}w_r(x)$ for each probability.
In particular, $\mathbb P(\mathsf D_x=0)=f(x)$.
The exact preservation of the deficit by core reduction,
the mixture formula and its fixed-size transfer are proved
in Theorem~\ref{thm:max2sat-deficit-law},
\S~\ref{proof:max2sat-deficit}.

\subsection{Further statements and constructions}
\label{sec:results-deferred}
\begin{corollary}[An explicit first-moment profile]
\label{sp:first-moment-corollary}
Let $(s_i,k_i)_{i\ge1}$ be the limiting component masses and
surpluses of the auxiliary graph $G(n,2p_n(x)-p_n(x)^2)$; their
Brownian construction is recalled before~\eqref{sp:SW}.
Let $e$ be a standard Brownian excursion of duration one, and put
\[
 A=\int_0^1 e(t)\,\mathrm dt.
\]
Then, in both clause models of Theorem~\ref{sp:theorem},
\begin{equation}\label{sp:first-moment-limit}
 n^{-2/3}\mathbb E\sigma(F_n(x))\longrightarrow
 \mu_{\rm sp}(x):=\mathbb E\mathsf S_x
 =2\mathbb E\sum_{i\ge1}s_i(1-2^{-k_i}),
\end{equation}
locally uniformly in $x$, where the fixed-size notation means
$F_n(x)=F(n,m_n(x))$. Moreover,
\begin{equation}\label{sp:first-moment-integral}
 {\begin{aligned}
 \mu_{\rm sp}(x)
 ={}&\frac{2}{\sqrt{2\pi}}\int_0^\infty
 s^{-3/2}\left(
     \mathbb E e^{s^{3/2}A}-\mathbb E e^{s^{3/2}A/2}
            \right)\\[-2pt]
 &\hspace{20mm}\cdot
       \exp\!\left(-\frac{s^3}{6}
                    +\frac{xs^2}{2}-\frac{x^2s}{2}\right)
       \,\mathrm ds .
 \end{aligned}}
\end{equation}
The integral is absolutely convergent for every real $x$.
In particular,
\begin{equation}\label{sp:first-moment-left-tail}
 \mu_{\rm sp}(x)\sim\frac{1}{2x^2}
 \qquad(x\to-\infty).
\end{equation}
\end{corollary}

\paragraph{Metric conventions.}
The two kernel edges in an orbit
$\alpha\in E_\mirror(K(C))$ expand into mirror paths of equal length.
Let $N_\alpha(C)$ be the number of implication arcs on either
path; such a path has $N_\alpha(C)-1$ internal vertices of type
$(1,1)$. All limit theorems below use this arc convention. Set
\begin{equation}
\label{eq:rescaled-edge-length}
\ell_\alpha^{(n)}(C):=n^{-1/3}N_\alpha(C),
\qquad
L_n(C):=
\sum_{\alpha\in E_\mirror(K(C))}\ell_\alpha^{(n)}(C).
\end{equation}
For a noncontradictory mirror pair, $\mirror$ exchanges $K(C)$ and
$K(\bar C)$; its edge orbits are therefore taken on
$K(C)\sqcup K(\bar C)$ and can be indexed by the edges of either
representative.

For a self-mirror kernel $K$ of a contradictory SCC, let
$\boldsymbol\ell$ be a family of positive lengths indexed by
$E_\mirror(K)$. We write $K[\boldsymbol\ell]$ for its metric realization after
forgetting orientation, assigning length $\ell_\alpha$ to each
of the two members of $\alpha$. Its full length measure,
denoted by $\lambda_{\boldsymbol\ell}$, satisfies
\begin{equation}
\label{eq:full-metric-mass}
\lambda_{\boldsymbol\ell}(K[\boldsymbol\ell])
=2\sum_{\alpha\in E_\mirror(K)}\ell_\alpha.
\end{equation}
Marked kernels are considered up to isomorphisms commuting with
$\mirror$. On each fixed kernel class, convergence of the length
marks means coordinatewise convergence after such an identification.

\paragraph{Airy notations.}
We use real indices $\alpha$ and complex arguments $z$.
Fix $c>0$, and let $\Pi$ follow the lower ray
$c+t e^{-i\pi/3}$ from $t=\infty$ to $t=0$, then the upper ray
$c+t e^{i\pi/3}$ from $t=0$ to $t=\infty$.
Powers of $T$ use the principal branch, with
$-\pi<\arg T<\pi$. Define
\begin{equation}
\label{eq:airy-generalized}
\mathcal A_\alpha(z):=
\frac{1}{2\pi i}
\int_\Pi
T^\alpha
\exp\!\left(\frac{T^3}{3}-zT\right)\,dT.
\end{equation}
In particular, the usual Airy function and its derivative satisfy
\begin{equation}
\label{eq:airy-classical-identification}
\mathcal A_0(z)=\operatorname{Ai}(z),
\qquad
\mathcal A_1(z)=-\operatorname{Ai}'(z).
\end{equation}

For marked kernel paths, let $k\in\mathbb Z_{\ge0}$ and
$\boldsymbol\sigma=(\sigma_1,\ldots,\sigma_k)\in[0,\infty)^k$,
and define
\begin{equation}
\label{eq:airy-shifted}
\mathcal A_{\alpha;k}(z;\boldsymbol\sigma):=
\frac{1}{2\pi i}
\int_\Pi
T^\alpha
\prod_{j=1}^k(T+\sigma_j)^{-1}
\exp\!\left(\frac{T^3}{3}-zT\right)\,dT.
\end{equation}
The contour lies to the right of $0$ and all poles $-\sigma_j$.
The empty product is one, so that
\begin{equation}
\label{eq:airy-shifted-reduction}
\mathcal A_{\alpha;0}(z)=\mathcal A_\alpha(z),
\qquad
\mathcal A_{\alpha;k}(z;0,\ldots,0)
=\mathcal A_{\alpha-k}(z).
\end{equation}
The critical quotient transform used throughout the paper is
\begin{equation}
\label{eq:airy-critical-transform}
\mathcal Q_{\alpha;k}(x;\boldsymbol\sigma):=
\frac{\sqrt{\pi}\,e^{-x^3/6}}{2\pi}
\int_{\mathbb R}
e^{-i2^{-2/3}x\theta}
\frac{
\mathcal A_{\alpha;k}
(-i2^{-1/3}\theta;\boldsymbol\sigma)
}{
\mathcal A_1(-i2^{1/3}\theta)
}\,d\theta.
\end{equation}
For standard Airy and steepest-descent asymptotics we refer to
\cite{BenderOrszag1999,Wong2001,Olver1974}.
In analytic combinatorics, Airy phenomena arise naturally
in the analysis of critical graph structures:
see Flajolet, Knuth and Pittel~\cite{FKP89},
Janson, Knuth, {\L}uczak and Pittel~\cite{JKLP93},
and the fixed-excess expansions of connected graphs obtained
by Flajolet, Salvy and Schaeffer~\cite{FlajoletSalvySchaeffer2004}.
The general generating-function and asymptotic framework is
developed in~\cite{FlajoletSedgewick2009}.
For directed graphs, the corresponding kernel enumeration
and Airy analysis are developed in~\cite{DPRRW2024}.
Here the exact implication enumeration leads to quotients
involving generalized Airy functions; the required contour
estimates and uniform control of the excess summation
are established below.

\paragraph{First occurrence of unsatisfiability.}
The limiting profile $f$ also describes when unsatisfiability
first appears as clauses are added in a uniformly random order.
The following corollary makes this interpretation precise.

\begin{corollary}[First occurrence of unsatisfiability]
\label{cor:first-unsat}
Reveal the $4 {n \choose 2}$ clauses in a uniformly random order. Let
$\tau_n$ be the smallest number of revealed clauses for which
the resulting formula is unsatisfiable.
Then
\[
 \frac{\tau_n-n}{n^{2/3}}
 \xrightarrow{\mathrm d}\mathsf T,
\]
where $\mathsf T$ has the continuous distribution function
\[
 \mathbb P(\mathsf T\le x)=1-f(x),
 \qquad x\in\mathbb R.
\]
Equivalently, for every real $x$,
\[
 \mathbb P\left(\frac{\tau_n-n}{n^{2/3}}>x\right)
 \longrightarrow f(x).
\]
\end{corollary}

\begin{proof}
If $F_m$ consists of the first $m$ clauses in the random ordering,
then $F_m$ has law $F(n,m)$ and
$\{\tau_n>m\}=\{F_m\in\SAT\}$.
The conclusion follows from Theorem~\ref{thm:main-scalar}
and the continuity and endpoint limits of $f$.
\end{proof}

\paragraph{Backbone pinning and approximation.}
For $r\ge1$, write $[r]=\{1,\ldots,r\}$ and let
$\boldsymbol\alpha=(\alpha_A)_{\varnothing\ne A\subseteq\{1,\ldots,r\}}$
be nonnegative rates. A root of type $A$ is imposed as a unit
literal in every colour in $A$. For each literal, events of type
$A$ are sampled independently with Poisson mean
$\alpha_A n^{-2/3}$.
The function $g_r(x;\boldsymbol\alpha)$ is specified by the
Brownian-tree and Poisson recursion of
Definition~\ref{bbl:def:recursion}, with zero-colour boundary
$g_0(x)=f(x)$. It is the limiting joint probability that all
$r$ pinned formulas are satisfiable; they share one base formula.

Define $g_0(x)=f(x)$ and $g_r(x;\boldsymbol\alpha)$ by
Definition~\ref{bbl:def:recursion}. For $r\ge1$, set
\[
 h_r(x,\lambda)=g_r\bigl(x;\alpha_{\{i\}}=\lambda/r\ (i\in[r]),
                           \ \alpha_A=0\ (|A|\ge2)\bigr).
\]
Then $H(x,\lambda)=\lim_{r\to\infty}h_r(x,\lambda)$ exists.

For every compact interval $I$, there is $C_I<\infty$ such that,
uniformly for $x\in I$,
\begin{equation}\label{bbl:eq:error}
 0\le H(x,\lambda)-h_r(x,\lambda)\le C_I\lambda^2/r.
\end{equation}

The generating-function approach also gives explicit Airy series
for the first two moments. These provide complementary formulas
for the moments of Theorem~\ref{thm:backbone-full}; an all-orders SGE moment
expansion is not needed to identify that law.

\paragraph{Spine exploration and approximation.}
For $r\ge1$, the function $\widehat g_r(x;\boldsymbol\alpha)$
in~\eqref{sp:recursion} is the limiting probability that each of
$r$ coloured root sets has an implication closure containing no
complementary pair. The nonnegative rate $\alpha_A$, indexed by
nonempty subsets $A\subseteq\{1,\ldots,r\}$, specifies roots
shared by the colours in $A$.
Put
\begin{equation}\label{sp:replica-limits}
 \widehat h_r(x,\lambda)=\widehat g_r\bigl(x;
 \alpha_{\{i\}}=\lambda/r\ (1\le i\le r),\quad
 \alpha_A=0\ (|A|\ge2)\bigr).
\end{equation}
Thus the $r$ root sets are sampled independently conditional on
one common formula. The deferred proof gives an explicit
finite-depth Brownian-tree and Poisson construction of
$\widehat g_r$, and $\widehat H(x,\lambda)=\lim_{r\to\infty}\widehat h_r(x,\lambda)$
as in Theorem~\ref{thm:spine-full}.

For each compact interval $I$ there is a constant $C_I$ such that
\begin{equation}\label{sp:replica-error-limit}
 0\le\widehat H(x,\lambda)-\widehat h_r(x,\lambda)
 \le C_I\lambda^2/r\qquad(x\in I,\ \lambda\ge0,\ r\ge1).
\end{equation}

The generating-function approach gives a complementary description
of the first two moments as convergent Airy series. It does not
currently provide an all-orders moment expansion identifying the
law. The full law above is obtained instead from local consistency,
coloured ancestor explorations and the controlled limit
\eqref{sp:replica-error-limit}.

\begin{corollary}[Airy expressions for the first two spine moments]
\label{thm:spine-two-moments}
There are continuous nonnegative profiles
$\mu_{\mathrm{sp}}$ and $\nu_{\mathrm{sp}}$, given by the
convergent series~\eqref{eq:spm-profile-series}, such that
\[
 \mathbb E\mathsf S_x=\mu_{\mathrm{sp}}(x),\qquad
 \mathbb E\mathsf S_x^2=\nu_{\mathrm{sp}}(x).
\]
In both clause models, the corresponding normalized finite-size
moments converge locally uniformly in $x$.
In particular, the Airy expression for $\mu_{\mathrm{sp}}$
and the excursion-area integral~\eqref{sp:first-moment-integral}
represent the same expectation.
\end{corollary}

\paragraph{The complete critical core.}
The kernel law records the internal structure of the complex
SCCs. We next describe the entire pure literal core, including
the paths joining its SCCs and its isolated cycle components.
This construction provides a common geometric description
on both the satisfiable and unsatisfiable sides.

Let $F_C$ be the pure literal core of a formula $F$: the clauses
remaining after repeated deletion of clauses containing a pure literal.
Write $V(F)=|\operatorname{Var}(F_C)|$ and
$X(F)=|F_C|-V(F)$ for its number of variables and its excess.
This core excess differs from the internal SCC excess $R$.
Suppress variables occurring once in each polarity by resolution,
retaining clause slots and multiplicities.
Record components consisting entirely of such variables separately
as isolated cycle components.
The remaining clause kernel retains the connections between SCCs.

For $r\ge1$, give each of $2r$ variables three distinguishable
incidence slots, one positive and two negative.
Let $\mathfrak P_r$ be the set of perfect matchings of these $6r$
slots. Each matched pair gives a clause; write $H(M)$ for the
resulting signed clause kernel.
Loops and repeated clauses are allowed in this reduced kernel.
For $r=0$, use the empty matching and empty kernel.
Variable names and choices of majority polarity are auxiliary.

For $x\in\mathbb R$ and $\ell>0$, define
\begin{equation}\label{pc:base-density}
 h_x(\ell)=2^{-2/3}e^{-x^3/6}\ell^{-1/2}
 \frac1{2\pi i}\int_{d-i\infty}^{d+i\infty}
 e^{xz/2}
 \frac{\operatorname{Ai}(2^{-2/3}(z+2\ell))}
      {\operatorname{Ai}(z)}\,\mathrm dz,
 \qquad d>0.
\end{equation}
This integral is absolutely convergent, independent of $d>0$,
and defines a nonnegative function.

\begin{theorem}[The whole critical core]\label{pc:global}
Let $F_n=F(n,p_n(x))$, where $p_n(x)=(1+xn^{-1/3})/(2n)$.
The pure literal core, with path lengths divided by $n^{1/3}$, has the following limit.
\begin{enumerate}
\item Draw a positive total length $\mathsf L$ with density
\begin{equation}\label{pc:total-density}
 p_x(\ell)=h_x(\ell)\cosh(\ell^{3/2}),\qquad \ell>0.
\end{equation}
This density integrates to one.

\item Given $\mathsf L=\ell$, draw the core excess $\mathsf X$ with
\[
 \mathbb P(\mathsf X=r\mid\mathsf L=\ell)
 =\frac{\ell^{3r}}{(2r)!\cosh(\ell^{3/2})},\qquad r\ge0.
\]
Given $\mathsf X=r$, draw $M$ uniformly from $\mathfrak P_r$.

\item Independently of $M$, draw
\[
 (D_1,\ldots,D_{3r},D_\circ)
 \sim\operatorname{Dirichlet}(1,\ldots,1,1/2).
\]
For $r=0$, set $D_\circ=1$.
Independently, draw $U_i\sim\operatorname{Beta}(1,1/2)$,
$i\ge1$, and rank the masses
$U_i\prod_{j<i}(1-U_j)$ in decreasing order as $(Q_i)_{i\ge1}$.
This defines the partition $\operatorname{PD}(0,1/2)$.

\item Give clause slot $e$ length $\ell D_e$ and isolated cycle
pair $i$ length $\ell D_\circ Q_i$.
Each clause slot represents two reversed complementary implication
paths of the same length; each isolated cycle component represents
two mirror directed cycles of the same length.
Retain all slots, including those with coincident endpoints,
and forget auxiliary labels and numberings.
\end{enumerate}
The convergence is joint in the finite clause kernel, its slot
lengths, and the ranked isolated-cycle lengths in $\ell^1$.
In particular,
\begin{equation}\label{pc:joint-X-L}
 \mathbb P(\mathsf X=r,\mathsf L\in\mathrm d\ell)
 =h_x(\ell)\frac{\ell^{3r}}{(2r)!}\,\mathrm d\ell.
\end{equation}
The satisfiability indicator converges jointly to
$\mathbf1_{\{H(M)\in\SAT\}}$.
Conditional on satisfiability, condition this same construction
on $H(M)\in\SAT$.
All convergence statements hold locally uniformly in $x$.
\end{theorem}

The proof of Theorem~\ref{pc:global} is deferred to
\S~\ref{proof:complete-core}.

\paragraph{Coordinates for the Dirichlet geometry.}
We now return to the internal geometry of the complex SCCs,
conditional on satisfiability.
Their path lengths can also be read from the complete core
by concatenating its slots.

The kernel law describes how directed paths are joined inside
the complex SCCs of the $2$-SAT implication digraph.
We now describe their lengths.
The joint law of the total lengths is specific to $2$-SAT,
incorporating the mirror constraint and conditioning on
satisfiability, while the path proportions within each
component are uniform on a simplex.

For a complex mirror pair of cubic type $K$, choose one
representative SCC $C$ and number the $3r(K)$ arcs of its
kernel. Let $\ell_{C,h}$ be the number of implication arcs
in the path replacing kernel arc $h$. Its total path length
satisfies the exact identity
\begin{equation}\label{eq:dirichlet-SCC-size}
 \Lambda_C
 =\sum_{h=1}^{3r(K)}\ell_{C,h}
 =e(C)
 =v(C)+r(K).
\end{equation}
Indeed, the kernel has $2r(K)$ vertices, and path $h$ adds
$\ell_{C,h}-1$ internal vertices.
The mirror SCC has the same path lengths, obtained by
reversing directions and complementing literals.
Each mirror pair is counted once.

Fix a limiting kernel configuration having positive
probability, and list its types as $K_1,\ldots,K_k$,
with repetitions retained.
Choose a directed representative of each type $K_j$
and number its $e_j=3r(K_j)$ arc slots.
For the finite components, choose uniformly among the
identifications with these numbered representatives,
and order components of the same type uniformly.
These choices only provide auxiliary coordinates.

To specify their joint law, let
\[
 m_K=\#\{j:K_j=K\},
 \qquad
 \boldsymbol m=(m_K)_{K\in\mathfrak K}.
\]
Recall that $\pi_{\boldsymbol m}(x)$ denotes the limiting
joint probability of satisfiability and kernel configuration
$\boldsymbol m$, as in~\eqref{kl:configuration-limit}.

The independence in
\eqref{eq:dirichlet-length-factorization} is conditional
on the internal SCC kernel configuration.
The structure outside these SCCs, including paths joining
distinct SCCs or an SCC to its mirror, is averaged over
rather than included in the conditioning.
The uniform-composition argument in
\S~\ref{dl:step-compositions} establishes the Dirichlet
proportions and their independence from the entire
vector of total lengths.

By~\eqref{eq:dirichlet-SCC-size}, conditional on a fixed
limiting kernel configuration, the SCC vertex counts divided
by $n^{1/3}$ have the same joint limit $\boldsymbol Y$
as their total path lengths divided by $n^{1/3}$.
This describes the internal geometry of the complex SCCs.
The $n^{2/3}$ scale of large critical reachability
explorations concerns a different object: such explorations
can visit many literals outside the SCC from which they start.

\paragraph{Example: exactly one complex mirror pair of excess one.}
Let $F_n=F(n,p_n(x))$.
On satisfiable formulas, let $M_n$ denote the number of
unordered mirror pairs of complex SCCs, each pair counted once.
For every fixed real $x$,
\[
 \mathbb P(F_n\in\SAT,\ M_n=1,\ R=1)
   =\pi_1(x)+o(1),
\]
and consequently
\[
 \mathbb P(M_n=1,\ R=1\mid F_n\in\SAT)
   =\frac{\pi_1(x)}{f(x)}+o(1).
\]
Any number of singleton SCCs and directed cycles is allowed.

\begin{proof}
Every complex mirror pair contributes a positive integer
to the physical excess $R$. Thus $R=1$ is equivalent to
having exactly one complex mirror pair, of excess one.
The first assertion is therefore the fixed-excess convergence
of $p_{n,1}(x)$ to $\pi_1(x)$ in
Theorem~\ref{thm:critical-refined}, whose limit is given by
\eqref{eq:critical-Airy-coefficient}.
Dividing by
$\mathbb P(F_n\in\SAT)\to f(x)>0$
proves the conditional assertion.
\end{proof}

\clearpage %
\paragraph{Statistical physics perspectives.}
Statistical mechanics provides another perspective on random
satisfiability, relating the SAT transition to entropy and the
structure of the solution space.
Replica calculations for random $K$-SAT were developed
in~\cite{MonassonZecchina1996,MonassonZecchina1997},
with variational descriptions of the ground-state
structure in~\cite{BiroliMonassonWeigt2000}.
Mixed $(2+p)$-SAT models were used to investigate changes
in the nature of the transition and their connection with
typical search complexity
\cite{MonassonZecchina1998,MonassonEtAl1999}.
The cavity and survey-propagation approaches subsequently
led to predictions for solution-space structure, satisfiability
thresholds, and algorithms
\cite{MezardParisiZecchina2002,MezardZecchina2002,MertensMezardZecchina2006};
see~\cite{MezardMontanari2009} for a systematic account.

Rigorous counterparts include interpolation bounds for diluted
spin systems and random satisfiability
\cite{FranzLeone2003,PanchenkoTalagrand2004},
and proofs of replica-symmetric free-energy formulas
in specified parameter regimes
\cite{Talagrand2001,Panchenko2014}.
Belief propagation and interpolation also yield algorithms
for approximately counting assignments that violate few
clauses in suitable random $k$-SAT regimes
\cite{MontanariShah2007}.
The broader probabilistic framework includes free-energy
results for Ising and factor models on locally tree-like
graphs~\cite{DemboMontanari2010,DemboMontanariSun2013},
and rigorous information-theoretic thresholds derived
from the cavity method~\cite{CojaOghlanKrzakalaPerkinsZdeborova2018}.

Finite-size scaling has also been used to study the
computational cost of satisfiability testing
\cite{SelmanKirkpatrick1996} and the success probability
of unit-propagation-based search heuristics
\cite{DeroulersMonasson2006}.
These algorithmic observables differ from the satisfiability
probability itself.
The present paper determines the limiting satisfiability
profile inside the random $2$-SAT critical window, together
with its forcing laws and critical geometry.

\paragraph{Threshold results for random $k$-SAT.}
For random $k$-SAT with $k\ge3$, several major advances concern
the location of the satisfiability transition and the existence
of a limiting threshold.
Achlioptas and Moore~\cite{AchlioptasMoore2006} showed that
second-moment arguments can yield strong satisfiability bounds
for symmetric constraints.
They located the transitions for random NAE-$k$-SAT and
hypergraph two-colourability within an additive constant
of $2^{k-1}\log 2$, and deduced that the random $k$-SAT
threshold has order $\Theta(2^k)$.
Achlioptas and Peres~\cite{AchlioptasPeres2004} brought the
satisfiability lower bound within an additive $O(k)$ of
the first-moment upper bound $2^k\log 2$.
These results sharply constrain the transition location
without establishing its convergence for each fixed $k$.

Ding, Sly and Sun~\cite{DingSlySun2022} established the existence
of a limiting satisfiability threshold for all sufficiently
large $k$ and identified its value with the one-step replica
symmetry breaking prediction from statistical physics.
Their proof develops an analytic method for moment calculations
that reduces a high-dimensional optimisation problem
to the analysis of recursions on trees.
It thereby connects the geometry of the solution space
with a rigorous determination of the threshold.

More recently, Carenini~\cite{CareniniScalingWindow2026}
obtained an $O(n/\log n)$ upper bound on the scaling-window
width for every fixed $k\ge3$, improving the
Friedgut--Bourgain bound of $O(n/\log\log n)$.
Her approach combines the strengthening of Bourgain's
sharp-threshold theorem by Keevash, Lifshitz, Long and Minzer
with a local-to-random replacement principle.
The framework also applies to random signed NAE-$k$-SAT
and hypergraph non-two-colourability.

In subsequent work, Carenini~\cite{Carenini2026} announced
a polynomial window bound of $O(n^{1/2+1/k})$
for every fixed $k\ge3$.
The argument controls the expected remaining lifetime of a
satisfiable formula, namely the expected number of further random
$k$-clauses needed to make it unsatisfiable.
A comparison between random $(k-1)$-clauses and random $k$-clauses
bounds the proportion of forced variables, and Aldous's
covering-time inequality converts these estimates into a variance
bound for the first unsatisfiable clause count.
Combined with the Abbe--Montanari
criterion~\cite{AbbeMontanari2014}, the resulting window bound
yields the existence of a limiting satisfiability threshold
for every fixed $k\ge3$.

ChatGPT assisted the development of proofs and computational
code; its role, together with that of Claude, 
is described in Section~\ref{ai:disclosure}.

\clearpage
\section{Main notations}\label{sec:notations}
\begingroup
\small
\setlength{\tabcolsep}{4pt}
\renewcommand{\arraystretch}{1.05}
\setlength{\LTpre}{0.4\baselineskip}
\setlength{\LTpost}{0.4\baselineskip}
\begin{xltabular}{\linewidth}{@{}l c >{\raggedright\arraybackslash}X@{}}
  \caption{Main notation. References point to definitions or statements introducing the notation.}
\label{tab:combinatorial-notations}\\
\hline
\textbf{Notation} & \textbf{Reference} & \textbf{Description}\\
\hline
\endfirsthead
\hline
\textbf{Notation} & \textbf{Reference} & \textbf{Description}\\
\hline
\endhead
$F,\ |F|,\ \SAT$
& ---
& Formula, number of clauses, and class of satisfiable formulae.\\
$F(n,p),\ F(n,m)$
& ---
& Binomial and uniform models.\\
$p_n(x),\ m_n(x)$
& \eqref{eq:critical-window-parameters}
& Critical-window parameters.\\
$D(F),\ \bar u,\ u\leadsto v$
& ---
& Implication digraph, complementary literal, and directed reachability.\\
$\mirror,\ \bar C$
& \eqref{eq:mirror-involution}
& Complement-reversal involution and mirror SCC.\\
$v(C),\ e(C),\ r(C)$
& \eqref{eq:scc-size-and-excess}
& Vertex count, arc count, and positive excess of an SCC.\\
$\mathfrak O(F),\ \mathfrak O_{\mathrm c}(F)$
& \eqref{eq:mirror-scc-orbits}
& Mirror orbits of SCCs and their complex subfamily.\\
$R(F)$
& \eqref{eq:physical-sat-excess}
& Total physical excess for $F\in\SAT$.\\
$q(C)$
& \eqref{eq:physical-contradictory-excess}
& Physical excess of a contradictory SCC.\\
$K(C)$
& ---
& Directed kernel of a complex SCC.\\
$E_\mirror(K)$
& \eqref{eq:kernel-edge-orbits}
& Mirror-edge orbits of a self-mirror kernel.\\
$\ell_\alpha^{(n)}(C),\ L_n(C)$
& \eqref{eq:rescaled-edge-length}
& Rescaled path lengths and their orbit sum.\\
$K[\boldsymbol\ell],\ \lambda_{\boldsymbol\ell}$
& \eqref{eq:full-metric-mass}
& Metric realization and full length measure.\\
\hline
$B(F),\ b(F)$
& \eqref{eq:backbone-set-and-size}
& Backbone and its size, for $F\in\SAT$.\\
$\operatorname{Sp}(F),\ \operatorname{sp}(F)$
& ---
& Spine and its size, defined for every formula;
$\operatorname{sp}(F)=b(F)$ on $\SAT$.\\
\hline
$\Delta(F)$
& \eqref{eq:max2sat-deficit}
& Minimum number of clauses to delete for satisfiability.\\
$\operatorname{MAX2SAT}(F)$
& \eqref{eq:max2sat-optimum}
& Maximum number of clauses simultaneously satisfied.\\
\hline
$f(x)$
& Theorem~\ref{thm:main-scalar}
& Limiting satisfiability probability.\\
$\pi_q(x)$
& Theorem~\ref{thm:critical-refined}
& Limiting joint probability of satisfiability and total
internal SCC excess $R=q$.\\
\hline
$\mathcal A_\alpha(z)$
& \eqref{eq:airy-generalized}
& Generalized Airy integral with algebraic factor $T^\alpha$.\\
$\mathcal A_{\alpha;k}(z;\boldsymbol\sigma)$
& \eqref{eq:airy-shifted}
& Generalized Airy integral with $k$ shifted reciprocal factors.\\
$\mathcal Q_{\alpha;k}(x;\boldsymbol\sigma)$
& \eqref{eq:airy-critical-transform}
& Critical Airy-quotient transform.\\
\hline
$F_C,\ V(F),\ X(F)$
& \eqref{pc:V-X}
& Pure literal core, its number of variables, and its clause excess;
$X(F)$ differs from the internal SCC excess $R(F)$.\\
$\mathfrak P_r,\ H(M)$
& Theorem~\ref{pc:global}
& Perfect matchings of the $6r$ incidence slots and the resulting
signed cubic clause kernel.\\
$h_x(\ell)$
& \eqref{pc:base-density}
& Base function determining the joint limiting core length
and excess law.\\
$\mathsf L,\ \mathsf X$
& \eqref{pc:joint-X-L}
& Limiting total core length and core excess.\\
$w_r(x)$
& \eqref{eq:deficit-excess-weights}
& Limiting probability that the whole core has excess $r$.\\
$a_{r,k}$
& \eqref{eq:deficit-kernel-probabilities}
& Probability that a uniform signed cubic kernel of excess $r$
has deficit $k$.\\
\hline
\end{xltabular}
\endgroup

\section{Proofs}
\label{sec:proofs}

\subsection{Proof of Theorem~\ref{thm:main-scalar}: the critical satisfiability law}
\label{proof:main-scalar}
\tikzset{
 cwex/lit/.style={circle,draw=blue!65!black,fill=blue!7,
   line width=.8pt,minimum size=6.8mm,inner sep=1pt,font=\small},
 cwex/mirror/.style={cwex/lit,draw=red!65!black,fill=red!7},
 cwex/suppressed/.style={cwex/lit,fill=gray!15},
 cwex/msuppressed/.style={cwex/mirror,fill=gray!15},
 cwex/internal/.style={circle,draw=blue!65!black,fill=white,
   line width=.85pt,minimum size=2.7mm,inner sep=0pt},
 cwex/arc/.style={-{Stealth[length=2.2mm,width=1.6mm]},
   line width=1pt,draw=black!85},
 cwex/flow/.style={line width=1.1pt,postaction={decorate},
   decoration={markings,mark=at position .57 with
     {\arrow{Stealth[length=2.2mm,width=1.6mm]}}}},
 cwex/green/.style={cwex/flow,draw=green!45!black},
 cwex/orange/.style={cwex/flow,draw=orange!80!black},
 cwex/purple/.style={cwex/flow,draw=violet!85!black},
 cwex/box/.style={draw=green!45!black,dashed,very thick,
   rounded corners=4mm,inner sep=5pt},
 cwex/arrow/.style={-{Stealth[length=3mm,width=2.2mm]},
   line width=1.2pt,draw=gray!80},
 cwex/tag/.style={font=\small,align=center}
}

We work with clauses on two distinct underlying variables, with neither
repeated clauses nor an ordering of their two literals. There are
$N_n=4\binom n2=2n(n-1)$ legal clauses. The implication digraph contains
both arcs $\bar u\to v$ and $\bar v\to u$ for the clause $u\vee v$.
Thus a clause is an orbit of two arcs under
$(u\to v)\mapsto(\bar v\to\bar u)$; these arcs are not independent
Bernoulli trials. Throughout,
\[
 p=p_n(x)=\frac{1+xn^{-1/3}}{2n},\qquad
 w=\frac p{1-p},\qquad a=\log(1+w)=-\log(1-p).
\]
On a compact interval $|x|\le A$, these expressions are used only for
$n$ large enough that $0<p<1$.

Recall that satisfiability is equivalent to the absence of an SCC
containing a literal and its complement. On $\SAT$, the components
come in distinct mirror pairs $\{C,\bar C\}$. Their internal excess
is $r(C)=e(C)-v(C)$. We use the physical excess
of~\eqref{eq:physical-sat-excess},
\[
 R(F)=\sum_{\{C,\bar C\}:\,r(C)>0}r(C),\qquad
 p_{n,q}(x)=\mathbb P(F(n,p_n(x))\in\SAT,\ R(F)=q).
\]
An unordered mirror pair is counted once. Loopless singletons have
excess $-1$; directed cycles, including $2$-cycles, have excess zero.
Neither contributes to $R$.

\begin{theorem}[Refined critical satisfiability law]
\label{thm:critical-refined}
There are continuous functions $\pi_q:\mathbb R\to[0,1]$, $q\ge0$,
with the following properties.
\begin{enumerate}[label=(\roman*),ref=\roman*,nosep]
\item\label{it:critical-fixed}
For each fixed $q$, $p_{n,q}\to\pi_q$ locally uniformly.
Each $\pi_q$ is a finite sum of absolutely convergent integrals of
products of generalized Airy functions divided by powers of
$\mathcal A_1$. The coefficients and integrals are specified
in~\eqref{cw:ab-leading}--\eqref{eq:critical-Airy-coefficient}.
In particular, $\pi_0(x)=2^{-1/6}\mathcal Q_{1/2;0}(x;\varnothing)$.
\item\label{it:critical-sum}
For every $A<\infty$ there are $C_A<\infty$ and $\rho_A>1$ such that
\begin{equation}\label{eq:critical-exponential-bound}
\begin{aligned}
 &\sup_{|x|\le A}\sum_{q\ge0}\rho_A^q\pi_q(x)\le C_A,\\
 &\sup_{|x|\le A}\sum_{q\ge0}\eta^q|p_{n,q}(x)-\pi_q(x)|
       \longrightarrow0\qquad(1\le\eta<\rho_A).
\end{aligned}
\end{equation}
Consequently,
\begin{equation}\label{cw:f-excess-expansion}
 f(x)=\sum_{q\ge0}\pi_q(x),\qquad
 0\le f(x)-\sum_{q=0}^L\pi_q(x)
 \le C_A\rho_A^{-(L+1)}\quad(|x|\le A).
\end{equation}
Every fixed moment of $R(F(n,p_n(x)))$ conditional on satisfiability
converges, locally uniformly in $x$, to that of
$(\pi_q(x)/f(x))_{q\ge0}$.
\item\label{it:critical-scalar}
The function $f$ is nonincreasing, takes values in $(0,1)$, and is
the locally uniform limit of the satisfiability probabilities in both
the independent-clause and the fixed-size models. Moreover,
\begin{align}
 1-f(-t)&=\frac1{16t^3}-\frac{113}{512t^6}+O(t^{-9})
                   &&(t\to+\infty),\label{cw:left-tail}\\
 f(x)&\longrightarrow0,\qquad
c_0 x^3 \le -\log f(x)\le\frac{x^3}{6}+O(x)
                   &&(x\to+\infty), \qquad c_0>0.\label{cw:right-tail}
\end{align}
\end{enumerate}
\end{theorem}

\begin{proof}
There are two separate limiting operations. First we keep $q$ fixed
and transfer the exact implication generating function to an Airy
quotient. Finiteness at this stage concerns the kernel types and the
algebraic decorations, not the number of vertices on their paths.
Second, an exponential bound on physical excess permits the sum over $q$.

We supply the contour estimates for the mixed quotient explicitly.
For probabilistic domination we use Kim's kernel concentration
theorem, stated with precise parameters in
\S~\ref{cw:excess-domination}.
His supercritical
satisfiability estimate supplies the cubic exponential upper bound
on $f$ in the right tail, and hence identifies the right endpoint.
The source-component enumeration is that of~\cite{DPR2023}; the
kernel expansion agrees with~\cite[Lemma~3.12]{DPRRW2024}.
The organization by excess and loss of singular order follows
the principles described in details in~\cite{JKLP93}.

Figure~\ref{cw:fig-proof-map} summarizes the proof and shows where
the fixed-excess Airy analysis meets uniform probabilistic domination.

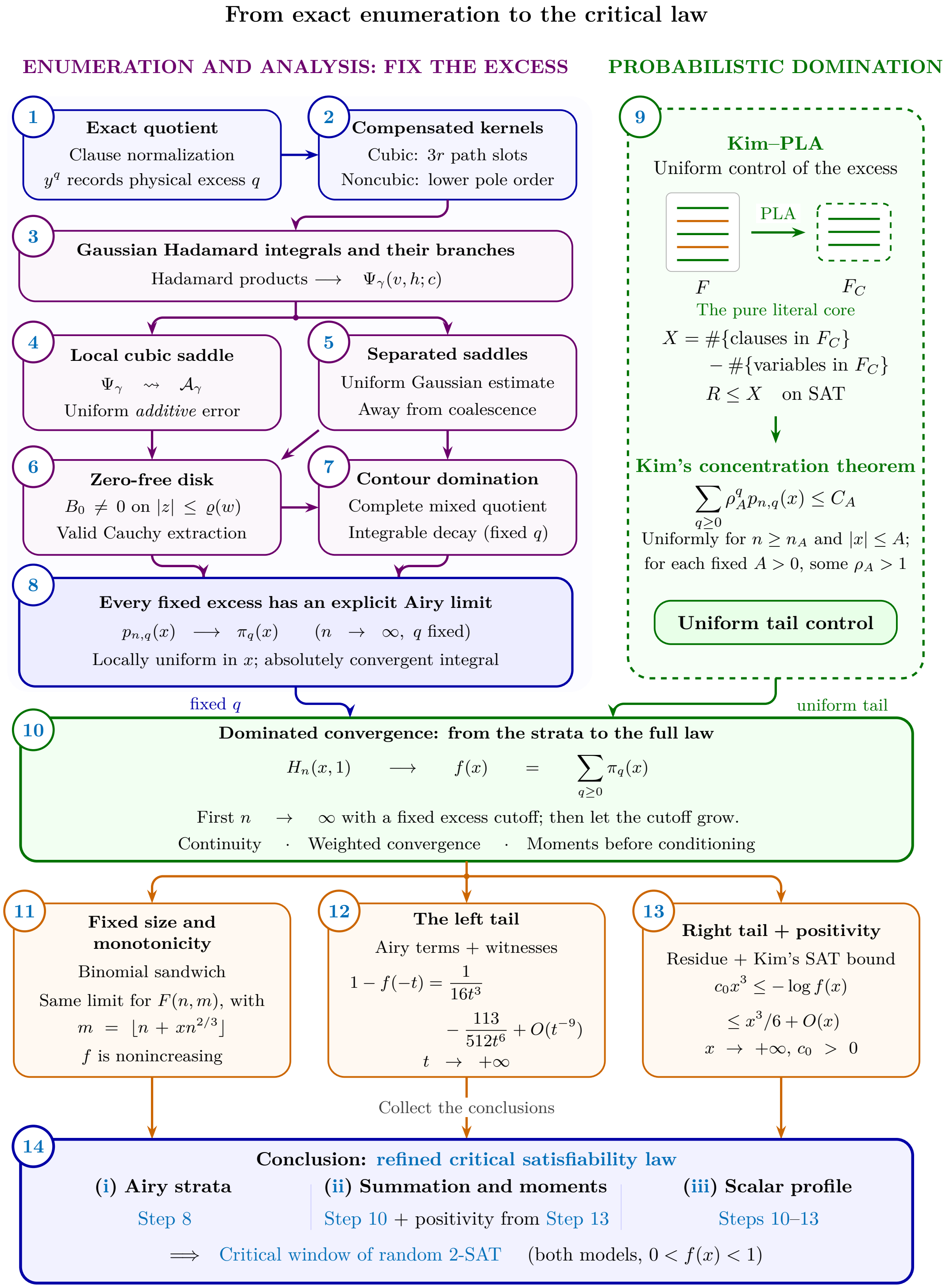
\begin{figure*}[p]
\centering
\begingroup
\tikzset{
 cwmap/card/.style={rounded corners=3mm,draw=blue!65!black,
   line width=.9pt,fill=blue!4,align=center,inner sep=4.5pt,
   font=\fontsize{9}{11}\selectfont,outer sep=0pt},
 cwmap/analytic/.style={cwmap/card,draw=violet!85!black,fill=violet!3},
 cwmap/result/.style={cwmap/card,draw=orange!80!black,fill=orange!5},
 cwmap/badge/.style={cwex/lit,minimum size=7.5mm,
   font=\small\bfseries,inner sep=0pt,fill=white,line width=1.1pt},
 cwmap/link/.style={cwex/arrow,draw=violet!85!black,
   -{Stealth[length=2.5mm,width=1.8mm]},rounded corners=2mm},
 cwmap/prob-link/.style={cwmap/link,draw=green!45!black},
 cwmap/out-link/.style={cwmap/link,draw=orange!80!black},
 cwmap/note/.style={cwex/tag,font=\footnotesize,fill=white,
   inner sep=2pt,text=black!75},
 cwmap/title/.style={font=\small\bfseries,align=center},
 cwmap/core-line/.style={draw=green!45!black,line width=1.1pt}
}
\resizebox{!}{0.84\textheight}{%
\begin{tikzpicture}[x=1cm,y=1cm]
 \node[font=\large\bfseries,align=center] at (8.35,1.80)
   {From exact enumeration to the critical law};
 \node[cwmap/title,text=violet!85!black] at (5.20,.83)
   {ENUMERATION AND ANALYSIS: FIX THE EXCESS};
 \node[cwmap/title,text=green!45!black] at (14.05,.83)
   {PROBABILISTIC DOMINATION};
 \fill[blue!1,rounded corners=4mm]
   (-.12,.28) rectangle (10.67,-10.70);

 \node[cwmap/card,text width=4.25cm,minimum width=4.75cm,
   minimum height=1.65cm] (s1) at (2.55,-.80)
   {\textbf{Exact quotient}\\[3pt]
    Clause normalization\\[2pt]
    $y^q$ records physical excess $q$};
 \node[cwmap/card,text width=4.25cm,minimum width=4.75cm,
   minimum height=1.65cm] (s2) at (8.00,-.80)
   {\textbf{Compensated kernels}\\[3pt]
    Cubic: $3r$ path slots\\[2pt]
    Noncubic: lower pole order};
 \node[cwmap/badge] at (.36,-.10)
   {\hyperref[cw:step-exact-quotient]{1}};
 \node[cwmap/badge] at (5.81,-.10)
   {\hyperref[cw:step-kernels]{2}};
 \draw[cwmap/link,draw=blue!65!black] (s1.east)--(s2.west);

 \node[cwmap/analytic,text width=9.45cm,minimum width=10.20cm,
   minimum height=1.30cm] (s3) at (5.20,-2.85)
   {\textbf{Gaussian Hadamard integrals and their branches}\\[4pt]
    Hadamard products $\longrightarrow\Psi_\gamma(v,h;c)$};
 \node[cwmap/badge,draw=violet!85!black] at (.36,-2.30)
   {\hyperref[cw:step-hadamard]{3}};
 \draw[cwmap/link] (s2.south)--(8.00,-1.94)--(5.20,-1.94)--(s3.north);

 \node[cwmap/analytic,text width=4.15cm,minimum width=4.75cm,
   minimum height=1.75cm] (s4) at (2.55,-5.00)
   {\textbf{Local cubic saddle}\\[4pt]
    $\Psi_\gamma\ \rightsquigarrow\ \mathcal A_\gamma$\\[3pt]
    Uniform \emph{additive} error};
 \node[cwmap/analytic,text width=4.15cm,minimum width=4.75cm,
   minimum height=1.75cm] (s5) at (8.00,-5.00)
   {\textbf{Separated saddles}\\[4pt]
    Uniform Gaussian estimate\\[3pt]
    Away from coalescence};
 \node[cwmap/badge,draw=violet!85!black] at (.36,-4.25)
   {\hyperref[cw:step-local-airy]{4}};
 \node[cwmap/badge,draw=violet!85!black] at (5.81,-4.25)
   {\hyperref[cw:step-simple-saddle]{5}};
 \draw[draw=violet!85!black,line width=1.2pt]
   (s3.south)--(5.20,-3.80);
 \draw[cwmap/link] (5.20,-3.80)-|(s4.north);
 \draw[cwmap/link] (5.20,-3.80)-|(s5.north);
 \fill[violet!85!black] (5.20,-3.80) circle(1.5pt);

 \node[cwmap/analytic,text width=4.15cm,minimum width=4.75cm,
   minimum height=1.75cm] (s6) at (2.55,-7.30)
   {\textbf{Zero-free disk}\\[3pt]
    $B_0\ne0$ on $|z|\le\varrho(w)$\\[3pt]
    Valid Cauchy extraction};
 \node[cwmap/analytic,text width=4.15cm,minimum width=4.75cm,
   minimum height=1.75cm] (s7) at (8.00,-7.30)
   {\textbf{Contour domination}\\[3pt]
    Complete mixed quotient\\[3pt]
    Integrable decay (fixed $q$)};
 \node[cwmap/badge,draw=violet!85!black] at (.36,-6.55)
   {\hyperref[cw:step-zero-free]{6}};
 \node[cwmap/badge,draw=violet!85!black] at (5.81,-6.55)
   {\hyperref[cw:step-contour-domination]{7}};
 \draw[cwmap/link] (s4.south)--(s6.north);
 \draw[cwmap/link] (s5.south)--(s7.north);
 \draw[cwmap/link] (s5.south west)--(s6.north east);
 \draw[cwmap/link] (s6.east)--(s7.west);

 \node[cwmap/card,draw=blue!65!black,fill=blue!7,line width=1.2pt,
   text width=9.40cm,minimum width=10.20cm,minimum height=2.00cm]
   (s8) at (5.20,-9.60)
   {\textbf{Every fixed excess has an explicit Airy limit}\\[4pt]
    $\displaystyle p_{n,q}(x)\longrightarrow\pi_q(x)
        \qquad(n\to\infty,\ q\ \hbox{fixed})$\\[4pt]
    Locally uniform in $x$; absolutely convergent integral};
 \node[cwmap/badge] at (.36,-8.73)
   {\hyperref[cw:step-fixed-excess]{8}};
 \draw[cwmap/link] (s6.south)--(2.55,-8.38)--(3.50,-8.38)
   --([xshift=-1.70cm]s8.north);
 \draw[cwmap/link] (s7.south)--(8.00,-8.38)--(7.10,-8.38)
   --([xshift=1.90cm]s8.north);

 \node[cwex/box,fill=green!3,minimum width=5.45cm,
   minimum height=10.50cm,outer sep=0pt] (s9) at (14.05,-5.20) {};
 \node[cwmap/badge,draw=green!45!black] at (11.55,-.10)
   {\hyperref[cw:excess-domination]{9}};
 \node[cwmap/title,text=green!45!black] at (14.05,-.58)
   {Kim--PLA};
 \node[cwex/tag] at (14.05,-1.03) {Uniform control of the excess};

 \draw[draw=gray!65,fill=white,rounded corners=1mm]
   (12.03,-1.50) rectangle (13.38,-2.95);
 \foreach \yy in {-1.78,-2.26,-2.74}
   \draw[cwmap/core-line] (12.23,\yy)--(13.18,\yy);
 \foreach \yy in {-2.02,-2.50}
   \draw[draw=orange!80!black,line width=1.1pt] (12.23,\yy)--(13.18,\yy);
 \node[cwex/tag] at (12.70,-3.24) {$F$};
 \draw[cwmap/prob-link] (13.60,-2.23)--(14.60,-2.23);
 \node[cwmap/note,text=green!45!black] at (14.10,-1.88) {PLA};
 \draw[cwex/box,fill=white,rounded corners=1.4mm,line width=.9pt]
   (14.82,-1.70) rectangle (16.17,-2.75);
 \foreach \yy in {-1.98,-2.22,-2.46}
   \draw[cwmap/core-line] (15.02,\yy)--(15.97,\yy);
 \node[cwex/tag] at (15.50,-3.24) {$F_C$};
 \node[cwex/tag,font=\footnotesize,text=green!45!black]
   at (14.05,-3.68) {The pure literal core};
 \node[cwex/tag,font=\small] at (14.05,-4.45)
   {$\begin{aligned}
       X={}&\#\{\text{clauses in }F_C\}\\[-1pt]
          &-\#\{\text{variables in }F_C\}
     \end{aligned}$};
 \node[cwex/tag] at (14.05,-5.22) {$R\le X\quad\text{on }\mathrm{SAT}$};
 \draw[cwmap/prob-link] (14.05,-5.62)--(14.05,-6.12);
 \node[cwmap/title,text=green!45!black] at (14.05,-6.52)
   {Kim's concentration theorem};
 \node[cwex/tag] at (14.05,-7.30)
   {$\displaystyle\sum_{q\ge0}\rho_A^q p_{n,q}(x)\le C_A$};
 \node[cwex/tag,font=\footnotesize] at (14.05,-8.12)
   {Uniformly for $n\ge n_A$ and $|x|\le A$;\\[2pt]
    for each fixed $A>0$, some $\rho_A>1$};
 \node[cwmap/card,draw=green!45!black,fill=green!9,
   text width=4.15cm,minimum height=.80cm,font=\small\bfseries]
   at (14.05,-9.42) {Uniform tail control};

 \node[cwmap/card,draw=green!45!black,line width=1.4pt,
   fill=green!5,text width=15.20cm,minimum width=16.45cm,
   minimum height=2.45cm] (s10) at (8.35,-12.50)
   {\textbf{Dominated convergence: from the strata to the full law}\\[5pt]
    $\displaystyle H_n(x,1)\longrightarrow f(x)=\sum_{q\ge0}\pi_q(x)$\\[5pt]
    First $n\to\infty$ with a fixed excess cutoff; then let the cutoff grow.\\[3pt]
    Continuity \quad$\cdot$\quad Weighted convergence
    \quad$\cdot$\quad Moments before conditioning};
 \node[cwmap/badge,draw=green!45!black] at (.36,-11.40)
   {\hyperref[cw:step-summation]{10}};
 \draw[cwmap/link,draw=blue!65!black] (s8.south)
   --(5.20,-10.92)--(6.20,-10.92)--([xshift=-2.15cm]s10.north);
 \node[cwmap/note,text=blue!65!black] at (3.72,-10.94) {fixed $q$};
 \draw[cwmap/prob-link] (s9.south)
   --(14.05,-10.92)--(11.05,-10.92)--([xshift=2.70cm]s10.north);
 \node[cwmap/note,text=green!45!black] at (15.28,-10.94) {uniform tail};

 \draw[draw=orange!80!black,line width=1.2pt]
   (s10.south)--(8.35,-14.10);
 \draw[cwmap/out-link] (8.35,-14.10)-|(2.55,-14.60);
 \draw[cwmap/out-link] (8.35,-14.10)--(8.35,-14.60);
 \draw[cwmap/out-link] (8.35,-14.10)-|(14.15,-14.60);
 \fill[orange!80!black] (8.35,-14.10) circle(1.5pt);

 \node[cwmap/result,text width=4.48cm,minimum width=5.10cm,
   minimum height=3.20cm] (s11) at (2.55,-16.20)
   {\textbf{Fixed size and monotonicity}\\[4pt]
    Binomial sandwich\\[4pt]
    Same limit for $F(n,m)$, with\\[3pt]
    $m=\lfloor n+xn^{2/3}\rfloor$\\[4pt]
    $f$ is nonincreasing};
 \node[cwmap/result,text width=4.48cm,minimum width=5.10cm,
   minimum height=3.20cm] (s12) at (8.35,-16.20)
   {\textbf{The left tail}\\[4pt]
    Airy terms + witnesses\\[4pt]
    $\displaystyle\begin{aligned}
       1-f(-t)&=\frac{1}{16t^3}\\[3pt]
         &\quad-\frac{113}{512t^6}+O(t^{-9})
     \end{aligned}$\\[4pt]
    $t\to+\infty$};
 \node[cwmap/result,text width=4.48cm,minimum width=5.10cm,
   minimum height=3.20cm] (s13) at (14.15,-16.20)
   {\textbf{Right tail + positivity}\\[4pt]
    Residue + Kim's SAT bound\\[4pt]
    $\displaystyle\begin{gathered}
      c_0x^3\le-\log f(x)\\[3pt]
      {}\le x^3/6+O(x)
    \end{gathered}$\\[4pt]
    $x\to+\infty$, $c_0>0$};
 \node[cwmap/badge,draw=orange!80!black] at (.20,-14.74)
   {\hyperref[cw:step-fixed-size]{11}};
 \node[cwmap/badge,draw=orange!80!black] at (6.00,-14.74)
   {\hyperref[cw:step-left-tail]{12}};
 \node[cwmap/badge,draw=orange!80!black] at (11.80,-14.74)
   {\hyperref[cw:step-right-tail]{13}};

 \draw[cwmap/out-link] (s11.south)--(2.55,-18.95);
 \draw[cwmap/out-link] (s12.south)--(8.35,-18.95);
 \draw[cwmap/out-link] (s13.south)--(14.15,-18.95);
 \node[cwmap/note] at (8.35,-18.36) {Collect the conclusions};
 \node[cwmap/card,draw=blue!65!black,fill=blue!5,line width=1.5pt,
   minimum width=16.45cm,minimum height=2.65cm] (s14) at (8.35,-20.275) {};
 \node[cwmap/badge,line width=1.4pt] at (.36,-19.08)
   {\hyperref[cw:step-completion]{14}};
 \node[cwmap/title] at (8.35,-19.34)
   {Conclusion: \hyperref[thm:critical-refined]{refined critical satisfiability law}};
 \draw[blue!20] (5.48,-19.78)--(5.48,-20.62);
 \draw[blue!20] (11.20,-19.78)--(11.20,-20.62);
 \node[cwex/tag,font=\small,text width=4.70cm] at (2.78,-20.13)
   {\textbf{(\ref{it:critical-fixed}) Airy strata}\\[5pt]
    \hyperref[cw:step-fixed-excess]{Step 8}};
 \node[cwex/tag,font=\small,text width=5.25cm] at (8.35,-20.13)
   {\textbf{(\ref{it:critical-sum}) Summation and moments}\\[5pt]
    \hyperref[cw:step-summation]{Step 10}
    + positivity from \hyperref[cw:step-right-tail]{Step 13}};
 \node[cwex/tag,font=\small,text width=4.70cm] at (13.92,-20.13)
   {\textbf{(\ref{it:critical-scalar}) Scalar profile}\\[5pt]
    \hyperref[cw:step-summation]{Steps 10}--\hyperref[cw:step-right-tail]{13}};
 \node[cwex/tag,font=\small] at (8.35,-21.10)
   {$\Longrightarrow$\quad
    \hyperref[thm:main-scalar]{Critical window of random $2$-SAT}
    \quad(both models, $0<f(x)<1$)};
\end{tikzpicture}%
}
\endgroup
\caption[Proof roadmap for the critical satisfiability law]{The thirteen steps and their conclusion.  
Numbers link to the corresponding steps; arrows indicate principal inputs. The fixed-excess
Airy analysis (Steps 1--8) and Kim--PLA domination (Step 9) meet at
dominated convergence (Step 10). Step 13 also uses Kim's supercritical
satisfiability bound, distinct from the concentration theorem used in
Step 9. Its positivity conclusion completes the conditional moments
in assertion~(\ref{it:critical-sum}).}
\label{cw:fig-proof-map}
\end{figure*}

\subsubsection{The exact marked implication quotient}
\label{cw:step-exact-quotient}

Our exponential Hadamard convention is
\[
 \left(\sum_{k\ge0}u_k\frac{z^k}{k!}\right)\od
 \left(\sum_{k\ge0}v_k\frac{z^k}{k!}\right)
 =\sum_{k\ge0}u_kv_k\frac{z^k}{k!}.
\]
Put
\begin{equation}\label{cw:empty-series}
 D_0(z,w)=\sum_{k\ge0}\frac{z^k}{k!(1+w)^{\binom k2}},
 \qquad
 I_0(z,w)=\sum_{k\ge0}\frac{z^k}{2^kk!(1+w)^{k(k-1)}}.
\end{equation}
Let $\mathcal S_r(z,w)$ count ordinary simple strongly connected
digraphs of excess $r\ge1$, with $z$ marking literal vertices and
$w$ marking arcs. The allowed noncomplex components have the following
exponential generating function (EGF for short)
\begin{equation}\label{cw:S0}
 \mathcal S_0(z,w)=z+\sum_{k\ge2}\frac{(wz)^k}{k}
                =(1-w)z-\log(1-wz).
\end{equation}
Here the subscript $0$ means absence of positive excess; it includes
the singleton term $z$.

\begin{figure}[!htbp]
\centering
\begin{tikzpicture}
 \node[cwex/lit] at (0,0) {$a$};
 \node[cwex/tag] at (0,-1.15) {singleton\\$z$};
 \begin{scope}[xshift=4.1cm]
  \node[cwex/lit] (a) at (-.85,0) {$a$};
  \node[cwex/lit] (b) at (.85,0) {$b$};
  \draw[cwex/arc] (a) to[bend left=30] (b);
  \draw[cwex/arc] (b) to[bend left=30] (a);
  \node[cwex/tag] at (0,-1.15) {directed $2$-cycle\\$\frac{t^2}{2}$};
 \end{scope}
 \begin{scope}[xshift=8.5cm]
  \node[cwex/lit] (a) at (0,.65) {$a$};
  \node[cwex/lit] (b) at (.85,-.4) {$b$};
  \node[cwex/lit] (c) at (-.85,-.4) {$c$};
  \draw[cwex/arc] (a)--(b);
  \draw[cwex/arc] (b)--(c);
  \draw[cwex/arc] (c)--(a);
  \node[cwex/tag] at (0,-1.15) {directed $3$-cycle\\$\frac{t^3}{3}$};
 \end{scope}
\end{tikzpicture}
\caption[Building blocks of the zero-excess stratum]{The first building blocks of the stratum $q=0$, with $t=wz$.
The singleton has excess $-1$, and a directed cycle has excess $0$.
Neither pays a power of $y$. Only one representative of each mirror
pair is shown; its partner reverses every arrow and complements
every literal. Arcs between SCCs are reconstructed by the quotient,
so these pictures are not a decomposition of a formula into
independent components.}
\label{cw:fig-noncomplex}
\end{figure}
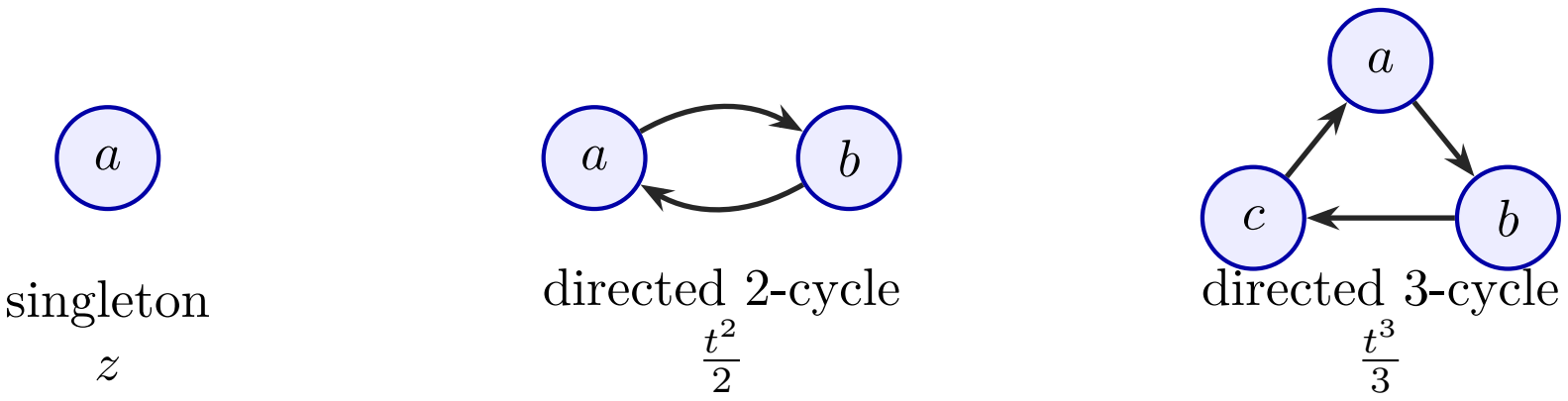
For a cycle on $k$ labelled vertices there are $(k-1)!$ cyclic
orders, hence the EGF contribution $w^kz^k/k=t^k/k$.
This explains both the logarithm in~\eqref{cw:S0} and the inclusion
of directed $2$-cycles. In particular, $q=0$ does not mean that the
implication digraph is acyclic.

We introduce a variable $y$ marking the physical excess:
an SCC of positive excess $r$ receives the weight $y^r$,
while singletons and directed cycles receive weight $1$.
Set
\begin{equation}
 \mathcal S(z,w;y)
 =\mathcal S_0(z,w)+\sum_{r\ge1}y^r\mathcal S_r(z,w).
\end{equation}
In the implication quotient below, this weight is counted
once per unordered mirror pair $\{C,\bar C\}$.
Thus a satisfiable formula $F$ receives the weight $y^{R(F)}$,
not $y^{2R(F)}$.
All marked identities below are initially formal: for fixed
coefficients of $z$ and $w$ only finitely many objects occur.

The implication source decomposition of~\cite{DPR2023} is stated
there for arbitrary families of ordinary SCCs. We need it with
weights attached to mirror pairs, in the following form.

\begin{lemma}[Weighted implication source identity]
\label{cw:weighted-source}
Let $\varphi$ be a function on finite simple strongly connected
digraphs, with values in a commutative \(\mathbb Q\)-algebra, invariant under
isomorphism and under reversal of all arcs. Put
\[
 \mathcal S_\varphi(z,w)
 =\sum_{k\ge1}\frac{z^k}{k!}\sum_{C}\varphi(C)\,w^{e(C)},
\]
where $C$ runs over the strongly connected digraphs on $[k]$.
For a satisfiable formula $F$ put
\[
 \varphi(F)=\prod_{\{C,\bar C\}\in\mathfrak O(F)}\varphi(C),
\]
where $\varphi(C)$ is evaluated on the subdigraph of $D(F)$ induced
by $C$. This is well defined, since complementing the literals maps
$\bar C$ onto the reversal of $C$. Let $\SAT_n$ denote the set of
satisfiable formulas on $n$ labelled variables, and
\[
 \ddot{\mathsf{SAT}}_\varphi(z,w)
 =\sum_{n\ge0}\frac{z^n}{2^nn!(1+w)^{n(n-1)}}
  \sum_{F\in\SAT_n}\varphi(F)\,w^{|F|}.
\]
Then, as formal power series in $z$,
\begin{equation}\label{cw:weighted-source-identity}
 \bigl(e^{-\mathcal S_\varphi(z,w)}\od D_0(z,w)\bigr)
 \ddot{\mathsf{SAT}}_\varphi(z,w)
 =e^{-\mathcal S_\varphi(2z,w)/2}\od I_0(z,w).
\end{equation}
\end{lemma}

\begin{proof}
For the indicator function of a family of SCCs, this
is~\cite[Proposition~4.5]{DPR2023} without contradictory components;
$D_0$ and $I_0$ are the generating functions of arc-free digraphs and
of arc-free implication digraphs. We repeat the inclusion--exclusion
argument with weights.

Fix $F\in\SAT_n$. A \emph{selection} is a set $T$ of source SCCs
of $D(F)$ containing at most one representative of each isolated
mirror pair. Its sign is $(-1)^{|T|}$. If $D(F)$ has $a$ non-isolated
source SCCs and $b$ isolated mirror pairs, the signed number of
selections is $(1-1)^a(1-2)^b$. If some SCC of $D(F)$ is not isolated,
the condensation has a non-isolated source, so $a\ge1$ and this sum
vanishes. Otherwise it equals $(-1)^b$.

Consequently, the sum of $(-1)^{|T|}\varphi(F)w^{|F|}$ over all pairs
$(F,T)$ retains only the formulas whose implication digraphs are
disjoint unions of isolated mirror pairs. Choosing the signs of the
literals of one representative, and identifying the two
representatives, gives the exponential generating function
$\mathcal S_\varphi(2z,w)/2$ for one unordered isolated pair.
With the sign $-1$ per pair and the normalization of
$\ddot{\mathsf{SAT}}_\varphi$, these formulas give the right-hand side
of~\eqref{cw:weighted-source-identity}.

Now decompose the pairs $(F,T)$. The selected SCCs are ordinary and no
two of them are mirror images, so they cover $k$ variables, with
exactly one selected literal on each. Deleting these variables leaves
a satisfiable formula $F'$ on the other $n-k$ variables. The SCCs of
$D(F')$ are those of $D(F)$ outside $T\cup\bar T$, with the same
internal arcs. Besides the internal clauses of the selected SCCs, the
clauses of $F$ meeting the deleted variables are the clauses
$\bar u\vee v$ with $u$ selected and $v$ not selected: any other
such clause would give an arc entering a selected source.
There are $2k(n-k)+\binom k2$ clauses $\bar u\vee v$, and any subset
of them may be present: their arcs leave a selected source or enter its
mirror sink, so no SCC is created or merged. This gives a bijection
between the pairs $(F,T)$ and the triples formed by the signed selected
SCCs, the formula $F'$, and a subset of these clauses. Moreover
$\varphi(F)=\varphi(F')\prod_{C\in T}\varphi(C)$. The factor $2^k$ for
the signs of the selected literals and the binomial coefficient
$\binom nk$ cancel against the normalizations, and
\[
 n(n-1)-(n-k)(n-k-1)-2k(n-k)-\binom k2=\binom k2 .
\]
Hence the selected SCCs contribute
$e^{-\mathcal S_\varphi(z,w)}\od D_0(z,w)$, multiplied by
$\ddot{\mathsf{SAT}}_\varphi(z,w)$ for $F'$. This is the left-hand side
of~\eqref{cw:weighted-source-identity}.
\end{proof}

We use Lemma~\ref{cw:weighted-source} with $\varphi(C)=y^{r(C)}$,
where $r(C)=(e(C)-v(C))_+$. Then $\mathcal S_\varphi=\mathcal S(z,w;y)$
and, by~\eqref{eq:physical-sat-excess}, $\varphi(F)=y^{R(F)}$.
Writing $\ddot{\mathsf{SAT}}(z,w;y)$ for
$\ddot{\mathsf{SAT}}_\varphi(z,w)$, we obtain
\begin{equation}\label{cw:source-identity}
 \bigl(e^{-\mathcal S(z,w;y)}\od D_0(z,w)\bigr)
 \ddot{\mathsf{SAT}}(z,w;y)
 =e^{-\mathcal S(2z,w;y)/2}\od I_0(z,w).
\end{equation}
The lemma is used again with weights that vanish on some classes of
SCCs, which removes every formula having a mirror pair in such a
class, and with markers of kernel types
in~\S~\ref{kl:step-marking}. The signed terms in these identities
are auxiliary inclusion--exclusion terms.

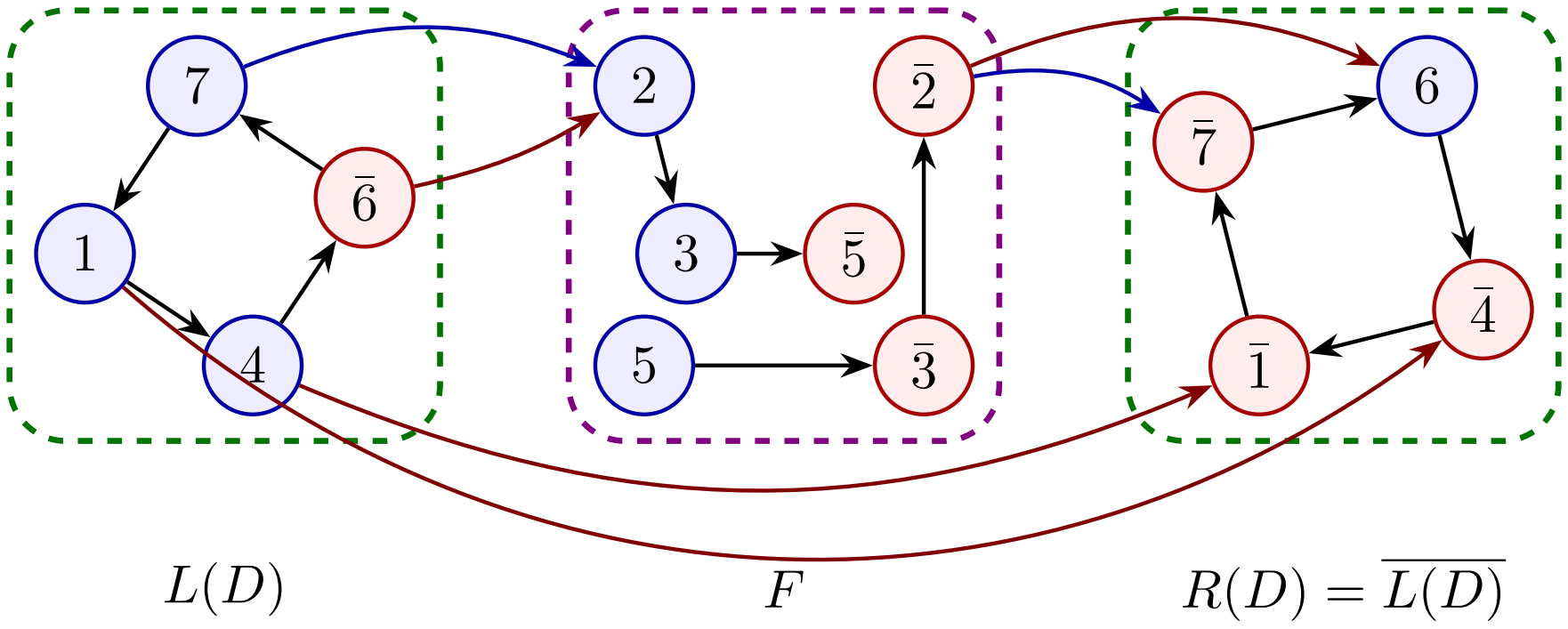
\begin{figure}[htbp]
\centering
\resizebox{0.70\linewidth}{!}{%
\begin{tikzpicture}[>=Stealth,thick,
 cwblue/.style={circle,draw=blue!65!black,fill=blue!7,minimum size=7mm,inner sep=1pt},
 cwred/.style={circle,draw=red!65!black,fill=red!7,minimum size=7mm,inner sep=1pt}]
 \node[cwblue] (x) at (-1,-.2) {$1$};
 \node[cwblue] (y) at (.2,-1) {$4$};
 \node[cwred] (z) at (1,.2) {$\bar6$};
 \node[cwblue] (t) at (-.2,1) {$7$};
 \node[cwblue] (aa) at (3,1) {$2$};
 \node[cwblue] (bb) at (3.3,-.2) {$3$};
 \node[cwblue] (cc) at (3,-1) {$5$};
 \node[cwred] (aaa) at (5,1) {$\bar2$};
 \node[cwred] (bbb) at (5,-1) {$\bar3$};
 \node[cwred] (ccc) at (4.5,-.2) {$\bar5$};
 \node[cwred] (xx) at (7.4,-1) {$\bar1$};
 \node[cwred] (yy) at (9,-.6) {$\bar4$};
 \node[cwblue] (zz) at (8.6,1) {$6$};
 \node[cwred] (tt) at (7,.6) {$\bar7$};
 \draw[->] (x)--(y); \draw[->] (y)--(z);
 \draw[->] (z)--(t); \draw[->] (t)--(x);
 \draw[->] (yy)--(xx); \draw[->] (zz)--(yy);
 \draw[->] (tt)--(zz); \draw[->] (xx)--(tt);
 \draw[->] (bb)--(ccc); \draw[->] (cc)--(bbb);
 \draw[->] (aa)--(bb); \draw[->] (bbb)--(aaa);
 \node[draw=green!45!black,dashed,very thick,rounded corners=4mm,
  fit=(x)(y)(z)(t),inner sep=5pt] {};
 \node[draw=green!45!black,dashed,very thick,rounded corners=4mm,
  fit=(xx)(yy)(zz)(tt),inner sep=5pt] {};
 \node[draw=violet,dashed,very thick,rounded corners=4mm,
  fit=(aa)(aaa)(cc)(bbb),inner sep=5pt] {};
 \draw[->,red!50!black] (y) to[bend right=23] (xx);
 \draw[->,red!50!black] (x) to[bend right=39] (yy);
 \draw[->,red!50!black] (z) to[bend right=9] (aa);
 \draw[->,red!50!black] (aaa) to[bend left=23] (zz);
 \draw[->,blue!65!black] (t) to[bend left=22] (aa);
 \draw[->,blue!65!black] (aaa) to[bend left=22] (tt);
 \node at (0,-2.6) {$L(D)$};
 \node at (4,-2.6) {$F$};
 \node at (8,-2.6) {$R(D)=\overline{L(D)}$};
\end{tikzpicture}}
\caption[An implication-product configuration]{An implication-product configuration from
\cite{DPR2023}. Each arc has its reversed complementary partner.
The green boxes contain a source component and its mirror sink.
The purple box contains the intervening formula, which need not
be strongly connected. The green components form one pair.}
\label{cw:fig-implication}
\end{figure}

If $s_n(w,y)=\sum_{F\in\SAT}w^{|F|}y^{R(F)}$, then
$[z^n]\ddot{\mathsf{SAT}}=s_n(w,y)/
(2^nn!(1+w)^{n(n-1)})$. The probability of a clause set of size $m$
is $(1-p)^{N_n}w^m$. Consequently,
\begin{equation}\label{eq:critical-DPR}
 H_n(x,y):=\sum_{q\ge0}p_{n,q}(x)y^q
 =\frac{2^nn!}{(1+w)^{n(n-1)}}[z^n]\,
 \frac{e^{-\mathcal S(2z,w;y)/2}\od I_0(z,w)}
      {e^{-\mathcal S(z,w;y)}\od D_0(z,w)}.
\end{equation}
The prefactor follows from the Bernoulli clause model.
Indeed, there are $N_n=2n(n-1)$ possible clauses, and a
formula $F$ with $m$ clauses has probability
\[
 p^m(1-p)^{N_n-m}=(1-p)^{N_n}w^m.
\]
On the other hand, the normalization of the implication
generating function gives
\[
 \sum_{F\in\SAT}w^{|F|}y^{R(F)}
 =2^nn!(1+w)^{n(n-1)}
   [z^n]\ddot{\mathsf{SAT}}(z,w;y).
\]
Since $1-p=\frac{1}{(1+w)}$, multiplication by
$(1-p)^{N_n}$ yields the prefactor
\[
 (1-p)^{N_n}\,2^nn!(1+w)^{n(n-1)}
 =\frac{2^nn!}{(1+w)^{n(n-1)}}.
\]

As an independent check, we compared~\eqref{eq:critical-DPR}, as an
identity between polynomials in $w$ and $y$, with an exhaustive
enumeration of all $2^{N_n}$ clause sets for $n\le4$; the two sides
agree. For instance, $2\,397$ of the $2^{12}$ clause sets on three
variables and $3\,049\,713$ of the $2^{24}$ clause sets on four
variables are satisfiable. For $n=5$ and $n=6$, the coefficients of
$w^m$ agree for $m\le9$ and $m\le7$, respectively. For $n=6$, the
formulas whose complex mirror pairs are exactly two pairs of excess
one, obtained from Lemma~\ref{cw:weighted-source} with a weight
vanishing on excess at least two, also agree with a direct count.
The polynomial $T_{3,1}$ computed below is the coefficient of $y$
for $n=3$.

Write numerator and denominator of the EGF part of~\eqref{eq:critical-DPR} as $\sum A_jy^j$ and $\sum B_jy^j$,
respectively, 
and their quotient as $\sum Q_qy^q$.
Since $B_0(0,w)=1$, the series $B_0(z,w)$ is
invertible as a formal power series in $z$;
hence formal division in $y$ is well defined.
Before applying the respective Hadamard products, the two
exponential factors expand as
\begin{equation}\label{eq:critical-first-decorations}
\begin{aligned}
 e^{-\mathcal S(2z,w;y)/2}
 &=e^{-\mathcal S_0(2z,w)/2}
 \Biggl(
 1-\frac y2\mathcal S_1(2z,w)\\
 &\qquad
 +y^2\left(
 \frac{\mathcal S_1(2z,w)^2}{8}
 -\frac{\mathcal S_2(2z,w)}{2}
 \right)+O(y^3)
 \Biggr),\\
 e^{-\mathcal S(z,w;y)}
 &=e^{-\mathcal S_0(z,w)}
 \Biggl(
 1-y\mathcal S_1(z,w)\\
 &\qquad
 +y^2\left(
 \frac{\mathcal S_1(z,w)^2}{2}
 -\mathcal S_2(z,w)
 \right)+O(y^3)
 \Biggr).
\end{aligned}
\end{equation}
Here $O(y^3)$ denotes terms of degree at least three in
the formal variable $y$.
Applying $\od I_0(z,w)$ to the first expansion yields
the coefficients $A_j(z,w)$; applying $\od D_0(z,w)$
to the second yields the coefficients $B_j(z,w)$.
Thus
\begin{equation}\label{eq:critical-quotient-recursion}
\begin{aligned}
 Q_0&=A_0/B_0,\\
 Q_1&=A_1/B_0-A_0B_1/B_0^2,\\
 Q_2&=A_2/B_0-(A_1B_1+A_0B_2)/B_0^2+A_0B_1^2/B_0^3,\\
 Q_q&=B_0^{-1}\left(A_q-\sum_{j=1}^qB_jQ_{q-j}\right).
\end{aligned}
\end{equation}
Equivalently,
\begin{equation}\label{cw:canonical-quotient}
 Q_q=\sum_{\substack{k\ge0,\ j_0\ge0,\ j_1,\ldots,j_k\ge1\\
                      j_0+j_1+\cdots+j_k=q}}
 (-1)^k\,\frac{A_{j_0}B_{j_1}\cdots B_{j_k}}{B_0^{k+1}}.
\end{equation}
Here $k\le q$, and only $\mathcal S_1,\ldots,\mathcal S_q$ enter.
Each monomial has exactly one numerator-scale factor.

\paragraph{Reading the first three strata $\mathbf{q \in \{0,1,2\}}$.}
The coefficient of $y^q$ records the sum of the positive internal
excesses, once per mirror pair. Thus the possibilities are
\[
\begin{array}{c|l}
q&\text{complex mirror pairs}\\ \hline
0&\text{none: only singletons and directed cycles}\\
1&\text{one pair of excess }1\\
2&\text{one pair of excess }2\text{, or two pairs of excess }1.
\end{array}
\]
There may also be any number of noncomplex components in the last
two rows. The polynomial parts of the first three decorations are
particularly useful to keep visible. Denote them by
$U_j(z,w)$ and $V_j(z,w)$, respectively:
\[
\begin{array}{c|c|c}
j&U_j(z,w)&V_j(z,w)\\ \hline
0&1&1\\[3pt]
1&-\mathcal S_1(2z,w)/2&-\mathcal S_1(z,w)\\[3pt]
2&
\mathcal S_1(2z,w)^2/8-\mathcal S_2(2z,w)/2&
\mathcal S_1(z,w)^2/2-\mathcal S_2(z,w).
\end{array}
\]
The corresponding numerator and denominator coefficients are
\[
\begin{aligned}
 A_j(z,w)
 &=\bigl[e^{-\mathcal S_0(2z,w)/2}U_j(z,w)\bigr]
       \od I_0(z,w),\\
 B_j(z,w)
 &=\bigl[e^{-\mathcal S_0(z,w)}V_j(z,w)\bigr]
       \od D_0(z,w),
 \qquad j=0,1,2.
\end{aligned}
\]
Here the Hadamard products act in the variable $z$.

Finally, with
\[
 \mathcal C_n(w)=2^nn!(1+w)^{-n(n-1)},
 \qquad w=\frac{p_n(x)}{1-p_n(x)},
\]
equation~\eqref{eq:critical-DPR} gives, exactly and for every $q\ge0$,
\begin{equation}\label{cw:first-strata-exact}
 [y^q]H_n(x,y)=p_{n,q}(x)
 =\mathcal C_n(w)[z^n]Q_q(z,w),
\end{equation}
where $Q_0,Q_1,Q_2$ are the quotients displayed
in~\eqref{eq:critical-quotient-recursion}.
In particular, neither $\mathcal S_2(z,w)$ nor
$\mathcal S_2(z,w)+\mathcal S_1(z,w)^2/2$ directly gives
the probability $p_{n,2}(x)$.
The signed exponential expansions, the two different
Hadamard multipliers, and formal division must be performed
before coefficient extraction and Bernoulli normalization.
The following examples make each of the SCC blocks
in this calculation explicit.
\FloatBarrier

\subsubsection{Finite kernels, compensation, and loss of poles}
\label{cw:step-kernels}

Suppress all vertices with in-degree and out-degree one in a
complex strongly connected digraph. Suppression removes one vertex
and one net arc, preserving excess. The resulting strongly connected
multigraph $K$ has minimum total degree three. If $r=e(K)-v(K)$,
\begin{equation}\label{cw:kernel-bounds}
 3v(K)\le2e(K),\qquad v(K)\le2r,\qquad e(K)\le3r.
\end{equation}
There are finitely many kernels at fixed $r$, loops and parallel
arcs included. Equality $e(K)=3r$ characterizes cubic kernels,
whose vertices have degree pairs
$(d^-(v),d^+(v))\in\{(1,2),(2,1)\}$,
where $d^-(v)$ and $d^+(v)$ denote the in-degree
and out-degree, respectively.

\paragraph{One kernel arc, one sequence of internal vertices.}
Put $t=wz$ within the combinatorial examples of this step.
The endpoints of a substituted path have already been counted
among the kernel vertices. With $\ell\ge0$ internal vertices,
the path contains $\ell+1$ arcs and has weight
$w^{\ell+1}z^\ell=wt^\ell$. Since its internal labels are ordered
along the path, the $\ell!$ orders cancel the EGF denominator
$\ell!$. There is therefore no extra factorial in
\begin{equation}\label{cw:path-series}
 L=L(z,w)=\sum_{\ell\ge0}w^{\ell+1}z^\ell
           =\frac{w}{1-t}.
\end{equation}

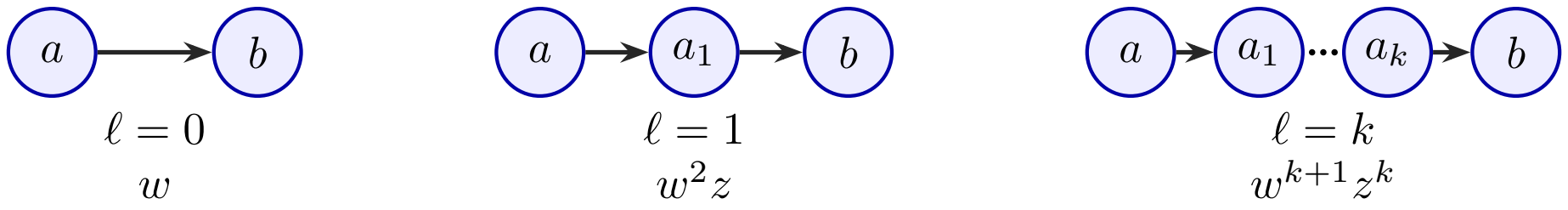
\begin{figure}[!htbp]
\centering
\begin{tikzpicture}
 \node[cwex/lit] (a0) at (0,0) {$a$};
 \node[cwex/lit] (b0) at (1.6,0) {$b$};
 \draw[cwex/arc] (a0)--(b0);
 \node[cwex/tag] at (.8,-.8) {$\ell=0$\\$w$};
 \begin{scope}[xshift=3.8cm]
  \node[cwex/lit] (a1) at (0,0) {$a$};
  \node[cwex/lit] (b1) at (2.4,0) {$b$};
  \node[cwex/lit] (u) at (1.2,0) {$a_1$};     
  \draw[cwex/arc] (a1)--(u);
  \draw[cwex/arc] (u)--(b1);
  \node[cwex/tag] at (1.2,-.8) {$\ell=1$\\$w^2z$};
 \end{scope}
 \begin{scope}[xshift=8.4cm]
  \node[cwex/lit] (a2) at (0,0) {$a$};
  \node[cwex/lit] (b2) at (3,0) {$b$};
  \node[cwex/lit] (u) at (1,0) {$a_1$};
  \node[cwex/lit] (v) at (2,0) {$a_k$};
  \draw[cwex/arc] (a2)--(u);
  \path[decorate,
      decoration={markings,
        mark=at position 0.2 with {\fill circle (0.7pt);},
        mark=at position 0.5 with {\fill circle (0.7pt);},
        mark=at position 0.8 with {\fill circle (0.7pt);}}]
      (u)--(v);
  \draw[cwex/arc] (v)--(b2);
  \node[cwex/tag] at (1.5,-.8) {$\ell=k$\\$w^{k+1}z^{k}$};
 \end{scope}
\end{tikzpicture}
\caption[Subdividing a directed kernel arc]{The first three substitutions for one directed kernel arc.
The white internal vertices disappear under suppression. Each
insertion adds one vertex and one arc, so it preserves excess.
The geometric series in~\eqref{cw:path-series} includes all lengths,
before restrictions that exclude loops and repeated arcs in the
expanded simple digraph.}
\label{cw:fig-path-substitution}
\end{figure}

We first focus on the path-substitution factor, leaving
the compensating coefficient and the simplicity corrections
to the next paragraph.
For a kernel with $v$ vertices and $e$ arcs, this factor is
$z^vL^e$. A cubic kernel of excess $r$ has $v=2r$ and $e=3r$,
and therefore yields
\begin{equation}\label{cw:cubic-path-count}
 z^{2r}\left(\frac{w}{1-wz}\right)^{3r}
       =\frac{w^rt^{2r}}{(1-t)^{3r}}.
\end{equation}
The exponent $3r$ counts path slots. It does not arise by counting
the mirror component a second time: its paths and their lengths
are forced by those of the chosen representative. A noncubic
kernel has fewer than $3r$ slots and hence a smaller possible pole
order. The critical length scale is determined later, by the
analysis near $t=1$; it is not an assumption in the substitution.

\paragraph{Compensation and the exact simplicity corrections.}
The compensation convention can be stated using adjacency matrices.
On the vertex set $[v]$, let $m_{ij}$ count the arcs $i\to j$,
and put $e=\sum_{i,j}m_{ij}$.
Before imposing simplicity restrictions, the corresponding
weighted contribution is
\[
 \frac{z^vL^e}{v!\prod_{i,j}m_{ij}!},
 \qquad L=\frac{w}{1-t},\quad t=wz.
\]
We sum over all adjacency matrices of the kernels under
consideration on $[v]$.
By the standard enumerative argument for graph
labellings \cite[Section~1.1]{HararyPalmer1973}, a directed
isomorphism class $K$ has
$v!/|\operatorname{Aut}_V(K)|$ distinct vertex labellings.
Here $\operatorname{Aut}_V(K)$ consists of the vertex
permutations preserving every arc multiplicity.
Since $\prod_{i,j}m_{ij}!$ is invariant under relabelling,
the total contribution of this class is
\[
 \frac{v!}{|\operatorname{Aut}_V(K)|}
 \frac{z^vL^e}{v!\prod_{i,j}m_{ij}!}
 =\kappa(K)z^vL^e,
\]
where
\begin{equation}\label{cw:kernel-class-weight}
 \kappa(K)
 =\frac1{|\operatorname{Aut}_V(K)|\prod_{i,j}m_{ij}!}.
\end{equation}
The vertex automorphisms account for equivalent vertex
labellings, while each factor $m_{ij}!$ compensates for
permutations of the parallel path slots from $i$ to $j$.

To recover simple digraphs, every kernel loop must be
replaced by a path with at least one internal vertex.
In a bundle of $m\ge1$ parallel arcs between distinct
endpoints, at most one substituted path may have no
internal vertex.
Thus the unrestricted bundle factor $L^m/m!$ is replaced by
\[
 \frac{(L-w)^m+mw(L-w)^{m-1}}{m!}.
\]
After extracting $w^m$, this becomes
\begin{equation}\label{cw:simple-path-factors}
 \frac1{m!}\left[
       \left(\frac{t}{1-t}\right)^m+
       m\left(\frac{t}{1-t}\right)^{m-1}\right].
\end{equation}
The first term makes all $m$ paths nonempty internally;
the second chooses the unique unsubdivided path, in $m$ ways.
The factor $1/m!$ already accounts for this bundle's
parallel-arc compensation and is not applied a second time.

For a bundle of $m$ loops, every substituted path must
have an internal vertex, so the factor is instead
\[
 \frac{(L-w)^m}{m!}
 =\frac{w^m}{m!}\left(\frac{t}{1-t}\right)^m.
\]
Oppositely oriented arcs impose no joint restriction:
directed $2$-cycles are legal.
The labelled product places the internal vertices of all
substituted paths on mutually disjoint label sets, also
disjoint from the kernel vertices. This prevents any
additional collisions between the substituted paths.
\FloatBarrier

\paragraph{Excess one: the cubic theta and the noncubic figure eight.}
At $r=1$,~\eqref{cw:kernel-bounds} leaves at most two kernel
vertices. With two vertices, strong connectivity and total
degree three force two arcs in one direction and one in the other;
a loop would use two incidences and leave its vertex unable to
communicate in both directions with the other vertex. With one
vertex there are two loops. These are the only two kernels.

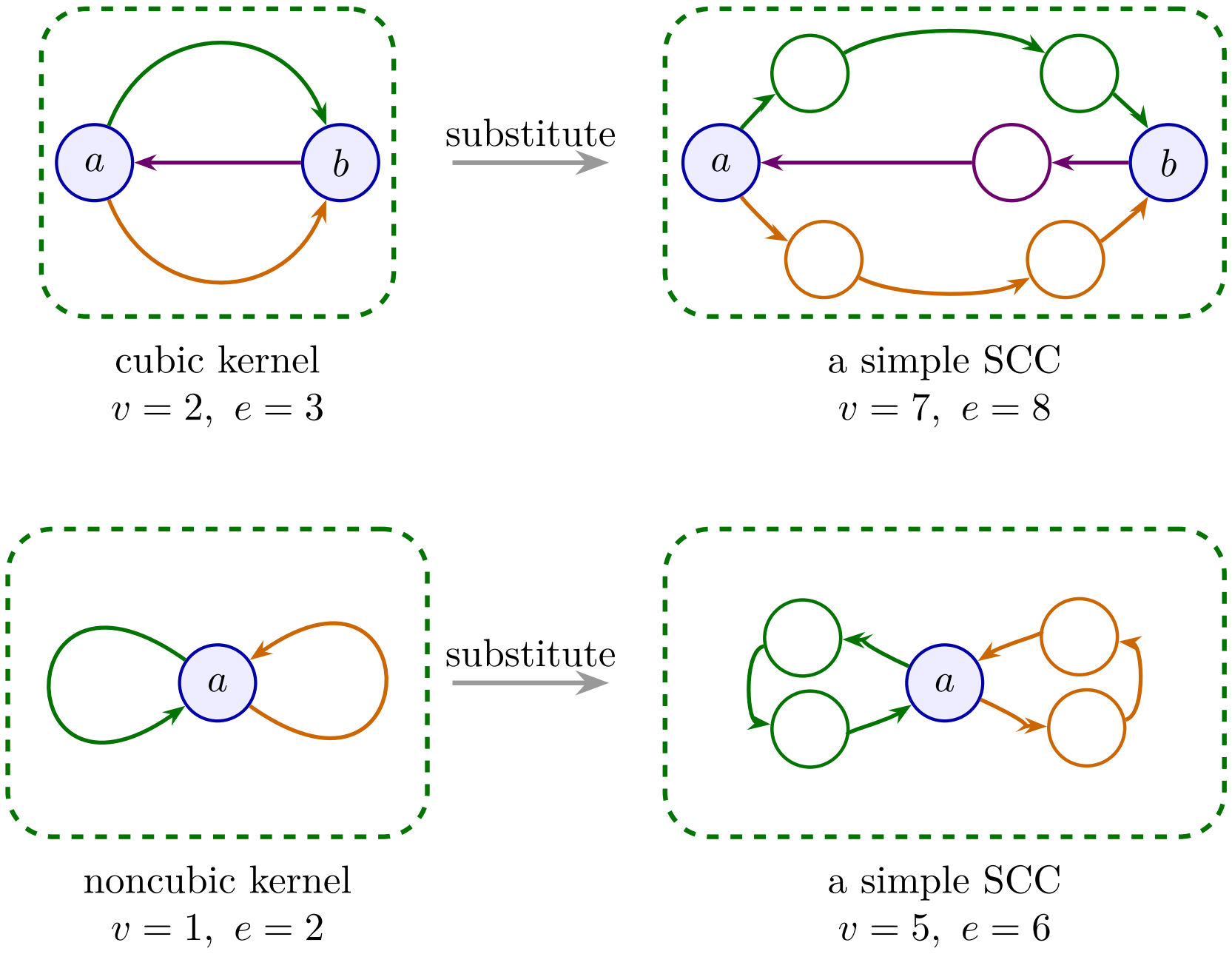
\begin{figure}[!htbp]
\centering
\begin{tikzpicture}[
 ka/lit/.style={circle,draw=blue!65!black,fill=blue!7,
  line width=.8pt,minimum size=6.8mm,inner sep=1pt,font=\small},
 ka/internal/.style={circle,fill=white,line width=.85pt,
  minimum size=6.8mm,inner sep=0pt},
 ka/arc/.style={-{Stealth[length=2mm,width=1.45mm]},line width=1pt},
 ka/box/.style={draw=green!45!black,dashed,very thick,
  rounded corners=4mm},
 ka/arrow/.style={-{Stealth[length=3mm,width=2.2mm]},
  line width=1.2pt,draw=gray!80},
 ka/tag/.style={font=\small,align=center}
]
\begin{scope}
\node[ka/lit] (a) at (0,0) {$a$};
\node[ka/lit] (b) at (2.2,0) {$b$};
\draw[ka/arc,draw=green!45!black] (a) .. controls (.5,1.3) and (1.7,1.3) .. (b);
\draw[ka/arc,draw=orange!80!black] (a) .. controls (.5,-1.3) and (1.7,-1.3) .. (b);
\draw[ka/arc,draw=violet!85!black] (b)--(a);
\node[ka/box,minimum width=3.15cm,minimum height=2.75cm] at (1.1,0) {};
\node[ka/tag] at (1.1,-2) {cubic kernel\\$v=2,\ e=3$};
\end{scope}
\draw[ka/arrow] (3.2,0)--node[above,ka/tag]{substitute}(4.6,0);
\begin{scope}[xshift=5.6cm]
\node[ka/lit] (a) at (0,0) {$a$};
\node[ka/lit] (b) at (4,0) {$b$};
\node[ka/internal,draw=green!45!black] (g0) at (0.79568,0.79695) {};
\node[ka/internal,draw=green!45!black] (g1) at (3.20432,0.79695) {};
\draw[ka/arc,draw=green!45!black] (a) .. controls (0.20700,0.34500) and (0.48277,0.61065) .. (g0);
\draw[ka/arc,draw=green!45!black] (g0) .. controls (1.53032,1.23435) and (2.46968,1.23435) .. (g1);
\draw[ka/arc,draw=green!45!black] (g1) .. controls (3.51723,0.61065) and (3.79300,0.34500) .. (b);
\node[ka/internal,draw=orange!80!black] (o0) at (0.91994,-0.86580) {};
\node[ka/internal,draw=orange!80!black] (o1) at (3.08006,-0.86580) {};
\draw[ka/arc,draw=orange!80!black] (a) .. controls (0.23400,-0.39000) and (0.55588,-0.67860) .. (o0);
\draw[ka/arc,draw=orange!80!black] (o0) .. controls (1.59206,-1.21140) and (2.40794,-1.21140) .. (o1);
\draw[ka/arc,draw=orange!80!black] (o1) .. controls (3.44412,-0.67860) and (3.76600,-0.39000) .. (b);
\node[ka/internal,draw=violet!85!black] (p) at (2.6,0) {};
\draw[ka/arc,draw=violet!85!black] (b)--(p);
\draw[ka/arc,draw=violet!85!black] (p)--(a);
\node[ka/box,minimum width=5cm,minimum height=2.75cm] at (2,0) {};
\node[ka/tag] at (2,-2) {a simple SCC\\$v=7,\ e=8$};
\end{scope}
\begin{scope}[yshift=-4.65cm]
\node[ka/lit] (a) at (1.1,0) {$a$};
\draw[ka/arc,draw=green!45!black] (a) .. controls (-.8,1.35) and (-.8,-1.35) .. (a);
\draw[ka/arc,draw=orange!80!black] (a) .. controls (3,-1.35) and (3,1.35) .. (a);
\node[ka/box,minimum width=3.75cm,minimum height=2.75cm] at (1.1,0) {};
\node[ka/tag] at (1.1,-2) {noncubic kernel\\$v=1,\ e=2$};
\draw[ka/arrow] (3.2,0)--node[above,ka/tag]{substitute}(4.6,0);
\node[ka/lit] (b) at (7.6,0) {$a$};
\node[ka/internal,draw=green!45!black] (lg0) at (6.33016,0.40173) {};
\node[ka/internal,draw=green!45!black] (lg1) at (6.39616,-0.41259) {};
\draw[ka/arc,draw=green!45!black] (b) .. controls (6.60472,0.45994) and (7.02800,0.37700) .. (lg0);
\draw[ka/arc,draw=green!45!black] (lg0) .. controls (5.80216,0.28979) and (5.82416,-0.34415) .. (lg1);
\draw[ka/arc,draw=green!45!black] (lg1) .. controls (6.67072,-0.44544) and (7.07200,-0.34800) .. (b);
\node[ka/internal,draw=orange!80!black] (lo0) at (8.86984,-0.40173) {};
\node[ka/internal,draw=orange!80!black] (lo1) at (8.80384,0.41259) {};
\draw[ka/arc,draw=orange!80!black] (b) .. controls (8.59528,-0.45994) and (8.17200,-0.37700) .. (lo0);
\draw[ka/arc,draw=orange!80!black] (lo0) .. controls (9.39784,-0.28979) and (9.37584,0.34415) .. (lo1);
\draw[ka/arc,draw=orange!80!black] (lo1) .. controls (8.52928,0.44544) and (8.12800,0.34800) .. (b);
\node[ka/box,minimum width=5cm,minimum height=2.75cm] at (7.6,0) {};
\node[ka/tag] at (7.6,-2) {a simple SCC\\$v=5,\ e=6$};
\end{scope}
\end{tikzpicture}
\caption[Excess-one kernels and their subdivisions]{The two excess-one kernels and sample substitutions.
The two figures in the right column are merely examples from larger families and
we omit the labels along the internal paths for clarity.
Each colour follows one directed path, with an arrow on every arc;
the white vertices have in-degree and out-degree one.
Reading from right to left gives suppression, and every graph has
$e-v=1$. The two kernel loops in the lower row become directed
cycles of length three here; in general their length is at least
two. Neither expanded SCC contains a loop. A single representative
of each mirror pair is shown, with its SCC boundary in dashed green.}
\label{cw:fig-kernel}
\end{figure}

For the cubic kernel, the unrestricted contribution is
$z^2L^3/2$. The two parallel paths form an unordered pair, but
they cannot both be reduced to the direct arc $a\to b$.
Their combined factor is therefore $(L^2-w^2)/2!$, giving
\begin{equation}\label{cw:S1-cubic-exact}
 {\mathcal S_{1,\mathrm{cub}}(z,w)
   =\frac{z^2}{2}L(L^2-w^2)
   =\frac{wt^3(2-t)}{2(1-t)^3}.}
\end{equation}
For the noncubic kernel, each loop must receive at least one
internal vertex. Its path factor is $L-w=wt/(1-t)$, and the two
loops can be exchanged. Thus
\begin{equation}\label{cw:S1-noncubic-exact}
 {\mathcal S_{1,\mathrm{noncub}}(z,w)
   =\frac z2(L-w)^2
   =\frac{wt^3}{2(1-t)^2}.}
\end{equation}
The loops belong to the compressed kernel, not to the legal
clause set. Adding the two contributions gives the exact block
\begin{equation}\label{cw:S1-exact}
 \mathcal S_1(z,w)
 =\frac{wt^3(3-2t)}{2(1-t)^3}
 =\frac32w^4z^3+\frac72w^5z^4+6w^6z^5+9w^7z^6+\cdots.
\end{equation}
In particular,
\[
 \mathcal S_1(z,w)=\frac{w}{2(1-t)^3}
                  +O\!\left(\frac{w}{(1-t)^2}\right) \mbox{ and }
 s_1=\frac12.
\]
The cubic contribution alone supplies the leading pole.
The noncubic one is present in the exact finite-size series, with
one fewer path factor. These substitutions are those of the simple
digraph model with directed $2$-cycles allowed
\cite[Lemma~3.12 and Corollary~3.17]{DPRRW2024}.
\FloatBarrier

\paragraph{A complete finite example: $\mathbf{T_{3,1}(w)}$.}
Let $T_{3,1}(w)$ count satisfiable formulas on three labelled
underlying variables with $R(F)=1$, with weight $w^{m(F)}$ for
their clauses. A simple SCC of positive excess needs at least
three vertices. Since a satisfiable SCC cannot contain both signs
of a variable, the entire implication digraph in this example
consists of exactly two SCCs, $C$ and $\bar C$, each with
$(v,e,r)=(3,4,1)$. Their excess is paid only once.

Fix one literal $a,b,c$ on each of the three variables. The two
possibilities for the four internal clauses are represented by
\begin{align}
 F_{\mathrm{cub}}
  &=(\bar a\vee b)\wedge(\bar a\vee c)
    \wedge(\bar c\vee b)\wedge(\bar b\vee a),\label{cw:T31-cubic-clauses}\\
 F_{\mathrm{noncub}}
  &=(\bar a\vee b)\wedge(\bar b\vee a)
    \wedge(\bar a\vee c)\wedge(\bar c\vee a).
    \label{cw:T31-noncubic-clauses}
\end{align}
The first contains the two paths $a\to b$ and $a\to c\to b$
and the return arc $b\to a$. The second contains the two cycles
$a\to b\to a$ and $a\to c\to a$. Each clause supplies an arc
in $C$ and its mirror in $\bar C$, so the eight internal arcs
in each row of Figure~\ref{cw:fig-T31} represent four clauses,
not eight. In either case, the implications force $a,b,c$ to
have the same truth value.

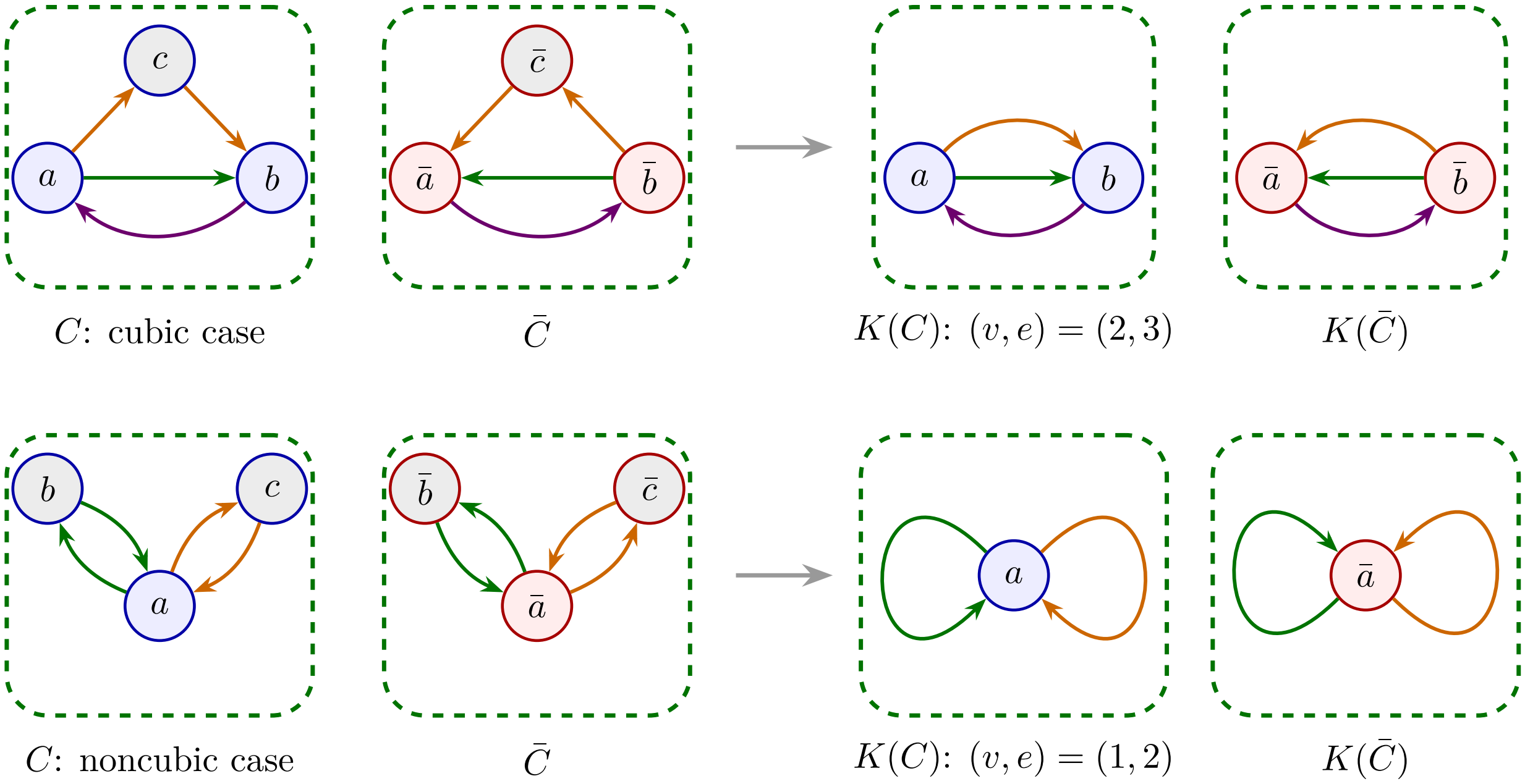
\begin{figure}[!htbp]
\centering
\resizebox{.99\linewidth}{!}{%
\begin{tikzpicture}
 \node[cwex/lit] (a) at (0,0) {$a$};
 \node[cwex/lit] (b) at (2.2,0) {$b$};
 \node[cwex/suppressed] (c) at (1.1,1.15) {$c$};
 \draw[cwex/arc,green!45!black] (a)--(b);
 \draw[cwex/arc,orange!80!black] (a)--(c);
 \draw[cwex/arc,orange!80!black] (c)--(b);
 \draw[cwex/arc,violet!85!black] (b) to[bend left=42] (a);
 \node[cwex/mirror] (am) at (3.7,0) {$\bar a$};
 \node[cwex/mirror] (bm) at (5.9,0) {$\bar b$};
 \node[cwex/msuppressed] (cm) at (4.8,1.15) {$\bar c$};
 \draw[cwex/arc,green!45!black] (bm)--(am);
 \draw[cwex/arc,orange!80!black] (bm)--(cm);
 \draw[cwex/arc,orange!80!black] (cm)--(am);
 \draw[cwex/arc,violet!85!black] (am) to[bend right=42] (bm);
 \draw[cwex/arrow] (6.75,.3)--(7.7,.3);
 \node[cwex/lit] (ka) at (8.55,0) {$a$};
 \node[cwex/lit] (kb) at (10.4,0) {$b$};
 \draw[cwex/arc,green!45!black] (ka)--(kb);
 \draw[cwex/arc,orange!80!black] (ka) to[bend left=47] (kb);
 \draw[cwex/arc,violet!85!black] (kb) to[bend left=47] (ka);
 \node[cwex/mirror] (kam) at (12,0) {$\bar a$};
 \node[cwex/mirror] (kbm) at (13.85,0) {$\bar b$};
 \draw[cwex/arc,green!45!black] (kbm)--(kam);
 \draw[cwex/arc,orange!80!black] (kbm) to[bend right=47] (kam);
 \draw[cwex/arc,violet!85!black] (kam) to[bend right=47] (kbm);
 \node[cwex/box,minimum width=3cm,minimum height=2.75cm] at (1.1,.3) {};
 \node[cwex/box,minimum width=3cm,minimum height=2.75cm] at (4.8,.3) {};
 \node[cwex/box,minimum width=2.75cm,minimum height=2.75cm] at (9.475,.3) {};
 \node[cwex/box,minimum width=2.75cm,minimum height=2.75cm] at (12.925,.3) {};
 \node[cwex/tag] at (1.1,-1.5) {$C$: cubic case};
 \node[cwex/tag] at (4.8,-1.5) {$\bar C$};
 \node[cwex/tag] at (9.475,-1.5) {$K(C)$: $(v,e)=(2,3)$};
 \node[cwex/tag] at (12.925,-1.5) {$K(\bar C)$};
 \begin{scope}[yshift=-4.2cm]
  \node[cwex/lit] (a) at (1.1,0) {$a$};
  \node[cwex/suppressed] (b) at (0,1.15) {$b$};
  \node[cwex/suppressed] (c) at (2.2,1.15) {$c$};
  \draw[cwex/arc,green!45!black] (a) to[bend left=24] (b);
  \draw[cwex/arc,green!45!black] (b) to[bend left=24] (a);
  \draw[cwex/arc,orange!80!black] (a) to[bend left=24] (c);
  \draw[cwex/arc,orange!80!black] (c) to[bend left=24] (a);
  \node[cwex/mirror] (am) at (4.8,0) {$\bar a$};
  \node[cwex/msuppressed] (bm) at (3.7,1.15) {$\bar b$};
  \node[cwex/msuppressed] (cm) at (5.9,1.15) {$\bar c$};
  \draw[cwex/arc,green!45!black] (bm) to[bend right=24] (am);
  \draw[cwex/arc,green!45!black] (am) to[bend right=24] (bm);
  \draw[cwex/arc,orange!80!black] (cm) to[bend right=24] (am);
  \draw[cwex/arc,orange!80!black] (am) to[bend right=24] (cm);
  \draw[cwex/arrow] (6.75,.3)--(7.7,.3);
  \node[cwex/lit] (ka) at (9.475,.3) {$a$};
  \draw[cwex/arc,green!45!black] (ka.140) .. controls +(135:1.9) and +(225:1.9) .. (ka.220);
  \draw[cwex/arc,orange!80!black] (ka.40) .. controls +(45:1.9) and +(-45:1.9) .. (ka.-40);
  \node[cwex/mirror] (kam) at (12.925,.3) {$\bar a$};
  \draw[cwex/arc,green!45!black] (kam.220) .. controls +(225:1.9) and +(135:1.9) .. (kam.140);
  \draw[cwex/arc,orange!80!black] (kam.-40) .. controls +(-45:1.9) and +(45:1.9) .. (kam.40);
  \node[cwex/box,minimum width=3cm,minimum height=2.75cm] at (1.1,.3) {};
  \node[cwex/box,minimum width=3cm,minimum height=2.75cm] at (4.8,.3) {};
  \node[cwex/box,minimum width=3cm,minimum height=2.75cm] at (9.475,.3) {};
  \node[cwex/box,minimum width=3cm,minimum height=2.75cm] at (12.925,.3) {};
  \node[cwex/tag] at (1.1,-1.5) {$C$: noncubic case};
  \node[cwex/tag] at (4.8,-1.5) {$\bar C$};
  \node[cwex/tag] at (9.475,-1.5) {$K(C)$: $(v,e)=(1,2)$};
  \node[cwex/tag] at (12.925,-1.5) {$K(\bar C)$};
 \end{scope}
\end{tikzpicture}}
\caption[Internal configurations on three variables]{The complete internal configurations on three variables,
before and after suppression. Blue and red nodes distinguish the
chosen literals and their complements; grey-filled nodes are
suppressed. The upper row has two degree-three branch vertices.
The lower row has one degree-four branch vertex and two compressed
cycles. Every coloured arc has a reversed complementary partner.
Clauses joining $C$ and $\bar C$ are not drawn here; their exact
contribution is the factor $2(1+w)^3-1$ computed below.}
\label{cw:fig-T31}
\end{figure}

For a fixed set of three literals there are $3\cdot2=6$ ordered
choices of the two branch vertices $a,b$ in the cubic case, and
$3$ choices of the central vertex $a$ in the noncubic case.
There are $2^3/2=4$ unordered choices of a literal set together
with its complement. Thus the numbers of internal configurations
are respectively $4\cdot6=24$ and $4\cdot3=12$, each of weight
$w^4$. Equivalently, the exact SCC series above give
\[
 3![z^3]\mathcal S_{1,\mathrm{cub}}=6w^4,
 \qquad
 3![z^3]\mathcal S_{1,\mathrm{noncub}}=3w^4,
\]
before multiplication by the sign factor $4$.

The six possible clauses between the SCCs form two families:
\[
\begin{array}{c@{\qquad}c}
\{a\vee b,\ a\vee c,\ b\vee c\}&
\{\bar a\vee\bar b,\ \bar a\vee\bar c,\ \bar b\vee\bar c\}\\[3pt]
\bar C\longrightarrow C&C\longrightarrow\bar C.
\end{array}
\]
A nonempty choice from the first family forces all of $a,b,c$
to be true; a nonempty choice from the second forces them all
to be false. Using a clause from each family would join the SCCs
in both directions and create a contradictory SCC. Consequently
the admissible choices have weight
\begin{equation}\label{cw:T31-cross-factor}
 (1+w)^3+(1+w)^3-1
 =2(1+w)^3-1=1+6w+6w^2+2w^3.
\end{equation}
The subtraction removes the empty choice counted in both
families. The two remaining legal clauses on the three variables
would add internal arcs, increasing $R$; hence they do not
contribute to $T_{3,1}$.

Writing $u=1+w$ just for this finite polynomial, we have proved
\begin{equation}\label{cw:T31-exact}
 {T_{3,1}(w)=
 \underbrace{24w^4(2u^3-1)}_{T_{3,1}^{\mathrm{cub}}(w)}
 +\underbrace{12w^4(2u^3-1)}_{T_{3,1}^{\mathrm{noncub}}(w)}.}
\end{equation}
The coefficients according to the number of clauses are
\[
\begin{array}{c|rrrr|r}
 & w^4 & w^5 & w^6 & w^7 &\text{total at }w=1\\ \hline
 T_{3,1}^{\mathrm{cub}}& 24 & 144 & 144 & 48 &360\\
 T_{3,1}^{\mathrm{noncub}}& 12 & 72 & 72 & 24 &180\\ \hline
 T_{3,1} & 36 & 216 & 216 & 72 & 540
\end{array}
\]
In particular, dominance of cubic kernels is an asymptotic assertion:
the noncubic part accounts for one third of these $540$ finite
formulas and must be retained in an exact calculation.
At $n=3$, the Bernoulli interpretation is simply
\[
 p_{3,1}(x)=(1-p)^{12}\,
 T_{3,1}\!\left(\frac p{1-p}\right)
\]
whenever $p=p_3(x)$ lies in $(0,1)$.
This provides both a direct finite-size check of \eqref{cw:first-strata-exact} and an example of it.
\FloatBarrier

\paragraph{Excess two in one SCC: all four cubic kernels.}
A cubic kernel of excess two has four vertices and six arcs.
There are exactly four directed isomorphism types, shown in
Figure~\ref{cw:fig-four-cubic}. They can also be enumerated
directly: choose the two vertices of out-degree two; the other
two have out-degree one, and the respective in-degrees are one
and two. Enumerate the nonnegative adjacency matrices with
these margins, retain the strongly connected ones, and quotient
by vertex permutations. This finite procedure gives precisely
the four matrices encoded by the drawings.

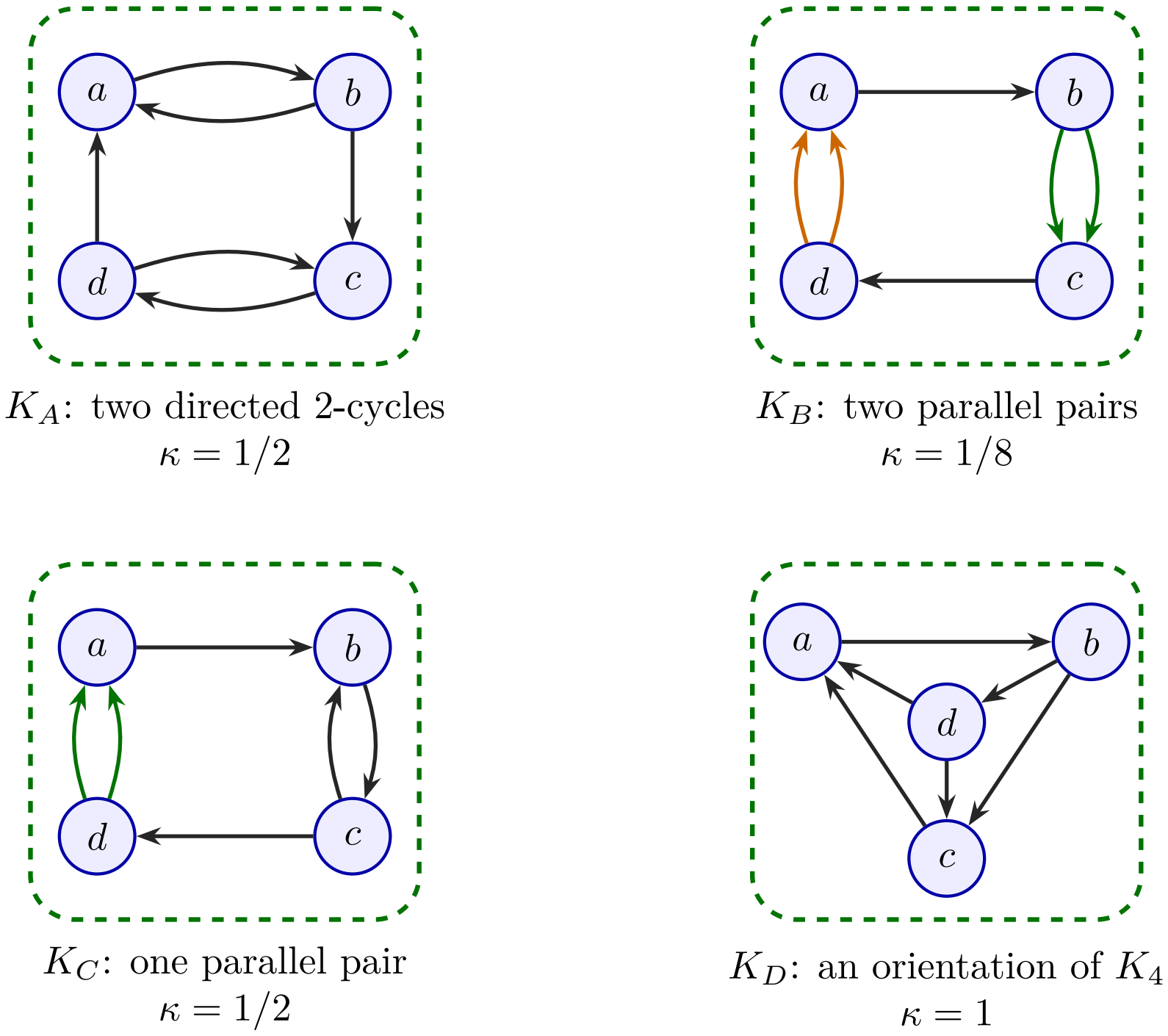
\begin{figure}[!htbp]
\centering
\begin{tikzpicture}
 \begin{scope}
  \node[cwex/lit] (a) at (-1.15,.85) {$a$};
  \node[cwex/lit] (b) at (1.15,.85) {$b$};
  \node[cwex/lit] (c) at (1.15,-.85) {$c$};
  \node[cwex/lit] (d) at (-1.15,-.85) {$d$};
  \draw[cwex/arc] (a) to[bend left=18] (b);
  \draw[cwex/arc] (b) to[bend left=18] (a);
  \draw[cwex/arc] (c) to[bend left=18] (d);
  \draw[cwex/arc] (d) to[bend left=18] (c);
  \draw[cwex/arc] (d)--(a);\draw[cwex/arc] (b)--(c);
  \node[cwex/box,minimum width=3.5cm,minimum height=3.2cm] {};
  \node[cwex/tag] at (0,-2.22) {$K_A$: two directed $2$-cycles\\$\kappa=1/2$};
 \end{scope}
 \begin{scope}[xshift=6.5cm]
  \node[cwex/lit] (a) at (-1.15,.85) {$a$};
  \node[cwex/lit] (b) at (1.15,.85) {$b$};
  \node[cwex/lit] (c) at (1.15,-.85) {$c$};
  \node[cwex/lit] (d) at (-1.15,-.85) {$d$};
  \draw[cwex/arc] (a)--(b);\draw[cwex/arc] (c)--(d);
  \draw[cwex/arc,green!45!black] (b) to[bend left=18] (c);
  \draw[cwex/arc,green!45!black] (b) to[bend right=18] (c);
  \draw[cwex/arc,orange!80!black] (d) to[bend left=18] (a);
  \draw[cwex/arc,orange!80!black] (d) to[bend right=18] (a);
  \node[cwex/box,minimum width=3.5cm,minimum height=3.2cm] {};
  \node[cwex/tag] at (0,-2.22) {$K_B$: two parallel pairs\\$\kappa=1/8$};
 \end{scope}
 \begin{scope}[yshift=-5cm]
  \node[cwex/lit] (a) at (-1.15,.85) {$a$};
  \node[cwex/lit] (b) at (1.15,.85) {$b$};
  \node[cwex/lit] (c) at (1.15,-.85) {$c$};
  \node[cwex/lit] (d) at (-1.15,-.85) {$d$};
  \draw[cwex/arc] (a)--(b);
  \draw[cwex/arc] (b) to[bend left=18] (c);
  \draw[cwex/arc] (c) to[bend left=18] (b);
  \draw[cwex/arc] (c)--(d);
  \draw[cwex/arc,green!45!black] (d) to[bend left=18] (a);
  \draw[cwex/arc,green!45!black] (d) to[bend right=18] (a);
  \node[cwex/box,minimum width=3.5cm,minimum height=3.2cm] {};
  \node[cwex/tag] at (0,-2.22) {$K_C$: one parallel pair\\$\kappa=1/2$};
 \end{scope}
 \begin{scope}[xshift=6.5cm,yshift=-5cm]
  \node[cwex/lit] (a) at (-1.3,.9) {$a$};
  \node[cwex/lit] (b) at (1.3,.9) {$b$};
  \node[cwex/lit] (c) at (0,-1.05) {$c$};
  \node[cwex/lit] (d) at (0,.18) {$d$};
  \draw[cwex/arc] (a)--(b);\draw[cwex/arc] (b)--(c);
  \draw[cwex/arc] (c)--(a);\draw[cwex/arc] (b)--(d);
  \draw[cwex/arc] (d)--(a);\draw[cwex/arc] (d)--(c);
  \node[cwex/box,minimum width=3.5cm,minimum height=3.2cm] {};
  \node[cwex/tag] at (0,-2.22) {$K_D$: an orientation of $K_4$\\$\kappa=1$};
 \end{scope}
\end{tikzpicture}
\caption[The four cubic kernels of excess two]{All four cubic kernels of excess two, up to directed
isomorphism. Each is strongly connected and has $v=4$, $e=6$.
Each of its six arcs is a path slot. Colours identify the parallel
bundles, whose direct-arc choices require the simplicity
correction. Letters identify vertices only; their labelled EGF
weights are obtained by compensation, not by counting the
letters as fixed labels.}
\label{cw:fig-four-cubic}
\end{figure}

The weights in~\eqref{cw:kernel-class-weight} are
\[
\begin{array}{c|ccc}
K & |\operatorname{Aut}_V(K)| & \prod_{i,j}m_{ij}! & \kappa(K)\\ \hline
K_A & 2 & 1 & 1/2\\
K_B & 2 & 4 & 1/8\\
K_C & 1 & 2 & 1/2\\
K_D & 1 & 1 &1
\end{array}
\]
For $K_A$ and $K_B$, the nontrivial vertex automorphism is the
half-turn $(a\ c)(b\ d)$. For $K_C$ and $K_D$ there is none.
Each parallel pair contributes an additional $2!$ in the
compensation denominator. These observations account separately
for every factor in the table.

Without parallel arcs, a kernel contributes
$\kappa(K)w^2t^4/(1-t)^6$. A parallel pair multiplies this by
\[
 \frac{L^2-w^2}{L^2}=1-(1-t)^2=t(2-t).
\]
The four exact cubic contributions therefore give
\begin{equation}\label{cw:S2-cubic-exact}
 {\mathcal S_{2,\mathrm{cub}}(z,w)
 =\frac{w^2t^4}{(1-t)^6}
 \left[\frac12+\frac18t^2(2-t)^2+\frac12t(2-t)+1\right].}
\end{equation}
The four summands are in the order $K_A,K_B,K_C,K_D$.
At $t=1$ all simplicity corrections tend to one; hence
\begin{equation}\label{cw:s2-four-weights}
 {s_2=\frac12+\frac18+\frac12+1=\frac{17}{8}.}
\end{equation}

Noncubic kernels of excess two have $v=1,2,3$ and respectively
$e=3,4,5$ path slots. Enumerating these finitely many matrices
with the loop and bundle factors in~\eqref{cw:simple-path-factors}
and adding them to~\eqref{cw:S2-cubic-exact} gives
\begin{equation}\label{cw:S2-exact}
 \mathcal S_2(z,w)=
 \frac{w^2t^3(24+172t-248t^2+127t^3-24t^4)}{24(1-t)^6}.
\end{equation}
For an explicit check of the noncubic part, subtraction of the
cubic expression yields
\[
 \mathcal S_{2,\mathrm{noncub}}(z,w)
 =\frac{w^2t^3(24+160t-112t^2+15t^3+3t^4)}{24(1-t)^5}.
\]
Thus
\[
 \begin{aligned}
 \mathcal S_2(z,w)
  &=w^5z^3+\frac{79}{6}w^6z^4+\frac{161}{3}w^7z^5+\cdots,\\
 \mathcal S_2(z,w)
  &=\frac{17w^2}{8(1-t)^6}
       +O\!\left(\frac{w^2}{(1-t)^5}\right)\qquad(t\to1).
 \end{aligned}
\]
The labelled counts for three, four and five vertices are
therefore $3!\cdot1=6$, $4!\cdot79/6=316$, and
$5!\cdot161/3=6440$.
Direct enumeration of the simple strongly connected digraphs with
$v+2$ arcs confirms these three numbers, as well as the next two
coefficients of~\eqref{cw:S2-exact}: $107\,850$ digraphs for $v=6$
and $1\,719\,060$ for $v=7$.
\FloatBarrier

\paragraph{Excess two split between two mirror pairs.}
The second possibility in the stratum $q=2$ consists of two
excess-one pairs. If both representatives have cubic kernels,
there are again four branch vertices and six path slots in total.

\begin{figure}[!htbp]
\centering
\begin{tikzpicture}
 \begin{scope}
  \node[cwex/lit] (a) at (0,0) {$a$};
  \node[cwex/lit] (b) at (2.2,0) {$b$};
  \draw[cwex/green] (a) .. controls (.5,1.3) and (1.7,1.3) .. (b);
  \draw[cwex/orange] (a) .. controls (.5,-1.3) and (1.7,-1.3) .. (b);
  \draw[cwex/purple] (b)--(a);
  \node[cwex/box,minimum width=3.2cm,minimum height=2.65cm] at (1.1,0) {};
  \node[cwex/tag] at (1.1,-1.65) {first representative: $r=1$};
 \end{scope}
 \begin{scope}[xshift=6.3cm]
  \node[cwex/lit] (a) at (0,0) {$c$};
  \node[cwex/lit] (b) at (2.2,0) {$d$};
  \draw[cwex/green] (a) .. controls (.5,1.3) and (1.7,1.3) .. (b);
  \draw[cwex/orange] (a) .. controls (.5,-1.3) and (1.7,-1.3) .. (b);
  \draw[cwex/purple] (b)--(a);
  \node[cwex/box,minimum width=3.2cm,minimum height=2.65cm] at (1.1,0) {};
  \node[cwex/tag] at (1.1,-1.65) {second representative: $r=1$};
 \end{scope}
\end{tikzpicture}
\caption[Two excess-one mirror pairs]{The $1+1$ possibility for $q=2$. There are $2+2=4$
kernel vertices and $3+3=6$ path slots, just as in a cubic
excess-two SCC. The mirror components and the arcs between SCCs
are omitted. The picture specifies the internal SCC blocks;
their assembly into formulas still uses the exact quotient.}
\label{cw:fig-excess-split}
\end{figure}
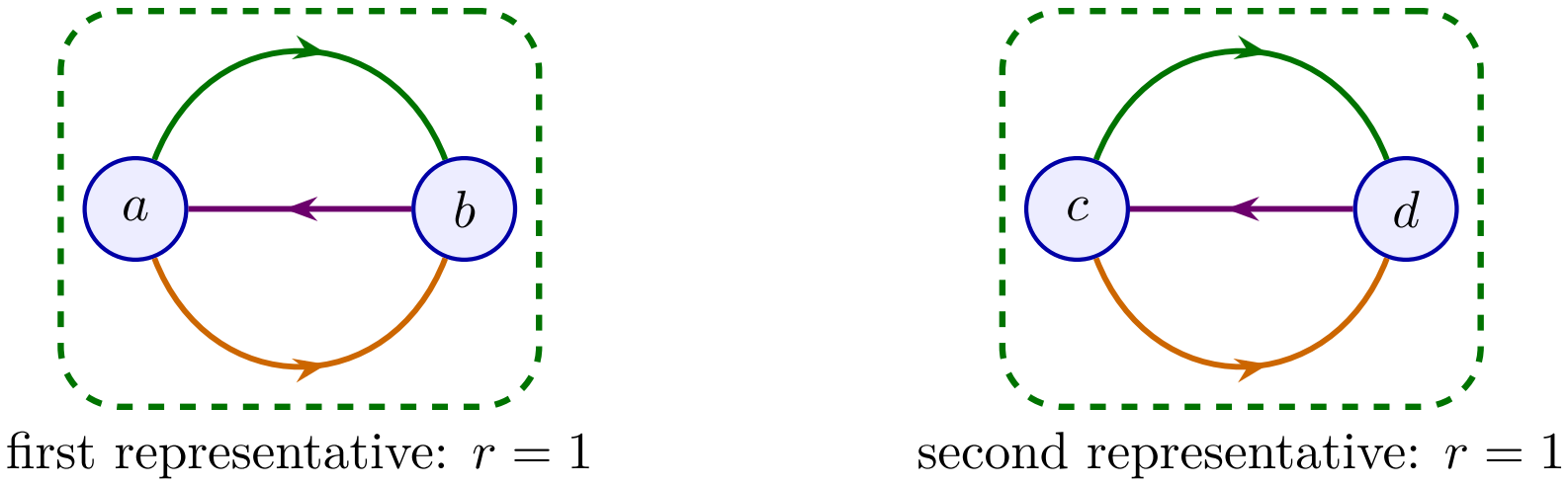

Consequently, $\mathcal S_2$ and $\mathcal S_1^2$ both have
maximal pole order six. Substituting the two cubic constants in
the order-two decorations of \hyperref[cw:step-exact-quotient]{Step~1} gives
\begin{equation}\label{cw:order-two-signed-weights}
\begin{aligned}
 \frac{\mathcal S_1^2}{8}-\frac{\mathcal S_2}{2}
  &=\left(\frac{(1/2)^2}{8}-\frac{17/8}{2}\right)
       \frac{w^2}{(1-t)^6}
       +O\!\left(\frac{w^2}{(1-t)^5}\right)\\
  &=-\frac{33}{32}\frac{w^2}{(1-t)^6}
       +O\!\left(\frac{w^2}{(1-t)^5}\right),\\[3pt]
 \frac{\mathcal S_1^2}{2}-\mathcal S_2
  &=\left(\frac{(1/2)^2}{2}-\frac{17}{8}\right)
       \frac{w^2}{(1-t)^6}
       +O\!\left(\frac{w^2}{(1-t)^5}\right)\\
  &=-2\frac{w^2}{(1-t)^6}
       +O\!\left(\frac{w^2}{(1-t)^5}\right).
\end{aligned}
\end{equation}
These negative coefficients belong to auxiliary signed series.
The coefficients $[y^q]H_n=p_{n,q}$ are nonnegative probabilities
only after the two Hadamard products, division, extraction of
$[z^n]$, and Bernoulli normalization.

The kernel configurations and their compensated weights
are now explicit. The following example shows how these
weights determine a conditional multinomial law, using
the marked Airy transfer proved in
\S~\ref{proof:joint-kernel-law}.

\paragraph{Example: excess-two kernels and a multinomial law.}
\label{cw:example-excess-two}

Consider the four cubic kernels in Figure~\ref{cw:fig-four-cubic},
denoted by $K_A,K_B,K_C,K_D$ and each of excess two.
Their compensated
weights, computed in~\eqref{cw:s2-four-weights}, are
$1/2,1/8,1/2,1$, respectively. We show that, after conditioning
on the number and excesses of the complex mirror pairs, these
weights give exact rational limiting probabilities for their
kernel types.

Total excess two can be distributed in two ways:
either one complex mirror pair has excess two,
or two complex mirror pairs each have excess one.
In both cases, there are no other complex mirror pairs.

In the first case, the limiting kernel type is one of
$K_A,K_B,K_C,K_D$ in Figure~\ref{cw:fig-four-cubic}.
In the second case, both pairs have the unique cubic
excess-one kernel type in the limit.
This type is shown after suppression in the upper row
of Figure~\ref{cw:fig-T31}; two distinct pairs of this
type are illustrated in Figure~\ref{cw:fig-excess-split}.

We first consider the first case: conditional on having
exactly one complex mirror pair of excess two, what are
the limiting probabilities of its four possible cubic
kernel types? We then extend the calculation to exactly
$k$ complex mirror pairs, each of excess two.

Fix $x\in\mathbb R$, and let $F_n=F(n,p_n(x))$, where
$p_n(x)=(1+xn^{-1/3})/(2n)$.
For an integer $k\ge1$, let $E_{n,k}$ be the event that
$F_n$ is satisfiable and has exactly $k$ complex mirror pairs,
each of internal excess two. No other complex mirror pair
is present; singleton SCCs and directed cycles are unrestricted.
Thus $R(F_n)=2k$ on $E_{n,k}$, but this equality alone does
not define $E_{n,k}$.
Here $k$ counts mirror pairs, not clauses.
For $J\in\{A,B,C,D\}$, we retain the notation
$N_{K_J}(F_n)$ of Theorem~\ref{thm:joint-kernel-law}:
it counts unordered mirror pairs whose kernel has type $K_J$,
each pair being counted once. At finite $n$, $E_{n,k}$ also
allows noncubic excess-two kernels; their contribution tends
to zero, as justified below.

To retain only the four cubic types, take four counting
variables $u_A,u_B,u_C,u_D$ and specialize the family
$\boldsymbol u=(u_K)_{K\in\mathfrak K}$ in the joint kernel
law as follows:
\begin{equation}\label{cw:example-four-type-markers}
 \boldsymbol u^{(2)}=\boldsymbol u^{(2)}(u_A,u_B,u_C,u_D),
 \qquad
 u^{(2)}_K=
 \begin{cases}
  u_J,&K=K_J,\quad J\in\{A,B,C,D\},\\
  0,&K\notin\{K_A,K_B,K_C,K_D\}.
 \end{cases}
\end{equation}
The exponent of $u_J$ records the count $N_{K_J}$.
Setting the other variables to zero excludes all other cubic
types. Each of the four retained types is isomorphic to its
arc reversal, so its weight $\omega_K$ in
\eqref{eq:kernel-marked-weights} equals its directed-class
weight $\kappa(K)$ from~\eqref{cw:kernel-class-weight}.
Consequently,
\begin{equation}\label{cw:example-marked-weights}
 s_2(\boldsymbol u^{(2)})
   =\frac12u_A+\frac18u_B+\frac12u_C+u_D,
 \qquad
 s_r(\boldsymbol u^{(2)})=0\quad(r\ge1,\ r\ne2).
\end{equation}

The polynomial $\pi_{2k}(x;\boldsymbol u)$ is the marked
fixed-excess probability from~\eqref{kl:marked-stratum-polynomial},
computed by~\eqref{kl:airy-replacements}--\eqref{kl:airy-coefficient}.
Define
\begin{equation}\label{cw:example-profile-mass}
 \eta_k(x)
 :=\pi_{2k}\bigl(x;\boldsymbol u^{(2)}(1,1,1,1)\bigr).
\end{equation}
The quantity $\eta_k(x)$ is the limiting probability that
the formula is satisfiable and has exactly $k$ complex
mirror pairs, each of excess two, with no other complex
mirror pair and $\mathbb P(E_{n,k})=\eta_k(x)+o(1)$.
Singleton SCCs and directed cycles remain unrestricted.
Conditional on satisfiability alone, the same event has
limiting probability $\eta_k(x)/f(x)$.

This probability is explicitly computable by the Airy
prescription
\eqref{eq:kernel-marked-decorations} and
\eqref{kl:airy-replacements}--\eqref{kl:airy-coefficient}:
set $s_2=17/8$ and $s_r=0$ for every $r\ne2$, and compute
the coefficient of total excess $2k$.
Thus $\eta_k(x)$ is a specified Airy quantity, rather than
an unspecified normalization constant.
The multinomial law below describes how this probability
is distributed among the four kernel types.
Then
\begin{equation}\label{cw:example-profile-limit}
 \mathbb P(E_{n,k})\longrightarrow\eta_k(x),
\end{equation}
and the limiting probabilities of the individual kernel
configurations within this excess profile are encoded by
\begin{equation}\label{cw:example-multinomial-polynomial}
 \pi_{2k}(x;\boldsymbol u^{(2)})
 =\eta_k(x)
   \left(\frac{4u_A+u_B+4u_C+8u_D}{17}\right)^k.
\end{equation}
The nonnegative quantity $\eta_k(x)$ retains the Airy dependence
on $x$. Whenever $\eta_k(x)>0$, conditioning on $E_{n,k}$
cancels this common factor.

For a single complex mirror pair of excess two, this gives,
for every fixed $x$ such that $\eta_1(x)>0$,
\begin{equation}\label{cw:example-one-pair-type-law}
 \lim_{n\to\infty}
 \mathbb P\bigl(N_{K_J}(F_n)=1\mid E_{n,1}\bigr)
 =\frac{\omega_{K_J}}{s_2}
 =\begin{cases}
    4/17,&J=A,\\
    1/17,&J=B,\\
    4/17,&J=C,\\
    8/17,&J=D.
   \end{cases}
\end{equation}
These are the four kernel types of
Figure~\ref{cw:fig-four-cubic}, in the same order.
In particular, this is a law conditional on one excess-two
pair, rather than on total excess two alone.

For every fixed $k\ge1$ and $x$ such that $\eta_k(x)>0$,
the kernel counts conditional on $E_{n,k}$ have the limiting
multinomial distribution with probabilities
$(4/17,1/17,4/17,8/17)$.
Explicitly, for nonnegative integers $h_A,h_B,h_C,h_D$
with $h_A+h_B+h_C+h_D=k$,
\begin{equation}\label{cw:example-multinomial-probabilities}
\begin{split}
 &\lim_{n\to\infty}
   \mathbb P\!\left(
     N_{K_J}(F_n)=h_J\text{ for every }J\in\{A,B,C,D\}
     \,\middle|\,E_{n,k}\right)\\
 &\hspace{1cm}=
 \frac{k!}{h_A!h_B!h_C!h_D!}
 \left(\frac4{17}\right)^{h_A+h_C}
 \left(\frac1{17}\right)^{h_B}
 \left(\frac8{17}\right)^{h_D}.
\end{split}
\end{equation}
For $k=1$, the four probabilities correspond respectively
to $K_A,K_B,K_C,K_D$ in Figure~\ref{cw:fig-four-cubic}.

The following proof uses results established later in
\S~\ref{proof:joint-kernel-law}: the marked Airy prescription
\eqref{eq:kernel-marked-decorations} and
\eqref{kl:airy-replacements}--\eqref{kl:airy-coefficient},
the coefficient transfer~\eqref{kl:fixed-excess-transfer},
and the vanishing contribution of noncubic kernels
in~\eqref{kl:noncubic-fixed}.

\begin{proof}[Proof of the multinomial formula~\eqref{cw:example-multinomial-probabilities}]
First apply the specialization
\eqref{cw:example-four-type-markers} to the marked Airy
prescription. Since only $s_2(\boldsymbol u^{(2)})$ survives,
the exponential decorations
\eqref{eq:kernel-marked-decorations} become, for every $j\ge0$,
\begin{equation}\label{cw:example-even-decorations}
\begin{aligned}
 a_{2j}(\boldsymbol u^{(2)})
   &=\frac{\bigl(-s_2(\boldsymbol u^{(2)})/2\bigr)^j}{j!},&
 a_{2j+1}(\boldsymbol u^{(2)})&=0,\\
 b_{2j}(\boldsymbol u^{(2)})
   &=\frac{\bigl(-s_2(\boldsymbol u^{(2)})\bigr)^j}{j!},&
 b_{2j+1}(\boldsymbol u^{(2)})&=0.
\end{aligned}
\end{equation}
By~\eqref{kl:airy-replacements}, the same powers of
$s_2(\boldsymbol u^{(2)})$ factor out of
$\mathcal N_{2j}$ and $\mathcal D_{2j}$.
The denominator
$\mathcal D_0(\zeta;\boldsymbol u^{(2)})=\mathcal A_1(\zeta)$
contains no counting variable. Induction in the quotient
recurrence~\eqref{kl:airy-recursion} therefore shows that
$\mathcal R_{2k}(\zeta;\boldsymbol u^{(2)})$ is
$s_2(\boldsymbol u^{(2)})^k$ times a function independent
of the four counting variables; all odd-indexed quotients
vanish. The linear integral~\eqref{kl:airy-coefficient}
preserves this factorization.
Evaluating at $u_A=u_B=u_C=u_D=1$, where $s_2=17/8$,
proves~\eqref{cw:example-multinomial-polynomial}, including
when $\eta_k(x)=0$.

We now identify the event probabilities. In the exact marked
quotient~\eqref{kl:exact-marked-quotient}, set $\beta=0$
to exclude noncubic complex kernels, and specialize the
counting variables by~\eqref{cw:example-four-type-markers}.
Every retained complex pair then has excess two.
Thus~\eqref{kl:cubic-coefficient-probability} gives the exact
polynomial identity
\begin{equation}\label{cw:example-exact-type-counts}
\begin{split}
 &[y^{2k}]H_n(x;y,\boldsymbol u^{(2)},0)\\
 &\quad=
 \sum_{\substack{h_A,h_B,h_C,h_D\ge0\\h_A+h_B+h_C+h_D=k}}
 \mathbb P\!\left(E_{n,k},
        N_{K_J}(F_n)=h_J\text{ for every }J\in\{A,B,C,D\}\right)
 \prod_{J\in\{A,B,C,D\}}u_J^{h_J}.
\end{split}
\end{equation}
The counts in each summand exhaust the $k$ complex pairs,
so no noncubic pair is present there.
The fixed-excess transfer~\eqref{kl:fixed-excess-transfer}
is uniform on the unit torus of these four variables.
Cauchy's coefficient formula therefore gives coefficientwise
convergence in~\eqref{cw:example-exact-type-counts} to
\eqref{cw:example-multinomial-polynomial}.

At $u_A=u_B=u_C=u_D=1$, the left-hand side of
\eqref{cw:example-exact-type-counts} is the probability of
$E_{n,k}$ with all complex kernels cubic.
The omitted part of $E_{n,k}$ is bounded by
$d_{n,2k}(x)$ in~\eqref{kl:noncubic-fixed}, which tends
to zero. This proves~\eqref{cw:example-profile-limit}
and $\eta_k(x)\ge0$.
When $\eta_k(x)>0$, divide the coefficient limits by
$\mathbb P(E_{n,k})\to\eta_k(x)$.
The remaining conditional probability, carried by noncubic
kernels, tends to zero by the same bound. This completes
the proof of~\eqref{cw:example-multinomial-probabilities}.
\end{proof}

\paragraph{From these examples to fixed excess.}
Putting the finite kernel sum over a common denominator gives
\begin{equation}\label{eq:critical-cubic-coefficients}
 \mathcal S_r(z,w)=\frac{w^rP_r(wz)}{(1-wz)^{3r}},\qquad s_r=P_r(1)>0.
\end{equation}
At $t=1$ the highest-order path factors have leading coefficient
one, and only cubic kernels survive. Explicitly,
\begin{equation}\label{cw:sr-compensation}
 s_r=\frac1{(2r)!}
 \sum_{\substack{M\ {\rm strongly\ connected}\\
          \sum_j(m_{ij}+m_{ji})=3\ \forall i}}
 \frac1{\prod_{i,j}m_{ij}!},
\end{equation}
where $M$ has size $2r$ and every row and column is nonzero.
This is a finite exact enumeration. The two examples supply
\[
 P_1(t)=\frac{t^3(3-2t)}2,\qquad
 P_2(t)=\frac{t^3(24+172t-248t^2+127t^3-24t^4)}{24}.
\]
For instance, the two labelled excess-one cubic matrices have
$(m_{12},m_{21})=(2,1)$ or $(1,2)$, giving
$s_1=(1/2!)(1/2!+1/2!)=1/2$.

The finite expansion
$P_r(t)=\sum_{d=0}^{\deg P_r}s_{r,d}(1-t)^d$,
with $s_{r,0}=s_r$, shows that each coefficient $[y^j]$ in an
exponential decoration is a finite sum of terms
\begin{equation}\label{cw:finite-decoration}
 c\,w^j(1-wz)^{-3j+d},\qquad d\ge0.
\end{equation}
The integer $d$ measures a loss of pole order. A noncubic kernel
has loss at least $3r-e(K)>0$; numerator polynomials and simplicity
restrictions can produce further losses. The coefficients can be
signed. For example,~\eqref{cw:S1-noncubic-exact} has one lost
pole, while~\eqref{cw:S1-cubic-exact} retains the three path factors.

The leading coefficients are
\begin{equation}\label{cw:ab-leading}
 a_j=[v^j]\exp\left(-\frac12\sum_{r\ge1}s_rv^r\right),\qquad
 b_j=[v^j]\exp\left(-\sum_{r\ge1}s_rv^r\right).
\end{equation}
They obey
\[
 ja_j=-\frac12\sum_{r=1}^jrs_ra_{j-r},\qquad
 jb_j=-\sum_{r=1}^jrs_rb_{j-r},\qquad a_0=b_0=1.
\]
In particular,
\begin{equation}\label{cw:first-ab}
 (a_0,a_1,a_2)=\left(1,-\frac14,-\frac{33}{32}\right),\qquad
 (b_0,b_1,b_2)=\left(1,-\frac12,-2\right).
\end{equation}
The order-two entries have just been derived path by path in
\eqref{cw:order-two-signed-weights}. They are coefficients of
signed decorations, not probabilities.

One may check the two cubic constants without generating any
subdivided paths. Fix the $r$ vertices of out-degree two (the
other $r$ have out-degree one), give every incoming and outgoing
stub a distinct label, and enumerate the $(3r)!$ bijections from
outgoing to incoming stubs. Keep those whose directed multigraph
is strongly connected. Let their number be $c_r$. A matrix $M$
occurs $2^{2r}/\prod m_{ij}!$ times. Hence
\[
 s_r=\frac{\binom{2r}{r}c_r}{(2r)!\,2^{2r}},
 \qquad
 \begin{array}{c|r|r|c}
 r &\binom{2r}{r} & c_r & s_r\\ \hline
 1 & 2 & 2 & 1/2\\
 2 &6 & 136 & 17/8.
 \end{array}
\]
This gives an explicit finite check of the constants used in the
left-tail calculation: enumerate the endpoint permutations and
test whether their reachability matrix has every entry equal to one.
The constants $(s_r)_{r\geq 1}=(1/2, 17/8, 275/12, 26\,141/64, \ldots)$ can be computed by finite formal
power-series operations. We refer to \cite[Remark~3.13]{DPRRW2024} for this procedure.
\subsubsection{Gaussian Hadamard integrals and their branches}
\label{cw:step-hadamard}
Assume $a=\log(1+w)>0$.
Let $U(z)=\sum_{k\ge0}u_kz^k/k!$ have radius of
convergence $R>0$. For $|z|e^{a/2}<R$, the Gaussian
Fourier identity gives
\begin{equation}\label{cw:gaussian-hadamard}
 (U\od D_0)(z,w)
 =\frac1{\sqrt{2\pi a}}
 \int_{\mathbb R}
 e^{-t^2/(2a)}U(ze^{a/2-it})\,dt.
\end{equation}
Indeed, termwise integration is justified by absolute
uniform convergence on the circle of radius $|z|e^{a/2}$,
together with the integrable Gaussian factor, and
\[
 \frac1{\sqrt{2\pi a}}
 \int_{\mathbb R}e^{-t^2/(2a)}
       e^{k(a/2-it)}\,dt
 =e^{ak/2}e^{-ak^2/2}
 =(1+w)^{-\binom{k}{2}}.
\]
This is precisely the coefficient multiplier defining
the exponential Hadamard product with $D_0(z,w)$.
Thus~\eqref{cw:gaussian-hadamard} converts the coefficientwise
Hadamard operation into a Gaussian integral representation,
which will serve as the starting point for the saddle-point
analysis below.
Termwise integration is justified by absolute uniform convergence
on the circle of arguments of $U$.
The identity
$U(2z)\od I_0(z,w)=U(z)\od I_0(2z,w)$ gives the multiplier
$e^{-ak(k-1)}$. Its Gaussian variance is therefore $2a$.
In particular,
\begin{equation}\label{eq:critical-elementary-integrals}
\begin{aligned}
 B_0(z,w)&=\frac1{\sqrt{2\pi a}}\int_{\mathbb R}
 e^{-t^2/(2a)-(1-w)ze^{a/2-it}}
 (1-wze^{a/2-it})\,dt,\\
 A_0(z,w)&=\frac1{\sqrt{4\pi a}}\int_{\mathbb R}
 e^{-t^2/(4a)-(1-w)ze^{a-it}/2}
 (1-wze^{a-it})^{1/2}\,dt.
\end{aligned}
\end{equation}
At each fixed marked order $j$, the factors before Hadamard
multiplication are analytic in a disk of positive radius.
Their coefficients grow at most exponentially on every smaller
disk. Multiplication by $e^{-ak(k-1)/2}$, or by $e^{-ak(k-1)}$,
makes the resulting ordinary power series entire.
Thus $A_j$ and $B_j$ are entire in $z$; possible poles of $Q_q$
can only be zeros of $B_0$ in~\eqref{cw:canonical-quotient}.

It is convenient to put all the elementary integrals in one form:
\begin{equation}\label{cw:Psi}
 \Psi_\gamma(v,h;c)=\frac1{\sqrt{2\pi h}}\int_{\mathbb R}
 \exp\left(-\frac{t^2}{2h}-\frac{ve^{-it}}h\right)
 (1-ve^{-it})^\gamma e^{cve^{-it}}\,dt.
\end{equation}
Initially $|v|<1$; the logarithm in
$(1-ve^{-it})^\gamma=\exp(\gamma\operatorname{Log}(1-ve^{-it}))$
is the principal logarithm. Along the real $t$ axis its argument
lies in the open right half-plane, so this convention is unambiguous
for all real $\gamma$, including negative half-integers.
Recall that $w=p_n(x)/(1-p_n(x))=e^a-1$.
Set
\begin{equation}\label{cw:maps}
\begin{gathered}
 v_D=w e^{a/2}z,\qquad v_N=w e^az,\\
 c_D=\frac1a-\frac{1-w}{w},\qquad c_N=\frac{c_D}{2}.
\end{gathered}
\end{equation}
Then
\[
 B_0=\Psi_1(v_D,a;c_D),\qquad
 A_0=\Psi_{1/2}(v_N,2a;c_N),\qquad
 c_D=\frac32+O(a),\quad c_N=\frac34+O(a).
 \]
In fact, since
\[
 \frac{1-w}{w}
 =\frac1{e^a-1}-1
 =\frac1a-\frac32+\frac a{12}+O(a^3),
\]
we obtain
\[
 c_D=\frac32-\frac a{12}+O(a^3),
 \qquad
 c_N=\frac34-\frac a{24}+O(a^3)
 \qquad(a\downarrow0).
\]
More generally, a term~\eqref{cw:finite-decoration} gives
$cw^j\Psi_{1-3j+d}(v_D,a;c_D)$ in $B_j$ and
$cw^j\Psi_{1/2-3j+d}(v_N,2a;c_N)$ in $A_j$.
These identities hold directly on the coefficient circle chosen below,
where both $|v_D|$ and $|v_N|$ are at most $e^{-1}$.

The potential branch points in the $t$ plane solve $ve^{-it}=1$:
\begin{equation}\label{cw:branch-points}
 t=\arg v+2\pi k+i\log(1/|v|),\qquad k\in\mathbb Z.
\end{equation}
We shall deform horizontal contours only through strips satisfying
$|v|e^{\operatorname{Im}t}<1$. On these strips the same principal
logarithm applies throughout. Gaussian decay at the horizontal
ends makes the vertical joining segments tend to zero.
This specifies the deformation, including the branch, rather than
appealing to an unspecified small displacement.

\subsubsection{The local cubic saddle with an additive error}
\label{cw:step-local-airy}
For $\gamma\in\mathbb R$, recall the integral representation of $\mathcal A_\gamma$ introduced in the notation section:
\begin{equation}\label{cw:generalized-Airy}
 \mathcal A_\gamma(\zeta)=\frac1{2\pi i}
 \int_{d-i\infty}^{d+i\infty}T^\gamma
       e^{T^3/3-\zeta T}\,dT,\qquad d>0,
\end{equation}
where $T^\gamma=\exp(\gamma\operatorname{Log}T)$ uses
the principal branch.
Writing $T=d+iy$, we have
\[
 \operatorname{Re}\left(\frac{T^3}{3}-\zeta T\right)
 =\frac{d^3}{3}-dy^2-d\operatorname{Re}\zeta
                       +y\operatorname{Im}\zeta.
\]
The negative quadratic term dominates the linear term
and the algebraic factor $|T|^\gamma$, uniformly for
$\zeta$ in compact subsets of $\mathbb C$.
Thus the integral converges absolutely and locally
uniformly in $\zeta$, and defines an entire function.

Its value is independent of $d>0$: Cauchy's theorem
applies in the strip between any two such vertical
lines, and the integrals over the horizontal joining
segments tend to zero by the same Gaussian bound.
Deforming the two ends gives the equivalent Airy
contour, oriented from infinity in direction $-\pi/3$
to infinity in direction $\pi/3$ and passing to the
right of zero, without crossing the branch cut
$(-\infty,0]$.
This deformation is analogous to that used in
\cite[Section~10, equations~(10.7)--(10.8) and the
discussion immediately following]{JKLP93} for cubic
exponential integrals with an algebraic factor.

For $\gamma=0$, this is the classical Airy integral
\cite[Section~9.5(ii), equation~(9.5.4)]{DLMF}.
Differentiation under the integral sign gives
\[
 \mathcal A_\gamma'(\zeta)
 =-\mathcal A_{\gamma+1}(\zeta),
 \qquad
 \mathcal A_0(\zeta)=\operatorname{Ai}(\zeta),
 \qquad
 \mathcal A_1(\zeta)=-\operatorname{Ai}'(\zeta).
\] 

The cubic scaling is classical in the analysis of coalescing saddle
points \cite{CFU1957,Temme2013}.
Here an algebraic factor also approaches the coalescence point.
We establish the required local limit directly, with an additive
error uniform on compact sets of the scaled parameter.
For related methods involving a saddle point near an algebraic
singularity, see \cite{Bleistein1966}.

\begin{lemma}[Local integral estimate]\label{cw:local-lemma}
Fix $\gamma\in\mathbb R$. For $\tau\in\mathbb C$, $c\in\mathbb R$
and $h>0$, put
\[
 v=e^{-1}(1-\tau h^{2/3}).
\]
As $h\downarrow0$,
\begin{equation}\label{cw:local-Psi}
 \Psi_\gamma(v,h;c)
 =\sqrt{2\pi}\,2^{(\gamma+1)/3}h^{\gamma/3-1/6}
 e^{-1/(2h)+\tau/h^{1/3}+c}
 \left(\mathcal A_\gamma(2^{1/3}\tau)+O(h^{1/3})\right).
\end{equation}
The error is uniform when $\tau$ and $c$ range over fixed compact
sets. More precisely, for every $M_\tau,M_c>0$, there exist
constants $K,h_0>0$, depending only on $\gamma,M_\tau,M_c$,
such that the remainder inside the parentheses has modulus at
most $Kh^{1/3}$ whenever
\[
 |\tau|\le M_\tau,\qquad |c|\le M_c,\qquad 0<h<h_0.
\]
For these parameters and sufficiently small $h$, one has $|v|<1$,
so the defining real-contour integral for $\Psi_\gamma$ applies.
\end{lemma}

\begin{proof}
Fix $M_\tau,M_c>0$ and restrict $\tau,c$ to the stated ranges.
All constants denoted by $K_j$ below are positive and depend at
most on $\gamma,M_\tau,M_c$. The positive threshold $h_0$ may
be decreased finitely many times, with the same allowed dependence.
The letter $T$ will denote only the complex integration variable;
$u\in\mathbb R$ will parametrize its vertical contour.

\smallskip
\noindent\emph{Contour shift and branches.}
The definition of $\mathcal A_\gamma$ is independent of the
positive real part $d$ of its vertical contour. We fix $d=1$
throughout this proof and set
\[
 \delta=(2h)^{1/3},\qquad b_h=1-\delta,\qquad
 \rho_h=ve^{b_h}=(1-\tau h^{2/3})e^{-\delta}.
\]
Uniformly for $|\tau|\le M_\tau$,
\begin{equation}\label{cw:local-rho-bounds}
 |\rho_h|=1-\delta+O(h^{2/3}),\qquad
 |1-\rho_h|\le K_1\delta,\qquad
 |\operatorname{Im}\rho_h|\le M_\tau h^{2/3}.
\end{equation}
We may therefore assume that $0<b_h<1$ and
$|\rho_h|\le1-\delta/2$.
For every $t$ in the closed strip
$0\le\operatorname{Im}t\le b_h$,
\[
 \operatorname{Re}(1-ve^{-it})
 \ge1-|v|e^{\operatorname{Im}t}
 \ge1-|\rho_h|
 \ge\delta/2>0.
\]
Thus $\operatorname{Log}(1-ve^{-it})$ on the principal branch
is analytic throughout a neighbourhood of this strip, and no
zero or branch cut is crossed.

For fixed $h,\tau,c$, the other factors in the integrand,
apart from the Gaussian, are bounded uniformly in $R$ on the
vertical joining segments
$t=\pm R+i\eta$, $0\le\eta\le b_h$.
The Gaussian has modulus
$e^{-R^2/(2h)+\eta^2/(2h)}$.
The integrals over these segments therefore tend to zero as
$R\to\infty$. Cauchy's theorem permits shifting the real
contour to $\operatorname{Im}t=b_h$.

Make the exact change of variables
\begin{equation}\label{cw:local-change}
 t=i-i\delta T,\qquad T=1+iu,\quad u\in\mathbb R,
 \qquad dt=-i\delta\,dT=\delta\,du.
\end{equation}
As $u$ increases, the shifted $t$-contour runs from left to right
and the $T$-contour runs upwards. In particular,
\[
 ve^{-it}=(1-\tau h^{2/3})e^{-\delta T}
         =\rho_h e^{-i\delta u}.
\]

\smallskip
\noindent\emph{Local expansions with uniform remainders.}
Let $U_h=h^{-1/30}$. On $|u|\le U_h$, one has
$|\delta T|\le K_2h^{3/10}$, so the Taylor remainders for
$e^{-\delta T}$ are bounded uniformly. Direct expansion gives
\begin{align}
 -\frac{t^2/2+ve^{-it}}h
 &=-\frac1{2h}+\frac{\tau}{h^{1/3}}
   +\frac{T^3}{3}-2^{1/3}\tau T+R_h(T),
   \label{cw:phase-Taylor}\\
 1-ve^{-it}
 &=\delta T\bigl(1+\eta_h(T)\bigr),
   \label{cw:power-Taylor}\\
 e^{cve^{-it}}
 &=e^c e^{E_h(T)},\qquad E_h(T)=c(ve^{-it}-1),
   \label{cw:perturb-Taylor}
\end{align}
where
\begin{equation}\label{cw:local-Taylor-bounds}
\begin{aligned}
 |R_h(T)|&\le K_3h^{1/3}(1+|u|)^4,\\
 |\eta_h(T)|&\le K_4h^{1/3}(1+|u|),\\
 |E_h(T)|&\le K_5h^{1/3}(1+|u|).
\end{aligned}
\end{equation}

For clarity, the phase calculation uses the exact identity
\[
 -\frac{t^2/2+ve^{-it}}h
 =\frac{(1-\delta T)^2/2
             -(1-\tau h^{2/3})e^{-\delta T}}h.
\]
The linear and quadratic terms in $\delta T$ cancel.
Since $\delta^3=2h$, the cubic term is $T^3/3$, while
\[
 -\frac{\tau h^{2/3}\delta T}{h}
 =-2^{1/3}\tau T.
\]
More explicitly, Taylor's integral remainder and
$\operatorname{Re}T=1$ give
\[
 |R_h(T)|
 \le \frac{\delta^4|T|^4}{24h}
    +\frac{M_\tau h^{2/3}\delta^2|T|^2}{2h}.
\]
Indeed, the remainders after the cubic and linear terms of
$e^{-\delta T}$ have respective moduli at most
$|\delta T|^4/24$ and $|\delta T|^2/2$, since
$|e^{-s\delta T}|\le1$ for $0\le s\le1$.

Likewise,
\[
 \left|1-(1-\tau h^{2/3})e^{-\delta T}-\delta T\right|
 \le\frac{\delta^2|T|^2}{2}+M_\tau h^{2/3}.
\]
Dividing by $\delta T$, with $|T|\ge1$, gives the bound on
$\eta_h$. The bound on $E_h$ follows from the same expansion.

On this segment, $\sup|\eta_h|\to0$, so we may assume
$|\eta_h|\le1/2$. Both $T$ and $(1-ve^{-it})/\delta$ belong
to the open right half-plane. Their principal arguments differ
by the principal argument of $1+\eta_h(T)$, and hence
\begin{equation}\label{cw:local-power-branch}
\begin{aligned}
 \delta^{-\gamma}(1-ve^{-it})^\gamma
 &=T^\gamma(1+\eta_h(T))^\gamma,\\
 |(1+\eta_h(T))^\gamma-1|
 &\le K_6|\eta_h(T)|.
\end{aligned}
\end{equation}
This justifies the power expansion also for negative and
nonintegral $\gamma$.

\smallskip
\noindent\emph{A bound on the whole shifted contour.}
Put $\phi(t)=-t^2/2-ve^{-it}$ and write $t=s+ib_h$.
An exact calculation gives
\[
 \operatorname{Re}\bigl(\phi(s+ib_h)-\phi(ib_h)\bigr)
 =-\frac{s^2}{2}
   +\operatorname{Re}\rho_h(1-\cos s)
   -\operatorname{Im}\rho_h\sin s.
\]
Using $1-\cos s\le s^2/2$ and $|\sin s|\le|s|$,
followed by~\eqref{cw:local-rho-bounds}, yields
\[
 \operatorname{Re}\bigl(\phi(s+ib_h)-\phi(ib_h)\bigr)
 \le-\frac{1-|\rho_h|}{2}s^2
       +|\operatorname{Im}\rho_h|\,|s|.
\]
Since $s=\delta u$ and $\delta^3=2h$, we obtain the explicit
uniform bound
\begin{equation}\label{cw:local-global-phase}
 \frac{\operatorname{Re}(\phi(s+ib_h)-\phi(ib_h))}{h}
 \le-\frac{u^2}{2}+2^{1/3}M_\tau|u|.
\end{equation}

The algebraic factor satisfies, for all $u\in\mathbb R$,
\begin{equation}\label{cw:local-global-power}
 \frac12
 \le\left|\frac{1-\rho_he^{-i\delta u}}\delta\right|
 \le K_7(1+|u|).
\end{equation}
The lower bound follows from $1-|\rho_h|\ge\delta/2$.
For the upper bound, use
\[
 |1-\rho_he^{-i\delta u}|
 \le |1-\rho_h|+|\rho_h|\,|1-e^{-i\delta u}|
 \le K_1\delta+\delta|u|.
\]
Also, $|c(ve^{-it}-1)|\le2M_c$ on this contour.

Define its normalized integrand by
\begin{equation}\label{cw:local-normalized-integrand}
\begin{split}
 J_h(T)={}&\delta^{-\gamma}(1-ve^{-it})^\gamma\\
 &\times\exp\left(
 -\frac{t^2/2+ve^{-it}}h
 +\frac1{2h}-\frac{\tau}{h^{1/3}}
 +cve^{-it}-c\right),
 \qquad t=i-i\delta T.
\end{split}
\end{equation}
At $u=0$,~\eqref{cw:phase-Taylor} with $T=1$ shows that
the normalized phase is uniformly bounded.
Let
\[
 m_\gamma=\max\{\gamma,0\},
 \qquad \beta=2^{1/3}M_\tau.
\]
Equations
\eqref{cw:local-global-phase}--\eqref{cw:local-global-power}
therefore imply
\begin{equation}\label{cw:local-J-bound}
 |J_h(1+iu)|
 \le K_8(1+|u|)^{m_\gamma}e^{-u^2/2+\beta|u|}
 \qquad(u\in\mathbb R).
\end{equation}
Here, for real $\gamma$, the modulus of a principal power
is the corresponding real power of its modulus. When
$\gamma<0$, the lower bound in~\eqref{cw:local-global-power}
controls the algebraic factor.

The limiting normalized integrand is
\[
 J_0(T)=T^\gamma e^{T^3/3-2^{1/3}\tau T}.
\]
Since
\[
 \operatorname{Re}\left(\frac{(1+iu)^3}{3}
              -2^{1/3}\tau(1+iu)\right)
 =\frac13-u^2-2^{1/3}\operatorname{Re}\tau
                    +2^{1/3}u\operatorname{Im}\tau,
\]
we also have
\begin{equation}\label{cw:local-J0-bound}
 |J_0(1+iu)|
 \le K_9(1+|u|)^{m_\gamma}e^{-u^2+\beta|u|}.
\end{equation}

\smallskip
\noindent\emph{Integration of the error.}
On $|u|\le U_h$, the exact normalized integrand is
\[
 J_h(T)=J_0(T)(1+\eta_h(T))^\gamma
                    e^{R_h(T)+E_h(T)}.
\]
By~\eqref{cw:local-Taylor-bounds},
\[
 \sup_{|u|\le U_h}
 \bigl(|R_h(T)|+|E_h(T)|+|\eta_h(T)|\bigr)
 \le K_{10}h^{1/5}\longrightarrow0.
\]
The elementary inequality $|e^z-1|\le|z|e^{|z|}$ and
\eqref{cw:local-power-branch} now give
\[
 \left|(1+\eta_h(T))^\gamma e^{R_h(T)+E_h(T)}-1\right|
 \le K_{11}h^{1/3}(1+|u|)^4.
\]
Multiplying by~\eqref{cw:local-J0-bound} and integrating,
we obtain
\begin{equation}\label{cw:local-central-error}
 \int_{|u|\le U_h}
 |J_h(1+iu)-J_0(1+iu)|\,du
 \le K_{12}h^{1/3}.
\end{equation}

On $|u|>U_h$, the Gaussian bounds
\eqref{cw:local-J-bound}--\eqref{cw:local-J0-bound} imply
\begin{equation}\label{cw:local-tail-error}
 \int_{|u|>U_h}
 \bigl(|J_h(1+iu)|+|J_0(1+iu)|\bigr)\,du
 \le K_{13}e^{-h^{-1/15}/8}.
\end{equation}
Indeed, for sufficiently large $|u|$, the linear exponential
and the polynomial factor can be absorbed into $e^{u^2/4}$;
the remaining Gaussian tail has the stated bound.
This error is smaller than every fixed positive power of $h$.

Combining the central and tail estimates gives
\begin{equation}\label{cw:local-integrated-error}
\begin{aligned}
 \int_{\mathbb R}J_h(1+iu)\,du
 &=\int_{\mathbb R}J_0(1+iu)\,du+O(h^{1/3})\\
 &=2\pi\mathcal A_\gamma(2^{1/3}\tau)+O(h^{1/3}).
\end{aligned}
\end{equation}
The last equality uses $dT=i\,du$ on the upwards-oriented
vertical contour in the definition of $\mathcal A_\gamma$.

Finally, the change of variables~\eqref{cw:local-change}
and the definition~\eqref{cw:local-normalized-integrand}
give the exact identity
\[
 \Psi_\gamma(v,h;c)
 =\frac{\delta^{\gamma+1}}{\sqrt{2\pi h}}
 e^{-1/(2h)+\tau/h^{1/3}+c}
 \int_{\mathbb R}J_h(1+iu)\,du.
\]
Substituting~\eqref{cw:local-integrated-error} and using
\[
 \frac{2\pi\delta^{\gamma+1}}{\sqrt{2\pi h}}
 =\sqrt{2\pi}\,2^{(\gamma+1)/3}h^{\gamma/3-1/6}
\]
proves~\eqref{cw:local-Psi}, with the asserted uniformity.
The error is additive: at no point have we divided by
$\mathcal A_\gamma(2^{1/3}\tau)$, which may vanish.
\end{proof}

The Airy structure also has a probabilistic counterpart in the
stable laws of index \(3/2\) arising in critical random forests
\cite{LuczakPittel1992}.
This connection suggests alternative representations of some of
the limiting integrals.
The analysis here additionally treats the marked generating-function
quotients associated with directed mirror components and establishes
the uniform estimates needed to sum over their excess.

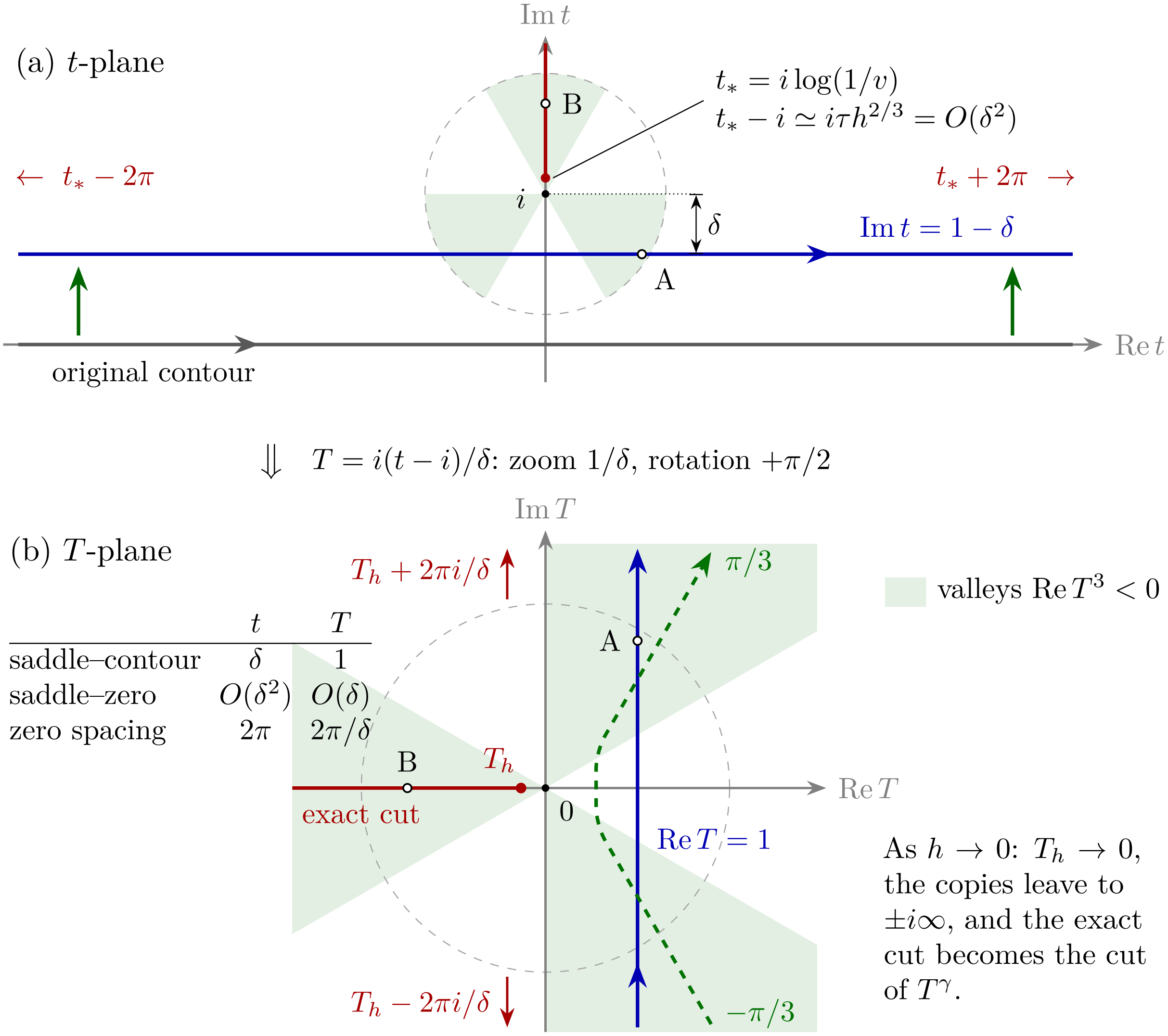
\begin{figure}[htbp]
\centering
\resizebox{.98\linewidth}{!}{%
\begin{tikzpicture}[>=Stealth,thick,
  valley/.style={fill=green!45!black,fill opacity=.11},
  mk/.style={circle,fill=white,draw=black,inner sep=1pt,line width=.6pt},
  every node/.append style={font=\small}]

\def\ts{1.1062}   %
\def\Th{-0.2656}  %

\begin{scope}[x=1.8cm,y=1.8cm]
 \begin{scope}
  \clip (0,1) circle (0.8);
  \fill[valley] (0,1) -- ++(-60:1) arc (-60:0:1) -- cycle;
  \fill[valley] (0,1) -- ++(60:1) arc (60:120:1) -- cycle;
  \fill[valley] (0,1) -- ++(180:1) arc (180:240:1) -- cycle;
 \end{scope}
 \draw[gray!70,thin,dashed] (0,1) circle (0.8);

 \draw[->,gray] (-3.6,0)--(3.7,0) node[right] {$\operatorname{Re}t$};
 \draw[->,gray] (0,-.25)--(0,2.05) node[above] {$\operatorname{Im}t$};

 \draw[->,black!65,very thick] (-3.5,0)--(-1.9,0);
 \draw[black!65,very thick] (-2,0)--(3.5,0);
 \node[anchor=north] at (-2.6,-.03) {original contour};

 \draw[->,blue!70!black,very thick] (-3.5,.6)--(1.9,.6);
 \draw[blue!70!black,very thick] (1.8,.6)--(3.5,.6);
 \node[anchor=south,text=blue!70!black] at (2.6,.62)
   {$\operatorname{Im}t=1-\delta$};
 \draw[->,green!40!black,very thick] (-3.1,.06)--(-3.1,.52);
 \draw[->,green!40!black,very thick] (3.1,.06)--(3.1,.52);

 \draw[red!65!black,very thick] (0,\ts)--(0,2.0);
 \fill[red!65!black] (0,\ts) circle (1.6pt);
 \node[anchor=east,text=red!65!black] at (3.6,\ts)
   {$t_*+2\pi\ \rightarrow$};
 \node[anchor=west,text=red!65!black] at (-3.6,\ts)
   {$\leftarrow\ t_*-2\pi$};

 \fill (0,1) circle (1.3pt);
 \node[anchor=east] at (-.05,.97) {$i$};

 \draw[|<->|,thin] (1.0,1)--(1.0,.6) node[midway,right] {$\delta$};
 \draw[densely dotted,thin] (0,1)--(1.0,1);
 \draw[thin] (.05,\ts) -- (1.05,1.62);
 \node[anchor=west,align=left] at (1.05,1.62)
   {$t_*=i\log(1/v)$\\[1pt]
    $t_*-i\simeq i\tau h^{2/3}=O(\delta^2)$};

 \node[mk] at (.64,.6) {}; \node[anchor=north west] at (.64,.58) {A};
 \node[mk] at (0,1.6) {}; \node[anchor=west] at (.03,1.6) {B};

 \node[anchor=north west,font=\normalsize] at (-3.6,2.05)
   {(a) $t$-plane};
\end{scope}

\node at (0,-1.4)
  {$\big\Downarrow\quad T=i(t-i)/\delta$:\ zoom $1/\delta$,
   rotation $+\pi/2$};

\begin{scope}[yshift=-5.3cm,x=1.1cm,y=1.1cm]
 \begin{scope}
  \clip (-2.75,-2.65) rectangle (2.95,2.65);
  \fill[valley] (0,0) -- (30:5) arc (30:90:5) -- cycle;
  \fill[valley] (0,0) -- (150:5) arc (150:210:5) -- cycle;
  \fill[valley] (0,0) -- (270:5) arc (270:330:5) -- cycle;
 \end{scope}
 \draw[gray!70,thin,dashed] (0,0) circle (2);

 \draw[->,gray] (-2.75,0)--(3.05,0) node[right] {$\operatorname{Re}T$};
 \draw[->,gray] (0,-2.65)--(0,2.8) node[above] {$\operatorname{Im}T$};

 \draw[red!65!black,very thick] (\Th,0)--(-2.75,0);
 \fill[red!65!black] (\Th,0) circle (1.8pt);
 \node[anchor=south,text=red!65!black] at (-.5,.04) {$T_h$};
 \fill (0,0) circle (1.3pt);
 \node[anchor=north west] at (.02,-.02) {$0$};
 \node[anchor=north,text=red!65!black] at (-2.0,-.05) {exact cut};

 \draw[->,red!65!black] (\Th-.15,2.05)--(\Th-.15,2.6);
 \node[anchor=east,text=red!65!black] at (\Th-.2,2.35)
   {$T_h+2\pi i/\delta$};
 \draw[->,red!65!black] (\Th-.15,-2.05)--(\Th-.15,-2.6);
 \node[anchor=east,text=red!65!black] at (\Th-.2,-2.35)
   {$T_h-2\pi i/\delta$};

 \draw[->,blue!70!black,very thick] (1,-2.6)--(1,-1.9);
 \draw[->,blue!70!black,very thick] (1,-2.0)--(1,2.6);
 \node[anchor=west,text=blue!70!black] at (1.08,-.55)
   {$\operatorname{Re}T=1$};

 \draw[green!45!black,dashed,very thick,rounded corners=6pt,->]
   (1.8,-2.565)--(.55,-.4)--(.55,.4)--(1.8,2.565);
 \node[anchor=west,text=green!45!black] at (1.82,2.45) {$\pi/3$};
 \node[anchor=west,text=green!45!black] at (1.82,-2.45) {$-\pi/3$};

 \node[mk] at (1,1.6) {}; \node[anchor=east] at (.95,1.6) {A};
 \node[mk] at (-1.5,0) {}; \node[anchor=south] at (-1.5,.05) {B};

 \end{scope}

\node[anchor=north west,font=\normalsize] at (-6.55,-2.15) {(b) $T$-plane};
\node[anchor=north west,align=left] at (-6.55,-3.0)
 {\begin{tabular}{@{}l@{\hspace{6pt}}c@{\hspace{6pt}}c@{}}
   & $t$ & $T$\\\hline
   saddle--contour & $\delta$ & $1$\\
   saddle--zero & $O(\delta^2)$ & $O(\delta)$\\
   zero spacing & $2\pi$ & $2\pi/\delta$
  \end{tabular}};
\node[anchor=north west] at (3.9,-2.6)
 {\fcolorbox{white}{green!45!black!11}{\rule{0pt}{4pt}\rule{8pt}{0pt}}\
  valleys $\operatorname{Re}T^3<0$};
\node[anchor=north west,align=left,text width=3.3cm] at (3.9,-5.75)
 {As $h\to0$: $T_h\to0$, the copies leave to $\pm i\infty$,
  and the exact cut becomes the cut of $T^\gamma$.};

\end{tikzpicture}%
}
\caption[Contours near the coalescence point]{Contours near the coalescence point, drawn to scale for
$\delta=(2h)^{1/3}=0.4$ and $\tau=1$; the proof uses $d=1$.
(a)~The zeros of $1-ve^{-it}$ are $t_*+2\pi k$,
$k\in\mathbb Z$, with $t_*=i\log(1/v)$; their upward cuts lie
above the shifted contour $\operatorname{Im}t=1-\delta$.
The zero $t_*$ lies closer to the limiting saddle~$i$
than the shifted contour does:
$t_*-i\simeq i\tau h^{2/3}=O(\delta^2)$,
whereas the contour lies at distance~$\delta$.
(b)~The map $T=i(t-i)/\delta$ magnifies the dashed window
$|t-i|\le2\delta$ by $1/\delta$ and rotates it by $+\pi/2$;
the markers A and B correspond.
Exactly, $1-ve^{-it}=1-e^{-\delta(T-T_h)}$, so the singularities
are $T_h+2\pi ik/\delta$, where
$T_h=\delta^{-1}\operatorname{Log}(1-\tau h^{2/3})
=-2^{-1/3}\tau h^{1/3}+O(h)$,
and the principal cuts are horizontal half-lines to the left.
Shaded sectors are the valleys of $e^{T^3/3}$.
For the limiting integral, both $\operatorname{Re}T=1$
and the dashed Airy contour
(asymptotic directions $\pm\pi/3$)
end in the two right-hand valleys and stay to the right
of the cut.
For integer $\gamma$, no branch cut is needed.
When $\gamma<0$, the exact algebraic factor has poles at
$T_h+2\pi ik/\delta$, whereas the limiting factor $T^\gamma$
has a pole at the origin.
For $\gamma\ge0$, these points are regular.}
\label{cw:fig-inner-contours}
\end{figure}

\subsubsection{A uniform simple-saddle estimate away from coalescence}
\label{cw:step-simple-saddle}

Let $\mathcal T(v)$ be the solution of
$\mathcal T=ve^{\mathcal T}$ with $\mathcal T(0)=0$, and put
$\mathcal U(v)=\mathcal T(v)-\mathcal T(v)^2/2$.
Both extend continuously to $|v|\le e^{-1}$.
By Lagrange inversion,
\[
 \mathcal T(v)=\sum_{m\ge1}\frac{m^{m-1}}{m!}v^m,\qquad
 \mathcal U(v)=\sum_{m\ge1}\frac{m^{m-2}}{m!}v^m.
\]
Their coefficients are positive. Hence
$|\mathcal T(v)|<1$ on this disk except at $v=e^{-1}$.
The strict inequality on its boundary follows already from the
terms of degrees one and two.

\begin{lemma}[Uniform separated-saddle estimate]\label{cw:simple-saddle}
Fix $\gamma$ and a bounded set of real $c$. Write
$T_0=\mathcal T(v)$, $D=1-T_0$ and $\kappa=1-|T_0|>0$.
On any family with $|v|\le e^{-1}$ and $|D|\le C\kappa$,
\begin{equation}\label{cw:simple-estimate}
 \Psi_\gamma(v,h;c)=
 e^{-\mathcal U(v)/h}D^{\gamma-1/2}e^{cT_0}
 \left(1+O\left(\sqrt{h/\kappa^3}\right)\right)
\end{equation}
provided $h/\kappa^3$ is sufficiently small.
All constants are uniform on this family.
\end{lemma}

\begin{proof}
Shift the contour to the horizontal line through $t_0=iT_0$.
It is allowed because $|v|e^{\operatorname{Re}T_0}=|T_0|<1$.
The exact phase identity on $t=t_0+s$, $s\in\mathbb R$, is
\[
 -\frac{t^2}{2}-ve^{-it}
 =-\mathcal U(v)-\frac{s^2}{2}
       -T_0(e^{-is}-1+is).
\]
Its derivative at zero vanishes and
\begin{equation}\label{cw:saddle-Gaussian-bound}
 \operatorname{Re}\left(-\frac{s^2}{2}
              -T_0(e^{-is}-1+is)\right)
 \le-\frac{\kappa s^2}{2}.
\end{equation}
Indeed its second real derivative is
$-1+\operatorname{Re}(T_0e^{-is})\le-\kappa$.
On $|s|\le c_0\kappa$, for a fixed sufficiently small $c_0$,
the phase is $-Ds^2/2+O(|s|^3)$ and
\[
 (1-T_0e^{-is})^\gamma e^{cT_0e^{-is}}
 =D^\gamma e^{cT_0}\left(1+O(|s|/\kappa)\right).
\]
After $s=\sqrt{h/\kappa}\,y$, the integrated relative errors
are bounded by a constant times
$\sqrt{h/\kappa^3}$, using Gaussian moments.
For example the cubic phase error contributes
$h^{-1}\mathbb E|s|^3=O(\sqrt{h/\kappa^3})$.
The exponential of the remainder is absorbed in
the Gaussian since $|s|^3\le c_0\kappa s^2$ in the local part.
On its complement,~\eqref{cw:saddle-Gaussian-bound} gives
$O(e^{-c\kappa^3/h})$ times a polynomial.
For negative $\gamma$ use $|1-T_0e^{-is}|\ge\kappa$;
for positive $\gamma$ use $|1-T_0e^{-is}|\le|D|+|s|$.
These observations also bound the tails of the amplitude.
Finally,
$\int_{\mathbb R}e^{-Ds^2/(2h)}\,ds=\sqrt{2\pi h}\,D^{-1/2}$
with the branch $\operatorname{Re}D>0$.
The assumption $|D|\le C\kappa$ ensures a uniform relative estimate
when dividing by this nonzero Gaussian integral.
\end{proof}

\subsubsection{A zero-free coefficient disk}
\label{cw:step-zero-free}

For $w>0$, set $a=\log(1+w)$ and choose the coefficient radius
\begin{equation}\label{cw:radius}
 \varrho(w)=\frac1{ew(1+w)}.
\end{equation}
On $z=\varrho(w)e^{iu}$, with $u\in[-\pi,\pi]$, the first
arguments of the function $\Psi_\gamma$ defined
in~\eqref{cw:Psi}, in the integral representations of
$A_0(z,w)$ and $B_0(z,w)$, are, respectively,
\begin{equation}\label{cw:circle-v}
 v_N(u)=we^az=e^{-1}e^{iu},\qquad
 v_D(u)=we^{a/2}z=e^{-1-a/2}e^{iu}.
\end{equation}
We need a disk free of denominator zeros, not merely nonvanishing
on the circle.

\begin{lemma}\label{cw:zero-free}
There exists $w_0>0$ such that, for every $w\in(0,w_0)$,
$B_0(z,w)$ has no zero in the closed disk
$|z|\le\varrho(w)$.
\end{lemma}

\begin{proof}
First take $0\le z\le\varrho(w)$. Then
$0\le v_D\le e^{-1-a/2}$, and $T_0=\mathcal T(v_D)$ is real in $[0,1)$.
If $(1-T_0)^3/a$ exceeds a sufficiently large fixed constant,
Lemma~\ref{cw:simple-saddle}, with $\gamma=1$, proves $B_0>0$:
its leading factor is positive and its relative error is below $1/2$.
In the complementary range,
$v_D=e^{-1}(1-\tau a^{2/3})$ with $\tau\ge0$ bounded.
This follows from
$ev_D=(1-D)e^D=1-D^2/2+O(D^3)$.
Lemma~\ref{cw:local-lemma} applies, and
$\mathcal A_1(2^{1/3}\tau)=-\operatorname{Ai}'(2^{1/3}\tau)>0$.
Its minimum on the compact $\tau$ interval is positive, so the
additive error also gives $B_0>0$ throughout this range.
At $z=0$ the assertion is exact, $B_0(0,w)=1$.

For the passage from the segment to the disk, the ordinary
source-component identity says that $1/B_0$ is the graphic
generating function of simple digraphs whose SCCs are only
singletons and directed cycles. Its coefficients are nonnegative
for real $w>0$. If $B_0$ had a zero of modulus at most
$\varrho(w)$, the Taylor series of $1/B_0$ would have a finite
radius of convergence $r\le\varrho(w)$. Pringsheim's theorem
would make the positive point $r$ a singularity. Since $B_0$ is
entire, this would force $B_0(r,w)=0$, contradicting the first
part. This proves nonvanishing on the entire closed disk.
\end{proof}

For the critical-window specialization, put
\begin{equation}\label{cw:radius-specialization}
 w_n(x)=\frac{p_n(x)}{1-p_n(x)},\qquad
 \varrho_n(x):=\varrho(w_n(x))
 =\frac{1}{e\,w_n(x)(1+w_n(x))}.
\end{equation}
For each fixed $A<\infty$, we have $0<w_n(x)<w_0$ uniformly
for $|x|\le A$ once $n$ is sufficiently large.
In the coefficient calculations below, we abbreviate
$w=w_n(x)$, $a=\log(1+w_n(x))$, and
$\varrho_n=\varrho_n(x)$.
The zero-free disk therefore gives the exact coefficient extraction
\begin{equation}\label{eq:critical-Cauchy}
 p_{n,q}(x)=
 \frac{2^nn!\varrho_n^{-n}}{(1+w)^{n(n-1)}}\,
 \frac1{2\pi}\int_{-\pi}^{\pi}e^{-inu}
                      Q_q(\varrho_ne^{iu},w)\,du.
\end{equation}
This also explains why the possible numerator zeros cause no
difficulty. Only the denominator required a zero-free disk.

\subsubsection{Domination of the mixed quotient off the central arc}
\label{cw:step-contour-domination}

We now prove the estimate that permits a limit in
\eqref{eq:critical-Cauchy}. Near $v=e^{-1}$, with
$\delta=1-ev$ and the branch continuous from $v<e^{-1}$,
\begin{equation}\label{cw:tree-expansions}
\begin{aligned}
 1-\mathcal T(v)&=\sqrt{2\delta}-\frac23\delta+O(\delta^{3/2}),\\
 \mathcal U(v)&=\frac12-\delta+\frac{2^{3/2}}3\delta^{3/2}
                      +O(\delta^2).
\end{aligned}
\end{equation}
These follow by inverting $(1-D)e^D=ev$ and then using
$\mathcal U=(1-D^2)/2$.
For $Ma^{2/3}\le|u|\le u_0$, with $M$ large and $u_0$ small,
both arguments in~\eqref{cw:circle-v} satisfy
\[
 |1-\mathcal T(v_N(u))|\asymp
 1-|\mathcal T(v_N(u))|\asymp\sqrt{|u|},
\]
and the same holds for $v_D$. This uses
$1-ev_N=-iu+O(u^2)$ and
$1-ev_D=a/2-iu+O(u^2+a|u|+a^2)$.
Their square roots have positive real part comparable to their
modulus. On $u_0\le|u|\le\pi$ the same comparability follows
by compactness and $|\mathcal T|<1$.
Consequently Lemma~\ref{cw:simple-saddle} applies uniformly
outside $|u|<Ma^{2/3}$, at scales $a$ and $2a$; increasing $M$
makes every required relative error at most $1/2$.

Consider one term of~\eqref{cw:canonical-quotient}, and expand all
its decorations as in~\eqref{cw:finite-decoration}. Write $q$
for its total excess and $d$ for its total pole loss.
There are $k$ direct factors at scale $a$ and $k+1$ inverse
elementary factors at this scale. Their phases cancel except for
one inverse factor. Together with the sole direct factor at $2a$,
the phase left is
\[
 \exp\left(\frac{\mathcal U(v_D(u))}{a}
                 -\frac{\mathcal U(v_N(u))}{2a}\right).
\]
In particular, the sign of the final decay must be checked for
this mixed expression; a bound on one integral alone would not suffice.
Define its centered real logarithm
\begin{equation}\label{cw:mixed-phase}
 \Lambda_a(u)=
 \frac{\operatorname{Re}\mathcal U(v_D(u))-\mathcal U(v_D(0))}{a}
 -\frac{\operatorname{Re}\mathcal U(v_N(u))-1/2}{2a}.
\end{equation}
For $Ma^{2/3}\le |u|\le u_0$, the expansion
\eqref{cw:tree-expansions} gives
\begin{equation}\label{cw:near-phase-loss}
 \Lambda_a(u)=-\frac{|u|^{3/2}}{3a}
 +O\left(|u|^{1/2}+\frac{u^2}{a}+a^{1/2}\right)
 \le-c\frac{|u|^{3/2}}a.
\end{equation}
To see the constant, for $u>0$,
$\operatorname{Re}(-iu)^{3/2}=-u^{3/2}/\sqrt2$.
The drops in the two $\mathcal U$ terms are thus
$-2u^{3/2}/3$; the coefficients $1/a$ and $-1/(2a)$
leave $-u^{3/2}/(3a)$.
The three relative errors are bounded respectively by
$a/|u|$, $\sqrt{|u|}$, and $(a/|u|)^{3/2}$.
Choose $u_0$ small and then $a$ small.

For $u_0\le|u|\le\pi$, positivity of the coefficients of $\mathcal U$
implies
\[
 H(u):=\operatorname{Re}\mathcal U(e^{-1}e^{iu})-\frac12<0.
\]
Indeed the degree-one term already has strictly smaller real part.
Continuity on this compact arc gives $\max H<0$.
The derivative $\mathcal U'(v)=\mathcal T(v)/v$ is bounded on
the closed disk, including its limit at $0$. Therefore changing
$v_N$ to $v_D$ changes $\mathcal U$ by $O(a)$, and
\begin{equation}\label{cw:far-phase-loss}
 \Lambda_a(u)=\frac{H(u)}{2a}+O(1)\le-\frac{c'}a.
\end{equation}

For completeness the algebraic power count is as follows.
The numerator has exponent $-3j_0+d_0$ after its Gaussian factor
$D^{-1/2}$ is included. The remaining denominator-scale factors
have combined exponent $-1/2-3(q-j_0)+(d-d_0)$.
Since $w\asymp a$, their modulus on the small noncentral arc is
at most
\[
 C a^q|u|^{(d-3q-1/2)/2}.
\]
Writing $u=\theta a^{2/3}$ turns this into
$Ca^{d/3-1/6}|\theta|^{(d-3q-1/2)/2}$.
All analytic perturbations $e^{cT_0}$ are uniformly bounded above
and away from zero. Also
\[
 \frac{\mathcal U(v_D(0))}{a}-\frac1{4a}
 =\frac1{4a}-\frac12+O(a^{1/2}).
\]
Thus each canonical decorated term $V_{q,d}$ satisfies, for some
fixed $K=K(q,d)$,
\begin{equation}\label{cw:envelope}
 |V_{q,d}(\varrho_ne^{i\theta a^{2/3}})|
 \le C a^{d/3-1/6}e^{1/(4a)-5/4}
 (1+|\theta|)^K e^{-c|\theta|^{3/2}}
\end{equation}
on $M\le|\theta|\le u_0a^{-2/3}$.
The constant $e^{-5/4}$ can be absorbed in $C$ here; its exact
value will matter in the local calculation.
On the remaining arc the integral is bounded by
$a^{-K'}e^{1/(4a)-5/4}e^{-c'/a}$ for a fixed $K'$.
These estimates are uniform for $|x|\le A$ and each fixed $q,d$.
They both dominate the contour tails and retain the factor
$a^{d/3}$ for a lost pole.

\begin{figure}[htbp]
\centering
\begin{tikzpicture}[>=Stealth,thick,scale=.95]
 \draw[->,gray] (-3,0)--(3.6,0) node[right,text=black,font=\bfseries\boldmath] {$\mathrm{Re}\,z$};
 \draw[->,gray] (0,-2.8)--(0,2.8) node[above,text=black,font=\bfseries\boldmath] {$\mathrm{Im}\,z$};
 \draw[gray!65,very thick] (2.3,0) circle(0pt);
 \draw[gray!65,very thick] (30:2.3) arc(30:330:2.3);
 \draw[blue!65!black,line width=2pt] (8:2.3) arc(8:30:2.3);
 \draw[blue!65!black,line width=2pt] (-30:2.3) arc(-30:-8:2.3);
 \draw[green!45!black,line width=5pt] (-8:2.3) arc(-8:8:2.3);
 \draw[->,gray] (-2.3,0)--(-2.27,-.35);
 \fill (0,0) circle(1.7pt);
 \node[anchor=north east] at (0,0) {$0$};
 \node[anchor=north west,fill=white] at (2.38,-.1) {$\varrho_n$};
 \node[draw=green!45!black,rounded corners,align=left,anchor=west,font=\small]
  at (5,1.4) {central: $|u|\le Ma^{2/3}$\\local Airy estimate};
 \node[draw=blue!65!black,rounded corners,align=left,anchor=west,font=\small]
  at (5,0) {intermediate: $Ma^{2/3}<|u|\le u_0$\\loss $e^{-c|u|^{3/2}/a}$};
 \node[draw=gray,rounded corners,align=left,anchor=west,font=\small]
  at (5,-1.4) {far: $u_0<|u|\le\pi$\\loss $e^{-c'/a}$};
 \node[align=center,font=\small] at (0,-3.2) {$B_0\ne0$ throughout the disk\\(the arcs are not drawn to scale)};
\end{tikzpicture}
\caption[The coefficient contour and its three regimes]{The coefficient contour and its three regimes.
The central width is of order $a^{2/3}\asymp n^{-2/3}$.
The two noncentral bounds are applied to the complete mixed
quotient after cancellation of its common phases.}
\label{cw:fig-outer-contour}
\end{figure}
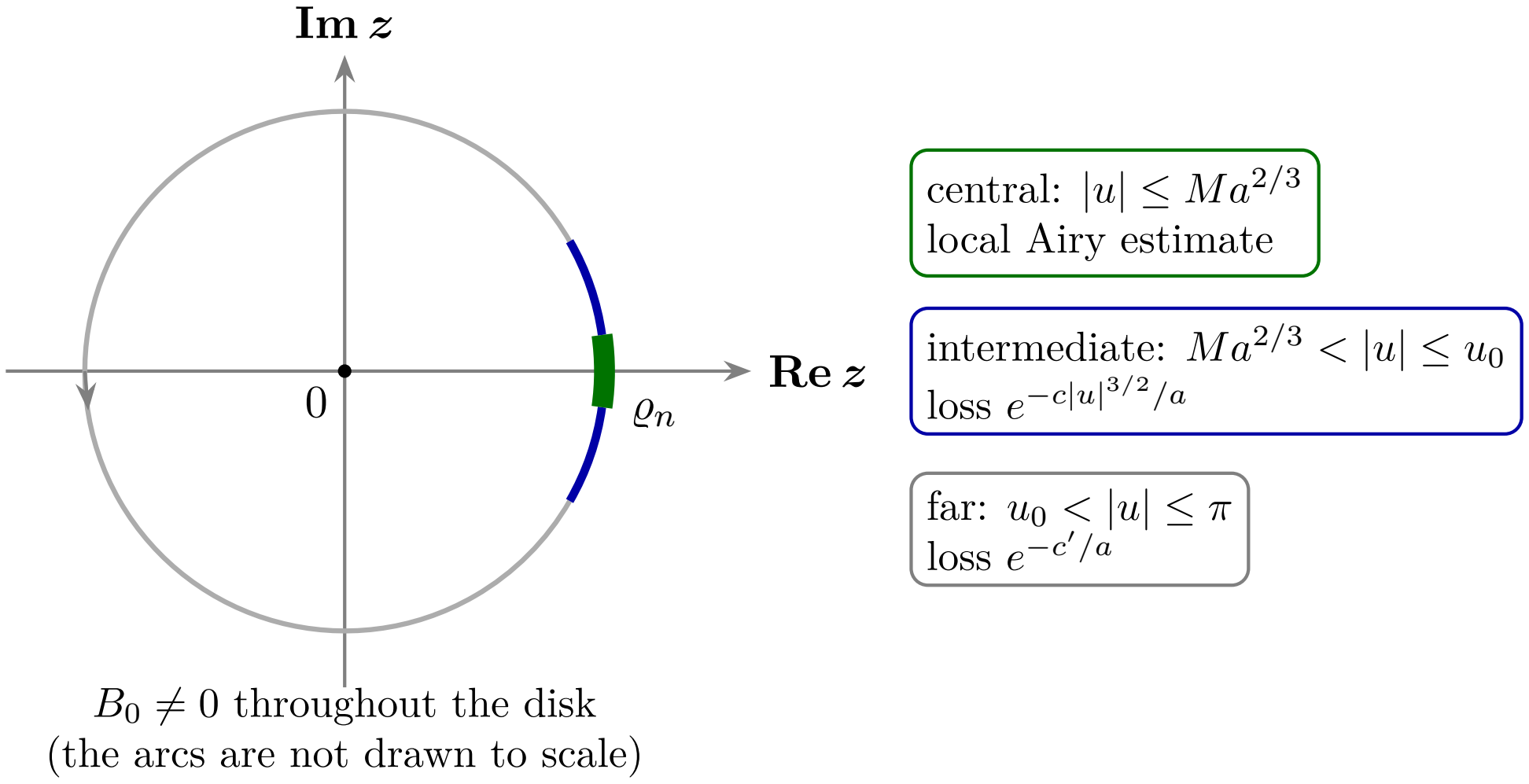

\subsubsection{Identification of every fixed-excess limit}
\label{cw:step-fixed-excess}

Set $u=\theta a^{2/3}$ in the central arc. For the two applications
of Lemma~\ref{cw:local-lemma} we have
\begin{equation}\label{cw:taus}
 \tau_D=\frac{1-e^{-a/2+i\theta a^{2/3}}}{a^{2/3}}
       =-i\theta+\frac12a^{1/3}+O_M(a^{2/3}),
 \qquad
 \tau_N=\frac{1-e^{i\theta a^{2/3}}}{(2a)^{2/3}}
       =-i2^{-2/3}\theta+O_M(a^{2/3}).
\end{equation}
The associated Airy arguments are
$-i2^{1/3}\theta$ and $-i2^{-1/3}\theta$.
The elementary local constants are
\[
 \sqrt{2\pi}\,2^{2/3}a^{1/6}
       e^{-1/(2a)+\tau_D/a^{1/3}+c_D}
 \quad\hbox{and}\quad
 2\sqrt\pi\,e^{-1/(4a)+\tau_N/(2a)^{1/3}+c_N}.
\]
Reducing an algebraic exponent by $3j$ multiplies the corresponding
constant by $2^{-j}h^{-j}$. After multiplication by $w^j$ this
converges to $2^{-j}$ at scale $a$, and $4^{-j}$ at scale $2a$.
A pole loss $d$ instead contributes $(2h)^{d/3}$.

Here is the complete finite prescription for the answer. For
$\zeta\in\mathbb C$ away from zeros of $\mathcal A_1$, put
\begin{equation}\label{cw:Airy-replacements}
 \mathcal N_j(\zeta)=4^{-j}a_j
        \mathcal A_{1/2-3j}(2^{-2/3}\zeta),\qquad
 \mathcal D_j(\zeta)=2^{-j}b_j\mathcal A_{1-3j}(\zeta).
\end{equation}
Define
\begin{equation}\label{cw:Airy-recursion}
 \mathcal R_0=\frac{\mathcal N_0}{\mathcal D_0},\qquad
 \mathcal R_q=\frac1{\mathcal D_0}
       \left(\mathcal N_q-\sum_{j=1}^q\mathcal D_j\mathcal R_{q-j}\right),
 \qquad
 \widehat Q_q(\theta)=\mathcal R_q(-i2^{1/3}\theta).
\end{equation}
Thus, for $j=0,1,2$, the replacements are
\[
\begin{array}{c|cc}
 j&\mathcal N_j(\zeta)&\mathcal D_j(\zeta)\\ \hline
0&\mathcal A_{1/2}(2^{-2/3}\zeta)&\mathcal A_1(\zeta)\\[2pt]
1&-\frac1{16}\mathcal A_{-5/2}(2^{-2/3}\zeta)
 &-\frac14\mathcal A_{-2}(\zeta)\\[2pt]
2&-\frac{33}{512}\mathcal A_{-11/2}(2^{-2/3}\zeta)
 &-\frac12\mathcal A_{-5}(\zeta).
\end{array}
\]
All zeros of $\operatorname{Ai}'$ are negative real and simple
(see \cite[\S~9.9(i)]{DLMF}). In particular,
$\mathcal A_1(-i2^{1/3}\theta)\ne0$ for real $\theta$.

The elementary ratio of constants is $2^{-1/6}a^{-1/6}$.
The phase difference in its exponent is
\[
 \frac{\tau_N}{(2a)^{1/3}}-\frac{\tau_D}{a^{1/3}}
 =-\frac12+\frac{i\theta}{2a^{1/3}}+O_M(a^{1/3}),
\]
and $c_N-c_D=-3/4+O(a)$. Combining the finite quotient expansion,
the local lemma, and the vanishing of positive pole losses, gives
\begin{equation}\label{eq:critical-local-quotient}
 Q_q(\varrho_ne^{i\theta a^{2/3}},w)
 =2^{-1/6}a^{-1/6}e^{1/(4a)-5/4}
 e^{i\theta/(2a^{1/3})}
 \left(\widehat Q_q(\theta)+O_{q,M}(a^{1/3})\right),
 \qquad |\theta|\le M.
\end{equation}
The error is additive. More precisely, a canonical term of total
pole loss $d$ has an extra factor $a^{d/3}$, and its contour
integral has the same extra factor by~\eqref{cw:envelope}.
Thus no noncubic or lower-pole term contributes to the limit.

We record the normalization in detail to fix the constants.
Let
\[
 G_n(x)=\frac{2^nn!\varrho_n^{-n}}{(1+w)^{n(n-1)}}\,
             a^{1/2}e^{1/(4a)},\qquad \lambda=1+xn^{-1/3}.
\]
Stirling's formula, $\varrho_n^{-1}=ew e^a$ and
$w=p/(1-p)$ give
\begin{align}
 \log G_n
 &=\frac12\log(2\pi na)+n\log(2nw)-an(n-2)+\frac1{4a}
                                                    +O(n^{-1})\notag\\
 &=\frac12\log(\pi\lambda)
   +n\left(\log\lambda-\frac{\lambda}{2}+\frac1{2\lambda}\right)
   -\frac{\lambda^2}{8}+\frac{3\lambda}{2}-\frac18+O_A(n^{-1}).
 \label{cw:normalization-explicit}
\end{align}
For the second line use
$a=\lambda/(2n)+\lambda^2/(8n^2)+O_A(n^{-3})$
and $1/(4a)=n/(2\lambda)-1/8+O_A(n^{-1})$.
If $\Phi(s)=\log(1+s)-(1+s)/2+1/(2(1+s))$, then
$\Phi(0)=\Phi'(0)=\Phi''(0)=0$ and $\Phi'''(0)=-1$.
Consequently, uniformly for $|x|\le A$,
\begin{equation}\label{cw:normalization-limits}
 G_n(x)\longrightarrow\sqrt\pi\,e^{5/4-x^3/6},
 \qquad
 a^{-1/3}(na-\tfrac12)\longrightarrow2^{-2/3}x.
\end{equation}
For later comparison with an outer-window calculation one also has
the exact identity
\[
 \Phi(s)+\frac{s^3}{6}
 =\int_0^s\frac{t^3(2+t)}{2(1+t)^2}\,dt.
\]
In particular,
\begin{equation}\label{eq:critical-Stirling-remainder}
 0\le n\Phi(xn^{-1/3})+\frac{x^3}{6}
       \le\frac{x^4}{4n^{1/3}}\qquad(x\ge0).
\end{equation}
No uniform claim in an unbounded $x$ range is needed to establish
the present critical limit.

Substitute~\eqref{eq:critical-local-quotient} in the exact
Cauchy integral. The angular oscillations combine into
$\exp(-i\theta a^{-1/3}(na-1/2))$, and
$du=a^{2/3}d\theta$ combines with $a^{-1/6}$ to give $a^{1/2}$.
Using~\eqref{cw:normalization-limits}, we obtain
\begin{equation}\label{eq:critical-Airy-coefficient}
 {\displaystyle
 \pi_q(x)=
 \frac{2^{-1/6}\sqrt\pi\,e^{-x^3/6}}{2\pi}
 \int_{\mathbb R}e^{-i2^{-2/3}x\theta}
                         \widehat Q_q(\theta)\,d\theta},
\end{equation}
where $\widehat Q_q(\theta)$ is defined
in~\eqref{cw:Airy-recursion}.
Here are the limit operations explicitly. For fixed $M$, the
integral over $|\theta|\le M$ converges uniformly on $|x|\le A$.
The intermediate part is bounded, uniformly in $n,x$, by a
constant times
$\int_{|\theta|>M}(1+|\theta|)^K e^{-c|\theta|^{3/2}}d\theta$;
the far part tends to zero exponentially. First let $n\to\infty$,
then $M\to\infty$. The same bounds apply to each of the finitely
many canonical terms and to every pole loss. They prove absolute
convergence of~\eqref{eq:critical-Airy-coefficient} and locally
uniform convergence $p_{n,q}\to\pi_q$.
Continuity follows by dominated convergence in $x$.
Nonnegativity follows from $p_{n,q}\ge0$, not from the signed
Airy integrands. At $q=0$,~\eqref{cw:Airy-recursion} gives precisely
the stated $\mathcal Q_{1/2;0}$ transform.
This proves assertion~(\ref{it:critical-fixed})
of Theorem~\ref{thm:critical-refined}.

\subsubsection{A probabilistic bound uniform in the excess}\label{cw:excess-domination}
The preceding analytic estimates hold for each fixed $q$,
but do not provide a bound uniform in $q$ that would justify
interchanging the limit and the infinite excess sum.
We obtain the required domination probabilistically:
Kim's concentration theorem for the pure literal algorithm
controls the core-excess tails uniformly throughout compact
critical windows.
Recall that the pure literal algorithm (PLA) repeatedly chooses
a literal that occurs in the current formula but whose complement
does not, sets it to true, and deletes all clauses containing it.
The underlying simplification is the ``affirmative-negative rule''
of \cite[Section~4, Rule~II, p.~210]{DavisPutnam1960};
see also \cite[Sections~1 and~3]{Kim2008} for its use
in random $2$-SAT.

The algorithm terminates when every variable still occurring
in the formula appears in both polarities. The clauses that
remain form the pure literal core, which we denote by $F_C$.
We next show that this core is independent of the deletion order.
It is the unique largest
subformula of $F$, under clause inclusion, in which every
occurring variable appears in both polarities.
Indeed, the union of any collection of subformulas with this
property again has the property. Moreover, no clause of any
such subformula $G$ can be deleted by the PLA: at the first
step deleting a clause of $G$, the selected literal would
still have its complement occurring in $G$, and hence in the
current formula, contradicting its purity.
Thus every such $G$ survives entirely. Conversely, the terminal
formula itself has the stated property, since it contains no
pure literal. It is therefore exactly the union of all such
subformulas, independently of the deletion order.

In particular, if $F\subseteq F'$, then $F_C$ is a subformula
of $F'$ with the same property, so
\begin{equation}\label{cw:core-monotonicity}
 F\subseteq F'\quad\Longrightarrow\quad F_C\subseteq F'_C.
\end{equation}

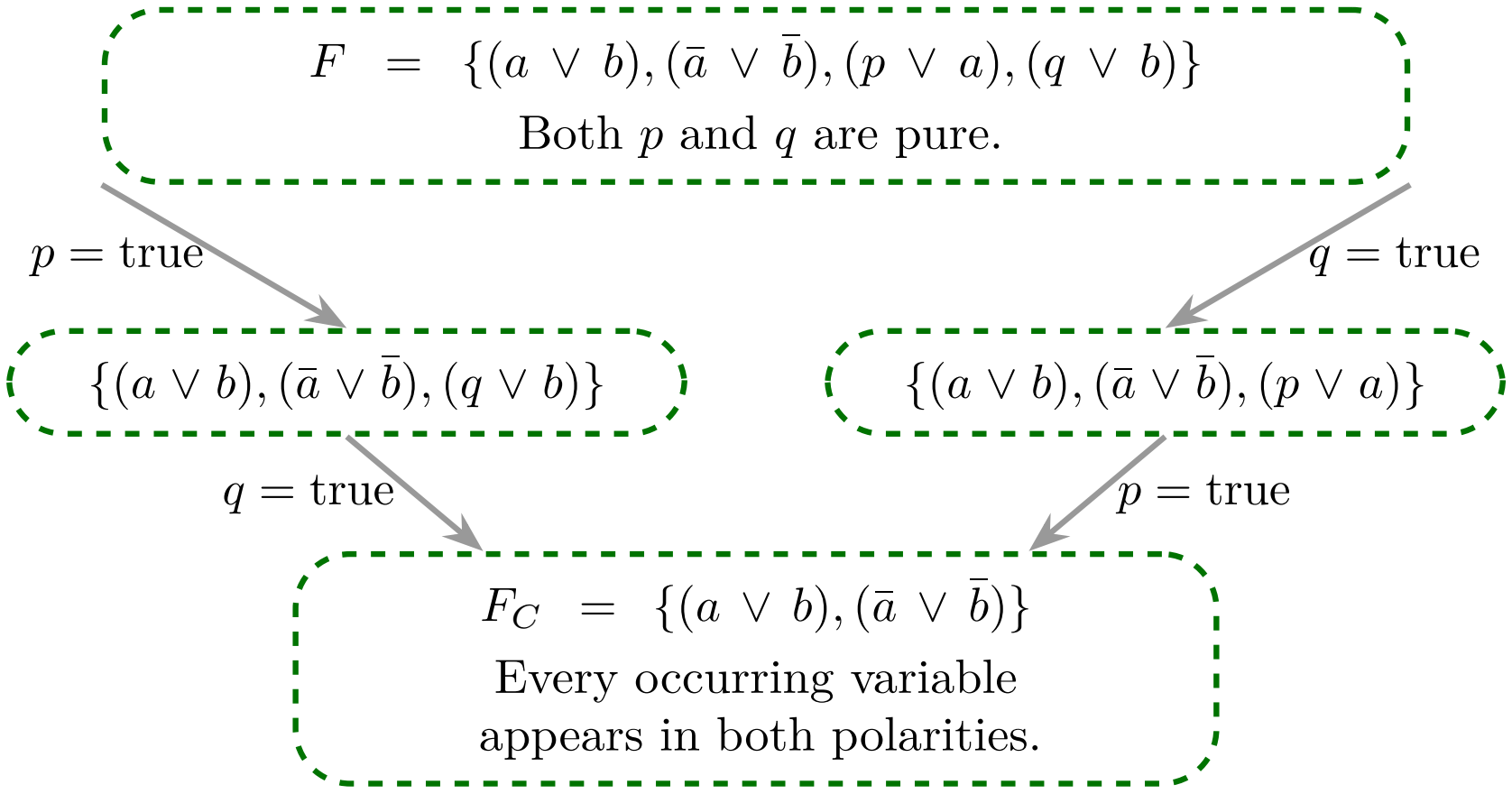
\begin{figure}[!htbp]
\centering
\begin{tikzpicture}
 \node[cwex/box,align=center,font=\small,
       text width=9.2cm] (F) at (0,0) {
   $F=\{(a\vee b),(\bar a\vee\bar b),
          (p\vee a),(q\vee b)\}$\\[3pt]
   Both $p$ and $q$ are pure.
 };

 \node[cwex/box,align=center,font=\small,
       text width=4.6cm] (L) at (-3,-2.1) {
   $\{(a\vee b),(\bar a\vee\bar b),(q\vee b)\}$
 };
 \node[cwex/box,align=center,font=\small,
       text width=4.6cm] (R) at (3,-2.1) {
   $\{(a\vee b),(\bar a\vee\bar b),(p\vee a)\}$
 };

 \node[cwex/box,align=center,font=\small,
       text width=6.4cm] (C) at (0,-4.2) {
   $F_C=\{(a\vee b),(\bar a\vee\bar b)\}$\\[3pt]
   Every occurring variable appears in both polarities.
 };

 \draw[cwex/arrow] (F.south west)--node[cwex/tag,left]
   {$p=\mathrm{true}$}(L.north);
 \draw[cwex/arrow] (F.south east)--node[cwex/tag,right]
   {$q=\mathrm{true}$}(R.north);
 \draw[cwex/arrow] (L.south)--node[cwex/tag,left]
   {$q=\mathrm{true}$}([xshift=-20mm]C.north);
 \draw[cwex/arrow] (R.south)--node[cwex/tag,right]
   {$p=\mathrm{true}$}([xshift=20mm]C.north);
\end{tikzpicture}
\caption[Order independence of pure literal elimination]{Two deletion orders for the pure literal algorithm
lead to the same core. Each arrow assigns a pure literal
to true and deletes the clauses containing it.
The two clauses of $F_C$ survive every deletion order:
within this subformula, each literal has its complement
present, so neither clause can be the first one deleted.
The arrows represent algorithmic steps, not implication arcs.}
\label{cw:fig-pla-core}
\end{figure}

Let $b_C,m_C$ denote the variable and clause counts of $F_C$, and
let $d_v$ be the total occurrence degree of a core variable.
Define
\begin{equation}\label{cw:X-definition}
 X(F)=m_C-b_C=\frac12\sum_{v\in F_C}(d_v-2)\ge0.
\end{equation}
Every summand is nonnegative. Old occurrence degrees can only
increase when clauses are added, and newly entering variables
also have degree at least two. Thus
\begin{equation}\label{cw:X-monotonicity}
 F\subseteq F'\quad\Longrightarrow\quad X(F)\le X(F').
\end{equation}

Suppress core variables of type $(1,1)$, retaining loops and clause
multiplicities. Throughout this suppression, clauses retain their two literal
positions: repeated literals, tautological clauses, and duplicate
clauses are retained, and degrees count occurrences with multiplicity.
A suppression removes one variable and one net
clause. Components made entirely of such variables have zero
excess and can be discarded. The residual kernel has variable and
clause counts $b,m$ and satisfies $m-b=X$; every remaining variable
has degree at least three.

\begin{lemma}\label{cw:R-X}
On satisfiable formulas, $R(F)\le X(F)$.
\end{lemma}
\begin{proof}
A pure literal has no outgoing implication arc, and its complement
has no incoming arc. Neither can lie in a nontrivial SCC.
Thus PLA preserves the positive SCC excesses. Suppressing a
$(1,1)$ vertex in an SCC removes one vertex and one net internal
arc, preserving its excess; a component disappearing entirely is
a cycle. Consequently the sum of positive SCC excesses can be
computed on the kernel implication multigraph.

This graph has $2b$ literal vertices and $2m$ arcs, with multiplicity.
Let $E_\times$ count cross-SCC arcs and let $\ell$ count loopless
singleton SCCs. If $P$ is the sum of positive SCC excesses, then
\[
 P-\ell=\sum_C(e(C)-v(C))=2X-E_\times.
\]
All incidences of a loopless singleton are cross-SCC incidences.
The kernel minimum total literal degree is three, hence
$3\ell\le2E_\times$. It follows that
$P=2X-E_\times+\ell\le2X$.
On $\SAT$, the mirror involution pairs the complex components
without fixed points, so $P=2R$. This proves the assertion.
\end{proof}

We now record the external concentration estimate needed below.
The Poisson cloning framework was developed by
Kim~\cite{KimPC}; the core estimates used here are those
of its random \(2\)-SAT analysis~\cite{Kim2008}.
Kim uses $\lambda=p(2n-1)$ as a parameter convention.
On our compact window,
$p_n(x)(2n-1)=1+xn^{-1/3}+O_A(n^{-1})$.
Write $b_C$ for the number of variables in the pure literal core
and $m_K$ for the number of clauses in its reduced kernel.
Suppressing a variable of type $(1,1)$ removes one variable and
one clause; isolated cycle components have excess zero.
Consequently,
\[
 X=m_C-b_C=m_K-b_K\le m_K,
\]
where $b_K$ is the number of kernel variables.

For $\lambda=1+\sigma>1$, let $\vartheta$ be the positive solution of
$\vartheta=1-e^{-\lambda\vartheta}$.
The estimates with explicit deviation parameter in
\cite[Theorem~3.3]{Kim2008}, together with Main Lemma~3.1 there,
give constants $\sigma_*,L_*,C_*,c_*>0$ such that
\begin{equation}\label{cw:Kim-input}
 \mathbb P\!\left(
 b_C>C_*\vartheta^2n
 \ \text{or}\ 
 m_K>C_*\vartheta^3n
 \right)
 \le C_*e^{-c_*\vartheta^3n}
\end{equation}
for all sufficiently large $n$, uniformly when
\[
 p=\frac{1+\sigma}{2n-1},
 \qquad 0<\sigma\le\sigma_*,
 \qquad \sigma n^{1/3}\ge L_*.
\]
We may decrease $\sigma_*$ so that $\sigma_*\le1/2$.

Here is the deduction of this coarse estimate.
Use Kim's notation $D(i,j)$ for the core variables with at least
$i$ positive and $j$ negative occurrences, and $M(i,j)$ for the
total number of occurrences of those variables.
Let
\[
 Q_j(u)=\mathbb P(\operatorname{Poisson}(u)\ge j).
\]
Choose a sufficiently small fixed $a>0$ and set
\[
 \alpha=a\sqrt{\vartheta^3n},
 \qquad
 \mu=\lambda\vartheta+
       \frac{\alpha}{\sqrt{\vartheta n}}
     =\vartheta(1+\sigma+a).
\]
After decreasing $\sigma_*$, we have $\mu\le2\vartheta$.
We use Kim's estimates in the following reading: the constants implied by
$\Omega(\cdot)$ and by his convention for $\ll$ depend only on an upper
bound for $\lambda$, not on $\sigma$. Under this reading the hypothesis
$\sigma\gg n^{-1/3}$ may be replaced by $\sigma n^{1/3}\ge L_*$ for a fixed
constant $L_*$. Otherwise there would be $n_1<n_2<\cdots$ and $\sigma_j$
with $\sigma_jn_j^{1/3}\ge j$ for which the estimate fails; putting
$\sigma_n=\sigma_j$ for $n=n_j$ and $\sigma_n=\sigma_*$ otherwise gives a
sequence with $\sigma_nn^{1/3}\to\infty$ that violates it.
The choice $\alpha=a\sqrt{\vartheta^3n}$ satisfies
$1/\varepsilon\le\alpha\le\varepsilon(\vartheta^3n)^{1/2}$,
the more restrictive range required by
\cite[Main Lemma~3.1]{Kim2008}, and is therefore also
admissible in \cite[Theorem~3.3]{Kim2008},
provided $a\le\varepsilon$ and
$\vartheta^3n\ge(a\varepsilon)^{-2}$.
Since $\vartheta\ge\sigma$ by~\eqref{cw:theta-bounds},
this holds after enlarging $L_*$.
The upper-deviation estimates in Theorem~3.3 give
\[
 \mathbb P\!\left(
 |D(1,1)|>Q_1(\mu)^2n+\Delta
 \right)
 \le
 C\exp\!\left(-c\min\left\{
 \Delta,\frac{\Delta^2}{\vartheta^2n}\right\}\right)
 +Ce^{-c\alpha^2}.
\]
Since $Q_1(\mu)\le\mu$, choosing $\Delta=\vartheta^2n$
bounds $b_C=|D(1,1)|$ by $5\vartheta^2n$, except on an event
of probability at most $Ce^{-c\vartheta^3n}$.

For each of $M(1,2)$ and $M(2,1)$, the corresponding upper
center is
\[
 \mu\bigl(Q_0(\mu)Q_2(\mu)+Q_1(\mu)^2\bigr)n
 \le \frac32\mu^3n
 \le12\vartheta^3n.
\]
For $M(i,j)$, the same theorem gives the same bound with
$\vartheta^2n$ replaced by $\vartheta^{i+j}n$, that is, by
$\vartheta^3n$ for $M(1,2)$ and $M(2,1)$. Taking
$\Delta=\vartheta^3n$ therefore bounds each count by
$13\vartheta^3n$, with error at most $Ce^{-c\vartheta^3n}$.
Finally,
\[
 2m_K=M(1,2)+M(2,1)-M(2,2)
      \le M(1,2)+M(2,1).
\]
A union bound proves~\eqref{cw:Kim-input}, after enlarging
$C_*$ and decreasing $c_*$.
Only deviations with $\alpha$ a small fixed multiple of
$\sqrt{\vartheta^3n}$ are used here.

\begin{lemma}[Unconditional exponential tail]\label{cw:X-tail}
For each $A<\infty$ there are $C_A,c_A>0$ and $n_A$ such that
\begin{equation}\label{cw:X-tail-eq}
 \sup_{\substack{n\ge n_A\\|x|\le A}}
 \mathbb P(X(F(n,p_n(x)))\ge k)\le C_Ae^{-c_Ak}
 \qquad(k\ge1).
\end{equation}
\end{lemma}

\begin{proof}
From $\lambda=-\log(1-\vartheta)/\vartheta$ we obtain, for
$0<\sigma\le1/2$,
\begin{equation}\label{cw:theta-bounds}
 \frac{2\sigma}{1+2\sigma}\le\vartheta\le2\sigma.
\end{equation}
Indeed,
$\sigma=\sum_{j\ge1}\vartheta^j/(j+1)$ lies between
$\vartheta/2$ and $\vartheta/(2(1-\vartheta))$.
In particular, $\sigma\le\vartheta\le2\sigma$ in this range.

Choose a fixed $\epsilon>0$ so small that
$8C_*\epsilon^3\le1/2$.
Choose $0<\kappa_0<1$ such that
$\epsilon\kappa_0^{1/3}\le\sigma_*$.
For $k\le\kappa_0n$, put
\[
 \sigma_k=\epsilon(k/n)^{1/3},
 \qquad
 p_k=\frac{1+\sigma_k}{2n-1}.
\]
For $k\ge K_A$, with $K_A$ a sufficiently large constant,
\[
 p_k\ge p_n(x)\quad(|x|\le A),
 \qquad
 \sigma_kn^{1/3}=\epsilon k^{1/3}\ge L_*.
\]
The monotone coupling of clauses
and~\eqref{cw:X-monotonicity} therefore imply
\[
 \mathbb P_{n,x}(X\ge k)
 \le \mathbb P_{p_k}(X\ge k).
\]

At $p_k$, write $\vartheta_k=\vartheta_{1+\sigma_k}$.
Our choice of $\epsilon$ gives
\[
 C_*\vartheta_k^3n
 \le8C_*\sigma_k^3n
 =8C_*\epsilon^3k
 \le k/2.
\]
Since $X\le m_K$, the event $X\ge k$ is contained in
$\{m_K>C_*\vartheta_k^3n\}$.
Equation~\eqref{cw:Kim-input} yields
\[
 \mathbb P_{n,x}(X\ge k)
 \le C_*e^{-c_*\vartheta_k^3n}
 \le C_*e^{-c_*\epsilon^3k},
 \qquad K_A\le k\le\kappa_0n.
\]

For $\kappa_0n<k\le4n$, apply this bound at
$\lfloor\kappa_0n\rfloor$ and decrease the exponential rate.
Increasing $n_A$ ensures that this threshold is at least $K_A$
and at least $\kappa_0n/2$.
For $k>4n$, use $X\le |F|$ and the binomial clause-count tail:
uniformly on the compact window,
$\mathbb E|F|=(1+o(1))n$, so Chernoff's bound gives
$Ce^{-ck}$.
The thresholds $k<K_A$ are absorbed by increasing $C_A$.
This proves~\eqref{cw:X-tail-eq}.
\end{proof}

This route directly bounds $X$ without conditioning on satisfiability.
For the scalar theorem it avoids any separate estimate for nearly
cubic configurations. It uses only the stated kernel concentration,
the monotonicity proved above, and the elementary binomial tail.
Choose $1<\rho_A<e^{c_A}$. Summation by parts gives
\[
 \mathbb E[\rho_A^X]
 =1+\sum_{k\ge1}(\rho_A^k-\rho_A^{k-1})\mathbb P(X\ge k)
 \le C_A.
\]
In~\eqref{eq:critical-finite-EM}, we set $R(F)=0$ when
$F\notin\SAT$; this convention does not affect the expectation
because of the indicator $\mathbf1_{\SAT}$.
Together with $R\le X$ on $\SAT$, this proves the finite-size bound
\begin{equation}\label{eq:critical-finite-EM}
 \sup_{\substack{n\ge n_A\\|x|\le A}}
 \sum_{q\ge0}\rho_A^qp_{n,q}(x)
 =\sup_{\substack{n\ge n_A\\|x|\le A}}
 \mathbb E[\rho_A^R\mathbf1_{\SAT}]\le C_A.
\end{equation}
Kim's concentration theorem for the pure literal algorithm,
through the uniform exponential-moment bound
in~\eqref{eq:critical-finite-EM}, supplies the domination
that makes the passage from fixed-excess Airy limits to
the full satisfiability probability rigorous.

\subsubsection{Summation, continuity, and conditional moments}
\label{cw:step-summation}

For every finite $L$, fixed-excess convergence and
\eqref{eq:critical-finite-EM} imply
$\sum_{q\le L}\rho_A^q\pi_q(x)\le C_A$, uniformly on $|x|\le A$.
Let $L\to\infty$ and use positivity. The limiting coefficients
therefore obey the same exponential moment bound.
For $1\le\eta<\rho_A$,
\begin{equation}\label{cw:weighted-convergence}
\begin{aligned}
 \sup_{|x|\le A}\sum_{q\ge0}\eta^q|p_{n,q}(x)-\pi_q(x)|
 &\le\sum_{q=0}^L\eta^q
             \sup_{|x|\le A}|p_{n,q}(x)-\pi_q(x)|\\
 &\quad+2C_A(\eta/\rho_A)^{L+1}.
\end{aligned}
\end{equation}
Let $n\to\infty$ for this fixed $L$, and then $L\to\infty$.
This proves~\eqref{eq:critical-exponential-bound}, and hence
assertion~(\ref{it:critical-sum}) of
Theorem~\ref{thm:critical-refined}.
At $\eta=1$ it proves locally uniform convergence
$H_n(x,1)\to f(x)=\sum_q\pi_q(x)$ and the remainder bound
\eqref{cw:f-excess-expansion}. The series converges locally
uniformly, hence $f$ is continuous; $0\le f\le1$ follows from its
probability interpretation.

For a fixed integer $r\ge1$, choose $1<\eta<\rho_A$ and use
$q^r\le C_{r,\eta}\eta^q$ in~\eqref{cw:weighted-convergence}.
This proves locally uniform convergence of the unnormalized
moments. The strict positivity proved in \hyperref[cw:step-right-tail]{Step~13} will allow division
by $H_n(x,1)\to f(x)$; on each compact set the positive continuous
limit has a positive minimum. This gives the asserted conditional
moment convergence, including ordinary and factorial moments.

\subsubsection{The fixed-size model and monotonicity}
\label{cw:step-fixed-size}

Write $g_n(m)=\mathbb P(F(n,m)\in\SAT)$, where $F(n,m)$ is
uniform among the $m$-subsets of the $N_n$ legal clauses.
Exposing a uniformly random ordering of all legal clauses proves
that $g_n$ is nonincreasing. Conditioning the binomial model on its
clause count gives the exact identity
\[
 H_n(x,1)=\mathbb E[g_n(M_x)],\qquad
 M_x\sim\operatorname{Bin}(N_n,p_n(x)).
\]
Let $m_n(x)=\lfloor n+xn^{2/3}\rfloor$ and $h_n=n^{-1/12}$.
Uniformly on $|x|\le A$,
\[
 \mathbb E M_{x\pm h_n}-m_n(x)=\pm n^{7/12}+O_A(1),
 \qquad \operatorname{Var}M_{x\pm h_n}=O_A(n).
\]
Chebyshev's inequality already suffices to bound the corresponding
wrong-side probabilities by $O_A(n^{-1/6})$. Monotonicity yields
\[
 H_n(x+h_n,1)-O_A(n^{-1/6})
 \le g_n(m_n(x))
 \le H_n(x-h_n,1)+O_A(n^{-1/6}).
\]
The locally uniform binomial convergence and uniform continuity of
$f$ on $[-A-1,A+1]$ prove the fixed-size limit, locally uniformly.
The same argument permits any bounded deterministic rounding error
in $m_n(x)$. Since every $H_n(x,1)$ is nonincreasing in $x$,
so is $f$. This establishes the locally uniform convergence in the fixed-size
model and the monotonicity of $f$ asserted in
Theorem~\ref{thm:main-scalar}.

\subsubsection{The left tail: coefficients and a bound on all other strata}
\label{cw:step-left-tail}

For the tail calculation, make the change of variables
$\zeta=-i2^{1/3}\theta$ in~\eqref{eq:critical-Airy-coefficient}.
Recall that $\mathcal R_q$ is defined by the Airy quotient
recursion~\eqref{cw:Airy-recursion}, with
$\widehat Q_q(\theta)=\mathcal R_q(-i2^{1/3}\theta)$.
As $\theta$ runs from $-\infty$ to $+\infty$, $\zeta$ traverses
the imaginary axis downwards, and
$d\theta=i2^{-1/3}\,d\zeta$.
Reversing this contour to orient it upwards and collecting
the constant factors gives the following representation
of Bromwich type; see \cite[\S~1.14(iii), equation~(1.14.20)]{DLMF}
for the classical Laplace inversion formula.
The contour is shifted to $\operatorname{Re}\zeta=d>0$;
no denominator zero is crossed, since the zeros of
$\mathcal A_1=-\operatorname{Ai}'$ lie on the negative real axis.
\begin{equation}\label{cw:Bromwich}
 \pi_q(x)=\sqrt{\frac\pi2}\,e^{-x^3/6}
 \frac1{2\pi i}\int_{d-i\infty}^{d+i\infty}
                 e^{x\zeta/2}\mathcal R_q(\zeta)\,d\zeta.
\end{equation}

We detail the estimates justifying this move and the expansions
that will be used.

The Airy saddle at $T=\sqrt\zeta$ gives, for any fixed $\gamma$
and $J$, uniformly in $|\arg\zeta|\le\pi-\delta$ for every fixed $\delta>0$,
\begin{equation}\label{cw:Airy-large}
 \mathcal A_\gamma(\zeta)=
 \frac{\zeta^{\gamma/2-1/4}}{2\sqrt\pi}\,
 e^{-2\zeta^{3/2}/3}
 \left(\sum_{j=0}^J\beta_j(\gamma)\zeta^{-3j/2}
              +O_{\gamma,J}(|\zeta|^{-3(J+1)/2})\right).
\end{equation}
Here
\begin{equation}\label{cw:beta-formula}
 \beta_j(\gamma)=\sum_{m=0}^{2j}
 (-1)^{j+m}\binom{\gamma}{2j-m}
 \frac{(2j+2m)!}{3^m m!\,4^{j+m}(j+m)!}.
\end{equation}
To verify both the constants and the remainder, move the defining
contour to the vertical line through $\sqrt\zeta$.
Writing $T=\sqrt\zeta+is$ gives the exact phase
\[
 \frac{T^3}{3}-\zeta T
 =-\frac23\zeta^{3/2}-\sqrt\zeta\,s^2-\frac{i}{3}s^3.
\]
Its real quadratic part is at most $-c|\zeta|^{1/2}s^2$ in the
stated closed sector. Taylor expansion of the amplitude and of the cubic
factor, with a Gaussian tail cutoff, is therefore uniform.
For $\zeta>0$, take $s=\zeta^{-1/4}y$ and multiply
$(1+iy\zeta^{-3/4})^\gamma$ by
$\exp(-iy^3\zeta^{-3/4}/3)$.
Odd powers integrate to zero, while
\[
 \frac1{\sqrt\pi}\int_{\mathbb R}y^{2r}e^{-y^2}\,dy
             =\frac{(2r)!}{4^rr!}.
\]
After multiplication and termwise Gaussian integration, the
coefficient of $\zeta^{-3j/2}$ in the normalized expansion
\[
 2\sqrt\pi\,\zeta^{1/4-\gamma/2}
 e^{2\zeta^{3/2}/3}\mathcal A_\gamma(\zeta)
\]
is $\beta_j(\gamma)$, as given explicitly
in~\eqref{cw:beta-formula}.

For complex $\zeta$, use the contour
$T=\sqrt\zeta+is$, $s\in\mathbb R$, with the principal square root.
The Gaussian factor is then $e^{-\sqrt\zeta\,s^2}$.
Since
\[
 \operatorname{Re}\sqrt\zeta
 \ge \sin(\delta/2)|\zeta|^{1/2}
 \qquad\text{for }|\arg\zeta|\le\pi-\delta,
\]
the Gaussian domination and Taylor remainder estimates are
uniform throughout this closed sector. This gives the sectorial
expansion stated in~\eqref{cw:Airy-large}.
Expanding through the next odd order gives the displayed even-order
remainder. In particular,
\[
\begin{array}{c|rr}
 \gamma&\beta_1(\gamma)&\beta_2(\gamma)\\ \hline
 1/2&1/12&-35/288\\
 1&7/48&-455/4\,608\\
 -5/2&-35/12&3\,745/288\\
 -2&-101/48&35\,905/4\,608
\end{array}
\]
and $\beta_0(\gamma)=1$ for every $\gamma$.

For each fixed $q$, substitution in~\eqref{cw:Airy-recursion}
shows that the exponential factor in $\mathcal R_q$ is
$e^{\zeta^{3/2}/3}$. On every fixed vertical strip this decays
like $e^{-c|\operatorname{Im}\zeta|^{3/2}}$ at the two ends,
up to fixed powers and lower-order exponential terms.
The horizontal sides of the contour deformations therefore vanish.
This proves~\eqref{cw:Bromwich}; it also permits its contour to be
moved to $\operatorname{Re}\zeta=t^2$ when $x=-t<0$.

Put $v=\zeta^{-3/2}$. Dividing the Airy expansions using the
finite recursion gives, for $q=0,1,2$,
\begin{equation}\label{cw:left-reduced}
\begin{aligned}
 \mathcal R_0(\zeta)
 &=e^{\zeta^{3/2}/3}\zeta^{-1/4}
       \left(1+\frac{v}{48}-\frac{1\,799v^2}{4\,608}+O(v^3)\right),\\
 \mathcal R_1(\zeta)
 &=e^{\zeta^{3/2}/3}\zeta^{-1/4}
       \left(\frac v8+\frac{73v^2}{384}+O(v^3)\right),\\
 \mathcal R_2(\zeta)
 &=e^{\zeta^{3/2}/3}\zeta^{-1/4}
       \left(\frac{35v^2}{128}+O(v^3)\right).
\end{aligned}
\end{equation}
For example, an index $j$ numerator has the reduced expansion
\[
 2^{-j}a_jv^j\sum_{k\ge0}2^k\beta_k(1/2-3j)v^k,
\]
whereas the corresponding denominator has
$2^{-j}b_jv^j\sum_{k\ge0}\beta_k(1-3j)v^k$.
Formal division to degree two proves every coefficient in
\eqref{cw:left-reduced}; no numerical fitting is involved.

The outer phase is
$\zeta^{3/2}/3-t\zeta/2$, with saddle $\zeta=t^2$.
On $\zeta=t^2+iV$,
\begin{equation}\label{cw:left-phase-bound}
 \operatorname{Re}\left(\frac{\zeta^{3/2}}3-\frac{t\zeta}{2}
                              +\frac{t^3}{6}\right)
 \le-c\min(V^2/t,|V|^{3/2}).
\end{equation}
Indeed, after $V=t^2s$ this amounts to bounding
$\operatorname{Re}(1+is)^{3/2}-1$. It is negative for $s\ne0$,
has a negative quadratic term at zero, and is a negative constant
times $|s|^{3/2}$ at infinity. Compactness handles the intervening
range.

To display the outer Gaussian calculation, define
\[
 J_k(t)=\sqrt{\frac\pi2}\,e^{t^3/6}\frac1{2\pi i}
 \int_{t^2-i\infty}^{t^2+i\infty}
 e^{\zeta^{3/2}/3-t\zeta/2}\zeta^{-1/4-3k/2}\,d\zeta.
\]
With $\epsilon=t^{-3/2}$ and
$\zeta=t^2(1+i\sqrt8\,y\epsilon)$, its leading density is
$e^{-y^2}/\sqrt\pi$. More explicitly the exponent, after
removing $-y^2$, is
\[
 \sum_{j\ge3}\frac13\binom{3/2}{j}
                    (i\sqrt8\,y)^j\epsilon^{j-2},
\]
and the amplitude is
$t^{-3k}(1+i\sqrt8\,y\epsilon)^{-1/4-3k/2}$.
Expanding, multiplying, and applying the even Gaussian moments gives
\begin{equation}\label{cw:J-table}
\begin{aligned}
 J_0(t)&=1-\frac5{24t^3}+\frac{1\,465}{1\,152t^6}+O(t^{-9}),\\
 J_1(t)&=t^{-3}\left(1-\frac{185}{24t^3}+O(t^{-6})\right),\\
 J_2(t)&=t^{-6}\left(1+O(t^{-3})\right).
\end{aligned}
\end{equation}
For a completely explicit remainder procedure, expand on
$|y|\le t^{1/20}$ through order $\epsilon^5$.
The integrated remainder is $O(\epsilon^6)$ by Gaussian
domination; the odd coefficients integrate to zero.
The rest of the contour is smaller than every power of $t$ by
\eqref{cw:left-phase-bound}. The uniform Airy remainders in
\eqref{cw:left-reduced} contribute $O(t^{-9})$ as well.
This justifies the algebra and its error terms.

Equations~\eqref{cw:left-reduced} and~\eqref{cw:J-table} now yield
\begin{equation}\label{eq:critical-left-strata}
\begin{aligned}
 \pi_0(-t)&=1-\frac3{16t^3}+\frac{369}{512t^6}+O(t^{-9}),\\
 \pi_1(-t)&=\frac1{8t^3}-\frac{99}{128t^6}+O(t^{-9}),\\
 \pi_2(-t)&=\frac{35}{128t^6}+O(t^{-9}).
\end{aligned}
\end{equation}
It remains to control \emph{all} $q\ge3$. A compact-window
exponential bound with a constant depending on $t$ would not
suffice for this purpose.

\begin{lemma}[Subcritical witness bound]\label{cw:witness}
For each fixed integer $h\ge1$ there is a constant $C_h$ such that
\begin{equation}\label{cw:witness-tail}
 \sum_{q\ge h}\pi_q(-t)\le C_ht^{-3h}\qquad(t\ge1).
\end{equation}
\end{lemma}
\begin{proof}
A strongly connected digraph of excess $r\ge h'$ contains a
strongly connected subgraph of excess exactly $h'$ for every
$1\le h'\le r$. To see this, start from a directed cycle.
As long as the chosen strongly connected subgraph is not the
whole component, add a directed ear with endpoints in it and
internal vertices outside it; once all vertices are included,
add missing arcs as ears with no internal vertices.
Each ear increases $e-v$ by exactly one. Strong connectivity
guarantees such an ear whenever a vertex remains outside.

On $\{\SAT,R\ge h\}$, choose finitely many distinct mirror
orbits and distribute a total excess $h$ among them, not exceeding
their individual excesses. In each selected representative choose
such a witness. The representatives use disjoint underlying
variable sets: if $C$ contains a literal of a variable whose
complement lies in $C'$, then $C'=\bar C$.
Hence all witness arcs correspond to distinct clauses.
After suppression there are only finitely many possible witness
collections, with total kernel vertex and arc counts
$V\le2h$, $E\le3h$ and $E-V=h$.

Fix one such collection. Let $L$ be the total number of internal
vertices of its subdivided paths. Valid assignments of distinct
underlying variables and signs number at most $(2n)^{V+L}$.
Each valid assignment requires $E+L$ distinct clauses, so has
probability $p^{E+L}$. With $\lambda=2np=1-tn^{-1/3}$, summing
the internal lengths independently bounds the expected number
of witnesses of this type by
\[
 (2n)^{V-E}\lambda^E
      \prod_{e=1}^E\sum_{\ell_e\ge0}\lambda^{\ell_e}
 =(2n)^{-h}\lambda^E(1-\lambda)^{-E}.
\]
Ignoring short-path simplicity restrictions only enlarges this bound.
We have not assigned independent probabilities to a pair of
mirror arcs: only one representative witness per selected orbit
was counted.

For fixed $t$ let $n\to\infty$. If $E<3h$, the bound tends to
zero, since its power of $n$ is $-h+E/3<0$. If $E=3h$, its limit
is $2^{-h}t^{-3h}$. Sum over the finite kernel collection and
apply the union bound. Finally \hyperref[cw:step-summation]{Step~10}, at this fixed $t$, identifies
the limit of $\mathbb P(\SAT,R\ge h)$ with $\sum_{q\ge h}\pi_q(-t)$.
The resulting constant depends only on $h$, proving
\eqref{cw:witness-tail} for all $t\ge1$.
\end{proof}

Take $h=3$ and sum~\eqref{eq:critical-left-strata}. At order $t^{-3}$
the coefficient is $-3/16+1/8=-1/16$; at order $t^{-6}$ it is
$369/512-99/128+35/128=113/512$. Thus
\[
 f(-t)=1-\frac1{16t^3}+\frac{113}{512t^6}+O(t^{-9}),
\]
which is~\eqref{cw:left-tail} with the signs as stated.

\subsubsection{The right tail and strict positivity}
\label{cw:step-right-tail}

For $q=0$,~\eqref{cw:Bromwich} becomes
\begin{equation}\label{cw:right-Bromwich}
 \pi_0(x)=\sqrt{\frac\pi2}\,e^{-x^3/6}\frac1{2\pi i}
 \int_{d-i\infty}^{d+i\infty}
 e^{x\zeta/2}\,
 \frac{\mathcal A_{1/2}(2^{-2/3}\zeta)}{\mathcal A_1(\zeta)}
 \,d\zeta.
\end{equation}
Let $a'_1>a'_2>\cdots$ be the negative zeros of $\operatorname{Ai}'$.
Move the line to a fixed $d_*$ with $a'_2<d_*<a'_1$.
The Airy asymptotics at large imaginary height still give an
integrable exponentially decreasing bound; the bounded part
of the line has no pole. Only the simple pole $a'_1$ is crossed.
Since
$\mathcal A_1'(a'_1)=-a'_1\operatorname{Ai}(a'_1)$,
the residue theorem gives
\begin{equation}\label{cw:pi0-right}
 \pi_0(x)=C_0e^{-x^3/6+a'_1x/2}
                   \left(1+O(e^{-\epsilon x})\right),\qquad
 \epsilon=\frac{a'_1-d_*}{2}>0,
\end{equation}
where
\begin{equation}\label{cw:C0}
 C_0=\sqrt{\frac\pi2}\,
 \frac{\mathcal A_{1/2}(2^{-2/3}a'_1)}
      {-a'_1\operatorname{Ai}(a'_1)}.
\end{equation}
To justify that the relative error is legitimate we check $C_0>0$.
Fubini's theorem on a right-half-plane Airy contour gives
\begin{equation}\label{cw:half-Airy-positive}
 \mathcal A_{1/2}(z)
 =\frac1{\sqrt\pi}\int_0^\infty
                    u^{-1/2}[-\operatorname{Ai}'(z+u)]\,du.
\end{equation}
Indeed the Laplace integral in $u$ contributes $T^{-1/2}$ to
the $T^1$ amplitude. For real $z>a'_1$, the integrand is
strictly positive. Because $2^{-2/3}a'_1>a'_1$ and
$\operatorname{Ai}(a'_1)>0$, both numerator and denominator
in~\eqref{cw:C0} are positive.
The integral over the displaced line in~\eqref{cw:right-Bromwich}
is bounded by a constant times $e^{d_*x/2}$, giving exactly the
error in~\eqref{cw:pi0-right}.

Nonnegativity of all strata implies $f(x)\ge\pi_0(x)$.
For sufficiently large $x$ this yields
\begin{equation}\label{cw:right-log-bound}
 -\log f(x)\le\frac{x^3}{6}-\frac{a'_1}{2}x-\log C_0+o(1)
             =\frac{x^3}{6}+O(x).
\end{equation}
This is a one-sided statement for the full sum. The residue
calculation is for $\pi_0$ and does not assert that this stratum
is asymptotic to $f$.

To obtain a quantitative right-tail bound without interchanging
critical and outer limits, use Kim's Theorem~1.8~\cite{Kim2008},
with the reading of his constants fixed
in~\S~\ref{cw:excess-domination}.
Here $\sigma^3n\to\infty$, so the hypothesis $\sigma\gg n^{-1/3}$
stated in Kim's abstract is also satisfied.
There is a constant $c_{\mathrm K}>0$ such that, whenever
$\lambda=p(2n-1)=1+\sigma$, $\sigma\to0^+$ and
$\sigma^3n\to\infty$, the satisfiability probability is at most
$e^{-c_{\mathrm K}\sigma^3n}$ for all sufficiently large $n$
along the sequence.

Let $x_j\to+\infty$ be any sequence of positive real numbers.
For each $j$, the already established convergence at the fixed
point $x_j$ allows us to choose $n_j$ arbitrarily large with
\[
 \left|H_{n_j}(x_j,1)-f(x_j)\right|
 \le e^{-c_{\mathrm K}x_j^3}.
\]
Choose the integers $n_j$ strictly increasing and large enough
also that $x_jn_j^{-1/3}\le j^{-1}$. Set
\[
 \sigma_j=p_{n_j}(x_j)(2n_j-1)-1
 =x_jn_j^{-1/3}-\frac{1+x_jn_j^{-1/3}}{2n_j}.
\]
Then $\sigma_j>0$ eventually, $\sigma_j\to0$, and
$\sigma_j^3n_j/x_j^3\to1$. In particular,
$\sigma_j^3n_j\ge x_j^3/2$ eventually. Kim's bound gives
\[
 f(x_j)
 \le H_{n_j}(x_j,1)+e^{-c_{\mathrm K}x_j^3}
 \le 2e^{-c_{\mathrm K}x_j^3/2}
 \le e^{-c_{\mathrm K}x_j^3/4}
\]
for all sufficiently large $j$.
Since the sequence $x_j\to+\infty$ was arbitrary, this implies
that, with $c_0=c_{\mathrm K}/4$, there exists $x_0>0$ such that
\begin{equation}\label{cw:right-cubic-upper}
 f(x)\le e^{-c_0x^3}\qquad(x\ge x_0).
\end{equation}
Indeed, failure of this eventual bound would provide a sequence
$x_j\to+\infty$ violating the preceding conclusion.
Thus $f(x)\to0$ as $x\to+\infty$; together with
$\pi_0(x)>0$ for all sufficiently large $x$, the same bound yields
$c_0x^3\le-\log f(x)$ in the right tail.

Finally, for any fixed $x$, choose $X>x$ large enough that
$\pi_0(X)>0$; monotonicity gives $f(x)\ge f(X)\ge\pi_0(X)>0$.
Choose $t$ large enough that $-t<x$ and that the left expansion
has $f(-t)<1$; then $f(x)\le f(-t)<1$.
Thus $0<f(x)<1$ on all of $\mathbb R$.
Since $f$ is continuous, it has a positive minimum on every
compact interval. This completes the division needed for
the conditional moment convergence.

\subsubsection{Completion of the three assertions of Theorem~\ref{thm:critical-refined}.}
\label{cw:step-completion}
We collect the conclusions and their dependencies.

\smallskip
\noindent\emph{Assertion~(\ref{it:critical-fixed})
of Theorem~\ref{thm:critical-refined}.}
For each fixed $q$, the finite quotient
expansion~\eqref{cw:canonical-quotient}, the local integral
estimate of Lemma~\ref{cw:local-lemma}, and the contour
bounds~\eqref{cw:envelope} give the local
approximation~\eqref{eq:critical-local-quotient}.
Together with the normalization
limits~\eqref{cw:normalization-limits}, these yield the
absolutely convergent representation
\eqref{eq:critical-Airy-coefficient} and the locally uniform
convergence $p_{n,q}\to\pi_q$.
The coefficients are determined by
\eqref{cw:ab-leading} and
\eqref{cw:Airy-replacements}--\eqref{cw:Airy-recursion}.
Dominated convergence gives continuity, and the finite-size
probability interpretation gives $0\le\pi_q\le1$.
The case $q=0$ follows directly from
\eqref{cw:Airy-recursion}.
This proves assertion~(\ref{it:critical-fixed})
of Theorem~\ref{thm:critical-refined}.

\smallskip
\noindent\emph{Assertion~(\ref{it:critical-sum})
of Theorem~\ref{thm:critical-refined}.}
Lemma~\ref{cw:R-X} and the unconditional exponential tail
of Lemma~\ref{cw:X-tail} imply the finite-size exponential
moment bound~\eqref{eq:critical-finite-EM}.
Combining this bound with fixed-excess convergence gives
\eqref{cw:weighted-convergence}, and hence both statements
of~\eqref{eq:critical-exponential-bound}.
Taking $\eta=1$ gives the locally uniform sum
$f=\sum_{q\ge0}\pi_q$ and its truncation
bound~\eqref{cw:f-excess-expansion}.
Taking $1<\eta<\rho_A$ also gives convergence of every fixed
unnormalized moment, since each fixed power of $q$ is bounded
by a constant times $\eta^q$.
The strict positivity and continuity of $f$ permit division
by the satisfiability probabilities, uniformly on compact
intervals.
This proves the conditional moment statement and completes
assertion~(\ref{it:critical-sum})
of Theorem~\ref{thm:critical-refined}.

\smallskip
\noindent\emph{Assertion~(\ref{it:critical-scalar})
of Theorem~\ref{thm:critical-refined}.}
The preceding summation establishes locally uniform convergence
of the independent-clause satisfiability probabilities to $f$.
The clause-addition coupling proves that $f$ is nonincreasing,
and the binomial clause-count sandwich transfers the same limit
to the fixed-size model, locally uniformly.
The expansions~\eqref{eq:critical-left-strata}, together with
Lemma~\ref{cw:witness} at $h=3$, prove the left-tail
formula~\eqref{cw:left-tail}.
The residue estimate~\eqref{cw:pi0-right}, with the positivity
of the constant in~\eqref{cw:C0}, gives the logarithmic
bound~\eqref{cw:right-log-bound}.
Kim's supercritical estimate, transferred by the quantitative
diagonal argument leading to~\eqref{cw:right-cubic-upper}, gives
$c_0x^3\le-\log f(x)$ for all sufficiently large $x$ and, in
particular, $f(x)\to0$ as $x\to+\infty$.
Together with~\eqref{cw:right-log-bound}, this proves both
inequalities in~\eqref{cw:right-tail}.
Finally, monotonicity, the positive right-tail contribution
$\pi_0$, and the left-tail expansion imply
$0<f(x)<1$ for every finite $x$.
This proves assertion~(\ref{it:critical-scalar})
of Theorem~\ref{thm:critical-refined}.

All three assertions of Theorem~\ref{thm:critical-refined}
are therefore established. In particular, its scalar assertion
proves Theorem~\ref{thm:main-scalar}.
\end{proof}

\subsection{Proof of Theorem~\ref{thm:backbone-full}: backbone law and moments}
\label{proof:backbone}

The first part constructs the full conditional law and proves
all exploration inputs subsequently used for the spine.
The second part gives the SGE--Airy derivation of the first two
moments. The only scalar input is Theorem~\ref{thm:main-scalar}.

\subsubsection{Statement, notation and inputs}
There are $N_n=2n(n-1)$ legal clauses, each on two distinct variables.
Each is present independently in $F(n,p)$. Write
\[
 p_n(x)=\frac{1+x n^{-1/3}}{2n},\qquad
 P_n(p)=\mathbb P(F(n,p)\in\SAT),\qquad P_0(p)=1.
\]
On satisfiable formulae let $B_n$ count variables with the same value in
every satisfying assignment; put $B_n=0$ otherwise, and set
$Y_n=n^{-2/3}B_n$. The scalar input from the main manuscript is
\begin{equation}\label{bbl:eq:scalar}
 P_n(p_n(x))\longrightarrow f(x)\quad\text{locally uniformly in }x,
 \qquad f\text{ continuous},\qquad f(x)>0\ (x\in\mathbb R).
\end{equation}
This is Theorem~\ref{thm:main-scalar}; its proof precedes the
present subsection.

On any compact interval $I$, the two bounds that we need are
\begin{equation}\label{bbl:eq:bounds}
 \mathbb E[B_n\mathbf1_{\SAT}]\le C_I n^{2/3},\qquad
 \mathbb E[|R_a|\mathbf1_{\{a\not\to\bar a\}}]\le C_I n^{1/3}
 \quad(x\in I).
\end{equation}
Here $R_a=\operatorname{Out}_F(a)$ is the full implication out-closure,
including the root literal. The first bound follows from the spine
estimates of BBCKW \cite{BBCKW2001}. The second combines their exact
trimmed-exploration coupling, \cite[Lemma~2.6]{BBCKW2001}, with the
random-graph first-moment bound proved in
Lemma~\ref{bbl:lem:critical-susceptibility} below.
More explicitly, the spine is monotone in the clause set and coincides
with the false-forced literals on satisfiable formulae. Theorems~3.1
and~3.2 of \cite{BBCKW2001}, evaluated at a fixed window parameter larger
than $\sup I$, imply
\[
 \sup_{x\in I}\mathbb E[B_n^2\mathbf1_{\SAT}]=O_I(n^{4/3}).
\]
For completeness, let $\widetilde R_a$ be the literal set of their
trimmed out-graph. By \cite[Lemmas~2.4 and~2.6]{BBCKW2001},
$\widetilde R_a=R_a$ on $\{a\not\to\bar a\}$ and
$|\widetilde R_a|$ has the component-size law of a fixed vertex
in $G(n,q_n(x))$, where $q_n(x)=2p_n(x)-p_n(x)^2$.
If $A\ge\sup_{x\in I}|x|$, then, exactly,
\[
 q_n(x)\le2p_n(x)\le\frac{1+A n^{-1/3}}n.
\]
Consequently Lemma~\ref{bbl:lem:critical-susceptibility} gives
\[
 \mathbb E[|R_a|\mathbf1_{\{a\not\to\bar a\}}]
 \le\mathbb E|\widetilde R_a|
 =\mathbb E|C_{n,q_n(x)}(v)|\le K_A n^{1/3}.
\]
This supplies the second bound in \eqref{bbl:eq:bounds}.
The susceptibility estimate in the critical window is not being
attributed to the subcritical expectation estimate of BBCKW.
These bounds concern the independent-clause model. The fixed-size
conclusion below will instead follow from a monotone coupling.

Other inputs are critical Erd\H{o}s--R\'enyi mass/surplus convergence
\cite[Section~2.3.2, equation~(2.8), and Theorem~5.1]{AMC},
the Cayley-tree height-process limit
\cite[Theorems~3 and~10]{ABG}, and uniform sub-Gaussian tree-height
tails \cite[Theorem~1.2]{ADJ}.
The directed-to-undirected DFS coupling follows the principle
of Goldschmidt and Stephenson
\cite[Proposition~2.2]{GoldschmidtStephenson2023}.
We give its root-covered formulation below and derive explicitly
the change of measure required for the implication basins.

A related critical-window large-component tail is given in
\cite[Section~6, Theorem~7]{NachmiasPeres2010}. We prove the uniform
first-moment bound directly here, including its large-component
contribution.

\begin{lemma}[Uniform susceptibility in the critical window]
\label{bbl:lem:critical-susceptibility}
For every $A\ge0$, there are constants $K_A<\infty$ and $n_A$ such
that, for all $n\ge n_A$, all
\[
 0\le q\le\frac{1+A n^{-1/3}}n,
\]
and every vertex $v$ of $G(n,q)$,
\begin{equation}\label{bbl:eq:critical-susceptibility}
 \mathbb E|C_{n,q}(v)|\le K_A n^{1/3}.
\end{equation}
Here $C_{n,q}(v)$ includes $v$. Equivalently, if $(C_i)_i$ are all
the connected components,
\[
 \mathbb E\sum_i|C_i|^2\le K_A n^{4/3}.
\]
\end{lemma}

\begin{proof}
By edge coupling it suffices to prove the assertion at
$q=(1+A n^{-1/3})/n$. Enlarge $n_A$ so that $nq\le3/2$ and
\[
 k_n=\lceil(A+2)n^{2/3}\rceil<n.
\]
Write $T=|C_{n,q}(v)|$.

First compare its exploration with a Galton--Watson process having
one ancestor and independent $\operatorname{Bin}(n,q)$ offspring.
Let $\mathcal T$ be the total progeny, with $\mathcal T=\infty$
on survival, and put $s_n=\mathbb P(\mathcal T=\infty)$.
The branching property gives
\[
 s_n=1-(1-qs_n)^n.
\]
For $\Phi_n(u)=1-(1-qu)^n$, uniformly for $0\le u\le1$ and all
sufficiently large $n$,
\[
 -\Phi_n''(u)=n(n-1)q^2(1-qu)^{n-2}
 \ge c_0:=\tfrac12e^{-3}>0.
\]
Taylor's formula thus gives
$\Phi_n(u)\le nq\,u-c_0u^2/2$. At $u=s_n$ this yields
\begin{equation}\label{bbl:eq:susceptibility-survival}
 s_n\le\frac{2}{c_0}(nq-1)=O_A(n^{-1/3}).
\end{equation}
The case $s_n=0$ is included.

For finite total progeny, the cyclic lemma, equivalently
Dwass's formula~\cite{Dwass1969}, gives
\[
 \mathbb P(\mathcal T=j)
 =\frac1j\,\mathbb P\bigl(\operatorname{Bin}(nj,q)=j-1\bigr)
 \le Cj^{-3/2},\qquad j\ge1.
\]
Indeed exactly one of the $j$ cyclic shifts of an offspring
sequence with sum $j-1$ has a queue that first reaches zero at
step $j$. The binomial point-mass bound follows, for example,
by Fourier inversion:
\[
 \sup_h\mathbb P(\operatorname{Bin}(nj,q)=h)
 \le\frac1{2\pi}\int_{-\pi}^{\pi}|1-q+qe^{it}|^{nj}\,\mathrm dt
 \le \frac{C}{\sqrt{njq(1-q)}}\le Cj^{-1/2}.
\]
The constants are absolute because $1\le nq\le3/2$ and $q\to0$.
Consequently
\begin{equation}\label{bbl:eq:susceptibility-truncated}
 \mathbb P(\mathcal T\ge j)\le s_n+Cj^{-1/2},\qquad
 \mathbb E[T\wedge k_n]
 \le\mathbb E[\mathcal T\wedge k_n]
 \le k_ns_n+C\sqrt{k_n}=O_A(n^{1/3}).
\end{equation}
The domination $T\le\mathcal T$ is obtained by adding independent
dummy Bernoulli trials to each step of the graph exploration.

Now let $Q_t^{\mathrm{act}}$ be its active queue after $t$ vertices
have been explored, stopped at zero at time $T$, with
$Q_0^{\mathrm{act}}=1$. Let $\mathcal F_t$ record the exploration
through time $t$. On $\{T>t\}$, there are
$n-t-Q_t^{\mathrm{act}}$ neutral vertices, so the number newly
discovered has conditional distribution
$\operatorname{Bin}(n-t-Q_t^{\mathrm{act}},q)$. Therefore
\begin{equation}\label{bbl:eq:susceptibility-active}
 \mathbb E Q_{k_n}^{\mathrm{act}}
 \le1+(nq-1)\mathbb E[T\wedge k_n]=O_A(1).
\end{equation}

After time $k_n$, every further offspring count is dominated by
$\operatorname{Bin}(n-k_n,q)$. Its mean satisfies
\[
 \mu_n=(n-k_n)q
 \le\bigl(1-(A+2)n^{-1/3}\bigr)
      \bigl(1+A n^{-1/3}\bigr)
 \le1-2n^{-1/3}.
\]
Conditional on $\mathcal F_{k_n}$, the remaining exploration is
thus dominated by a subcritical Galton--Watson forest with
$Q_{k_n}^{\mathrm{act}}$ ancestors. In particular,
\begin{equation}\label{bbl:eq:susceptibility-remainder}
 \mathbb E[(T-k_n)_+\mid\mathcal F_{k_n}]
 \le\frac{Q_{k_n}^{\mathrm{act}}}{1-\mu_n}
 \le\frac12 n^{1/3}Q_{k_n}^{\mathrm{act}}.
\end{equation}
Taking expectations and combining
\eqref{bbl:eq:susceptibility-truncated}--\eqref{bbl:eq:susceptibility-remainder}
proves \eqref{bbl:eq:critical-susceptibility}.
Finally, exchangeability gives
\[
 \mathbb E|C_{n,q}(v)|=n^{-1}\mathbb E\sum_i|C_i|^2.
\]
\end{proof}

\begin{lemma}[Uniform integrability below order three]\label{bbl:lem:moments}
For any formula $F$, define $\sigma(F)=\#\{a:a\leadsto\bar a\}$ and
$Z_n(x)=n^{-2/3}\sigma(F(n,p_n(x)))$.
For every compact interval $I$, there are $L_I,C_I,n_I$ such that
\begin{equation}\label{bbl:eq:spine-tail}
 \sup_{\substack{x\in I\\n\ge n_I}}\mathbb P(Z_n(x)>L)\le C_I L^{-3},
 \qquad L\ge L_I.
\end{equation}
Consequently, for $0<\beta<3$, the variables $Y_n^\beta$ are uniformly
integrable, locally uniformly in $x$.
\end{lemma}
\begin{proof}
The one- and two-literal estimates in
\cite[Theorems~3.1(ii) and~3.2(ii), equations~(3.5) and~(3.7)]{BBCKW2001}
give constants $\lambda_0,\varepsilon_0,C_0,C_1>0$ with
\[
 \mathbb E[\sigma(F(n,p_n(\lambda)))]\le C_0\lambda n^{2/3},
 \qquad
 \operatorname{Var}(\sigma(F(n,p_n(\lambda))))
          \le C_1n^{4/3}/\lambda
\]
for $\lambda_0\le\lambda\le\varepsilon_0n^{1/3}$.
In summing the two-literal estimate, the diagonal and complementary
pairs contribute $O(n)$, which is absorbed on this range.
Choose $\eta>0$ with $2\eta\le\varepsilon_0$ and $C_0\eta\le1/2$.
For $L_I\le L\le2n^{1/3}$, set $\lambda=\eta L$, taking $L_I$
so large that $\lambda\ge\max(\lambda_0,\sup I)$.
Spine monotonicity and Chebyshev give
\[
 \mathbb P(Z_n(x)>L)
 \le \frac{4C_1n^{4/3}}{\eta L\,L^2n^{4/3}}
 =\frac{4C_1}{\eta L^3}.
\]
For $L>2n^{1/3}$ the event is empty. Integrating this tail gives
\[
 \mathbb E[Y_n^\beta\mathbf1_{\{Y_n>L\}}]\le C_{I,\beta}L^{\beta-3};
\]
we used $B_n\le\sigma(F)$, including on unsatisfiable formulae.
\end{proof}

For $r\ge1$, write $[r]=\{1,\ldots,r\}$ and let
$\boldsymbol\alpha=(\alpha_A)_{\varnothing\ne A\subseteq[r]}$ be a vector
of nonnegative rates. A type $A$ unit is imposed in all colours in $A$.
The functions $g_r(x;\boldsymbol\alpha)$ used in the theorem are constructed
by the explicit decreasing recursion in Definition~\ref{bbl:def:recursion};
that definition uses $f$ and standard random-tree data, and does not
refer to a limiting backbone variable.

The full conditional law is stated in Theorem~\ref{thm:backbone-full}.

The recursion decreases the number of colours at every step. Its
ingredients are $f$, Brownian excursions and finite Poisson ancestor
explorations. Thus \eqref{bbl:eq:LT} specifies the entire distribution,
including atoms, rather than just a finite set of its moments.

\subsubsection{Unit feasibility and the uniform replica reduction}
Implications are mirrored: $a\to b$ gives $\bar b\to\bar a$.
On a satisfiable formula, a unit set is infeasible precisely when it
contains a false-forced root $a$ with $a\to\bar a$, or two individually
feasible roots $a,b$ with $a\to\bar b$. Indeed, intersecting a root
closure with another's mirror gives such a path. Conversely, if the
closure is strictly distinct, set it true and its mirror false. There
are no forbidden cross clauses by closure, and the residual subformula
is satisfiable, being a subformula of the satisfiable base formula.

Let $D(F)$ count unordered incompatible pairs of distinct individually
feasible literals, including opposite literals of the same variable
(paths are reflexive). Mirroring makes incompatibility symmetric and
\[
 2D(F)\le\sum_{a:\,a\not\to\bar a}|R_a|.
\]
Consequently
\begin{equation}\label{bbl:eq:D}
 \mathbb E[D(F)\mathbf1_{\SAT}]\le C_I n^{4/3}.
\end{equation}
Independently pin each literal with probability
$\rho_n(\theta)=1-e^{-\theta n^{-2/3}}$. Let $Q_F(\theta)$ be its
conditional feasibility probability, zero on unsatisfiable $F$.
There is one false-forced literal per backbone variable, so on $\SAT$
\[
 0\le e^{-\theta Y_n}-Q_F(\theta)\le\rho_n(\theta)^2D(F).
\]
Writing $\mathcal H_n(x,\lambda)=\mathbb E[e^{-\lambda Y_n}\mathbf1_{\SAT}]$, the inequality
$a^r-b^r\le r(a-b)$ for $0\le b\le a\le1$ gives
\begin{equation}\label{bbl:eq:replica}
 {0\le \mathcal H_n(x,\lambda)-\mathbb E[Q_F(\lambda/r)^r]
                                      \le C_I\lambda^2/r.}
\end{equation}
All $r$ pin lots use the same underlying formula. Conditional independence
of the lots gives the power $Q_F(\lambda/r)^r$; it does not replace the
underlying formula by independent copies. We never assert equality
between one-lot feasibility and the backbone Laplace transform.

\subsubsection{Coloured pins and the exact ancestral cut}\label{bbl:sec:cut}
For each nonempty $A\subseteq[r]$ and each literal, independently
generate Poisson events of mean $\alpha_A n^{-2/3}$. Each event pins its
literal in every colour in $A$. Let $G_{n,r}(x;\boldsymbol\alpha)$ be the
probability that all $r$ pinned formulae are satisfiable. By convention
$G_{n,0}(x)=P_n(p_n(x))$: even with no colour left, the base formula is
required to be satisfiable. Independent replicas are singleton types.
Put
\[
 \theta_1=\sum_{A\ni1}\alpha_A,\qquad
 \Lambda=\sum_{\varnothing\ne C\subseteq\{2,\ldots,r\}}\alpha_C.
\]
Correlated types are essential because the cut produces simultaneous
units in several remaining colours.

Suppose the first lot is feasible and its closure is $H$. Call its
$h$ strictly distinct literals positive and their mirrors negative;
$j=n-h$ variables remain outside. Mixed clauses on $H$ define a digraph
$D_H$ on the positive literals. Negative-negative clauses on $H$ and
negative-$H$ cross clauses are absent. Positive-positive and positive-$H$
cross clauses are unrestricted. The outside subformula $F_0$ is
independent of these clauses.

For $i\ge2$, negative-$H$ pins give terminals $T_i\subseteq H$. Set
\[
 S_i=\{a\in H:a\leadsto v\text{ in }D_H\text{ for some }v\in T_i\}.
\]
Feasibility of colour $i$ is equivalent to the following conditions:
no positive-$H$ pin lies in $S_i$; no positive-positive clause has both
endpoints in $S_i$; and the outside formula is feasible after turning
each cross clause $a\vee b$, $a\in S_i$, into the unit $b$.
Necessity holds because all ancestors of a false terminal must be
false. For sufficiency set $S_i$ false and $H\setminus S_i$ true;
predecessor closure satisfies the mixed clauses, and the other clauses
are satisfied by exactly the listed conditions.

Define the exact profile and its count by
\[
 C_a=\{i\ge2:a\in S_i\},\qquad
 h_C=|\{a\in H:C_a=C\}|\quad(C\ne\varnothing).
\]
For every outside literal, its cross clauses from the $h_C$ vertices
create a unit of type $C$ with probability $1-(1-p)^{h_C}$, independently
over literals and profiles. This is exactly represented by Poisson
mean $-h_C\log(1-p)$, since only presence matters. Therefore the new
residual parameters are
\begin{equation}\label{bbl:eq:update-n}
 \alpha'_{C,n}=j^{2/3}\bigl(\alpha_C n^{-2/3}-h_C\log(1-p)\bigr).
\end{equation}

\paragraph{Recursive DFS and the probability change of measure}
Give vertices independent continuous search labels; scan neighbours in
label order. Give roots independent priorities, separate from these
labels. Search roots in priority order, skipping a root already
discovered by an earlier search. Use ordinary recursive DFS, completing each subtree before
returning to its parent.

The following lemma is a root-covered version of the DFS
coupling in \cite[Section~2.2, Proposition~2.2]{GoldschmidtStephenson2023}.
We include the proof to specify the root priorities, neighbour
ordering, and unnormalised product-measure factorisation
used in the subsequent change of measure.

\begin{lemma}[Directed DFS disintegration]\label{bbl:lem:DFS}
For a root-covered digraph, if $u$ is discovered before $v$, put the
undirected edge $uv$ in $G$ exactly when $u\to v$ is present. Record
$v\to u$ separately. This is a bijection with undirected graphs whose
every component contains a root, together with arbitrary reverse bits.
Both searches, using the same root priorities and neighbour labels,
have identical forests and discovery order. The
unnormalised Bernoulli-$p$ arc measure factors into Bernoulli-$p$ edge
measure restricted to such $G$ and independent Bernoulli-$p$ reverse bits.
\end{lemma}
\begin{proof}
At each recursive call, outgoing arcs to undiscovered vertices match
the undirected edges to undiscovered vertices. Reverse bits point to
already discovered vertices and cannot affect the search. Induction
over calls proves the claim and its inverse. Every unordered pair
contributes precisely one forward and one reverse bit, giving the
product-measure factorisation.
\end{proof}
Every undirected recursive-DFS non-tree edge joins an ancestor to a
descendant. Its forward arc is redundant for reachability. Thus only
the out-oriented forest and reverse bits are needed for ancestor sets.

Set
\begin{equation}\label{bbl:eq:ER}
 q=2p-p^2,\quad \eta=\frac{2(1-p)}{2-p},\quad
 \rho_1=1-e^{-\theta_1n^{-2/3}},\quad \delta=\frac{2\rho_1}{1+\rho_1}.
\end{equation}
Sample $G(n,q)$ and independent Bernoulli-$\delta$ vertex marks.
Let $H$ be the union of hit components. In a hit component write
$h_i,M_i,J_i$ for vertices, edges and marks, and $k_i=M_i-h_i+1$.
Its first-priority mark is its DFS root. Components are processed in
increasing order of these first priorities. At each marked positive literal
draw the original Poisson events containing $1$, conditioned on at
least one event. Sample independent Bernoulli-$p$ reverse arcs on $H$
in global discovery order. Negative-$H$ events of types without $1$
retain their independent original Poisson laws.

Let $K_n$ test compatibility of all shared positive root events with
the ancestor profiles, and let $E_n$ count unordered pairs $a,b$ in $H$
with $C_a\cap C_b\ne\varnothing$. Put
\[
 W_n=\prod_{J_i>0}2^{1-J_i-k_i}\eta^{M_i},\qquad
 A_n=\exp\left(-n^{-2/3}\sum_{a\in H}
                     \sum_{C:\,C\cap C_a\ne\varnothing}\alpha_C\right),
\]
where the inner sum excludes types containing $1$. With
$y_{n,h}=(2jp-1)j^{1/3}$, the exact identity is
\begin{equation}\label{bbl:eq:exact}
 {\displaystyle
 G_{n,r}(x;\boldsymbol\alpha)=(1-\rho_1^2)^n
 \mathbb E\left[W_nK_nA_n(1-p)^{E_n}
               G_{j,r-1}(y_{n,h};\boldsymbol\alpha'_n)\right].}
\end{equation}
Relabel the remaining colours. If $j=0$, the residual factor is $1$;
for $r=1$ it is $P_j(p)$. The parameters in the residual term are
chosen so that
\[
 \frac{1+y_{n,h}j^{-1/3}}{2j}=p\qquad(j>0).
\]
Thus this is an exact identity at fixed $n$, not an asymptotic
replacement of the residual clause density. The graph used to sample
$H$ is auxiliary; the residual formula has its own independent clause
variables, with the same parameter $p$.

For the weight, fix the basin, signs, roots and forward graph. Summing
over $2^h$ signs and changing the root probability to $\delta$ gives
$2^{h-J}$ and the prefactor $(1-\rho_1^2)^n$. Absent negative clauses
give $(1-p)$ per internal pair and $(1-p)^2$ per cross pair. They match
the Erd\H{o}s--R\'enyi absent-edge factors because $1-q=(1-p)^2$.
A present forward edge has relative weight $p(1-p)/q=\eta/2$.
The total weight is $2^{h-J-M}\eta^M=\prod_i2^{1-J_i-k_i}\eta^{M_i}$.
Remaining positive pin events give $K_nA_n$, internal positive clauses
give $(1-p)^{E_n}$, and cross clauses give \eqref{bbl:eq:update-n}.

\subsubsection{The DFS tree limit and explicit Wright constants}\label{bbl:sec:trees}
For a rooted labelled tree $T$ with search labels $z$, a non-tree edge
$uv$ is permitted precisely when $u$ is an ancestor of $v$, their
distance is at least two, and $z_v>z_{c(u,v)}$, where $c(u,v)$ is the
child of $u$ toward $v$. Every subset of these edges preserves recursive
DFS: the tree child is examined before any extra neighbour in its
subtree. Let $a(T,z)$ count permitted edges.

\begin{lemma}[Excursion-area bias]\label{bbl:lem:area}
For a uniform connected graph on $h$ vertices with $h-1+k$ edges,
rooted at a uniform vertex and given independent search labels, its
recursive DFS height process divided by $\sqrt h$ converges, for fixed
$k$, to $2e_k$. Here $e_k$ has density $A^k/\mathbb E[A^k]$ relative to a
standard excursion, with $A=\int_0^1e(t)\,\mathrm d t$. Uniform vertices converge
to mass points, with preorder ranks the excursion times; joint finite
reduced trees and length measures on their edges also converge.
\end{lemma}
\begin{proof}
The joint DFS tree/label law relative to a uniform rooted Cayley tree
and independent labels is biased by $\binom{a(T,z)}k$. Given $T$,
\[
 \mathbb E[a\mid T]=\tfrac12\sum_v(\operatorname{depth}(v)-1)_+.
\]
Changing $z_v$ affects at most $\operatorname{depth}(v)+|T_v|$ indicators,
where $T_v$ is its descendant subtree. Efron--Stein yields
\begin{align*}
 \operatorname{Var}(a\mid T)
 &\le C\sum_v(\operatorname{depth}(v)+|T_v|)^2\\
 &\le C\{h^2(1+\operatorname{height}(T))+h\operatorname{height}(T)^2\}.
\end{align*}
For the last bound use $|T_v|\le h$ and
$\sum_v|T_v|=\sum_v(\operatorname{depth}(v)+1)$.
The uniform Gaussian height bound \cite{ADJ} implies
$(a-\mathbb E[a\mid T])/h^{3/2}\to0$ in $L^2$.
Child lists ordered by independent labels give the Poisson(1)
Galton--Watson plane tree conditioned on $h$ vertices; its height
process tends to $2e$ \cite{ABG}. Thus $a/h^{3/2}\Longrightarrow A$
jointly with that process. Since $a\le h\operatorname{height}(T)$,
every fixed power is uniformly integrable. Tilting by
$h^{-3k/2}\binom ak\to A^k/k!$ proves the process limit. Finite reduced
distances are height values and interval minima at sampled times.
Limit edges are nondegenerate almost surely; counting along them
converges to length measure.
\end{proof}

The number of connected labelled graphs with $h-1+k$ edges is therefore
asymptotic to $\gamma_k h^{h-2+3k/2}$, with explicit normalisations
\begin{align}\label{bbl:eq:gamma}
 \gamma_k&=\frac{\mathbb E[A^k]}{k!}
       =\frac{4\sqrt\pi\,2^{-k/2}K_k}{\Gamma((3k-1)/2)},\\
 K_0&=-\frac12,\qquad
 K_k=\frac{3k-4}{4}K_{k-1}+\sum_{j=1}^{k-1}K_jK_{k-j}.
 \label{bbl:eq:K}
\end{align}
In particular
\[
 \gamma_0=1,\quad\gamma_1=\sqrt{\pi/8},\quad\gamma_2=5/24,
 \quad\gamma_3=5\sqrt{2\pi}/256,\quad\gamma_4=221/24192.
\]
Wright's asymptotic, in this area convention \cite{Janson}, reads
\begin{equation}\label{bbl:eq:Wright}
 \gamma_k\sim3\sqrt{k/\pi}\left(\frac e{12k}\right)^{k/2}.
\end{equation}
These are connected-graph constants, not ordinary backbone moments.

\begin{lemma}[Height domination for unbounded surplus]\label{bbl:lem:height}
The height $\mathsf H_k$ of the tree coded by $2e_k$ satisfies
$\mathbb E[\mathsf H_k]\le C\sqrt{k+1}$.
\end{lemma}
\begin{proof}
From \eqref{bbl:eq:Wright} and Stirling,
$\mathbb E[A^{2k}]/\mathbb E[A^k]^2\le D^{k+1}$. The ordinary CRT has Gaussian height
tails, by \cite{ADJ} and its limit. Cauchy--Schwarz gives
\[
 \mathbb P(\mathsf H_k>t)
 \le \frac{\mathbb E[A^{2k}]^{1/2}}{\mathbb E[A^k]}
            \mathbb P(\mathsf H_0>t)^{1/2}
 \le\min\{1,C\exp(Ck-ct^2)\}.
\]
Integration proves the bound.
\end{proof}

\subsubsection{The continuum recursion}\label{bbl:sec:recursion}
Let $(s_i,k_i)_{i\ge1}$ be the critical augmented Erd\H{o}s--R\'enyi
state at $x$. Explicitly, reflect $B(t)+xt-t^2/2$ above its past minimum;
excursion lengths give $s_i$, and rate-one Poisson points under the
excursions give their surpluses $k_i$. Almost surely \cite{AMC},
\begin{equation}\label{bbl:eq:state}
 \sum_i s_i^2<\infty,\qquad\sum_i s_i k_i<\infty.
\end{equation}
The state convergence used below is in the metric
\begin{equation}\label{bbl:eq:state-metric}
 d_{\mathbb U}((s,k),(\widetilde s,\widetilde k))
 =\left(\sum_i(s_i-\widetilde s_i)^2\right)^{1/2}
       +\sum_i|s_i k_i-\widetilde s_i\widetilde k_i|.
\end{equation}
It holds along $x_n\to x$; coordinatewise surplus convergence alone
would not justify the small-component truncation.
For completeness, in \cite[Theorem~5.1]{AMC} take initial masses
$n^{-2/3}$, initial surpluses zero, and time
$n^{1/3}+x_n+o(1)$. Its conditions read
$s_3/s_2^3=1$, $\max_i s_i/s_2=n^{-1/3}$, and
$s_1(\max_i s_i/s_2)^\varsigma=n^{(1-\varsigma)/3}\to0$
for $\varsigma>1$. Suppressing the finitely many Poisson-model loops
and repeated edges does not change the limiting metric
\eqref{bbl:eq:state-metric}: their uniformly located endpoints belong
to components of rescaled mass tending to zero. This gives the
simple-graph version for $q=2p-p^2$.

For $\theta_1>0$, construct the following random data.
\begin{enumerate}
\item Given the state, draw independent
$J_i\sim\operatorname{Poisson}(2\theta_1s_i)$, keeping $J_i>0$. Put
\begin{equation}\label{bbl:eq:SW}
 S=\sum_{J_i>0}s_i,
 \qquad W=2^{-\sum_i[(J_i-1)_++k_i\mathbf1_{\{J_i>0\}}]}.
\end{equation}
Both $S$ and the exponent are finite almost surely.
\item Independently for each kept component draw $e_{k_i}$ from
Lemma~\ref{bbl:lem:area} and its plane tree $\mathcal T_i$ coded by
$2\sqrt{s_i}e_{k_i}$. Give it mass measure $\mu_i$ equal to $s_i$ times
the push-forward of Lebesgue measure on $[0,1]$, and skeleton length
measure $\ell_i$. Its root is the first unit. Draw its priority $V_i$
as the minimum of $J_i$ uniform priorities, and its type $A_i\ni1$
with probabilities $\alpha_{A_i}/\theta_1$.
\item On the kept forest $\mathcal F$, write $\mu=\sum\mu_i$ and $\ell=\sum\ell_i$.
For each nonempty $C\subseteq\{2,\ldots,r\}$ independently draw terminals
of type $C$ with Poisson intensity $\alpha_C\mu$. There are finitely
many terminals since $\mu(\mathcal F)=S<\infty$.
\item Orient the trees away from their roots. Add reverse arrows
$y\to z$ from a Poisson process of intensity
\begin{equation}\label{bbl:eq:arrows}
 \tfrac12\mu(\,\mathrm d y)\ell(\,\mathrm d z)
       \mathbf1_{\{y\text{ discovered later than }z\}}.
\end{equation}
Across components compare $V_i$; within a component compare source
preorder time with target first-visit time. Skeleton length is
$\sigma$-finite, using root paths to a countable mass-dense set. Only
arrows encountered by the ancestor exploration need to be exposed.
\item Let $C(z)$ be the colours of terminals reachable from $z$. Put
\begin{equation}\label{bbl:eq:profiles}
 L_C=\ell\{z:C(z)=C\},\qquad
 \kappa=\prod_{J_i>0}\mathbf1_{\{A_i\cap C(\operatorname{root}_i)=\varnothing\}}.
\end{equation}
The exploration is finite, as proved below; only finitely many roots
have nonempty profiles. Profiles on the skeleton use reachability by
finite directed paths; all points on the root path to a reached point
are ancestors, because tree edges point away from the root. Put $\alpha'_C=\alpha_C+L_C/2$.
\end{enumerate}
For infinitely many kept components, priorities define pairwise order
comparisons; a first component in the entire infinite order is not
required. Restriction to any finite sampled set is well-defined.

\begin{definition}[Positive recursion]\label{bbl:def:recursion}
Set $g_0(x)=f(x)$. For $r\ge1$ and $\theta_1>0$, define
\begin{equation}\label{bbl:eq:recursion}
 {\displaystyle
 g_r(x;\boldsymbol\alpha)=\mathbb E\left[W\kappa\,
                           g_{r-1}(x-S;\boldsymbol\alpha')\right].}
\end{equation}
Relabel remaining colours. If $\theta_1=0$, delete the first colour;
when no colour remains use $g_0=f$. All factors lie in $[0,1]$ and all
updated parameters are finite.
\end{definition}

For one colour the expression is simply
\[
 g_1(x;\theta)=\mathbb E\left[W_\theta f(x-S_\theta)\right].
\]
For two independent colours of rates $\theta,\beta$, if $L$ is the
ancestor length of rate-$\beta\mu$ terminals in the first forest,
\[
 g_2(x;\alpha_{\{1\}}=\theta,\alpha_{\{2\}}=\beta)
             =\mathbb E[W_\theta g_1(x-S_\theta;\beta+L/2)].
\]
From three colours onward, exact intersection profiles $L_C$ must be
retained; separate independent basin lengths are not equivalent.

\subsubsection{Termination and its uniform finite-size counterpart}\label{bbl:sec:tail}
First, conditional on the state, expected selected mass and surplus
are bounded by $2\theta_1\sum s_i^2$ and $2\theta_1\sum s_i k_i$.
Also $\mathbb E[(J_i-1)_+]\le(2\theta_1s_i)^2/2$. This proves finiteness in
\eqref{bbl:eq:SW}. By Lemma~\ref{bbl:lem:height},
\begin{equation}\label{bbl:eq:height-mass}
 \mathbb E\left[\int_{\mathcal F}d(o(y),y)\mu(\,\mathrm d y)\,\middle|\,(s_i,k_i)_i\right]
 \le C\sum_i\min(1,2\theta_1s_i)s_i^{3/2}\sqrt{k_i+1}<\infty.
\end{equation}
For $s_i\le1$ each summand is bounded by a constant times
$s_i^2+s_i k_i$; only finitely many $s_i>1$ occur. Thus the mass
integral of height is finite almost surely. This is where the Wright
growth supplies domination for unbounded surplus.

\begin{lemma}[Sublinear reduced length]\label{bbl:lem:sublinear}
On a countable forest of compact rooted trees with finite total mass
$S$, full-support atomless component masses and integrable root height,
let $Y_j$ be independent $\mu/S$ points and $\mathcal L_k$ the length
of the union of their $k$ root paths. Then $\mathcal L_k/k\to0$ almost
surely.
\end{lemma}
\begin{proof}
Include all roots as zero-length placeholders. For fixed $m$, let
$d_m(y)$ be the length of the root path to $y$ outside the first $m$
paths. Then $\mathcal L_k\le\mathcal L_m+\sum_{j=m+1}^k d_m(Y_j)$.
The conditional strong law bounds the limsup of $\mathcal L_k/k$ by
$S^{-1}\int d_m\,\mathrm d\mu$. The sampled points are dense in each component,
so $d_m\to0$ almost everywhere. Since $d_m(y)\le d(o(y),y)$, dominated
convergence followed by $m\to\infty$ proves the claim.
\end{proof}

\begin{lemma}[Finite exploration]\label{bbl:lem:finite}
The ancestor exploration exposes finitely many reverse arrows and root
paths almost surely.
\end{lemma}
\begin{proof}
Remove the order restriction in \eqref{bbl:eq:arrows}. Incoming arrows have
constant rate $c=S/2$ per newly scanned target length, and independent
sources with law $\mu/S$. Start from the finite $J$ terminals; each
incoming source adds its root path, and no target length is scanned
twice. If the exploration never stops, the $k$th arrival scan length
$T_k$ satisfies $T_k\le\mathcal L_{J+k}$ for all $k$. But
$T_k/k\to1/c>0$, whereas Lemma~\ref{bbl:lem:sublinear} gives
$\mathcal L_{J+k}/k\to0$. This is impossible. For $S=0$ there is nothing to explore; otherwise thinning by the order
restriction gives the actual exploration. At every finite stage the
scanned length is finite, hence only finitely many Poisson marks are
encountered. Therefore a hypothetical infinite exploration would indeed
have infinitely many arrivals; it cannot add infinitely many paths
without arrivals.
\end{proof}

Almost-sure finiteness alone does not prove a uniform prelimit tail.
For that, dominate each reverse Bernoulli bit by a Poisson variable of
mean $-\log(1-p)$ on every ordered pair, including order-excluded pairs.
Scan a target vertex in a block of length $n^{-1/3}$. The rate per
scaled length is
\[
 c_n=h n^{1/3}[-\log(1-p)]\Longrightarrow S/2,
\]
and each source is uniform on $H$.
The dominating exploration scans only previously unscanned target
vertices and exposes their incoming Poisson marks at that time.
Conditional on the forest, sources of successive marks are independent
uniform vertices. Initial terminal events are also independent
uniform vertices conditional on their total count; repeated events
are allowed and only enlarge the explored list.
The scan is nonanticipating, so successive arrival
lengths have the usual Poisson-process law even though the next target
segment is chosen adaptively. Marks whose source or target was already
seen can be ignored; counting them only enlarges the domination.
 Let $\mathcal L_{n,k}$ be $n^{-1/3}$
times the vertex count of the $k$ sampled root paths. Only roots of
sampled components are included and scanned. For fixed $k_0$,
Lemma~\ref{bbl:lem:area}, selected-mass tail truncation and the component
state limit give
\begin{equation}\label{bbl:eq:reduced}
 (\mathcal L_{n,k})_{k\le k_0}\Longrightarrow
                                     (\mathcal L_k)_{k\le k_0}.
\end{equation}
Vertex and edge counts in these unions differ by at most $k_0$.

Let $N_n^{\rm a}$ count incoming marks in the dominating exploration,
and $J_n$ initial terminals. On $\{c_n\le M,J_n\le J_0\}$,
$N_n^{\rm a}\ge k$ implies $T_{n,k}\le\mathcal L_{n,J_0+k}$, padding
the terminal list by independent mass points. A gamma lower-tail bound
therefore gives
\begin{align}\label{bbl:eq:tail}
 \mathbb P(N_n^{\rm a}\ge k)
 &\le\mathbb P(c_n>M)+\mathbb P(J_n>J_0)\\
 &\quad+\mathbb P(\mathcal L_{n,J_0+k}\ge k/(2M))+e^{-c_0k}.\notag
\end{align}
Both $c_n$ and $J_n$ are tight. Take $n\to\infty$ first, using
\eqref{bbl:eq:reduced} and the closed-set bound; next take $k\to\infty$
using sublinearity; finally take $M,J_0$ large. This proves
\begin{equation}\label{bbl:eq:uniform-tail}
 \lim_{k\to\infty}\limsup_n\mathbb P(N_n^{\rm a}\ge k)=0.
\end{equation}

\subsubsection{The coloured ancestor transfer}\label{bbl:sec:transfer}
\begin{proposition}\label{bbl:prop:transfer}
For fixed $r$, along $x_n\to x$ and $\boldsymbol\alpha_n\to\boldsymbol\alpha$ with
$\theta_1>0$, the exact-cut data converge jointly as
\begin{equation}\label{bbl:eq:transfer}
 (n^{-2/3}h,W_n,K_n,(n^{-1/3}h_C)_{C\ne\varnothing})
       \Longrightarrow(S,W,\kappa,(L_C)_{C\ne\varnothing}).
\end{equation}
Moreover $A_n(1-p)^{E_n}\to1$ in probability.
\end{proposition}
\begin{proof}
The augmented state limit gives selected-mass convergence and tightness
of selected surplus and $\sum(J_i-1)_+$. For tail components, conditional
expected selected mass is at most $2\theta_1\sum_{i>m}s_i^2$ and
selected surplus at most $2\theta_1\sum_{i>m}s_i k_i$. The same estimates
hold discretely, up to convergent constants. Truncate these random
state sums before conditional Markov; no convergence of their
unconditional expectations is assumed. Also
$\eta^{\sum M_i}\to1$, as $\sum M_i\le h+\sum_{\rm hit}k_i$.

Given sizes, surpluses, mark counts and priorities, the first root is
uniform and the other roots are uniform distinct vertices independent
of the rooted search tree. Lemma~\ref{bbl:lem:area} supplies the DFS tree
limits. Multiple unit events on one literal anywhere have probability
$O(n^{-1/3})$ on compact parameter sets; root types converge to the
categorical law specified above. Negative-$H$ events converge to the
finite tagged terminal processes.

For a fixed number of explored arrows, the reverse-bit Poissonisation
gives \eqref{bbl:eq:arrows}, since a mass block contains $n^{2/3}$ vertices,
a length block $n^{1/3}$ vertices, and $p\sim1/(2n)$.
Order comparisons are stable almost surely. Across components priorities
are diffuse. Within a component, a source is a diffuse mass time. For
a target of height $a$ on the path to a leaf of time $t$, its first-visit
time is the left boundary of the component of $\{e>a\}$ containing $t$.
This boundary is monotone in $a$ and has at most countably many
discontinuities. Uniform height-process convergence brackets the
discrete boundary between the limiting boundaries at $a-\varepsilon$
and $a+\varepsilon$. Length samples avoid exceptional heights, and
source times avoid the boundaries. Branch points and endpoints have
zero length measure. This proves the finite marked-tree convergence
without assuming continuity of general directed reachability in GHP.

After a fixed number of arrows, subdivide the finite reduced forest at
branch points and arrow endpoints. Profiles and root compatibility are
reachability properties of a finite directed graph, with constant
profiles on its segments. Its combinatorics and lengths converge
because distinct endpoints are generic. Equation~\eqref{bbl:eq:uniform-tail}
removes the fixed-arrow restriction. In particular the total ancestor
vertex count is $O_{\mathbb P}(n^{1/3})$.

Only first roots remain in $K_n$. The finitely many other roots in an
activated component converge to independent mass leaves and hence
cannot lie in its finite ancestor skeleton. At fixed exploration count,
components in a discarded mass tail are activated only by a terminal
or incoming source there; their probability tends to zero with the
selected mass tail. This justifies passing from all shared root tests
to $\kappa$, including correlated unit types.

Finally, if $h_*=|\bigcup_i S_i|=O_{\mathbb P}(n^{1/3})$, then
$-\log A_n\le\Lambda n^{-2/3}h_*=o_{\mathbb P}(1)$ and $E_n\le h_*^2/2$,
so $-E_n\log(1-p)=o_{\mathbb P}(1)$.
\end{proof}

\begin{lemma}[Uniform parameter continuity]\label{bbl:lem:Lip}
For fixed $r$, $G_{n,r}$ are uniformly Lipschitz in $\boldsymbol\alpha$ on
compact $x$ and parameter sets.
\end{lemma}
\begin{proof}
Increase parameters, giving colour $i$ added marginal rate $\delta_i$
and old marginal rate $\theta_i$. A feasible lot can fail only by a
new false-forced root or an incompatible pair involving a new root.
On a satisfiable base formula their probability is bounded by
\[
 \delta_i n^{-2/3}B_n+
            (2\delta_i\theta_i+\delta_i^2)n^{-4/3}D(F).
\]
Take expectations, apply \eqref{bbl:eq:bounds}--\eqref{bbl:eq:D}, and sum over
colours. For arbitrary parameter vectors compare both with their
coordinatewise maximum. Bounded parameters turn the resulting bound
into a constant times $\sum_A|\alpha_A-\beta_A|$.
\end{proof}

\begin{theorem}[Finite-colour critical limit]\label{bbl:thm:colours}
For every fixed $r$, $G_{n,r}(x;\boldsymbol\alpha)\to g_r(x;\boldsymbol\alpha)$
locally uniformly, and $g_r$ is continuous. The transfer uses the standard inputs stated in the first section
and the coloured exploration estimates proved above.
\end{theorem}
\begin{proof}
Induct on $r$, proving the sequential assertion along every deterministic
$x_n\to x$, $\boldsymbol\alpha_n\to\boldsymbol\alpha$. For $r=0$ use
\eqref{bbl:eq:scalar}. If $\theta_1>0$, Proposition~\ref{bbl:prop:transfer} and
\eqref{bbl:eq:update-n} give
\[
 y_{n,h}\Longrightarrow x-S,
 \qquad\alpha'_{C,n}\Longrightarrow\alpha_C+L_C/2.
\]
Indeed $j/n\to1$, $n\log(1-p)\to-1/2$, and
$y_{n,h}=x_n-hn^{-2/3}+o_{\mathbb P}(1)$. Residual coordinates and rates
are tight; restrict them to a compact set and use the preceding
locally uniform colour limit. Also $j\to\infty$ in probability.
Every factor in \eqref{bbl:eq:exact} is bounded by one and
$(1-\rho_1^2)^n\to1$. Coupling and bounded convergence, then removal
of compact truncation, give precisely \eqref{bbl:eq:recursion}.

If $\theta_1=0$, delete all types containing $1$ in the approximating
vectors; their total rate tends to zero, so Lemma~\ref{bbl:lem:Lip} makes
the error $o(1)$. The first colour is now an unpinned base formula and
its requirement is redundant. The preceding colour statement applies.

The sequential assertion also implies continuity and local uniformity.
For parameters $u_m\to u$, choose increasing $n_m$ with
$|G_{n_m,r}(u_m)-g_r(u_m)|\le1/m$. The sequential assertion forces
$g_r(u_m)\to g_r(u)$. Failure of uniform convergence on a compact set
would produce a convergent parameter subsequence contradicting that
assertion and continuity. This closes the induction.
\end{proof}

\begin{corollary}[Fixing a critical number of variables]
\label{cor:critical-fixed-pins}
Let $L_n$ be a deterministic consistent set of literals,
chosen independently of the random formula, with
$|L_n|/n^{1/3}\to c\in[0,\infty)$.
For every fixed $x\in\mathbb R$,
\[
 \mathbb P\!\left(
 F(n,p_n(x))\land\bigwedge_{a\in L_n}a\in\SAT
 \right)
 \longrightarrow g_1(x;c/2).
\]
The same limit holds for a uniform formula with
$m=n+xn^{2/3}+O(1)$ distinct legal clauses, and for a formula
obtained by sampling $m$ legal clauses independently and
uniformly with replacement.
The convergence is locally uniform in $x$.
\end{corollary}

\begin{proof}
Write $a_{n,k}(p)$ for the probability of satisfiability after
imposing any fixed consistent set of $k$ literals on $F(n,p)$.
Permutation and sign symmetry make this probability independent
of the chosen consistent set.
Moreover, $a_{n,k}(p)$ is nonincreasing in both $k$ and $p$.

In the one-colour Poisson construction with parameter $\alpha$,
each literal is present independently with probability
$\rho_n=1-e^{-\alpha n^{-2/3}}$.
The number $J_n$ of distinct imposed literals satisfies
\[
 \frac{J_n}{n^{1/3}}\xrightarrow{\mathbb P}2\alpha.
\]
The probability that the imposed set is inconsistent is at most
\[
 n\rho_n^2\le\alpha^2n^{-1/3}=o(1).
\]
Conditional on consistency and on $J_n=k$, the imposed set
is uniform among consistent sets of size $k$.
Thus $G_{n,1}(x;\alpha)$ is, up to an error tending to zero,
a mixture of $a_{n,k}(p_n(x))$ concentrated at
$k/n^{1/3}=2\alpha$.

For $c>0$, compare this mixture at
$\alpha=c/2-\varepsilon$ and $\alpha=c/2+\varepsilon$,
where $0<\varepsilon<c/2$.
Concentration of $J_n$ and monotonicity in $k$ give
\[
 g_1(x;c/2+\varepsilon)
 \le\liminf_n a_{n,|L_n|}(p_n(x))
 \le\limsup_n a_{n,|L_n|}(p_n(x))
 \le g_1(x;c/2-\varepsilon).
\]
Theorem~\ref{bbl:thm:colours} and continuity in $\alpha$
allow $\varepsilon\downarrow0$.
For $c=0$, use the mixture at $\alpha=\varepsilon$
for the lower bound and the unpinned probability for the
upper bound, noting that $g_1(x;0)=f(x)$.

For distinct fixed-size clauses, couple formulas through a uniform
ordering of all legal clauses.
The binomial clause counts at $p_n(x-\varepsilon)$ and
$p_n(x+\varepsilon)$ bracket
$m=n+xn^{2/3}+O(1)$ with probability tending to one.
Monotonicity in the clause set, followed by continuity in $x$,
transfers the limit.

For sampling with replacement, let $U_n$ be the number of
distinct sampled clauses.
Since there are $2n(n-1)$ legal clauses and $m=O(n)$,
\[
 \mathbb E[m-U_n]
 \le \binom m2\frac1{2n(n-1)}=O(1).
\]
Conditional on $U_n$, the distinct clause set is uniform.
Hence $m-U_n=O_{\mathbb P}(1)$, and another monotone
sandwich transfers the same limit.
The concentration estimates are uniform on compact
$x$-intervals; the locally uniform convergence in
Theorem~\ref{bbl:thm:colours} gives the asserted uniformity.
\end{proof}

Basse-O'Connor, Overgaard and Skj{\o}tt~\cite{BasseOvergaardSkjott2025}
studied the effect of fixing variables in under-constrained
random \(2\)-SAT and \(3\)-SAT, obtaining explicit limiting
satisfiability probabilities at the corresponding pinning scales.
Basse-O'Connor and Skj{\o}tt~\cite{BasseSkjott2025}
subsequently established \(n^{1/3}\) degrees of freedom in a
weak sense for critical random \(2\)-SAT.
Corollary~\ref{cor:critical-fixed-pins} identifies the limiting
satisfiability probability at this critical pinning scale,
the regime left open in their work.

\subsubsection{Identification of the full law and fixed-size transfer}
Theorem~\ref{bbl:thm:colours} supplies every fixed replica limit.
Equation~\eqref{bbl:eq:replica} gives
$|h_r-h_s|\le C_I\lambda^2(1/r+1/s)$, hence existence of $H$ and
\eqref{bbl:eq:error}. It also gives $\mathcal H_n\to H$ locally uniformly in
$(x,\lambda)$, by first fixing $r$ and then taking $r\to\infty$.
Thus $H$ is continuous and $H(x,0)=f(x)$.

By \eqref{bbl:eq:bounds} and positivity of $f$, the conditional laws of
$Y_n$ are tight. Every subsequential limit has Laplace transform
$H(x,\lambda)/f(x)$. To identify it by Hausdorff, put $Z=e^{-Y}$.
Its complete moment sequence is
\begin{equation}\label{bbl:eq:Hausdorff}
 \mathbb E[Z^m]=H(x,m)/f(x),\qquad m=0,1,2,\ldots.
\end{equation}
Polynomials are dense in $C([0,1])$, so these moments determine a
unique probability on $[0,1]$. Conditional tightness of $Y_n$ excludes
mass at $Z=0$. The inverse $Y=-\log Z$ therefore determines a unique
law on $[0,\infty)$, proving \eqref{bbl:eq:law}--\eqref{bbl:eq:LT}.
Uniform conditional tightness on compact $x$ intervals and continuity
of $H/f$ give weak continuity of $\nu_x$ and convergence along $x_n\to x$.

For fixed size, the observable
$e^{-\lambda n^{-2/3}B(F)}\mathbf1_{\{F\in\SAT\}}$ decreases when clauses
are added: while satisfiable, the backbone only increases; after
unsatisfiability the observable is zero. Binomial clause-count
fluctuations are $O(\sqrt n)=o(n^{2/3})$. At
$p_n(x\pm\varepsilon_n)$ with $\varepsilon_n=n^{-1/6}\log n$, counts
fall on opposite sides of $m=n+x n^{2/3}+O(1)$ with probability tending
to one. Coupling by a uniform clause ordering sandwiches the fixed-size
expectation between the two binomial expectations up to $o(1)$.
Local uniformity gives $H(x,\lambda)$, and at $\lambda=0$ gives $f(x)$.
After division, continuity at zero gives conditional tightness: for
$t,A>0$,
\[
 \mathbb P(Y_n>A\mid\SAT)
 \le\frac{1-\mathbb E[e^{-tY_n}\mid\SAT]}{1-e^{-tA}}.
\]
Take the transform limit, then $A\to\infty$, then $t\downarrow0$.
The same Hausdorff argument completes Theorem~\ref{thm:backbone-full}.

\paragraph{Moment convergence.}
For the independent-clause model,
Lemma~\ref{bbl:lem:moments}, positivity of $f$ and weak convergence prove
all the stated moments of orders $\beta<3$. The same argument along
$x_n\to x$ proves continuity and local uniformity of their limits.
For the fixed-size model couple with a binomial formula at
$p_n(x+\delta)$, for fixed $\delta>0$. Except on an event of probability
$e^{-c_\delta n^{1/3}}$, that formula contains the $m$-clause prefix.
On this event, $B(F_m)\le\sigma(F(n,p_n(x+\delta)))$:
the inequality holds regardless of the satisfiability of the comparator.
Since $B(F_m)\le n$, its moment tail is at most the corresponding
binomial spine tail plus
$n^{\beta/3}e^{-c_\delta n^{1/3}}$.
This proves uniform integrability and hence moment convergence in
the fixed-size model too.

\subsubsection{Consistency, evaluation and ordinary moment coefficients}
\paragraph{A positive random-variable construction}
The transform prescription also gives a construction by bounded
random feasibility probabilities, without an unbounded moment problem.
For finitely many rates $\theta_1,\ldots,\theta_d\ge0$, define a random
vector $(\mathsf Q_x(\theta_j))_{j\le d}$ in $[0,1]^d$ by its mixed
moments
\begin{equation}\label{bbl:eq:Q-moments}
 \mathbb E\prod_{j=1}^d\mathsf Q_x(\theta_j)^{m_j}
 =\frac1{f(x)}
 g_{r}\left(x;\alpha_{\{i\}}=\theta_{j(i)},\
                         \alpha_A=0\ (|A|\ge2)\right),
 \quad r=\sum_{j=1}^d m_j .
\end{equation}
Here $m_j$ are nonnegative integers, and $j(i)$ lists each index
$j$ exactly $m_j$ times. If $r=0$, the right side is one.
Existence follows by compactness from the conditional vectors
$(Q_F(\theta_j))_{j\le d}$; their moments converge by
Theorem~\ref{bbl:thm:colours}. Uniqueness follows from polynomial density
on the compact cube. The finite-dimensional laws are consistent, so
they define one process $\mathsf Q_x(\theta)$.
On a countable dense set it satisfies simultaneously
$0\le\mathsf Q_x(\theta)\le1$, $\mathsf Q_x(0)=1$, and monotonicity
in $\theta$. Taking right limits gives a nonincreasing version on
$[0,\infty)$ with the same finite-dimensional laws:
continuity of $g_r$ and boundedness identify all its mixed moments.

There is then a direct almost-sure construction of the limiting
backbone:
\begin{equation}\label{bbl:eq:positive-backbone}
 {\displaystyle
 \mathsf B_x=\lim_{k\to\infty}
      2^k\bigl(1-\mathsf Q_x(2^{-k})\bigr),\qquad
 \mathcal L(\mathsf B_x)=\nu_x .}
\end{equation}
The convergence is also in $L^1$, with error at most $C_I2^{-k}$
uniformly for $x\in I$. To prove this, on the finite formula put
$A_{n,\theta}=(1-Q_F(\theta))/\theta$ and condition on satisfiability.
For $y\ge0$, $0\le y-(1-e^{-\theta y})/\theta\le\theta y^2/2$.
The one-lot incompatibility inequality therefore gives
\begin{equation}\label{bbl:eq:derivative-error}
 \mathbb E[|Y_n-A_{n,\theta}|\mid\SAT]
 \le\theta\,\mathbb E[Y_n^2/2+n^{-4/3}D(F)\mid\SAT]
 \le C_I\theta .
\end{equation}
Hence the variables
$A_\theta=(1-\mathsf Q_x(\theta))/\theta$
satisfy $\mathbb E|A_\theta-A_\phi|\le C_I(\theta+\phi)$.
They are Cauchy in $L^1$ as $\theta\downarrow0$.
The limit is nonnegative; taking $\phi\downarrow0$ gives
$\mathbb E|\mathsf B_x-A_\theta|\le C_I\theta$.
Summability at $\theta=2^{-k}$ proves almost-sure convergence in
\eqref{bbl:eq:positive-backbone}.
Combining \eqref{bbl:eq:derivative-error} with the finite-colour limit
identifies its law as the limit of $Y_n\mid\SAT$.

An equivalent sampling description uses unit-feasibility answers.
For any finite list of tests, the probability that every answer
is feasible is the corresponding $g_r/f(x)$.
For prescribed feasible and infeasible answers, inclusion--exclusion
gives their probability. These numbers are nonnegative because they
are limits of the finite formula probabilities.
They define a consistent infinite array of answers; within each
fixed rate the answers are exchangeable.
Their empirical frequency is $\mathsf Q_x(\theta)$.
Thus the recursion specifies a probability construction, followed by
the limit \eqref{bbl:eq:positive-backbone}. 

\paragraph{Checks and scope}
If only type $\{1,2\}$ has rate $\theta$, the lots coincide, there
are no terminals, and $g_2(x;\alpha_{12}=\theta)=g_1(x;\theta)$.
If types $\{1,2\}$ and $\{2\}$ have rates $\theta,\beta$, colour 2
contains colour 1. Every first root carries colour 2 and any negative
terminal makes $\kappa=0$. The recursion therefore gives
\[
 g_1(x;\theta+\beta)
  =\mathbb E[W_\theta e^{-\beta S_\theta}g_1(x-S_\theta;\beta)].
\]
These identities check the common-root compatibility factor.

For a desired replica accuracy, choose $r$ using \eqref{bbl:eq:error}.
The positive bounded-integrand recursion then has finite depth.
Component truncation is controlled by \eqref{bbl:eq:state}, surplus
normalisations by \eqref{bbl:eq:K}, and ancestor truncation by
\eqref{bbl:eq:tail}. This is a convergent specification of the
distribution, not a numerical extrapolation in $n$ or a claimed
elementary density.
However, in numerical evaluations, truncating the excursions at a
finite horizon $T$ is not harmless: the many small late components
each contribute a factor $1-\theta_1^2s_i^2+O(s_i^3)$ to $W$ through
$(J_i-1)_+$, and $\sum_{\text{late}}s_i^2\approx1/(T-x)$. Their joint
effect, approximately $e^{-\theta_1^2/(T-x)}$ on $W$ and
$2\theta_1/(T-x)$ on $S$, must be added back.

This construction identifies the full probability law through its
Laplace transform. It does not assert an elementary density or
convergence of every ordinary moment.
Lemma~\ref{bbl:lem:moments} supplies the additional conclusion for
orders below three, while the construction of the law itself needs
only the first-moment and incompatibility bounds.

\subsubsection{The SGE--Airy proof of the first two moments}
\label{proof:backbone-two-moments}

We retain the clause convention and the physical excess $R(F)$
from the scalar proof. On satisfiable formulas, $b(F)$ counts
forced variables, equivalently literals $\ell$ for which
$\ell\leadsto\bar\ell$ in the implication digraph. Exactly one
literal of each forced variable has this property. For expectations
without conditioning, extend $b(F)$ by zero on unsatisfiable
formulas. This convention will not be used for the spine statistic
introduced below.
We write $(b)_2=b(b-1)$ for the second falling factorial.

Write
\[
 \begin{gathered}
 F_n(x)=F(n,p_n(x)),\qquad
 \mathcal E_n(x)=\{F_n(x)\in\SAT\},\qquad
 f_n(x)=\mathbb P(\mathcal E_n(x)),\\
 X_n(x)=n^{-2/3}b(F_n(x)),\qquad
 \mu_n(x)=\mathbb E[X_n(x)],\qquad
 \nu_n(x)=\mathbb E[X_n(x)^2].
 \end{gathered}
\]
All statements on a compact interval of $x$ concern sufficiently
large $n$ that $0<p_n(x)<1$.

To specify the first-moment integral, use the scalar replacements
$\mathcal N_j(\zeta)$ and $\mathcal D_j(\zeta)$ from
\eqref{cw:Airy-replacements} and form the formal series
\[
 \mathcal N(\zeta,y)=\sum_{j\ge0}\mathcal N_j(\zeta)y^j,
 \qquad
 \mathcal D(\zeta,y)=\sum_{j\ge0}\mathcal D_j(\zeta)y^j.
\]
Here $y$ still marks physical excess. Only finitely many
coefficients are used in each extraction below. Derivatives in
$\zeta$ act on the displayed functions, including the factor
$2^{-2/3}$ in the numerator's Airy argument. Put
\begin{equation}\label{eq:bbm-mean-integrand}
 \mathcal V_q(\zeta)
 =-2[y^q]\left(
       \frac{2\partial_\zeta\mathcal N(\zeta,y)}
            {\mathcal D(\zeta,y)}
       -\frac{\mathcal N(\zeta,y)
                     \partial_\zeta\mathcal D(\zeta,y)}
              {\mathcal D(\zeta,y)^2}\right),
 \qquad q\ge0,
\end{equation}
and define
\begin{equation}\label{eq:bbm-mean-coefficient}
 \mu_q(x)=
 \frac{2^{-1/6}\sqrt\pi\,e^{-x^3/6}}{2\pi}
 \int_{\mathbb R}e^{-i2^{-2/3}x\theta}
       \mathcal V_q(-i2^{1/3}\theta)\,d\theta.
\end{equation}
As in the scalar formula, the contour contains no zero of
$\mathcal D_0=\mathcal A_1$. Absolute convergence of each
integral will follow from the estimates below.

\begin{theorem}[Refined first and second backbone moments]
\label{thm:backbone-two-moments-refined}
The following assertions hold.
\begin{enumerate}[label=(\roman*),ref=\roman*]
\item\label{it:bbm-first}
For every fixed $q\ge0$, locally uniformly in $x$,
\[
 n^{-2/3}\mathbb E\!\left[
   b(F_n(x))\mathbf1_{\{\mathcal E_n(x),\ R(F_n(x))=q\}}
 \right]\longrightarrow\mu_q(x).
\]
The functions $\mu_q$ are continuous and nonnegative, and
\begin{equation}\label{eq:bbm-mean-series}
 \mu(x)=\sum_{q\ge0}\mu_q(x)
       =\lim_{n\to\infty}\mu_n(x),
\end{equation}
with locally uniform convergence. For every $A>0$ there are
$C_A<\infty$ and $\rho_A>1$ such that
\[
 \sup_{|x|\le A}\sum_{q>Q}\mu_q(x)
 \le C_A\rho_A^{-Q/2},\qquad Q\ge0.
\]

\item\label{it:bbm-second}
The scalar profile belongs to $C^1(\mathbb R)$, and locally
uniformly in $x$,
\begin{equation}\label{eq:bbm-second-limit}
 \nu_n(x)\longrightarrow -4f'(x),\qquad
 n^{-4/3}\mathbb E\!\left[
    b(F_n(x))(b(F_n(x))-1)\right]
       \longrightarrow -4f'(x).
\end{equation}
Moreover, $f_n'\to f'$ locally uniformly.

\item\label{it:bbm-conditional}
For every $A>0$, the conditional squares $X_n(x)^2$, given
$\mathcal E_n(x)$, are uniformly integrable for $|x|\le A$
and sufficiently large $n$. The two conditional moment limits
in Theorem~\ref{thm:backbone-two-moments} hold, and
\begin{equation}\label{eq:bbm-variance-limit}
 n^{-4/3}\operatorname{Var}\!\left(
     b(F_n(x))\mid\mathcal E_n(x)\right)
 \longrightarrow
 -4\frac{f'(x)}{f(x)}-\left(\frac{\mu(x)}{f(x)}\right)^2,
\end{equation}
locally uniformly in $x$.

\item\label{it:bbm-fixed}
For $F_n^{\mathrm{fix}}(x)=F(n,\lfloor n+xn^{2/3}\rfloor)$,
the unconditioned-on-satisfiability first and second moment
limits are also $\mu(x)$ and $-4f'(x)$, with the zero extension
of $b$ specified above. The same conditional moment and variance
limits hold, locally uniformly in $x$.
\end{enumerate}
\end{theorem}

The proof uses the scalar Airy transfer for the first moment.
For the second moment, we first establish uniform integrability
and continuity estimates, and only then pass to the limit in
the exact clause-addition identity.

\paragraph{A tail bound from the two-point spine estimate.}
For any formula, satisfiable or not, define
\[
 \sigma(F)=\#\{\ell:\ell\leadsto\bar\ell\},\qquad
 \Sigma_n(x)=\sigma(F_n(x)).
\]
Thus $0\le\sigma(F)\le2n$ and $\sigma$ is nondecreasing when
clauses are added. On satisfiable formulas it equals $b(F)$;
with our zero extension, $0\le b(F)\le\sigma(F)$ always.

We use the following precise consequences of
\cite[Theorems~3.1(ii) and~3.2(ii), equations~(3.5) and~(3.7)]{BBCKW2001}.
There are constants $\lambda_0>0$, $0<\varepsilon_0<1$ and
$c_1,c_2<\infty$ such that, for all sufficiently large $n$
and
$\lambda_0\le\lambda\le\varepsilon_0n^{1/3}$,
\begin{equation}\label{eq:bbm-BBCKW2001-input}
 \begin{split}
 \mathbb P(\ell\leadsto\bar\ell)
     &\le c_1\lambda n^{-1/3},\\
 \operatorname{Cov}\!\left(
     \mathbf1_{\{\ell\leadsto\bar\ell\}},
     \mathbf1_{\{k\leadsto\bar k\}}\right)
     &\le c_2n^{-2/3}/\lambda
       \qquad(k\ne\ell,\bar\ell),
 \end{split}
\end{equation}
in $F(n,(1+\lambda n^{-1/3})/(2n))$.
The letters $\ell,k$ denote literals. The exclusion in the
second line means that they belong to distinct variables.
The constants are uniform on this entire range; this also
follows from the convention on $o$-terms stated immediately
before those theorems.

Summing over literals gives constants $C_0,C_1$ such that
\begin{equation}\label{eq:bbm-supercritical-spine}
 \mathbb E[\Sigma_n(\lambda)]\le C_0\lambda n^{2/3},
 \qquad
 \operatorname{Var}(\Sigma_n(\lambda))
       \le C_1n^{4/3}/\lambda.
\end{equation}
Indeed, there are at most $4n^2$ ordered pairs on distinct
variables. The diagonal and complementary pairs contribute
at most $4n$, which is absorbed because
$\lambda\le\varepsilon_0n^{1/3}$.

\begin{lemma}[Uniform tail and square integrability]
\label{lem:bbm-tail}
For every $A>0$ there are $L_A\ge1$, $C_A<\infty$ and $n_A$
such that
\begin{equation}\label{eq:bbm-spine-tail}
 \sup_{\substack{n\ge n_A\\|x|\le A}}
 \mathbb P\!\left(n^{-2/3}\Sigma_n(x)>L\right)
 \le C_AL^{-3},\qquad L\ge L_A.
\end{equation}
Consequently,
\begin{equation}\label{eq:bbm-square-tail}
 \sup_{\substack{n\ge n_A\\|x|\le A}}
 \mathbb E\!\left[X_n(x)^2\mathbf1_{\{X_n(x)>L\}}\right]
 \le C_A/L,\qquad L\ge L_A.
\end{equation}
For every fixed $0<r<3$, the $r$th moments of
$n^{-2/3}\Sigma_n(x)$ are uniformly bounded on the same range
of $n,x$.
\end{lemma}

\begin{proof}
The tail bound~\eqref{eq:bbm-spine-tail} is
Lemma~\ref{bbl:lem:moments}, since $\Sigma_n(x)=\sigma(F_n(x))$.
For any nonnegative random variable $Z$,
\[
 \mathbb E[Z^2\mathbf1_{\{Z>L\}}]
 =L^2\mathbb P(Z>L)+\int_L^\infty2t\mathbb P(Z>t)\,dt.
\]
Apply this to $Z=n^{-2/3}\Sigma_n(x)$, then use $X_n\le Z$.
The two terms are bounded by $C_A/L$ and $2C_A/L$,
respectively. Integration of $rt^{r-1}\mathbb P(Z>t)$ also
gives the stated moment bounds for $r<3$.
\end{proof}

\paragraph{The exact generating function for the first moment.}
Keep the arguments in the scalar quotient explicit:
\[
 \begin{gathered}
 A(z,w;y)=e^{-\mathcal S(2z,w;y)/2}\odot I_0(z,w),\\
 B(z,w;y)=e^{-\mathcal S(z,w;y)}\odot D_0(z,w),\qquad
 Q(z,w;y)=\frac{A(z,w;y)}{B(z,w;y)}.
 \end{gathered}
\]
The product $\odot$ is the exponential Hadamard product.
Define the implication series marking one forced variable by
\[
 \mathcal M_1(z,w;y)=\sum_{n\ge0}
 \frac{z^n}{2^nn!(1+w)^{n(n-1)}}
 \sum_{F\in\SAT}b(F)w^{|F|}y^{R(F)},
\]
where the inner sum is over formulas on the labelled variable
set $[n]$. Then
\begin{equation}\label{eq:bbm-first-exact}
 \mathcal M_1(z,w;y)
 =\frac{2z\partial_z A(z,w;y)}{B(z,w;y)}
  -\frac{zA(z,w;y)\partial_z B(z,w;y)}{B(z,w;y)^2}.
\end{equation}
Here and below $\partial_z$ holds $w,y$ fixed.

For completeness, this identity can be obtained from the
source cancellation as follows. In this paragraph only, write
$A(z),B(z),Q(z),\mathcal S(z)$ with their common arguments
$w,y$ suppressed, and put
\[
 J(z,w)=\sum_{n\ge0}2^n(1+w)^{n(n-1)}\frac{z^n}{n!}.
\]
Hadamard multiplication by $J$ is inverse to multiplication
by $I_0$. Weight every source SCC $C$ by $1-s^{|C|}$, and
let $\operatorname{Tr}(s)$ be the corresponding ordinary EGF.
Expanding the product over sources gives
\begin{equation}\label{eq:bbm-source-trace}
 \operatorname{Tr}(s)
 =\bigl(Q(z)B(sz)\odot J(z,w)\bigr)
                     e^{\mathcal S(2s^2z)/2}.
\end{equation}
The factor $B(sz)$ selects source components with alternating
signs. An isolated mirror pair is counted twice among the
sources; the exponential factor supplies the correction for
selecting both sides. Scaling $z$ by $s^2$ marks the literals
on both sides of that pair. Removal of source components and
their mirror sinks preserves the SCCs of the remainder, so
the physical-excess marker is preserved by this cancellation.

Let $\Omega=-\partial_s\operatorname{Tr}(s)|_{s=1}$.
Only formulas with a unique source SCC contribute, weighted
by the number of literals in that source. A literal in the
unique source reaches every component, including its own
complement. The one-mark source cancellation consequently gives
\[
 \mathcal M_1
 =\frac1B\bigl(e^{-\mathcal S(2z)/2}\Omega\odot I_0\bigr).
\]
Differentiating~\eqref{eq:bbm-source-trace}, using $QB=A$,
gives
\[
 \Omega=-e^{\mathcal S(2z)/2}
              \bigl(zQB_z\odot J\bigr)
              -2z\mathcal S'(2z).
\]
Since
$-2z\mathcal S'(2z)e^{-\mathcal S(2z)/2}
 =2z\partial_z(e^{-\mathcal S(2z)/2})$
and $z\partial_z$ commutes with Hadamard multiplication,
the last two displays give~\eqref{eq:bbm-first-exact}.

\paragraph{The first-moment Airy transfer.}
Set $a=\log(1+w)$ and use $\Psi_\gamma(v,h;c)$ from the scalar
Gaussian--Hadamard representation. Direct differentiation
under its branch-safe integral gives the exact identity
\begin{equation}\label{eq:bbm-Psi-derivative}
 (v\partial_v+h^{-1}-c)\Psi_\gamma(v,h;c)
 =\gamma\Psi_\gamma(v,h;c)
  +(h^{-1}-c)\Psi_{\gamma+1}(v,h;c)
  -\gamma\Psi_{\gamma-1}(v,h;c).
\end{equation}
Indeed, putting $Z=ve^{-it}$, the logarithmic derivative of
the integrand is $-(h^{-1}-c)Z-\gamma Z/(1-Z)$.
Replacing $Z$ by $1-(1-Z)$ yields the identity.
The displaced Gaussian contour justifies differentiation.

The numerator uses $h_N=2a$ and the denominator $h_D=a$.
Their scalar perturbations satisfy $c_D=2c_N$, where
\[
 c_D=\frac1a-\frac{1-w}{w},\qquad c_N=c_D/2.
\]
Define
\[
 L_N=z\partial_z+(2a)^{-1}-c_N,
 \qquad L_D=z\partial_z+a^{-1}-c_D.
\]
The potentially larger phase derivatives cancel exactly:
\[
 2\bigl(-(2a)^{-1}+c_N\bigr)
       -\bigl(-a^{-1}+c_D\bigr)=0.
\]
Thus~\eqref{eq:bbm-first-exact} is equivalently
\begin{equation}\label{eq:bbm-recentered}
 \mathcal M_1=2\frac{L_NA}{B}-\frac{A L_DB}{B^2}.
\end{equation}

Fix $q$. The finite canonical expansion in the scalar proof
expresses each relevant coefficient of $A$ and $B$ as a
finite linear combination of the functions $\Psi_\gamma$.
Formula~\eqref{eq:bbm-Psi-derivative} differentiates these
terms exactly. In Lemma~\ref{cw:local-lemma}, raising the
algebraic exponent by one multiplies the local prefactor by
$(2h)^{1/3}$. The leading term in
\eqref{eq:bbm-Psi-derivative} is therefore
$h^{-1}\Psi_{\gamma+1}$, of relative order $h^{-2/3}$.
The term $\Psi_{\gamma-1}$ has relative order $h^{-1/3}$,
and the remaining terms are also lower order.
Using $\mathcal A_\gamma'=-\mathcal A_{\gamma+1}$,
both recentered operators act to leading order on the
corresponding Airy replacements as
\[
 -2^{1/3}a^{-2/3}\partial_\zeta.
\]
For the numerator this calculation includes its argument
factor $2^{-2/3}$. Since $a\sim(2n)^{-1}$, division by
$n^{2/3}$ changes this common coefficient to $-2$.
Substitution in~\eqref{eq:bbm-recentered} gives precisely
$\mathcal V_q$ in~\eqref{eq:bbm-mean-integrand}.

Here the passage from the central expansion to coefficient
asymptotics uses the same three arcs as the scalar proof.
The exact recurrence~\eqref{eq:bbm-Psi-derivative} adds only
the exponent shifts $\gamma\mapsto\gamma\pm1$ to a finite
collection of canonical integrals. On the intermediate arc,
these shifts change powers of the saddle distance, leaving
the mixed phase unchanged. Products and quotients still have
a power of the same zero-free denominator from
Lemma~\ref{cw:zero-free}. After normalization by $n^{2/3}$,
the resulting bound has the form
\begin{equation}\label{eq:bbm-mean-envelope}
 C_q(1+|\theta|)^{K_q}e^{-c_q|\theta|^{3/2}},
\end{equation}
with constants depending on $q$ and the compact $x$-interval.
This follows from~\eqref{cw:envelope}, with the finitely many
shifted algebraic exponents; no new exponential factor occurs.
On the far arc these shifts contribute at most fixed powers
of $a^{-1}$ and leave the exponential loss $e^{-c/a}$.
Terms with a positive pole loss retain that loss after the
same normalized differentiation.

For $|\theta|\le M$ the local limit is uniform. The integral
over $|\theta|>M$ is uniformly bounded by the tail of
\eqref{eq:bbm-mean-envelope}, and the far arc tends to zero.
First letting $n\to\infty$, then $M\to\infty$, and using
the scalar normalization~\eqref{cw:normalization-limits}
proves~\eqref{eq:bbm-mean-coefficient} and the fixed-$q$
convergence in Theorem~\ref{thm:backbone-two-moments-refined}
(\ref{it:bbm-first}). This argument differentiates the exact
integral, rather than an asymptotic remainder.
The envelope proves absolute convergence and continuity;
nonnegativity follows from the finite-size expectations.

For example, the first stratum gives
\[
 \mathcal V_0(\zeta)=
 2^{4/3}\frac{\mathcal A_{3/2}(2^{-2/3}\zeta)}
                   {\mathcal A_1(\zeta)}
 -2\frac{\mathcal A_{1/2}(2^{-2/3}\zeta)
                    \mathcal A_2(\zeta)}
                  {\mathcal A_1(\zeta)^2}.
\]

To sum over $q$, combine Lemma~\ref{lem:bbm-tail} with the
scalar physical-excess bound~\eqref{eq:critical-finite-EM}.
Cauchy--Schwarz gives, uniformly on $|x|\le A$,
\begin{align*}
 \mathbb E\!\left[
      X_n(x)\mathbf1_{\{\mathcal E_n(x),\ R(F_n(x))>Q\}}
             \right]
 &\le\mathbb E[X_n(x)^2]^{1/2}
       \mathbb P(\mathcal E_n(x),R(F_n(x))>Q)^{1/2}\\
 &\le C_A\rho_A^{-Q/2}.
\end{align*}
The same tail bound holds for the limiting sum by positivity.
Finite truncation, followed by $Q\to\infty$, proves
\eqref{eq:bbm-mean-series}, its local uniformity, and continuity
of $\mu$. This completes assertion~(\ref{it:bbm-first}) of
Theorem~\ref{thm:backbone-two-moments-refined}.

\paragraph{The exact second-moment identity.}
If $F$ is satisfiable, adding a legal clause $\ell\vee k$
makes it unsatisfiable if and only if every solution of $F$
makes both literals false. Thus the fatal clauses are exactly
the unordered pairs of false-forced literals. These literals
belong to distinct variables, and every such clause is absent
from $F$. There are exactly $\binom{b(F)}2$ fatal clauses.

For a fixed clause, its probability of being absent and fatal
is $1-p$ times its pivotal probability under sampling of all
the other clauses. Differentiating the finite product measure
and summing over clauses consequently gives
\[
 -\frac{d}{dp}\mathbb P(F(n,p)\in\SAT)
 =\frac{\mathbb E[b(F(n,p))(b(F(n,p))-1)]}{2(1-p)}.
\]
This is the independent-clause counterpart of the
clause-addition identity in \cite[equations~(3.13)--(3.14)]{BBCKW2001}.
Since $p_n'(x)=1/(2n^{4/3})$, it becomes
\begin{equation}\label{eq:bbm-Russo}
 -4(1-p_n(x))f_n'(x)
   =\nu_n(x)-n^{-2/3}\mu_n(x).
\end{equation}
The factor $4$ is fixed by the chosen window coordinate.

There is also a useful exact generating-function version.
For $y=1$, let $\mathcal M_2(z,w;1)$ be the implication series
with weight $b(F)(b(F)-1)$. Then
\begin{equation}\label{eq:bbm-second-exact}
 \mathcal M_2(z,w;1)
       =2z^2\partial_z^2Q(z,w;1)
         -2(1+w)\partial_wQ(z,w;1).
\end{equation}
To check it, put
$T_n(w)=\sum_{F\in\SAT}w^{|F|}$ and
$N_n=2n(n-1)$. The polynomial version of the fatal-clause
identity is
\[
 \sum_{F\in\SAT}(b(F))_2w^{|F|}
       =2N_nT_n(w)-2(1+w)T_n'(w).
\]
Dividing by $2^nn!(1+w)^{n(n-1)}$ yields
\eqref{eq:bbm-second-exact}. This identity is used after
setting $y=1$: adding a clause need not preserve physical
excess.

\paragraph{Equicontinuity of the second moments.}
Give each legal clause an independent uniform random variable
on $[0,1]$, and include it in $F_n(x)$ when that variable is
at most $p_n(x)$. If $x\le y$, the formulas are nested and
$\mathcal E_n(y)\subseteq\mathcal E_n(x)$.
On $\mathcal E_n(y)$ both formulas are satisfiable, and a
forced variable remains forced after adding clauses. Hence
$X_n(y)\ge X_n(x)$ there. On
$\mathcal E_n(x)\setminus\mathcal E_n(y)$, the later
zero-extended value is zero. On $\mathcal E_n(x)^c$, both
values are zero. Therefore
\begin{align}
 \mathbb E|X_n(y)-X_n(x)|
 &=\mu_n(y)-\mu_n(x)
   +2\mathbb E\!\left[
      X_n(x)\mathbf1_{\mathcal E_n(x)\setminus\mathcal E_n(y)}
                  \right]\notag\\
 &\le |\mu_n(y)-\mu_n(x)|
        +2\nu_n(x)^{1/2}
                   (f_n(x)-f_n(y))^{1/2}.
 \label{eq:bbm-coupling-L1}
\end{align}
The second moments are uniformly bounded by
Lemma~\ref{lem:bbm-tail}. Both $\mu_n\to\mu$ and $f_n\to f$
locally uniformly, with continuous limits. Thus the
right-hand side tends uniformly to zero as $y-x\to0$,
uniformly for sufficiently large $n$ on a fixed compact
interval. The finitely many smaller admissible $n$ have
continuous moment functions and cause no difficulty.

For $L>0$, the function $t\mapsto\min(t^2,L^2)$ on
$[0,\infty)$ is $2L$-Lipschitz. By
\eqref{eq:bbm-square-tail},
\begin{equation}\label{eq:bbm-coupling-L2}
 |\nu_n(y)-\nu_n(x)|
 \le 2L\,\mathbb E|X_n(y)-X_n(x)|+C_A/L
 \qquad(L\ge L_A).
\end{equation}
First choose $L$ large, then choose $|y-x|$ small.
This proves equicontinuity of $\nu_n$ on compact intervals.
Together with their uniform bound, it gives relative
compactness for locally uniform convergence.

\paragraph{Identification of the second-moment limit.}
Take any subsequence along which $\nu_n$ converges locally
uniformly to a continuous function $\nu$. In
\eqref{eq:bbm-Russo}, $p_n\to0$ and
$n^{-2/3}\mu_n\to0$ locally uniformly, so
$f_n'\to-\nu/4$ along this subsequence. Integration between
any two fixed real endpoints $a<b$ gives
\[
 f(b)-f(a)=-\frac14\int_a^b\nu(t)\,dt.
\]
Consequently $f\in C^1(\mathbb R)$ and $\nu=-4f'$.
Every convergent subsequence has the same limit. Relative
compactness therefore gives the convergence of the full
sequence $\nu_n$, and~\eqref{eq:bbm-Russo} also gives
$f_n'\to f'$ locally uniformly. Finally,
\[
 n^{-4/3}\mathbb E[(b(F_n(x)))_2]
       =\nu_n(x)-n^{-2/3}\mu_n(x),
\]
which proves assertion~(\ref{it:bbm-second}) of
Theorem~\ref{thm:backbone-two-moments-refined}.
No termwise differentiation of $\sum_q\pi_q$ is needed.

\paragraph{Conditioning and the variance.}
On each compact interval, $f_n\to f$ uniformly and the
positive continuous function $f$ has a positive minimum.
Dividing the two unconditioned moment limits by $f_n$
proves the conditional limits. The same division in
\eqref{eq:bbm-square-tail} proves uniform integrability
under conditioning. Subtracting the square of the
conditional mean gives~\eqref{eq:bbm-variance-limit}.
This proves assertion~(\ref{it:bbm-conditional}) of
Theorem~\ref{thm:backbone-two-moments-refined}.

\paragraph{Transfer to a fixed number of clauses.}
Fix $A>0$ and $0<\delta\le1$. Use the uniform-clause
coupling above; the ordering of its uniform variables is
a uniform permutation of all legal clauses. Let
$F_m$ be its first $m=\lfloor n+xn^{2/3}\rfloor$ clauses
and set
\[
 F_-=F_n(x-\delta),\qquad F_+=F_n(x+\delta),\qquad
 \mathcal E_\pm=\{F_\pm\in\SAT\}.
\]
For $|x|\le A$, binomial concentration gives an event
$\mathcal G_n$ such that
\[
 F_-\subseteq F_m\subseteq F_+\quad\hbox{on }\mathcal G_n,
 \qquad
 \mathbb P(\mathcal G_n^c)
     \le2e^{-c_{A,\delta}n^{1/3}}.
\]
Indeed, the two expected clause counts differ from $m$
by $\pm\delta n^{2/3}+O_A(1)$ and have variances $O_A(n)$.

Put $X_\pm=n^{-2/3}b(F_\pm)$,
$X_m=n^{-2/3}b(F_m)$, with the zero extensions as before,
and $Z_+=n^{-2/3}\sigma(F_+)$. The only possible failure
of monotonicity for the zero-extended backbone between
the two endpoint formulas is on
$\mathcal D_n=\mathcal E_-\setminus\mathcal E_+$.
For $r=1,2$, on $\mathcal G_n$ this gives
\[
 X_-^r-Z_+^r\mathbf1_{\mathcal D_n}
 \le X_m^r\le
 X_+^r+Z_+^r\mathbf1_{\mathcal D_n}.
\]
Lemma~\ref{lem:bbm-tail}, with exponent $5/2<3$ and
window bound $A+1$, supplies a uniform bound for
$\mathbb E[Z_+^{5/2}]$. H\"older's inequality therefore yields
\[
 \mathbb E[Z_+^r\mathbf1_{\mathcal D_n}]
 \le C_A\bigl(f_n(x-\delta)-f_n(x+\delta)\bigr)^{1-2r/5}.
\]
The contribution of $\mathcal G_n^c$ to either sandwich
inequality is at most
$n^{r/3}\mathbb P(\mathcal G_n^c)=o(1)$, uniformly in $x$.
First let $n\to\infty$ for fixed $\delta$. The endpoint
moments tend to $\mu(x\pm\delta)$ for $r=1$ and to
$-4f'(x\pm\delta)$ for $r=2$.
Then let $\delta\downarrow0$. Continuity of these functions
and of $f$ makes the two bounds coincide, uniformly on
$|x|\le A$. This proves the unconditioned moment limits
in the fixed-size model. Its satisfiability probability
tends locally uniformly to $f$ by the scalar theorem;
division and subtraction of the squared mean give the
conditional moment and variance limits. This proves
assertion~(\ref{it:bbm-fixed}) of
Theorem~\ref{thm:backbone-two-moments-refined}.

Assertions~(\ref{it:bbm-first})--(\ref{it:bbm-fixed}) of
Theorem~\ref{thm:backbone-two-moments-refined} prove
Theorem~\ref{thm:backbone-two-moments}.

\subsection{Proof of Theorem~\ref{sp:theorem}: spine law and moments}
\label{proof:spine}\label{proof:spine-two-moments}

The law is proved by local consistency and a controlled replica
limit. The SGE--Airy argument is then given separately for the
first two moments. We use the auxiliary-data transfer of
Proposition~\ref{bbl:prop:transfer}, its ancestor tail
\eqref{bbl:eq:uniform-tail}, and the susceptibility estimate of
Lemma~\ref{bbl:lem:critical-susceptibility}; none of these inputs
requires a satisfiable residual formula.
For a literal set $U$, write
$\operatorname{Out}_F(U)=\bigcup_{a\in U}\operatorname{Out}_F(a)$,
including the roots. Call $U$ locally consistent when this closure
contains no complementary pair. The empty set is locally consistent
in every formula, including an unsatisfiable one.
For $\theta\ge0$, independently select each literal with probability
\begin{equation}\label{sp:pin-probability}
 \rho_n(\theta)=1-e^{-\theta n^{-2/3}},
\end{equation}
and let $Q_F^{\rm loc}(\theta)$ be the conditional probability
that the selected set is locally consistent.

\subsubsection{The unconditional incompatibility and replica bounds}
Let $D(F)$ count unordered pairs of distinct individually locally
consistent literals $a,b$ with $a\leadsto\bar b$. Mirroring makes
this condition symmetric; opposite literals are included.

\begin{lemma}[The two deterministic failure mechanisms]
\label{sp:failure}
A lot $U$ is locally consistent if and only if it contains no
spine literal and no pair counted by $D(F)$. Consequently
\begin{equation}\label{sp:pointwise}
 0\le e^{-\theta n^{-2/3}\sigma(F)}-Q_F^{\rm loc}(\theta)
 \le\rho_n(\theta)^2D(F).
\end{equation}
These assertions hold for every formula.
\end{lemma}
\begin{proof}
A single root $a$ has an inconsistent closure if and only if
$a\leadsto\bar a$: if it reaches $b$ and $\bar b$, mirroring the
path to $\bar b$ gives $b\leadsto\bar a$. If two individually safe
root closures meet on complementary literals, say
$a\leadsto v$ and $b\leadsto\bar v$, then
$a\leadsto v\leadsto\bar b$. Conversely $a\leadsto\bar b$
makes the union inconsistent since it contains $b$ and $\bar b$.
Every inconsistency in a union of closures is of one of these two
forms. Avoiding all $\sigma(F)$ spine literals has probability
$(1-\rho_n(\theta))^{\sigma(F)}$. On that event a failure requires
one of the pairs counted by $D(F)$; a union bound proves
\eqref{sp:pointwise}.
\end{proof}

For a locally consistent root, the full out-closure agrees with
the trimmed out-set of~\cite[Lemma~2.6]{BBCKW2001}. The trimmed
out-set has the component-size law of a fixed vertex in
$G(n,q_n(x))$, where
$q_n(x)=2p_n(x)-p_n(x)^2$. The susceptibility lemma applies because
\[
 q_n(x)\le2p_n(x)\le(1+A n^{-1/3})/n\qquad(|x|\le A).
\]
Importantly, this coupling and this expectation bound do not require
$F\in\SAT$. Hence
\begin{equation}\label{sp:unconditional-bounds}
 \mathbb E[|\operatorname{Out}_F(a)|\mathbf1_{\{a\notin\operatorname{Sp}(F)\}}]\le K_A n^{1/3},
 \qquad \mathbb E D(F_n(x))\le K_A n^{4/3}.
\end{equation}
Indeed $2D(F)\le\sum_{a\notin\operatorname{Sp}(F)}|\operatorname{Out}_F(a)|$.

Conditional on the same base formula, take $r$ independent lots
with rate $\lambda/r$. Set
$\widehat H_n(x,\lambda)=\mathbb E e^{-\lambda Z_n(x)}$.
Lemma~\ref{sp:failure} and $a^r-b^r\le r(a-b)$ give
\begin{equation}\label{sp:finite-replica}
 {\quad
 0\le\widehat H_n(x,\lambda)
 -\mathbb E[Q_{F_n(x)}^{\rm loc}(\lambda/r)^r]
 \le K_A\lambda^2/r\qquad(|x|\le A).
 \quad}
\end{equation}
The formula is shared by the lots; there are no independent copies
of $F_n(x)$ here.

\subsubsection{Why the exact ancestral cut still works}
Fix nonnegative rates $\boldsymbol\alpha=(\alpha_A)_{\varnothing\ne A\subseteq[r]}$.
For every literal and nonempty colour type $A$, generate independent
Poisson events of mean $\alpha_A n^{-2/3}$; an event places that
literal in every lot indexed by $A$. Let
\begin{equation}\label{sp:finite-colours}
 \widehat G_{n,r}(x;\boldsymbol\alpha)
 =\mathbb P(\hbox{each of the $r$ lots is locally consistent}),\qquad
 \widehat G_{n,0}=1.
\end{equation}
Shared types are needed because eliminating a colour creates
simultaneous roots in several remaining colours.

\begin{lemma}[Local-consistency cut]\label{sp:cut-lemma}
Suppose the first lot has consistent closure $H$. Regard its
literals as positive, their complements as negative, and let $F_0$
be the induced formula on the other $j=n-|H|$ variables.
For another lot $U$, let
\[
 S=\{a\in H:a\leadsto v\hbox{ inside }H
                       \hbox{ for some }\bar v\in U\}.
\]
The closure of $U$ in $F$ is consistent if and only if:
\begin{enumerate}
\item no positive-$H$ root belongs to $S$;
\item no positive-positive clause has both endpoints in $S$;
\item in $F_0$, the outside roots together with every unit $b$
      induced by a clause $a\vee b$, $a\in S$, have consistent
      implication closure.
\end{enumerate}
There is no satisfiability requirement on $F_0$.
\end{lemma}
\begin{proof}
Closure of $H$ implies the absence of negative-negative clauses on
$H$ and of negative-$H$ cross clauses. A path can enter the negative
copy of $H$ only from that copy. Thus its reachable negative
literals are precisely $\bar S$. The induced mixed digraph on $H$
makes $S$ predecessor-closed. A positive root in $S$, or a clause
with both endpoints in $S$, immediately gives a complementary pair.
The reachable outside literals are exactly the closure in $F_0$
of the roots and units in (iii): positive-$H$ literals have no arcs
to outside, whereas $\bar a$ with $a\in S$ produces the units listed
there. This proves necessity.

For sufficiency let $V$ be that consistent outside closure. Consider
the literal set
\[
 T=(H\setminus S)\cup\bar S\cup V.
\]
It is consistent and contains all roots of $U$. It is also
implication-closed. Mixed internal arcs preserve the stated parts
because $S$ is predecessor-closed. An arc from $\bar S$ arising
from a positive-positive clause has its target in $H\setminus S$
by (ii). A cross clause from $\bar S$ leads to a unit in $V$.
Finally a cross clause $a\vee b$ could send an outside literal
$\bar b\in V$ to a forbidden positive $a\in S$ only if the induced
unit $b$ were also in $V$, contradicting consistency of $V$.
All other cross targets lie in $H\setminus S$. Outside arcs stay
in $V$ by its definition. Therefore $\operatorname{Out}_F(U)\subseteq T$,
proving sufficiency without completing an assignment of $F_0$.
\end{proof}

Put $\theta_1=\sum_{A\ni1}\alpha_A$ and suppose $\theta_1>0$.
For each remaining colour $i$ obtain its ancestor set $S_i$ by
Lemma~\ref{sp:cut-lemma}. For $a\in H$, define its exact profile
\begin{equation}\label{sp:profiles-discrete}
 C_a=\{i\ge2:a\in S_i\},\qquad
 h_C=|\{a\in H:C_a=C\}|\quad(C\ne\varnothing).
\end{equation}
Every outside literal receives a type-$C$ induced root with
probability $1-(1-p)^{h_C}$, independently over profiles and
outside literals. Thus the updated rate, with the residual
normalisation, is exactly
\begin{equation}\label{sp:rates-discrete}
 \alpha'_{C,n}=j^{2/3}
       \bigl(\alpha_C n^{-2/3}-h_C\log(1-p)\bigr).
\end{equation}

Here is the complete probability version of the cut. Set
\begin{equation}\label{sp:auxiliary}
 q=2p-p^2,\quad\eta=\frac{2(1-p)}{2-p},\quad
 \rho_1=1-e^{-\theta_1 n^{-2/3}},\quad\delta=\frac{2\rho_1}{1+\rho_1}.
\end{equation}
Sample $G(n,q)$ and independent Bernoulli-$\delta$ vertex marks;
$H$ is the union of its hit components. For each hit component
write $h_i,M_i,J_i$ for its vertex, edge and mark counts and
$k_i=M_i-h_i+1$. Perform the rooted recursive DFS disintegration
of~the preceding backbone exploration proof (Proposition~\ref{bbl:prop:transfer},
Lemma~\ref{bbl:lem:DFS}, and the tail bound~\eqref{bbl:eq:uniform-tail}): the first
mark in priority order is the root, forward edges follow discovery
order, and reverse bits are independent Bernoulli-$p$ variables.
At marked vertices sample the types containing $1$ conditional on
at least one such event. Sample negative-$H$ events of types not
containing $1$ from their original laws. They determine the profiles
in~\eqref{sp:profiles-discrete}.

Let $K_n$ test that no shared positive root event has a colour in
its vertex profile. Let $E_n$ count unordered vertex pairs in $H$
whose profiles intersect, and put
\begin{align}\label{sp:weights-discrete}
 W_n&=\prod_{J_i>0}2^{1-J_i-k_i}\eta^{M_i},\\
 A_n&=\exp\left\{-n^{-2/3}\sum_{a\in H}
       \sum_{\substack{\varnothing\ne C\subseteq\{2,\ldots,r\}\\
                        C\cap C_a\ne\varnothing}}\alpha_C\right\}.
 \notag
\end{align}
For $j>0$ write $y_{n,h}=(2jp-1)j^{1/3}$. Then
\begin{equation}\label{sp:exact-cut}
 {\quad
 \widehat G_{n,r}(x;\boldsymbol\alpha)=(1-\rho_1^2)^n
 \mathbb E\left[W_nK_nA_n(1-p)^{E_n}
       \widehat G_{j,r-1}(y_{n,h};\boldsymbol\alpha'_n)\right].
 \quad}
\end{equation}
For $j=0$ the residual factor is one. For $r=1$ it is also one,
for every $j$. If $\theta_1=0$, delete the first colour.

To justify the weights, summing over basin signs and changing the
root probability gives $(1-\rho_1^2)^n2^{h-\sum J_i}$.
Absent edges agree because $1-q=(1-p)^2$; each present forward
edge has relative weight $p(1-p)/q=\eta/2$.
This gives $W_n$. The three tests of Lemma~\ref{sp:cut-lemma}
give respectively $K_nA_n$, $(1-p)^{E_n}$, and the residual
factor with rates~\eqref{sp:rates-discrete}. Unexposed residual
clause coordinates remain independent Bernoulli-$p$ variables.
No weight in this computation depends on whether $F_0$ is SAT.
This is the exact reason that the backbone identity extends with
the boundary $\widehat G_{j,0}=1$.

\subsubsection{The positive continuum recursion and its transfer}
For completeness we specify its random data; these are the same
data as in~the preceding backbone exploration proof (Proposition~\ref{bbl:prop:transfer},
Lemma~\ref{bbl:lem:DFS}, and the tail bound~\eqref{bbl:eq:uniform-tail}).
At window parameter $x$, reflect $B(t)+xt-t^2/2$ above its running
minimum, with $B$ a standard Brownian motion. Its ordered excursion
lengths are $s_i$, and rate-one Poisson points under those excursions
give the surpluses $k_i$. Almost surely
\[
 \sum_i s_i^2<\infty,\qquad\sum_i s_i k_i<\infty.
\]
The joint critical random-graph convergence used in the backbone
transfer includes these two tail controls, not just coordinatewise
convergence of the $k_i$.

Given $\theta_1>0$, construct the following data.
\begin{enumerate}
\item Independently conditional on the state, draw
      $J_i\sim\operatorname{Poisson}(2\theta_1s_i)$ and keep the
      components with $J_i>0$. Put
\begin{equation}\label{sp:SW}
 S=\sum_{J_i>0}s_i,\qquad
 W=2^{-\sum_i[(J_i-1)_++k_i\mathbf1_{\{J_i>0\}}]}.
\end{equation}
\item For each kept component draw a standard Brownian excursion
      tilted by the $k_i$th power of its area. The tree coded by
      twice this excursion, scaled by $\sqrt{s_i}$, has mass $s_i$.
      Denote its mass and skeleton length measures by $\mu_i,\ell_i$.
      Its root priority is the minimum of $J_i$ independent uniform
      priorities. Give the first root type $A_i\ni1$ with
      probability $\alpha_{A_i}/\theta_1$.
\item On the kept forest, with measures $\mu=\sum\mu_i$ and
      $\ell=\sum\ell_i$, sample independent terminals of each
      nonempty type $C\subseteq\{2,\ldots,r\}$ with intensity
      $\alpha_C\mu$. Orient all tree edges away from their roots.
\item Add reverse arrows $y\to z$ with intensity
\begin{equation}\label{sp:arrow-intensity}
 \tfrac12\mu(\,\mathrm d y)\ell(\,\mathrm d z)
       \mathbf1_{\{y\text{ discovered later than }z\}}.
\end{equation}
      Between components use root priorities; inside one component
      use the excursion preorder and first-visit times. As in the
      backbone construction, expose only arrows encountered when
      finding ancestors of the finitely many terminals.
\item Let $C(z)$ be the union of colours of terminals reachable
      from $z$ by finite directed paths. Define
\begin{equation}\label{sp:continuum-profiles}
 L_C=\ell\{z:C(z)=C\},\qquad
 \kappa=\prod_{J_i>0}
      \mathbf1_{\{A_i\cap C(\operatorname{root}_i)=\varnothing\}},
 \qquad\alpha'_C=\alpha_C+L_C/2.
\end{equation}
\end{enumerate}
All quantities in~\eqref{sp:SW}--\eqref{sp:continuum-profiles} are
well-defined by the finite-ancestor exploration and its tail bound
proved in~the preceding backbone exploration proof (Proposition~\ref{bbl:prop:transfer},
Lemma~\ref{bbl:lem:DFS}, and the tail bound~\eqref{bbl:eq:uniform-tail}). In particular only finitely
many reverse arrows are explored, and each $L_C$ is finite. The
order comparison in~\eqref{sp:arrow-intensity} is pairwise and does
not require a first element of an infinite list of priorities.

\begin{definition}[Spine recursion]\label{sp:recursion-definition}
Start with $\widehat g_0(x)=1$. For $r\ge1$ and $\theta_1>0$ define
\begin{equation}\label{sp:recursion}
 {\quad
 \widehat g_r(x;\boldsymbol\alpha)
   =\mathbb E\left[W\kappa\,
              \widehat g_{r-1}(x-S;\boldsymbol\alpha')\right].
 \quad}
\end{equation}
Relabel the remaining colours. If $\theta_1=0$, delete that colour.
\end{definition}
This recursion has finite depth. Its random ingredients are explicit
Brownian excursions and Poisson ancestor explorations. For one colour, the recursion reduces to
$\widehat g_1(x;\theta)=\mathbb E W_\theta$.
The zero-colour boundary is one, since local consistency of an
empty root set imposes no condition on the residual formula.

\begin{proposition}[Unconditional finite-colour transfer]
\label{sp:colour-transfer}
For each fixed $r$, $\widehat G_{n,r}(x;\boldsymbol\alpha)$ converges to
$\widehat g_r(x;\boldsymbol\alpha)$ locally uniformly, and $\widehat g_r$ is
continuous.
\end{proposition}
\begin{proof}
We use the geometric transfer of~the preceding backbone exploration proof (Proposition~\ref{bbl:prop:transfer},
Lemma~\ref{bbl:lem:DFS}, and the tail bound~\eqref{bbl:eq:uniform-tail}), whose prelimit
random data and weights are exactly those in~\eqref{sp:exact-cut}.
Along $x_n\to x$ and $\boldsymbol\alpha_n\to\boldsymbol\alpha$ with $\theta_1>0$, it gives
\begin{equation}\label{sp:data-transfer}
 (n^{-2/3}h,W_n,K_n,(n^{-1/3}h_C)_C)
 \Longrightarrow(S,W,\kappa,(L_C)_C),\qquad
 A_n(1-p)^{E_n}\longrightarrow1
\end{equation}
in probability for the last factor. This proposition is independent
of the eventual residual observable. Its proof uses the area-biased
DFS trees and the uniform ancestor tail; it does not impose SAT on
the residual formula. Thus it applies without modification here.

Induct on $r$ in~\eqref{sp:exact-cut}; the initial assertion is the
identity $\widehat G_{n,0}=\widehat g_0=1$.
By~\eqref{sp:rates-discrete} and~\eqref{sp:data-transfer},
\[
 y_{n,h}\Longrightarrow x-S,\qquad
 \alpha'_{C,n}\Longrightarrow\alpha_C+L_C/2,\qquad j/n\to1.
\]
The residual parameters are tight. Restrict them to a compact set,
use the induction hypothesis there, and remove the compact
restriction; every weight and residual probability lies in $[0,1]$.
This gives~\eqref{sp:recursion} along every convergent parameter
sequence with $\theta_1>0$.

For the boundary $\theta_1=0$ we need uniform continuity in the
rates. Increasing a marginal rate $\theta_i$ by $\delta_i$ can
destroy local consistency only through a new spine root, or an
incompatible pair involving a new root. A union bound gives at most
\[
 \delta_i n^{-2/3}\mathbb E\sigma(F)
 +(2\delta_i\theta_i+\delta_i^2)n^{-4/3}\mathbb E D(F).
\]
The first expectation is $O_I(n^{2/3})$ by the spine bounds of
BBCKW, and the second is bounded in~\eqref{sp:unconditional-bounds}.
Comparing arbitrary parameter vectors with their coordinatewise
maximum proves a uniform Lipschitz bound on compact sets.
Vanishing rates containing colour $1$ can therefore be deleted
at an $o(1)$ cost. The first empty lot has no condition, and the
induction applies to the remaining colours.

The resulting sequential convergence implies both continuity of
the limit and locally uniform convergence: otherwise a sequence of
parameters in a compact set would have a convergent subsequence
contradicting that sequential assertion.
\end{proof}

\subsubsection{Identification, fixed size, and moments}
For the singleton rates in~\eqref{sp:replica-limits}, conditional
independence of the lots gives
\[
 \widehat G_{n,r}(x;\boldsymbol\alpha)
       =\mathbb E[Q_{F_n(x)}^{\rm loc}(\lambda/r)^r].
\]
Equations~\eqref{sp:finite-replica} and
Proposition~\ref{sp:colour-transfer} show that the $\widehat h_r$ are Cauchy
uniformly on compact $(x,\lambda)$ sets, with difference bounded
by $C_I\lambda^2(1/r+1/s)$. Their limit is continuous and equals
one at $\lambda=0$. The same bounds imply
\eqref{sp:replica-error-limit} and locally uniform convergence
$\widehat H_n\to\widehat H$.

For completeness, tightness follows already from
$\sup_{x\in I}\mathbb E Z_n(x)<\infty$. Every subsequential limit has
Laplace transform $\widehat H(x,\lambda)$, which determines a
unique probability law on $[0,\infty)$. One direct argument puts
$U=e^{-Z}$: its moments $\widehat H(x,m)$, $m\ge0$, determine
its law on $[0,1]$ by polynomial density. Tightness of $Z_n$
excludes an atom at $U=0$. This proves~\eqref{sp:weak-law}; the
same reasoning along $x_n\to x$ gives weak continuity in $x$.

In the uniform fixed-size model, $\sigma(F)$ is nondecreasing
under clause addition. Thus $e^{-\lambda n^{-2/3}\sigma(F)}$ is
nonincreasing, on both SAT and UNSAT formulae. Couple by a uniform
ordering of all clauses. Binomial clause counts at
$p_n(x\pm\varepsilon_n)$ with
$\varepsilon_n=n^{-1/6}\log n$ fall on opposite sides of
$m_n(x)=n+xn^{2/3}+O(1)$ with probability tending to one, locally
uniformly. Their standard deviations are $O(\sqrt n)$ whereas the
mean separation is of order $\sqrt n\log n$. The monotone sandwich
and the established transform continuity give the same limit.

We record precisely the integrability used for moments. The
one- and two-literal estimates of
\cite[Theorems~3.1(ii), 3.2(ii), equations~(3.5), (3.7)]{BBCKW2001}
give constants $C_0,C_1,\lambda_0,\varepsilon_0>0$ such that
\[
 \mathbb E\sigma(F_n(t))\le C_0t n^{2/3},\qquad
 \operatorname{Var}\sigma(F_n(t))\le C_1n^{4/3}/t
\]
for $\lambda_0\le t\le\varepsilon_0n^{1/3}$.
Complementary and diagonal literal pairs contribute $O(n)$ to
the variance and are absorbed on this range. Choose $\eta>0$
with $C_0\eta\le1/2$ and $2\eta\le\varepsilon_0$.
For $L_I\le L\le2n^{1/3}$, compare the formula at $x\in I$
with that at $t=\eta L\ge\sup I$. Monotonicity and Chebyshev give
\begin{equation}\label{sp:tail}
 \sup_{x\in I}\mathbb P(Z_n(x)>L)\le\frac{4C_1}{\eta L^3}.
\end{equation}
For larger $L$ the event is empty since $\sigma\le2n$.
For $0<\beta<3$, integrating~\eqref{sp:tail} yields
\begin{equation}\label{sp:UI}
 \sup_{n\ge n_I,\,x\in I}
 \mathbb E[Z_n(x)^\beta\mathbf1_{\{Z_n(x)>L\}}]
 \le C_{I,\beta}L^{\beta-3}.
\end{equation}
For fixed size, dominate the $m_n(x)$-clause prefix by a binomial
formula at $p_n(x+\delta)$ for any fixed $\delta>0$. The coupling
fails with probability at most $e^{-c_\delta n^{1/3}}$; its moment
contribution is at most $(2n^{1/3})^\beta$ times that probability.
Thus the same uniform integrability holds. Weak convergence and
\eqref{sp:UI} prove all claimed moment limits, including local
uniformity by the sequential argument. This proves
Theorem~\ref{sp:theorem}. No moment assertion at order three or
above is made.

\subsubsection{An explicit first-moment profile}
The first-moment corollary follows as follows.

\begin{proof}
Theorem~4.1 of~\cite{JansonSpencer2007}, with its area
normalisation fixed in equations~(3.2)--(3.3), gives the intensity
of component masses of surplus $k\ge0$:
\begin{equation}\label{sp:marked-component-intensity}
 \Lambda_{x,k}(s)
 =\frac{1}{\sqrt{2\pi}}\frac{\mathbb E A^k}{k!}
   s^{3k/2-5/2}
   \exp\!\left(-\frac{s^3}{6}
                  +\frac{xs^2}{2}-\frac{x^2s}{2}\right),
 \qquad s>0.
\end{equation}
Thus Tonelli's theorem, applied to $2s(1-2^{-k})$, gives the
integral in~\eqref{sp:first-moment-integral} for the expectation
on the right of~\eqref{sp:first-moment-limit}.
At zero the difference of the two exponential moments is
$(\mathbb E A/2)s^{3/2}+O(s^3)$, so the integrand is bounded.
At infinity, equation~(3.4) of~\cite{JansonSpencer2007} gives
\[
 \mathbb E e^{tA}=O\bigl((1+t^2)e^{t^2/24}\bigr),\qquad t\ge0.
\]
The integrand is therefore bounded, for large $s$ and $x$ in
a fixed compact interval $I$, by
\[
 C_I s^{3/2}\exp\!\left(-s^3/8+C_I s^2\right).
\]
This proves integrability, uniformly on compact $x$-intervals.
The same intensity formula applied to $s^2$ also proves
$\mathbb E\sum_i s_i^2<\infty$.

We next identify this expectation with the mean of the spine
law. Conditional on the entire state $(s_i,k_i)_i$, the
independent variables $J_i\sim\operatorname{Poisson}(2\theta s_i)$
in~\eqref{sp:SW} give exactly
\begin{equation}\label{sp:one-colour-product}
 \widehat g_1(x;\theta)
 =\mathbb E\prod_{i\ge1}
 e^{-2\theta s_i}
       \left[1+2^{1-k_i}(e^{\theta s_i}-1)\right].
\end{equation}
Indeed the component weight is one for $J_i=0$ and
$2^{1-J_i-k_i}$ for $J_i\ge1$. Denote its conditional mean by
$q_i(\theta)$, the factor displayed in this product. Then
\[
 -q_i'(0)=2s_i(1-2^{-k_i}).
\]
The infinite product and its derivative require a domination
argument. For $j\ge1$,
\[
 1-2^{1-j-k}
 \le (1-2^{-k})+(j-1)_+.
\]
Using $\mathbb P(J_i\ge1)\le2\theta s_i$ and
$\mathbb E(J_i-1)_+\le(2\theta s_i)^2/2$, we obtain
\[
 0\le\frac{1-\prod_i q_i(\theta)}{\theta}
 \le 2\sum_i s_i(1-2^{-k_i})
       +2\theta\sum_i s_i^2.
\]
Finite products give the matching lower limit as their number
of factors increases. Both sums on the right have finite
expectation by~\eqref{sp:marked-component-intensity} and the
integrability just proved. Dominated convergence therefore yields
\begin{equation}\label{sp:one-colour-derivative}
 \lim_{\theta\downarrow0}
       \frac{1-\widehat g_1(x;\theta)}{\theta}
 =2\mathbb E\sum_i s_i(1-2^{-k_i}).
\end{equation}
Finally,~\eqref{sp:replica-error-limit} with $r=1$ gives
\[
 0\le\widehat H(x,\theta)-\widehat g_1(x;\theta)
 \le C_I\theta^2.
\]
Hence these functions have the same right derivative at zero.
The finite first moment of $\mathsf S_x$ identifies the left
side of~\eqref{sp:one-colour-derivative} with $\mathbb E\mathsf S_x$.
The finite-size and locally uniform expectation convergence in
\eqref{sp:first-moment-limit} is the order-one case of
Theorem~\ref{sp:theorem}.

To check~\eqref{sp:first-moment-left-tail}, put $x=-t$ and
$s=u/t^2$ in~\eqref{sp:first-moment-integral}.
The function
\[
 s^{-3/2}\left(\mathbb E e^{s^{3/2}A}-\mathbb E e^{s^{3/2}A/2}\right)e^{-s^3/6}
\]
is bounded on $(0,\infty)$ and tends to $\mathbb E A/2$ at zero.
Dominated convergence against $e^{-u/2}$ gives
$t^2\mu_{\rm sp}(-t)\to2\mathbb E A/\sqrt{2\pi}=1/2$, since
$\mathbb E A=\sqrt{\pi/8}$.
\end{proof}

The masses $s_i$ and surpluses $k_i$ in
\eqref{sp:first-moment-limit} belong to the auxiliary undirected
critical random graph used by the cut. Its weighted sum represents
the mean; the full spine distribution is specified by the coloured
recursion~\eqref{sp:recursion} and the limit~\eqref{sp:transform}.

\subsubsection{The generating-function route to two moments}
\label{sp:step-sge}
The following argument is independent of the replica identification
of the law. It supplies the Airy expressions for its first two
moments, using the scalar analytic estimates and the backbone
moment identities referenced below.
Throughout this part of the proof the spine counts literals:
\[
 \sigma(F)=\#\{\ell:\ell\leadsto\bar\ell\}.
\]
It is defined on every formula. In particular, it is not set
to zero on unsatisfiable formulas. Write
\[
 F_n(x)=F(n,p_n(x)),\qquad
 p_n(x)=\frac{1+xn^{-1/3}}{2n}.
\]
All uniform statements on a compact interval of $x$ concern
sufficiently large $n$ that $0<p_n(x)<1$.

Let $V_\perp(F)$ be the number of variables whose two literals
belong to the same strongly connected component. Such a
component is called contradictory. Let $J_\perp(F)$ be the
number of clauses whose two implication arcs are internal to
one contradictory component. Each such clause is counted once.

We extend the scalar physical excess to all formulas by setting
\begin{equation}\label{eq:spm-total-excess}
 R_*(F)=\frac12\sum_{C\in\operatorname{SCC}(F)}
                         (e(C)-v(C))_+,
 \qquad a_+=\max\{a,0\}.
\end{equation}
Here $v(C)$ counts literals and $e(C)$ counts internal implication
arcs. An ordinary mirror pair contributes its excess once.
A contradictory component on $v$ variables and $m$ internal
clauses contributes $m-v$. Thus $R_*$ is a nonnegative integer
and agrees with $R$ on satisfiable formulas. Moreover,
\begin{equation}\label{eq:spm-internal-excess}
 0\le J_\perp(F)-V_\perp(F)\le R_*(F).
\end{equation}
To see that a contradictory component has positive physical
excess, note that every one of its literals has positive
in-degree and out-degree. Equality $m=v$ would make its
implication digraph a single directed cycle. The mirror
involution would then act on that cycle as a reflection,
fixing a vertex or an arc. The first is impossible for literal
negation, and the second would be an arc joining complementary
literals, excluded by the clause convention. Hence $m>v$.

\begin{theorem}[Refined first and second spine moments]
\label{thm:spine-two-moments-refined}
The following assertions hold.
\begin{enumerate}[label=(\roman*),ref=\roman*]
\item\label{it:spm-strata}
For every fixed $q\ge0$, there are continuous nonnegative
functions $\mu_{\mathrm{sp},q}$ and $\eta_q$ such that, locally
uniformly in $x$,
\begin{align}
 n^{-2/3}\mathbb E\!\left[
   \sigma(F_n(x))\mathbf1_{\{R_*(F_n(x))=q\}}\right]
   &\longrightarrow\mu_{\mathrm{sp},q}(x),
       \label{eq:spm-fixed-first}\\
 n^{-1/3}\mathbb E\!\left[
   V_\perp(F_n(x))\mathbf1_{\{R_*(F_n(x))=q\}}\right]
   &\longrightarrow\eta_q(x).
       \label{eq:spm-fixed-contradictory}
\end{align}
Their absolutely convergent Airy integrals are
\eqref{eq:spm-Airy-integrals} below. For every $A>0$, there
are $C_A<\infty$ and $\rho_A>1$ such that
\begin{equation}\label{eq:spm-series-tail}
 \sup_{|x|\le A}\sum_{q>Q}
       \bigl(\mu_{\mathrm{sp},q}(x)+\eta_q(x)\bigr)
       \le C_A\rho_A^{-Q/2},\qquad Q\ge0.
\end{equation}

\item\label{it:spm-moments}
The profiles in Theorem~\ref{thm:spine-two-moments} are
\begin{equation}\label{eq:spm-profile-series}
 \mu_{\mathrm{sp}}(x)=\sum_{q\ge0}\mu_{\mathrm{sp},q}(x),
 \qquad
 \eta(x)=\sum_{q\ge0}\eta_q(x),
 \qquad
 \nu_{\mathrm{sp}}(x)=4\eta(x).
\end{equation}
The series converge locally uniformly. In addition to the two
limits in that theorem, locally uniformly in $x$,
\begin{align}
 n^{-1/3}\mathbb E[V_\perp(F_n(x))]
   &\longrightarrow\eta(x),\label{eq:spm-contradictory-limit}\\
 n^{-1/3}\mathbb E[J_\perp(F_n(x))]
   &\longrightarrow\eta(x),\label{eq:spm-clause-limit}\\
 n^{-4/3}\mathbb E[\sigma(F_n(x))(\sigma(F_n(x))-1)]
   &\longrightarrow\nu_{\mathrm{sp}}(x).
       \label{eq:spm-factorial-limit}
\end{align}

\item\label{it:spm-conditional}
The variance satisfies
\begin{equation}\label{eq:spm-variance}
 n^{-4/3}\operatorname{Var}(\sigma(F_n(x)))
 \longrightarrow\nu_{\mathrm{sp}}(x)
                         -\mu_{\mathrm{sp}}(x)^2.
\end{equation}
Let $\mu$ be the unconditioned, zero-extended backbone mean
profile in~\eqref{eq:bbm-mean-series}. Then
\begin{align}
 n^{-2/3}\mathbb E[\sigma(F_n(x))\mid F_n(x)\notin\SAT]
 &\longrightarrow
       \frac{\mu_{\mathrm{sp}}(x)-\mu(x)}{1-f(x)},
       \label{eq:spm-unsat-first}\\
 n^{-4/3}\mathbb E[\sigma(F_n(x))^2\mid F_n(x)\notin\SAT]
 &\longrightarrow
       \frac{\nu_{\mathrm{sp}}(x)+4f'(x)}{1-f(x)}.
       \label{eq:spm-unsat-second}
\end{align}
All three convergences are locally uniform in $x$.

\item\label{it:spm-fixed}
In the fixed-size model
$F(n,\lfloor n+xn^{2/3}\rfloor)$, the total moment limits,
the variance limit, and the conditional limits in
assertions~(\ref{it:spm-moments}) and~(\ref{it:spm-conditional})
hold with the same functions, locally uniformly in $x$.
\end{enumerate}
\end{theorem}

\paragraph{An exact identity for the second moment.}
\label{spm:step-insertion}
Fix a legal clause $c=\ell\vee k$, whose literals belong to
distinct variables. Let $E_c(F)$ denote the event that both
$\ell$ and $k$ belong to $\operatorname{Sp}(F)$.
This event does not depend on whether $c$ is present.
Indeed, a simple path from $\ell$ to $\bar\ell$ cannot use
either of the arcs of $c$: $\bar\ell\to k$ leaves its terminal
vertex, and $\bar k\to\ell$ enters its initial vertex.
The same argument applies to a path from $k$ to $\bar k$.
Thus adding or removing $c$ preserves both reachability
conditions defining $E_c$.

When $c$ is present, $E_c$ holds if and only if the two arcs
of $c$ are internal to a contradictory component. In one
direction, the paths $\ell\leadsto\bar\ell$ and
$k\leadsto\bar k$, together with the two arcs of $c$, put
all four literals in one strongly connected component.
The converse follows immediately from strong connectivity.

Under the independent-clause measure, independence of $E_c$
from the presence of $c$ gives
\[
 \mathbb E[J_\perp(F(n,p))]
       =p\sum_c\mathbb P(E_c(F(n,p))).
\]
The ordered pairs of distinct spine literals on different
variables contribute $2\sum_c\mathbf1_{E_c}$.
The ordered complementary pairs contribute $2V_\perp$.
Consequently, for every $n$ and $0<p<1$,
\begin{equation}\label{eq:spm-insertion-identity}
 \mathbb E[\sigma(F(n,p))(\sigma(F(n,p))-1)]
   =2\mathbb E[V_\perp(F(n,p))]
      +\frac2p\mathbb E[J_\perp(F(n,p))].
\end{equation}
The complementary-pair term is necessary because the spine
counts literals. This identity is unconditional; it is not
the satisfiability derivative identity~\eqref{eq:bbm-Russo}.

\paragraph{Uniform bounds from the pure-literal core.}
\label{spm:step-core}
Use the pure-literal core from the scalar proof. Let $b_C(F)$
and $m_C(F)$ denote its variable and clause counts, and put
$X(F)=m_C(F)-b_C(F)$ as in~\eqref{cw:X-definition}.
Every internal clause of a nontrivial SCC survives the
pure-literal algorithm. Therefore
\begin{equation}\label{eq:spm-core-domination}
 V_\perp\le b_C,\qquad J_\perp\le m_C,\qquad R_*\le X.
\end{equation}
For the last inequality, the proof of Lemma~\ref{cw:R-X}
applies without its SAT restriction: on the suppressed core,
the sum $P$ of the positive literal SCC excesses is at most
$2X$. Equation~\eqref{eq:spm-total-excess} gives $P=2R_*$
also in the presence of contradictory components. Hence
Lemma~\ref{cw:X-tail} implies, for suitable $C_A,c_A>0$,
\begin{equation}\label{eq:spm-excess-tail}
 \sup_{|x|\le A}\mathbb P(R_*(F_n(x))>Q)
       \le C_Ae^{-c_AQ}.
\end{equation}
Its constants, and all bounds below, are uniform for
sufficiently large $n$.

We also need a bound on the number of core variables, rather
than just the excess. We use the core-variable estimate
already established in~\eqref{cw:Kim-input}:
\begin{equation}\label{eq:spm-Kim-core}
 \mathbb P(b_C>C_*\vartheta^2n)
 \le C_*e^{-c_*\vartheta^3n},
 \qquad
 p=\frac{1+\delta}{2n-1},
\end{equation}
uniformly for $0<\delta\le\sigma_*$ and
$\delta n^{1/3}\ge L_*$, for all sufficiently large $n$.
Here $\vartheta$ is the positive solution of
$\vartheta=1-e^{-(1+\delta)\vartheta}$.
By~\eqref{cw:theta-bounds},
$\delta\le\vartheta\le2\delta$ in this range.

\begin{lemma}[Core-size domination]
\label{lem:spm-core-size}
For every $A>0$, there are $L_A,C_A,c_A>0$ and $n_A$
such that, for all $n\ge n_A$,
\begin{equation}\label{eq:spm-core-tail}
 \sup_{|x|\le A}
 \mathbb P(b_C(F_n(x))>Ln^{1/3})
 \le C_Ae^{-c_AL^{3/2}},
 \qquad L\ge L_A.
\end{equation}
For every fixed $r\ge1$, the $r$th moments of
$n^{-1/3}b_C(F_n(x))$ and $n^{-1/3}m_C(F_n(x))$
are uniformly bounded for $n\ge n_A$ and $|x|\le A$.
\end{lemma}

\begin{proof}
Choose a fixed $\epsilon>0$ so small that
$4C_*\epsilon^2\le1/2$.
Choose $0<\kappa<1$ such that
$\epsilon\sqrt{\kappa}\le\sigma_*$.
For $L_A\le L\le\kappa n^{2/3}$, set
\[
 \delta_L=\epsilon\sqrt L\,n^{-1/3},
 \qquad
 p_L=\frac{1+\delta_L}{2n-1}.
\]
Choose $L_A$ sufficiently large that
$\epsilon\sqrt{L_A}\ge L_*$ and
$p_L\ge p_n(x)$ for every $|x|\le A$.
Core inclusion~\eqref{cw:core-monotonicity} then gives
\[
 \mathbb P_{n,x}(b_C>Ln^{1/3})
 \le \mathbb P_{p_L}(b_C>Ln^{1/3}).
\]

Write $\vartheta_L=\vartheta_{1+\delta_L}$.
Since $\delta_L\le\vartheta_L\le2\delta_L$,
\[
 C_*\vartheta_L^2n
 \le4C_*\epsilon^2Ln^{1/3}
 \le\frac12Ln^{1/3}.
\]
Consequently,~\eqref{eq:spm-Kim-core} yields
\[
 \mathbb P_{n,x}(b_C>Ln^{1/3})
 \le C_*e^{-c_*\vartheta_L^3n}
 \le C_*e^{-c_*\epsilon^3L^{3/2}}.
\]
This proves~\eqref{eq:spm-core-tail} for
$L_A\le L\le\kappa n^{2/3}$.

Increase $n_A$ so that $\kappa n^{2/3}\ge L_A$
whenever $n\ge n_A$.
For $\kappa n^{2/3}<L\le n^{2/3}$, apply the preceding
bound at $L=\kappa n^{2/3}$.
It gives $Ce^{-c n}$, which is at most
$Ce^{-c' L^{3/2}}$ after decreasing the exponential
constant.
For $L>n^{2/3}$, the event is empty because $b_C\le n$.
This proves the stated tail bound on its entire range.

Integrating the tail gives every fixed moment of
$n^{-1/3}b_C$ uniformly on compact $x$-intervals.
Finally, $m_C=b_C+X$, and Lemma~\ref{cw:X-tail}
bounds every fixed moment of $X$ uniformly on those
intervals.
The asserted moment bounds for $n^{-1/3}m_C$ follow.
\end{proof}

Combining~\eqref{eq:spm-insertion-identity} with
Lemma~\ref{lem:spm-core-size} gives
\begin{equation}\label{eq:spm-uniform-moments}
 \sup_{|x|\le A}\mathbb E[\sigma(F_n(x))^2]
        \le C_An^{4/3},\qquad
 \sup_{|x|\le A}\mathbb E[\sigma(F_n(x))]
        \le C_An^{2/3}.
\end{equation}
For the first bound, initially use $\sigma\le2n$ in
$\mathbb E\sigma^2=\mathbb E\sigma+
2\mathbb EV_\perp+2p_n(x)^{-1}\mathbb EJ_\perp$.
The second bound then follows from Cauchy--Schwarz.

\paragraph{Generating functions with contradictory components.}
\label{spm:step-series}
Keep the ordinary SCC series $\mathcal S(z,w;y)$ of the
scalar proof. Define
\[
 \mathcal S^\perp(z,w;y)
       =\sum_{r\ge1}y^r\mathcal S^\perp_r(z,w),
\]
where $\mathcal S^\perp_r$ is the ordinary EGF of contradictory
strongly connected implication digraphs of physical excess $r$.
In this series $z$ marks variables and $w$ marks clauses;
in $\mathcal S$ they mark literal vertices and arcs.
Thus, if $c^\perp_{v,m}$ is the number of contradictory
strongly connected formulas on $v$ labelled variables with
$m$ clauses,
\begin{equation}\label{eq:spm-contradictory-series}
 \mathcal S^\perp_r(z,w)
   =\sum_{v\ge1}c^\perp_{v,v+r}
                           w^{v+r}\frac{z^v}{v!}.
\end{equation}
There is no excess-zero term, as proved above.

For clarity, the unmarked series is determined by the exact
SCC enumeration. With
\[
 G(z,w)=\sum_{n\ge0}(1+w)^{\binom n2}\frac{z^n}{n!},
 \qquad
 D(z,w)=\sum_{n\ge0}(1+w)^{n(n-1)}\frac{z^n}{n!},
\]
it is
\begin{equation}\label{eq:spm-contradictory-exact}
 \mathcal S^\perp(z,w;1)
 =\frac12\mathcal S(2z,w;1)
  +\log\left(
     D(z,w)\odot\frac{D(z,w)}{G(2z,w)}\right).
\end{equation}
All expressions involving $G,D$ here are formal power series;
no positive radius of convergence is assumed for them.

Using the multipliers $I_0,D_0$ of the scalar proof, put
\begin{equation}\label{eq:spm-marked-quotient}
 \begin{gathered}
 E_*(z,w;y)=
    \exp\!\left(\mathcal S^\perp(z,w;y)
                         -\tfrac12\mathcal S(2z,w;y)\right),\\
 A_*(z,w;y)=E_*(z,w;y)\odot I_0(z,w),\qquad
 B(z,w;y)=e^{-\mathcal S(z,w;y)}\odot D_0(z,w),\\
 Q_*(z,w;y)=\frac{A_*(z,w;y)}{B(z,w;y)}.
 \end{gathered}
\end{equation}
The source decomposition underlying~\eqref{eq:critical-DPR},
with contradictory components retained in its central factor,
gives
\begin{equation}\label{eq:spm-probability-series}
 Q_*(z,w;y)=\sum_{n\ge0}
 \frac{z^n}{2^nn!(1+w)^{n(n-1)}}
              \sum_F w^{|F|}y^{R_*(F)}.
\end{equation}
Indeed, deleting an ordinary source SCC and its mirror sink
preserves every remaining SCC, and contradictory SCCs cannot
be ordinary sources or sinks. Thus both kinds of excess marker
are preserved by the same source cancellation. A contradictory
source or sink is isolated, and the set of isolated contradictory
blocks gives the factor $e^{\mathcal S^\perp}$.
In particular,
\[
 B(z,w;1)=G(z,w)^{-1},\qquad Q_*(z,w;1)=D(z/2,w).
\]

Write $\Theta=z\partial_z$, holding $w,y$ fixed.
Let $\mathcal M_{\mathrm{sp},1}$, $\mathcal V_\perp$ and
$\mathcal J_\perp$ be the series in~\eqref{eq:spm-probability-series}
with respective extra weights $\sigma(F)$, $V_\perp(F)$ and
$J_\perp(F)$. Marking one variable or one clause inside a
contradictory block gives the exact identities
\begin{align}
 \mathcal V_\perp(z,w;y)
 &=\frac{\bigl((\Theta\mathcal S^\perp(z,w;y))
                         E_*(z,w;y)\bigr)\odot I_0(z,w)}
          {B(z,w;y)},\label{eq:spm-vertex-series}\\
 \mathcal J_\perp(z,w;y)
 &=\frac{\bigl((w\partial_w\mathcal S^\perp(z,w;y))
                         E_*(z,w;y)\bigr)\odot I_0(z,w)}
          {B(z,w;y)}.\label{eq:spm-clause-series}
\end{align}
The derivative in the second formula acts only on
$\mathcal S^\perp$, with $z,y$ fixed.

The first spine moment has the exact form
\begin{equation}\label{eq:spm-first-series}
 \mathcal M_{\mathrm{sp},1}(z,w;y)
   =\frac{2\Theta A_*(z,w;y)}{B(z,w;y)}
       -\frac{A_*(z,w;y)\Theta B(z,w;y)}{B(z,w;y)^2}.
\end{equation}
With the scalar normalization
$\mathcal C_n(w)=2^nn!(1+w)^{-n(n-1)}$ and
$w=p_n(x)/(1-p_n(x))$, the exact probability extractions are
\begin{equation}\label{eq:spm-extraction}
 \begin{aligned}
 \mathbb E[\sigma(F_n(x))\mathbf1_{\{R_*=q\}}]
   &=\mathcal C_n(w)[z^ny^q]\mathcal M_{\mathrm{sp},1}(z,w;y),\\
 \mathbb E[V_\perp(F_n(x))\mathbf1_{\{R_*=q\}}]
   &=\mathcal C_n(w)[z^ny^q]\mathcal V_\perp(z,w;y).
 \end{aligned}
\end{equation}
Here are the additional terms in the source argument when
contradictions are allowed. Suppress $w,y$ in this paragraph
only, and let $\mathcal J_0$ be the inverse Hadamard multiplier
to $I_0$:
\[
 \mathcal J_0(z,w)=\sum_{n\ge0}
           2^n(1+w)^{n(n-1)}\frac{z^n}{n!}.
\]
The ordinary EGF obtained by giving each ordinary source SCC
$C$ the weight $1-s^{|C|}$ is
\[
 \operatorname{Tr}(s)=
       \bigl(Q_*(z)B(sz)\odot\mathcal J_0(z,w)\bigr)
                           e^{\mathcal S(2s^2z)/2}.
\]
The isolated ordinary mirror-pair correction is the same as
in~\eqref{eq:bbm-source-trace}. Formulas with no ordinary
source are disjoint unions of contradictory SCCs, and hence
$\operatorname{Tr}(1)=e^{\mathcal S^\perp(z)}$.
Differentiation of the spine source inversion at its marking
variable equal to one retains a unique ordinary source, or
no ordinary source. The latter case has all $2n$ literals
in the spine. Its source contribution is therefore
\[
 \Omega=-\partial_s\operatorname{Tr}(s)|_{s=1}
                              +2\Theta e^{\mathcal S^\perp(z)}.
\]
A unique ordinary source reaches its mirror: after isolated
contradictory components are removed, it is the unique source
of the condensation digraph. The one-source cancellation
therefore gives
\[
 \mathcal M_{\mathrm{sp},1}
   =\frac1B\bigl(e^{-\mathcal S(2z)/2}\Omega\odot I_0\bigr).
\]
Differentiating the displayed trace and combining its
$\mathcal S'$ term with $2\Theta e^{\mathcal S^\perp}$ yields
\[
 e^{-\mathcal S(2z)/2}\Omega
       =-(Q_*\Theta B\odot\mathcal J_0)+2\Theta E_*.
\]
Hadamard multiplication by $I_0$ proves
\eqref{eq:spm-first-series}.

At $y=1$,~\eqref{eq:spm-insertion-identity} also gives an
exact factorial-moment series. With the arguments restored,
\begin{equation}\label{eq:spm-second-series}
 \mathcal M_{\mathrm{sp},(2)}(z,w;1)
 =\frac{2\left(
  \left(\bigl((1+w)\partial_w+\Theta\bigr)
                   \mathcal S^\perp(z,w;1)\right)
                  E_*(z,w;1)\odot I_0(z,w)\right)}
         {B(z,w;1)}.
\end{equation}
The ordinary second-moment series is the sum of
$\mathcal M_{\mathrm{sp},(2)}$ and $\mathcal M_{\mathrm{sp},1}$.
Formula~\eqref{eq:spm-second-series} is unmarked in the physical
excess: inserting a clause can merge SCCs and change that
excess. For the asymptotics we instead use the genuinely
marked vertex series~\eqref{eq:spm-vertex-series}.

\paragraph{The finite kernel calculation for contradictory blocks.}
\label{spm:step-kernels}
Fix $r\ge1$ and suppress variables of occurrence type $(1,1)$
inside a contradictory component. Suppression replaces two
clauses by one, preserves $m-v=r$, and preserves strong
connectivity on the remaining literals. The remaining signed
clause multigraph has $v\le2r$ variables and $m=v+r\le3r$
clauses, since every variable has total occurrence degree at
least three. There are therefore only finitely many kernels.
Equality $m=3r$ is equivalent to $v=2r$ and degree three at
every variable; both polarities occur, with occurrence types
$(1,2)$ and $(2,1)$.

For a distinguished clause slot, subdivision into a path and
its mirror contributes
\[
 L_\perp(z,w)=\frac{w}{1-2wz}.
\]
Each new variable has two choices for the literal used on
the distinguished path. The two paths use complementary
literals of the same new variables. Distinct slots use
disjoint variable sets. The symmetry of a slot whose two
clause literals coincide is compensated by a factor $1/2$.
Repeated clause slots have their usual factorial compensation.
Forbidden unsubdivided loops and repeated clauses impose only
finitely many restrictions on empty paths; these replace
powers of $L_\perp$ by finite linear combinations of powers
with the same leading term. A coincident-literal slot must
have an internal variable, so its orientation reversal acts
freely on its admissible expansions.

Consequently there is a polynomial $P_r^\perp$ such that,
with $t=2wz$,
\begin{equation}\label{eq:spm-kernel-rational}
 \mathcal S_r^\perp(z,w)
       =w^r\frac{P_r^\perp(t)}{(1-t)^{3r}},
 \qquad c_r^\perp=P_r^\perp(1).
\end{equation}
Noncubic kernels have a pole loss of at least one.
In particular,
\begin{equation}\label{eq:spm-marked-pole}
 \Theta\mathcal S_r^\perp(z,w)
 =w^r\left(
       \frac{3r c_r^\perp}{(1-t)^{3r+1}}
                    +O((1-t)^{-3r})\right),
\end{equation}
where the remainder is a finite rational expression.

Here is an explicit convention for the computable constants
$c_r^\perp$. Use $2r$ labelled variables and their $4r$
literals, with any fixed ordering of the literals. Let
$\mathfrak H_r$ be the finite set of multiplicity arrays
$\boldsymbol m=(m_{\ell k})_{\ell\le k}$ describing multisets
of $3r$ clauses on these literals, allowing coincident literals
and complementary literals in a kernel clause. Require total
occurrence degree three at each variable, both polarities
present, and strong connectivity of the implication
multigraph. A clause $\ell\vee\ell$ contributes two
occurrences of $\ell$. Then
\begin{equation}\label{eq:spm-cubic-constants}
 c_r^\perp=
 \frac1{2^{2r}(2r)!}
 \sum_{\boldsymbol m\in\mathfrak H_r}
 \frac1{
       \displaystyle\prod_{\ell<k}m_{\ell k}!
       \prod_\ell 2^{m_{\ell\ell}}m_{\ell\ell}!}.
\end{equation}
The factorial $(2r)!$ is the variable EGF normalization;
$2^{-2r}$ comes from $z^{2r}=(t/(2w))^{2r}$.
For the compensation, distinguish all occurrence ports of
each polarity and pair them into clauses. Dividing by the
factorials of the numbers of ports leaves $m_{\ell k}!$
for parallel clauses and $2^{m_{\ell\ell}}m_{\ell\ell}!$
for clauses with coincident literals. This proves the weight
in~\eqref{eq:spm-cubic-constants} and includes the slot
orientation symmetry just described. All simplicity
corrections lower the pole order and do not change this sum.
For example, at $r=1$ there are four cubic arrays: two
coincident-literal clauses on distinct variables and the
clause joining their opposite literals. Each contributes
$1/32$, so
\begin{equation}\label{eq:spm-first-constant}
 c_1^\perp=\frac18.
\end{equation}

\paragraph{Explicit Airy prescriptions.}
\label{spm:step-Airy}
Retain the ordinary cubic constants $s_r$ from the scalar
proof. Using a formal variable $\xi$, define
\begin{equation}\label{eq:spm-decoration-constants}
 \begin{aligned}
 \alpha_j&=[\xi^j]\exp\!\left(
       \sum_{r\ge1}(c_r^\perp-s_r/2)\xi^r\right),\\
 b_j&=[\xi^j]\exp\!\left(-\sum_{r\ge1}s_r\xi^r\right),\\
 d_j^\perp&=[\xi^j]\left[
       \left(\sum_{r\ge1}3r c_r^\perp\xi^r\right)
       \exp\!\left(
          \sum_{r\ge1}(c_r^\perp-s_r/2)\xi^r\right)
                     \right].
 \end{aligned}
\end{equation}
The $b_j$ are exactly the scalar denominator coefficients.
In particular, $\alpha_0=b_0=1$, $d_0^\perp=0$,
$\alpha_1=-1/8$ and $d_1^\perp=3/8$.

For the generalized Airy functions already defined in
\eqref{cw:generalized-Airy}, set
\begin{equation}\label{eq:spm-Airy-series}
 \begin{aligned}
 \mathcal N_*(\zeta,y)
   &=\sum_{j\ge0}4^{-j}\alpha_j
       \mathcal A_{1/2-3j}(2^{-2/3}\zeta)y^j,\\
 \mathcal D(\zeta,y)
   &=\sum_{j\ge0}2^{-j}b_j
       \mathcal A_{1-3j}(\zeta)y^j,\\
 \mathcal P_\perp(\zeta,y)
   &=2^{-1/3}\sum_{j\ge0}4^{-j}d_j^\perp
       \mathcal A_{-1/2-3j}(2^{-2/3}\zeta)y^j.
 \end{aligned}
\end{equation}
These are formal series in $y$; every fixed coefficient
requires only finitely many terms. Define
\begin{equation}\label{eq:spm-Airy-integrands}
 \begin{aligned}
 \mathcal V_{\mathrm{sp},q}(\zeta)
 &=-2[y^q]\left(
       \frac{2\partial_\zeta\mathcal N_*(\zeta,y)}
            {\mathcal D(\zeta,y)}
       -\frac{\mathcal N_*(\zeta,y)
                          \partial_\zeta\mathcal D(\zeta,y)}
              {\mathcal D(\zeta,y)^2}\right),\\
 \mathcal W_{\perp,q}(\zeta)
 &=[y^q]\frac{\mathcal P_\perp(\zeta,y)}
                   {\mathcal D(\zeta,y)}.
 \end{aligned}
\end{equation}
All derivatives include the displayed scaling of the Airy
argument. Formal division is possible wherever
$\mathcal D(\zeta,0)=\mathcal A_1(\zeta)\ne0$.
The required profiles are
\begin{equation}\label{eq:spm-Airy-integrals}
 \begin{aligned}
 \mu_{\mathrm{sp},q}(x)
   &=\frac{2^{-1/6}\sqrt\pi\,e^{-x^3/6}}{2\pi}
     \int_{\mathbb R}e^{-i2^{-2/3}x\theta}
        \mathcal V_{\mathrm{sp},q}(-i2^{1/3}\theta)\,d\theta,\\
 \eta_q(x)
   &=\frac{2^{-1/6}\sqrt\pi\,e^{-x^3/6}}{2\pi}
     \int_{\mathbb R}e^{-i2^{-2/3}x\theta}
        \mathcal W_{\perp,q}(-i2^{1/3}\theta)\,d\theta.
 \end{aligned}
\end{equation}
In particular, $\eta_0=0$ and
$\mu_{\mathrm{sp},0}=\mu_0$, the scalar excess-zero backbone
mean contribution. The first contradictory integrand is
\[
 \mathcal W_{\perp,1}(\zeta)
  =\frac{3}{32\,2^{1/3}}
       \frac{\mathcal A_{-7/2}(2^{-2/3}\zeta)}
            {\mathcal A_1(\zeta)}.
\]

We now justify both transfers and their normalizations.
Let $a=\log(1+w)$, with $w=p_n(x)/(1-p_n(x))$.
For fixed total excess $q$,~\eqref{eq:spm-kernel-rational}
and the ordinary kernel expansion give a finite canonical
expansion of $[y^q]A_*$ and $[y^q]B$.
Its leading numerator decoration is $\alpha_q$; its
denominator decoration is the unchanged $b_q$.
The base factors are still $e^{-\mathcal S_0(2z,w)/2}$
and $e^{-\mathcal S_0(z,w)}$.
Thus the Gaussian--Hadamard scales remain $2a$ and $a$,
respectively. Lemma~\ref{cw:local-lemma} gives the first two
lines of~\eqref{eq:spm-Airy-series}, exactly as in
\eqref{cw:Airy-replacements}.

For the first moment, apply the exact recurrence
\eqref{eq:bbm-Psi-derivative} to~\eqref{eq:spm-first-series}.
The recentered operators are
\[
 L_N=\Theta+(2a)^{-1}-c_N,\qquad
 L_D=\Theta+a^{-1}-c_D,\qquad c_D=2c_N.
\]
The phase derivatives cancel in $2L_NA_*/B-A_*L_DB/B^2$.
After division by $n^{2/3}$ both recentered derivatives act
to leading order as $-2\partial_\zeta$.
This is precisely the computation in
\eqref{eq:bbm-recentered}--\eqref{eq:bbm-mean-envelope};
only the finite numerator coefficients $\alpha_j$ change.
It gives $\mathcal V_{\mathrm{sp},q}$.

For the variable mark,~\eqref{eq:spm-marked-pole} raises
the numerator pole order by one and introduces $d_j^\perp$.
The local integral therefore changes its Airy index from
$1/2-3j$ to $-1/2-3j$. Relative to the scalar numerator
prefactor this contributes $(4a)^{-1/3}$. Since $an\to1/2$,
\[
 n^{-1/3}(4a)^{-1/3}\longrightarrow2^{-1/3}.
\]
This explains the full prefactor of $\mathcal P_\perp$;
the quotient extraction gives $\mathcal W_{\perp,q}$.

For completeness, these local replacements also satisfy the
global estimates needed for coefficient extraction. The
finite canonical expansions just used contain the same
Gaussian phase as the scalar calculation. The vertex mark
lowers an algebraic exponent by one; the exact derivative
recurrence for the spine mean adds only exponent shifts by
$\pm1$. On the intermediate arc these changes contribute
fixed powers of the saddle distance. After the respective
normalizations $n^{-1/3}$ and $n^{-2/3}$, the mixed quotients
are bounded by
\begin{equation}\label{eq:spm-Airy-envelope}
 C_{q,A}(1+|\theta|)^{K_{q,A}}
                         e^{-c_{q,A}|\theta|^{3/2}}.
\end{equation}
This is~\eqref{cw:envelope} for the finitely many shifted
exponents. The denominator remains a power of the zero-free
$B_0$ from Lemma~\ref{cw:zero-free}; its limiting factor is
$\mathcal A_1$, which has no zero on the imaginary axis.
On the far arc the shifts contribute only fixed powers of
$a^{-1}$ and preserve the scalar exponential loss.
Every positive pole loss still contributes an additional
$a^{1/3}$ or a higher power after normalization.

The local expansion is uniform on $|\theta|\le M$ and
$|x|\le A$. The tail of~\eqref{eq:spm-Airy-envelope} tends
to zero as $M\to\infty$, uniformly in $n,x$, and the far
arc tends to zero exponentially. First taking $n\to\infty$,
then $M\to\infty$, and using~\eqref{cw:normalization-limits}
proves~\eqref{eq:spm-fixed-first} and
\eqref{eq:spm-fixed-contradictory} with the integrals in
\eqref{eq:spm-Airy-integrals}. The same bounds prove their
absolute convergence and continuity in $x$. Nonnegativity
follows from the finite-size expectations.

\paragraph{Summation and the second-moment limit.}
\label{spm:step-summation}
The constants in the analytic estimates depend on $q$.
To sum over $q$, use the positive finite-size weights.
By~\eqref{eq:spm-uniform-moments} and
\eqref{eq:spm-excess-tail}, Cauchy--Schwarz gives
\[
 \sup_{|x|\le A}\mathbb E\!\left[
   n^{-2/3}\sigma(F_n(x))\mathbf1_{\{R_*>Q\}}\right]
                 \le C_Ae^{-c_AQ/2}.
\]
The same argument, using $V_\perp\le b_C$ and the second
moment in Lemma~\ref{lem:spm-core-size}, gives
\[
 \sup_{|x|\le A}\mathbb E\!\left[
   n^{-1/3}V_\perp(F_n(x))\mathbf1_{\{R_*>Q\}}\right]
                 \le C_Ae^{-c_AQ/2}.
\]
Finite truncation followed by $Q\to\infty$ proves
\eqref{eq:spm-profile-series},~\eqref{eq:spm-series-tail},
the first spine-moment limit, and
\eqref{eq:spm-contradictory-limit}, all locally uniformly.
It also proves continuity of the summed profiles.
This completes assertion~(\ref{it:spm-strata}) of
Theorem~\ref{thm:spine-two-moments-refined}.

Equations~\eqref{eq:spm-internal-excess} and
\eqref{eq:spm-excess-tail} imply
\[
 \sup_{|x|\le A}
  \mathbb E[J_\perp(F_n(x))-V_\perp(F_n(x))]\le C_A.
\]
Thus~\eqref{eq:spm-clause-limit} has the same limit $\eta$.
Now~\eqref{eq:spm-insertion-identity} gives
\begin{align*}
 n^{-4/3}\mathbb E[\sigma(F_n(x))^2]
  ={}&n^{-4/3}\mathbb E[\sigma(F_n(x))]
      +2n^{-4/3}\mathbb E[V_\perp(F_n(x))]\\
     &+\frac{2}{np_n(x)}\,
                     n^{-1/3}\mathbb E[J_\perp(F_n(x))]
       \longrightarrow4\eta(x).
\end{align*}
The first two terms tend to zero locally uniformly by the
bounds already proved, while $2/(np_n(x))\to4$.
The ordinary and factorial second moments have the same
limit because their difference is the first moment.
This proves assertion~(\ref{it:spm-moments}) of
Theorem~\ref{thm:spine-two-moments-refined}.

\paragraph{Variance and conditioning on unsatisfiability.}
\label{spm:step-conditioning}
Subtracting the square of the first moment gives
\eqref{eq:spm-variance}. On satisfiable formulas
$\sigma=b$, so the zero-extended backbone satisfies
\[
 \mathbb E[\sigma(F_n)\mathbf1_{\{F_n\notin\SAT\}}]
       =\mathbb E[\sigma(F_n)]-\mathbb E[b(F_n)],
\]
and the identical subtraction holds for squares.
By Theorem~\ref{thm:backbone-two-moments-refined}, the two
normalized backbone contributions tend to $\mu$ and
$-4f'$. Since the scalar theorem gives $0<f(x)<1$, both
$f$ and $1-f$ are bounded away from zero on every compact
interval. Division by $1-\mathbb P(F_n(x)\in\SAT)$ proves
\eqref{eq:spm-unsat-first} and~\eqref{eq:spm-unsat-second},
locally uniformly. This proves assertion~(\ref{it:spm-conditional})
of Theorem~\ref{thm:spine-two-moments-refined}.

\paragraph{The fixed-size model.}
\label{spm:step-fixed}
Use one uniform ordering of all $2n(n-1)$ legal clauses.
For a fixed $\Delta>0$, the binomial clause counts at
$p_n(x-\Delta)$ and $p_n(x+\Delta)$ bracket
$\lfloor n+xn^{2/3}\rfloor$ except on an event of probability
at most $C_Ae^{-c_\Delta n^{1/3}}$, uniformly on $|x|\le A$.
This follows from the Chernoff bound: their means differ from
the target by $\Delta n^{2/3}+O_A(1)$ and their variances
are $O_A(n)$.

The three statistics $\sigma,V_\perp,J_\perp$ are
nondecreasing when clauses are added. For $J_\perp$, an
internal clause remains internal to a contradictory component
when that component grows or merges. On the bracketing event,
each statistic, and each positive power of it, is therefore
sandwiched between its values at the two Bernoulli endpoints.
The deterministic bounds
\[
 \sigma\le2n,\qquad V_\perp\le n,\qquad
 J_\perp\le2n(n-1)
\]
make the contribution of the exceptional event vanish under
all the normalizations used here. Applying the Bernoulli
moment limits first, and then letting $\Delta\downarrow0$,
proves the fixed-size first and second spine-moment limits
and the first moments of $V_\perp,J_\perp$.
Continuity of their profiles makes this argument uniform
on compact $x$-intervals. The factorial and variance limits
follow algebraically. Finally, the fixed-size scalar and
backbone limits give the same SAT/UNSAT subtraction and
division as above. This proves assertion~(\ref{it:spm-fixed})
of Theorem~\ref{thm:spine-two-moments-refined}.

Assertions~(\ref{it:spm-strata})--(\ref{it:spm-fixed}) of
Theorem~\ref{thm:spine-two-moments-refined} prove
Theorem~\ref{thm:spine-two-moments}.

\subsection{Proof of Theorem~\ref{thm:joint-kernel-law}: joint kernel law}
\label{proof:joint-kernel-law}

We prove a stronger form of the kernel convergence announced in
Theorem~\ref{thm:joint-kernel-law}, including locally uniform
convergence in total variation and convergence of mixed moments.
The analytic inputs are the fixed-excess contour estimates used
in Theorem~\ref{thm:critical-refined} and the finite-size
exponential bound~\eqref{eq:critical-finite-EM}.
We first state the refinement, then give the exact marked
enumeration and its Airy limit.

Recall that $\mathfrak K$ is the set of cubic kernel types,
identified up to directed isomorphism and reversal of all arcs.
For a satisfiable formula $F$ and $K\in\mathfrak K$, let $N_K(F)$
count the unordered mirror pairs of complex SCCs whose kernels
have type $K$, each pair being counted once.
Let $\mathcal M$ be the set of finite configurations of these
kernel types. A configuration $\boldsymbol m=(m_K)_{K\in\mathfrak K}$
specifies, for each type $K$, the number $m_K$ of unordered
mirror pairs having that type. More explicitly,
\begin{equation}\label{kl:configuration-space}
 \mathcal M=
 \left\{\boldsymbol m=(m_K)_{K\in\mathfrak K}:
   m_K\in\mathbb Z_{\ge0},\quad
   m_K=0\text{ for all but finitely many }K\right\}.
\end{equation}
The zero vector is the empty configuration. For a finite formula,
vanishing of all the counts $N_K(F)$ excludes complex SCCs
with cubic kernels, but does not exclude those with noncubic
kernels.

Recall that $r(K)=e(K)-v(K)$ is the excess of a kernel type $K$.
For a configuration in~\eqref{kl:configuration-space}, define
its total excess and the corresponding fixed-excess classes by
\begin{align}
 r(\boldsymbol m)
 &=\sum_{K\in\mathfrak K}r(K)m_K,
 \label{kl:configuration-excess}\\
 \mathcal M_q
 &=\{\boldsymbol m\in\mathcal M:r(\boldsymbol m)=q\},
 \qquad q\ge0.
 \label{kl:configuration-strata}
\end{align}
Each set $\mathcal M_q$ in~\eqref{kl:configuration-strata}
is finite. Indeed, every kernel type has positive integer
excess, only types with $r(K)\le q$ can occur, there are
finitely many such types, and~\eqref{kl:configuration-excess}
implies $\sum_Km_K\le q$. In particular,
$\mathcal M_0=\{\boldsymbol 0\}$.
Thus $\mathcal M=\bigcup_{q\ge0}\mathcal M_q$ is countable;
we equip it with the discrete $\sigma$-algebra.

Let $\boldsymbol u=(u_K)_{K\in\mathfrak K}$ be a family of
complex variables, where $u_K$ records the number of mirror
pairs of type $K$. Associate with each configuration its monomial
\begin{equation}\label{kl:configuration-monomial}
 \boldsymbol u^{\boldsymbol m}
 =\prod_{\substack{K\in\mathfrak K\\m_K>0}}u_K^{m_K}.
\end{equation}
The finite-support condition in~\eqref{kl:configuration-space}
makes this product finite. The empty product equals one.

Throughout this subsection, use the independent-clause model
\begin{equation}\label{kl:critical-model}
 F_n=F(n,p_n(x)),
 \qquad
 p_n(x)=\frac{1+xn^{-1/3}}{2n}.
\end{equation}
For a satisfiable formula $F$, define its cubic kernel
configuration by
\begin{equation}\label{kl:kernel-count-vector}
 \boldsymbol N(F)=(N_K(F))_{K\in\mathfrak K}\in\mathcal M.
\end{equation}
On $\{F_n\in\SAT\}$, put
$\boldsymbol N_n=\boldsymbol N(F_n)$ and $R=R(F_n)$,
where $R(F_n)$ is the physical excess.
Let
\begin{equation}\label{kl:cubic-event}
 G_n=\{\text{every complex SCC of }F_n
                  \text{ has a cubic kernel}\}.
\end{equation}
By~\eqref{kl:configuration-excess} and
\eqref{kl:kernel-count-vector}, on $\{F_n\in\SAT\}$ we have
\begin{equation}\label{kl:excess-comparison}
 r(\boldsymbol N_n)\le R,
 \qquad
 r(\boldsymbol N_n)=R\quad\text{if }G_n\text{ occurs}.
\end{equation}
The inequality allows for complex pairs with noncubic kernels,
which are not counted by the coordinates of $\boldsymbol N_n$.

We now specify the probabilistic meaning of the marked
polynomials $\pi_q(x;\boldsymbol u)$ appearing in the theorem.
For $\boldsymbol m\in\mathcal M$, write
\begin{equation}\label{kl:configuration-limit}
 \pi_{\boldsymbol m}(x)
 =
 \lim_{n\to\infty}
 \mathbb P\!\left(
   F_n\in\SAT,\ \boldsymbol N(F_n)=\boldsymbol m
 \right).
\end{equation}
The event in~\eqref{kl:configuration-limit} consists of
satisfiable formulas whose cubic kernel configuration is
$\boldsymbol m$; no value of $\boldsymbol N(F_n)$ outside
$\SAT$ is needed. The existence of these limits is part of
the theorem below.

Using the classes~\eqref{kl:configuration-strata} and the
monomials~\eqref{kl:configuration-monomial}, define
\begin{equation}\label{kl:marked-stratum-polynomial}
 \pi_q(x;\boldsymbol u)
 =
 \sum_{\boldsymbol m\in\mathcal M_q}
   \pi_{\boldsymbol m}(x)\,\boldsymbol u^{\boldsymbol m},
 \qquad q\ge0.
\end{equation}
Since $\mathcal M_q$ is finite, this is a polynomial involving
only finitely many variables $u_K$, with nonnegative coefficients.
The theorem also establishes the specialization identity
\begin{equation}\label{kl:unmarked-specialization}
 \pi_q(x;\boldsymbol 1)
 =
 \sum_{\boldsymbol m\in\mathcal M_q}\pi_{\boldsymbol m}(x)
 =
 \pi_q(x).
\end{equation}
Here $\boldsymbol 1$ means that every variable $u_K$ is set
to one, and $\pi_q(x)$ is the unmarked fixed-excess limit
from Theorem~\ref{thm:critical-refined}.
The identity~\eqref{kl:unmarked-specialization} uses the
asymptotic disappearance, conditional on satisfiability,
of noncubic complex kernels: by~\eqref{kl:excess-comparison},
the cubic configuration excess then agrees with the physical
excess.

The proof below constructs the polynomials
in~\eqref{kl:marked-stratum-polynomial} explicitly through
the marked Airy representation.
Their coefficients~\eqref{kl:configuration-limit} are
limits of unconditional joint probabilities. Since $f(x)>0$, the
corresponding limiting conditional probabilities are
\begin{equation}\label{kl:conditional-configuration-law}
 \lim_{n\to\infty}
 \mathbb P\!\left(
   \boldsymbol N(F_n)=\boldsymbol m
   \,\middle|\,F_n\in\SAT
 \right)
 =
 \frac{\pi_{\boldsymbol m}(x)}{f(x)}.
\end{equation}

\begin{theorem}[Refined joint kernel law]
\label{thm:joint-kernel-refined}
The limits in~\eqref{kl:configuration-limit} exist locally
uniformly in $x$. They define continuous nonnegative functions
$\pi_{\boldsymbol m}(x)$, indexed by
$\boldsymbol m\in\mathcal M$, such that
\begin{equation}\label{kl:marked-strata}
 \pi_q(x;\boldsymbol u)
   =\sum_{\boldsymbol m\in\mathcal M_q}
      \pi_{\boldsymbol m}(x)\boldsymbol u^{\boldsymbol m},
 \qquad
 \pi_q(x;\boldsymbol 1)=\pi_q(x).
\end{equation}
For every $x\in\mathbb R$, the probabilities
\[
 \nu_x(\boldsymbol m)
    =\frac{\pi_{\boldsymbol m}(x)}{f(x)},
 \qquad \boldsymbol m\in\mathcal M,
\]
define a random configuration
$\boldsymbol{\mathsf N}_x=(\mathsf N_{x,K})_{K\in\mathfrak K}$.
For every $A>0$, there are constants $\rho_A>1$, $C_A<\infty$
and $n_A$ with the following properties.

\begin{enumerate}[label=(\roman*),ref=\roman*]
\item\label{it:kernel-cubic}
For every $1\le\eta<\rho_A$,
\begin{equation}\label{kl:noncubic-weighted}
 \sup_{|x|\le A}
 \mathbb E\!\left[
   \eta^R\mathbf 1_{G_n^{\mathrm c}}
   \,\middle|\,F_n\in\SAT
 \right]\longrightarrow0.
\end{equation}
In particular, conditional on satisfiability, all complex
SCCs have cubic kernels with probability tending to one,
locally uniformly in $x$.

\item\label{it:kernel-joint}
Writing
\[
 \nu_{n,x}(\boldsymbol m)
   =\mathbb P(\boldsymbol N_n=\boldsymbol m
                \mid F_n\in\SAT),
\]
we have, for every $1\le\eta<\rho_A$,
\begin{equation}\label{kl:weighted-tv}
 \sup_{|x|\le A}
 \sum_{\boldsymbol m\in\mathcal M}
   \eta^{r(\boldsymbol m)}
   \left|\nu_{n,x}(\boldsymbol m)-\nu_x(\boldsymbol m)\right|
 \longrightarrow0.
\end{equation}
At $\eta=1$ this is convergence in total variation.
The limiting probability generating function is
\begin{equation}\label{kl:refined-pgf}
 \mathbb E\!\left[
   \prod_{K\in\mathfrak K}u_K^{\mathsf N_{x,K}}
 \right]
  =\frac1{f(x)}\sum_{q\ge0}\pi_q(x;\boldsymbol u).
\end{equation}
Each polynomial in this series is given by the finite Airy
prescription~\eqref{eq:kernel-marked-weights}--\eqref{kl:airy-coefficient}
below. For every $1\le\eta<\rho_A$, the series converges
absolutely and uniformly on
\[
 |x|\le A,\qquad |u_K|\le\eta^{r(K)}\quad(K\in\mathfrak K).
\]
The conditional probability generating functions of
$\boldsymbol N_n$ converge uniformly to~\eqref{kl:refined-pgf}
on the same set.

\item\label{it:kernel-moments}
The finite and limiting laws satisfy
\begin{equation}\label{kl:conditional-em}
 \sup_{\substack{n\ge n_A\\|x|\le A}}
   \mathbb E[\rho_A^R\mid F_n\in\SAT]\le C_A,
 \qquad
 \sup_{|x|\le A}
   \mathbb E[\rho_A^{r(\boldsymbol{\mathsf N}_x)}]\le C_A.
\end{equation}
For any finite collection $K_1,\ldots,K_\ell\in\mathfrak K$
and nonnegative integers $d_1,\ldots,d_\ell$,
\begin{equation}\label{kl:mixed-moments}
 \mathbb E\!\left[
   \prod_{i=1}^{\ell}N_{K_i}(F_n)^{d_i}
   \,\middle|\, F_n\in\SAT
 \right]
 \longrightarrow
 \mathbb E\!\left[
   \prod_{i=1}^{\ell}\mathsf N_{x,K_i}^{d_i}
 \right],
\end{equation}
locally uniformly in $x$.
The same holds for mixed factorial moments, with each power
$z^d$ replaced by $(z)_d=z(z-1)\cdots(z-d+1)$ and $(z)_0=1$.
\end{enumerate}
\end{theorem}

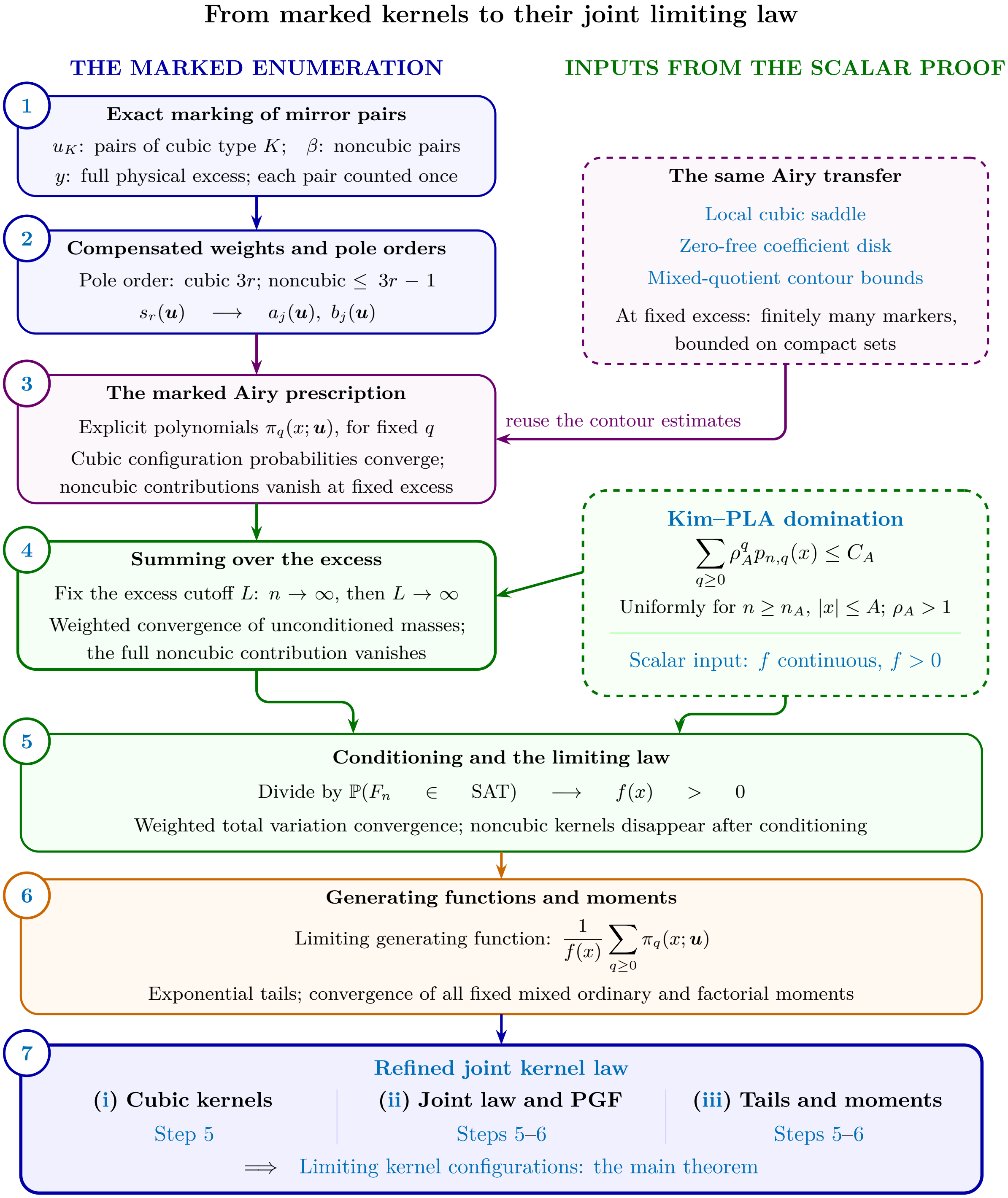
\begin{figure*}[!htbp]
\centering
\begingroup
\tikzset{
 klmap/card/.style={draw=blue!65!black,fill=blue!4,
   rounded corners=3mm,line width=1pt,align=center,
   inner sep=5pt,outer sep=0pt,font=\fontsize{9}{11}\selectfont},
 klmap/analytic/.style={klmap/card,draw=violet!85!black,fill=violet!3},
 klmap/prob/.style={klmap/card,draw=green!45!black,fill=green!4},
 klmap/end/.style={klmap/card,draw=orange!80!black,fill=orange!5},
 klmap/badge/.style={cwex/lit,fill=white,minimum size=7.5mm,
   inner sep=0pt,font=\small\bfseries,line width=1.2pt},
 klmap/link/.style={cwex/arrow,draw=blue!65!black,
   -{Stealth[length=2.5mm,width=1.8mm]},rounded corners=2mm},
 klmap/note/.style={cwex/tag,font=\footnotesize,
   fill=white,inner sep=2pt},
 klmap/title/.style={align=center,font=\small\bfseries}
}
\resizebox{.96\linewidth}{!}{%
\begin{tikzpicture}[x=1cm,y=1cm]
 \node[font=\large\bfseries,align=center] at (8.2,1.40)
   {From marked kernels to their joint limiting law};
 \node[klmap/title,text=blue!65!black] at (4.15,.55)
   {THE MARKED ENUMERATION};
 \node[klmap/title,text=green!45!black] at (12.90,.55)
   {INPUTS FROM THE SCALAR PROOF};

 \node[klmap/card,text width=7.1cm,minimum width=7.9cm,
   minimum height=1.60cm] (s1) at (4.15,-.75)
   {\textbf{Exact marking of mirror pairs}\\[4pt]
    $u_K$: pairs of cubic type $K$;\quad
    $\beta$: noncubic pairs\\[3pt]
    $y$: full physical excess; each pair counted once};
 \node[klmap/badge] at (.35,-.08)
   {\hyperref[kl:step-marking]{1}};

 \node[klmap/card,text width=7.1cm,minimum width=7.9cm,
   minimum height=1.70cm] (s2) at (4.15,-3.00)
   {\textbf{Compensated weights and pole orders}\\[4pt]
    Pole order: cubic $3r$; noncubic $\le3r-1$\\[4pt]
    $s_r(\boldsymbol u)\ \longrightarrow\
       a_j(\boldsymbol u),\ b_j(\boldsymbol u)$};
 \node[klmap/badge] at (.35,-2.28)
   {\hyperref[kl:step-weights]{2}};
 \draw[klmap/link] (s1.south)--(s2.north);

 \node[klmap/analytic,dashed,text width=5.85cm,minimum width=6.70cm,
   minimum height=3.10cm] (analytic) at (12.90,-2.65)
   {\textbf{The same Airy transfer}\\[7pt]
    \hyperref[cw:step-local-airy]{Local cubic saddle}\\[4pt]
    \hyperref[cw:step-zero-free]{Zero-free coefficient disk}\\[4pt]
    \hyperref[cw:step-contour-domination]{Mixed-quotient contour bounds}\\[7pt]
    At fixed excess: finitely many markers,\\[2pt]
    bounded on compact sets};

 \node[klmap/analytic,text width=7.1cm,minimum width=7.9cm,
   minimum height=2.10cm] (s3) at (4.15,-5.60)
   {\textbf{The marked Airy prescription}\\[5pt]
    Explicit polynomials $\pi_q(x;\boldsymbol u)$, for fixed $q$\\[4pt]
    Cubic configuration probabilities converge;\\[2pt]
    noncubic contributions vanish at fixed excess};
 \node[klmap/badge,draw=violet!85!black] at (.35,-4.68)
   {\hyperref[kl:step-airy]{3}};
 \draw[klmap/link,draw=violet!85!black] (s2.south)--(s3.north);
 \draw[klmap/link,draw=violet!85!black] (analytic.south)
   --(12.90,-5.60)--(s3.east);
 \node[klmap/note,text=violet!85!black] at (10.22,-5.28)
   {reuse the contour estimates};

 \node[cwex/box,fill=green!3,minimum width=6.70cm,
   minimum height=3.40cm,outer sep=0pt] (prob) at (12.90,-8.15) {};
 \node[klmap/title,text=green!45!black] at (12.90,-6.91)
   {\hyperref[cw:excess-domination]{Kim--PLA domination}};
 \node[cwex/tag,font=\small] at (12.90,-7.65)
   {$\displaystyle\sum_{q\ge0}\rho_A^q p_{n,q}(x)\le C_A$};
 \node[cwex/tag,font=\footnotesize] at (12.90,-8.40)
   {Uniformly for $n\ge n_A$, $|x|\le A$; $\rho_A>1$};
 \draw[green!25,line width=.7pt] (10.00,-8.81)--(15.80,-8.81);
 \node[cwex/tag,font=\small] at (12.90,-9.28)
   {\hyperref[cw:step-right-tail]{Scalar input: $f$ continuous, $f>0$}};

 \node[klmap/prob,text width=7.1cm,minimum width=7.9cm,
   minimum height=2.10cm,line width=1.3pt] (s4) at (4.15,-8.35)
   {\textbf{Summing over the excess}\\[5pt]
    Fix the excess cutoff $L$: $n\to\infty$, then $L\to\infty$\\[4pt]
    Weighted convergence of unconditioned masses;\\[2pt]
    the full noncubic contribution vanishes};
 \node[klmap/badge,draw=green!45!black] at (.35,-7.43)
   {\hyperref[kl:step-summation]{4}};
 \draw[klmap/link,draw=green!45!black] (s3.south)--(s4.north);
 \draw[klmap/link,draw=green!45!black]
   ([yshift=.35cm]prob.west)--([yshift=.15cm]s4.east);

 \node[klmap/prob,text width=14.65cm,minimum width=15.90cm,
   minimum height=1.95cm] (s5) at (8.20,-11.45)
   {\textbf{Conditioning and the limiting law}\\[5pt]
    Divide by $\mathbb P(F_n\in\mathrm{SAT})\longrightarrow f(x)>0$\\[5pt]
    Weighted total variation convergence;
    noncubic kernels disappear after conditioning};
 \node[klmap/badge,draw=green!45!black] at (.35,-10.60)
   {\hyperref[kl:step-conditioning]{5}};
 \draw[klmap/link,draw=green!45!black] (s4.south)
   --(4.15,-9.95)--(5.75,-9.95)--([xshift=-2.45cm]s5.north);
 \draw[klmap/link,draw=green!45!black] (prob.south)
   --(12.90,-10.15)--(11.15,-10.15)--([xshift=2.95cm]s5.north);

 \node[klmap/end,text width=14.65cm,minimum width=15.90cm,
   minimum height=1.95cm] (s6) at (8.20,-14.00)
   {\textbf{Generating functions and moments}\\[5pt]
    Limiting generating function:
    $\displaystyle\frac{1}{f(x)}\sum_{q\ge0}\pi_q(x;\boldsymbol u)$\\[5pt]
    Exponential tails; convergence of all fixed mixed ordinary and factorial moments};
 \node[klmap/badge,draw=orange!80!black] at (.35,-13.15)
   {\hyperref[kl:step-moments]{6}};
 \draw[klmap/link,draw=orange!80!black] (s5.south)--(s6.north);

 \node[klmap/card,fill=blue!6,line width=1.5pt,
   minimum width=15.90cm,minimum height=2.45cm] (s7) at (8.20,-16.85) {};
 \node[klmap/badge] at (.35,-15.76)
   {\hyperref[kl:step-deduction]{7}};
 \draw[klmap/link] (s6.south)--(s7.north);
 \node[klmap/title] at (8.20,-16.03)
   {\hyperref[thm:joint-kernel-refined]{Refined joint kernel law}};
 \node[cwex/tag,font=\small,text width=4.5cm] at (2.95,-16.83)
   {\textbf{(\ref{it:kernel-cubic}) Cubic kernels}\\[4pt]
    \hyperref[kl:step-conditioning]{Step 5}};
 \node[cwex/tag,font=\small,text width=5.1cm] at (8.20,-16.83)
   {\textbf{(\ref{it:kernel-joint}) Joint law and PGF}\\[4pt]
    \hyperref[kl:step-conditioning]{Steps 5}--\hyperref[kl:step-moments]{6}};
 \node[cwex/tag,font=\small,text width=4.5cm] at (13.45,-16.83)
   {\textbf{(\ref{it:kernel-moments}) Tails and moments}\\[4pt]
    \hyperref[kl:step-conditioning]{Steps 5}--\hyperref[kl:step-moments]{6}};
 \draw[blue!20] (5.48,-16.36)--(5.48,-17.27);
 \draw[blue!20] (10.92,-16.36)--(10.92,-17.27);
 \node[cwex/tag,font=\small] at (8.20,-17.66)
   {$\Longrightarrow$\quad
    \hyperref[thm:joint-kernel-law]{Limiting kernel configurations: the main theorem}};
\end{tikzpicture}%
}
\endgroup
\caption[Proof roadmap for the joint kernel law]{Proof of the joint kernel law. The numbered nodes link to the
seven steps; the dashed boxes contain inputs already established in
the scalar proof. Noncubic kernels are retained in the exact enumeration.
Their loss of pole order makes their contribution vanish at fixed excess
in \hyperref[kl:step-airy]{Step 3}; Kim--PLA domination permits
summation in \hyperref[kl:step-summation]{Step 4}.
Strict positivity of $f$ then allows uniform conditioning on compact
intervals of $x$. The final box identifies the assertions of the
\hyperref[thm:joint-kernel-refined]{refined joint kernel law}.}
\label{kl:fig-proof-map}
\end{figure*}

Figure~\ref{kl:fig-proof-map} summarizes the seven steps and
identifies their analytic and probabilistic inputs from the scalar
proof. The first six steps prove Theorem~\ref{thm:joint-kernel-refined};
the last deduces Theorem~\ref{thm:joint-kernel-law}.
In the diagram, $\beta$ records noncubic complex mirror pairs,
$y$ records the physical excess, and $L$ is an excess cutoff.
The coefficients $s_r(\boldsymbol u)$, $a_j(\boldsymbol u)$ and
$b_j(\boldsymbol u)$ are defined in
\eqref{eq:kernel-marked-weights} and~\eqref{eq:kernel-marked-decorations}.

\begin{proof}
We retain noncubic kernels in the exact enumeration and discard
their contribution only after applying the contour estimates.

\subsubsection{Exact marking of mirror pairs.}\label{kl:step-marking}
For $K\in\mathfrak K$, let $\mathcal S_K(z,w)$ be the EGF
of ordinary simple strongly connected digraphs whose suppressed
kernel has type $K$, including both directed orientations when
they are not isomorphic.
Let $\mathcal S_{r,\mathrm{nc}}(z,w)$ be the corresponding EGF
for noncubic kernels of excess $r$.
These are disjoint subclasses of the ordinary SCC class, so
\[
 \mathcal S_r(z,w)
  =\sum_{\substack{K\in\mathfrak K\\r(K)=r}}\mathcal S_K(z,w)
     +\mathcal S_{r,\mathrm{nc}}(z,w).
\]
Introduce an auxiliary marker $\beta$ for the number of noncubic
complex mirror pairs, and set
\begin{equation}\label{kl:marked-scc}
\begin{split}
 \mathcal S(z,w;y,\boldsymbol u,\beta)
  =\mathcal S_0(z,w)
  +\sum_{r\ge1}y^r\left(
    \sum_{\substack{K\in\mathfrak K\\r(K)=r}}
       u_K\mathcal S_K(z,w)
       +\beta\mathcal S_{r,\mathrm{nc}}(z,w)\right).
\end{split}
\end{equation}
The variable $y$ still marks the full physical excess, including
the excess of noncubic pairs. All identities involving $y$ are
formal until its coefficient of a fixed degree has been extracted.

Write $J(F)$ for the number of noncubic complex mirror pairs in
a satisfiable formula. Define
\[
 H_n(x;y,\boldsymbol u,\beta)
  =\sum_{F\in\SAT}\mathbb P(F_n=F)
       y^{R(F)}\boldsymbol u^{\boldsymbol N(F)}\beta^{J(F)}.
\]
In particular, setting $\beta=0$ retains precisely the formulas
in $G_n$, whereas $\beta=1$ retains all satisfiable formulas.
The exact source identity becomes
\begin{equation}\label{kl:exact-marked-quotient}
 H_n(x;y,\boldsymbol u,\beta)
 =\mathcal C_n(w)[z^n]
 \frac{
   e^{-\mathcal S(2z,w;y,\boldsymbol u,\beta)/2}\od I_0(z,w)}{
   e^{-\mathcal S(z,w;y,\boldsymbol u,\beta)}\od D_0(z,w)},
 \qquad
 \mathcal C_n(w)=\frac{2^nn!}{(1+w)^{n(n-1)}},
\end{equation}
where $w=p_n(x)/(1-p_n(x))$, and $D_0,I_0$ and $\od$ have
the conventions of~\eqref{cw:empty-series} and
\eqref{eq:critical-DPR}.

The extra markers in~\eqref{kl:exact-marked-quotient} are justified
by Lemma~\ref{cw:weighted-source}.
Assign to an ordinary SCC $C$ the weight $1$ when it is
noncomplex, $y^{r(C)}u_K$ when its kernel has cubic type $K$,
and $y^{r(C)}\beta$ otherwise.
This weight is invariant under reversal, because $K$ is defined
modulo reversal, and its series $\mathcal S_\varphi$ is
$\mathcal S(z,w;y,\boldsymbol u,\beta)$ of~\eqref{kl:marked-scc}.
The lemma and the Bernoulli normalization of~\eqref{eq:critical-DPR}
give~\eqref{kl:exact-marked-quotient}.
Thus the type marker, like $y^{r(C)}$, is counted once per pair.

\subsubsection{Compensated kernel weights and lower pole orders.}
\label{kl:step-weights}
For a directed kernel $H$ before identification under reversal,
use the compensation factor of~\eqref{cw:kernel-class-weight}:
\[
 \kappa(H)=\frac1{
   |\operatorname{Aut}_V(H)|\prod_{i,j}m_{ij}(H)!}.
\]
For a type $K\in\mathfrak K$, put
\begin{equation}\label{eq:kernel-marked-weights}
 \omega_K=\sum_{[H]\in K}\kappa(H),
 \qquad
 s_r(\boldsymbol u)
   =\sum_{\substack{K\in\mathfrak K\\r(K)=r}}\omega_Ku_K.
\end{equation}
The first sum runs over directed isomorphism classes: it has
one term if $H$ is isomorphic to its reversal and two otherwise.
In particular, $s_r(\boldsymbol1)=s_r$ by
\eqref{cw:sr-compensation}. Grouping the directed classes in this
way introduces no further factor of $1/2$; the unordered-pair
factor is already present in the numerator of
\eqref{kl:exact-marked-quotient}.

Put $t=wz$ in the following kernel expansions.
The exact path substitutions and simplicity corrections
of~\eqref{cw:path-series} and~\eqref{cw:simple-path-factors}
apply separately to each directed kernel.
A kernel of excess $r$ with $e$ arcs contributes $w^r$ times
a rational function of $t$ with pole order at most $e$.
The bounds~\eqref{cw:kernel-bounds} give $e\le3r$, with equality
precisely for cubic kernels.
Consequently there are polynomials $P_K$ and $P_{r,\mathrm{nc}}$
such that
\begin{equation}\label{kl:individual-poles}
 \mathcal S_K(z,w)
   =\frac{w^{r(K)}P_K(t)}{(1-t)^{3r(K)}},
 \quad P_K(1)=\omega_K,
 \qquad
 \mathcal S_{r,\mathrm{nc}}(z,w)
   =\frac{w^rP_{r,\mathrm{nc}}(t)}{(1-t)^{3r-1}}.
\end{equation}
The identity $P_K(1)=\omega_K$ follows because each unrestricted
path has leading coefficient one at its pole and the simplicity
corrections leave this coefficient unchanged.
In particular, the highest-pole coefficient of the marked
excess-$r$ block is $s_r(\boldsymbol u)$, independently of $\beta$.

Using a formal variable $\xi$, define
\begin{equation}\label{eq:kernel-marked-decorations}
\begin{aligned}
 a_j(\boldsymbol u)
   &=[\xi^j]\exp\!\left(-\frac12
                   \sum_{r\ge1}s_r(\boldsymbol u)\xi^r\right),\\
 b_j(\boldsymbol u)
   &=[\xi^j]\exp\!\left(-
                   \sum_{r\ge1}s_r(\boldsymbol u)\xi^r\right).
\end{aligned}
\end{equation}
These finite polynomials satisfy $a_0=b_0=1$ and
\[
 ja_j(\boldsymbol u)
   =-\frac12\sum_{r=1}^j r s_r(\boldsymbol u)a_{j-r}(\boldsymbol u),
 \qquad
 jb_j(\boldsymbol u)
   =-\sum_{r=1}^j r s_r(\boldsymbol u)b_{j-r}(\boldsymbol u).
\]

For precision, define the two decorated coefficients with their
different arguments by
\begin{equation}\label{kl:marked-ab-exact}
\begin{aligned}
 A_j(z,w;\boldsymbol u,\beta)
   &=\bigl([y^j]e^{-\mathcal S(2z,w;y,\boldsymbol u,\beta)/2}\bigr)
          \od I_0(z,w),\\
 B_j(z,w;\boldsymbol u,\beta)
   &=\bigl([y^j]e^{-\mathcal S(z,w;y,\boldsymbol u,\beta)}\bigr)
          \od D_0(z,w).
\end{aligned}
\end{equation}
Here every Hadamard product acts in $z$.
The coefficients $A_0(z,w)$ and $B_0(z,w)$ are unchanged by
the markers. In particular, $B_0(0,w)=1$, and the quotient
coefficients $Q_q(z,w;\boldsymbol u,\beta)$ are well defined by
\begin{equation}\label{kl:exact-recursion}
 Q_0=\frac{A_0}{B_0},\qquad
 Q_q=\frac1{B_0}\left(A_q-\sum_{j=1}^qB_jQ_{q-j}\right).
\end{equation}
Arguments in this recurrence are those of
\eqref{kl:marked-ab-exact}; no change of scale is implicit.

At fixed $q$, only kernel types of excess at most $q$ occur.
Expanding their numerator polynomials in powers of $1-t$ gives
the finite decorations of~\eqref{cw:finite-decoration}, with
coefficients that are now polynomials in $\boldsymbol u,\beta$.
Their pole losses $d$ are nonnegative.
Every term containing $\beta$ has at least one lost pole, by
\eqref{kl:individual-poles}.
Terms of total loss zero have precisely the coefficients
$a_j(\boldsymbol u)$ and $b_j(\boldsymbol u)$ above.

\subsubsection{The marked Airy prescription.}\label{kl:step-airy}
Define
\begin{equation}\label{kl:airy-replacements}
\begin{aligned}
 \mathcal N_j(\zeta;\boldsymbol u)
   &=4^{-j}a_j(\boldsymbol u)
             \mathcal A_{1/2-3j}(2^{-2/3}\zeta),\\
 \mathcal D_j(\zeta;\boldsymbol u)
   &=2^{-j}b_j(\boldsymbol u)\mathcal A_{1-3j}(\zeta).
\end{aligned}
\end{equation}
The generalized Airy functions and their branches are those of
\eqref{cw:generalized-Airy}. Wherever $\mathcal A_1(\zeta)\ne0$,
put
\begin{equation}\label{kl:airy-recursion}
\begin{aligned}
 \mathcal R_0(\zeta;\boldsymbol u)
   &=\frac{\mathcal A_{1/2}(2^{-2/3}\zeta)}
           {\mathcal A_1(\zeta)},\\
 \mathcal R_q(\zeta;\boldsymbol u)
   &=\frac{\mathcal N_q(\zeta;\boldsymbol u)
       -\sum_{j=1}^q\mathcal D_j(\zeta;\boldsymbol u)
                    \mathcal R_{q-j}(\zeta;\boldsymbol u)}
           {\mathcal A_1(\zeta)}.
\end{aligned}
\end{equation}
The polynomial needed in the theorem is
\begin{equation}\label{kl:airy-coefficient}
 \pi_q(x;\boldsymbol u)
  =\frac{2^{-1/6}\sqrt\pi\,e^{-x^3/6}}{2\pi}
     \int_{\mathbb R}e^{-i2^{-2/3}x\theta}
       \mathcal R_q(-i2^{1/3}\theta;\boldsymbol u)\,d\theta.
\end{equation}
The denominator is nonzero on this contour, as in
\eqref{cw:Airy-replacements}--\eqref{cw:Airy-recursion}.
This is a finite prescription at each $q$: enumerate the
cubic kernels of excess at most $q$, compute their compensated
weights, and apply the two finite recurrences.

We now verify both convergence and the probability interpretation
of this prescription. Set
\[
 h_{n,q}(x;\boldsymbol u,\beta)
   =[y^q]H_n(x;y,\boldsymbol u,\beta).
\]
For every fixed $q$, $A>0$ and $B\ge1$, we claim that
\begin{equation}\label{kl:fixed-excess-transfer}
 \sup_{\substack{|x|\le A,\ |\beta|\le B\\
          |u_K|\le B\ (r(K)\le q)}}
 \left|h_{n,q}(x;\boldsymbol u,\beta)
             -\pi_q(x;\boldsymbol u)\right|
 \longrightarrow0.
\end{equation}
Only finitely many markers occur in this supremum.
The bound on the markers is fixed here; it is not an estimate
uniform in $q$.

To prove the claim, expand~\eqref{kl:exact-recursion} in the
canonical finite form~\eqref{cw:canonical-quotient}.
Each summand still has one numerator-scale factor and a finite
number of denominator-scale factors. Its coefficient is a
polynomial in the bounded markers, so it is bounded uniformly
on the stated set.
All functions of $z,w$ in that summand are exactly the elementary
integrals from the scalar proof, with the same excess and pole
loss. In particular, the denominator $B_0$ is independent of
the markers, and Lemma~\ref{cw:zero-free} supplies the same
zero-free coefficient disk.

On the central arc, Lemma~\ref{cw:local-lemma} gives the
replacements~\eqref{kl:airy-replacements}, with the factors
$4^{-j}$ and $2^{-j}$ calculated in
\hyperref[cw:step-fixed-excess]{Step~8} of the scalar proof.
A total pole loss $d$ contributes an additional factor $a^{d/3}$,
where $a=\log(1+w)\asymp n^{-1}$ uniformly on $|x|\le A$.
For the noncentral arcs,~\eqref{cw:envelope} applies to each
of these finitely many terms, uniformly in the markers.
After Bernoulli normalization, the intermediate part has an
integrable bound of the form
\[
 C_{A,q,B}(1+|\theta|)^{M_q}e^{-c_q|\theta|^{3/2}},
\]
for some fixed exponent $M_q$, and the far part is exponentially
small. The additional factor $a^{d/3}$ is retained in these bounds.
First taking $n\to\infty$ on a fixed central interval and then
letting that interval increase proves
\eqref{kl:fixed-excess-transfer}, using the unchanged
normalization~\eqref{cw:normalization-limits}.
The terms with $d>0$ vanish; all remaining terms are independent
of $\beta$ and give exactly~\eqref{kl:airy-coefficient}.
The same bounds prove absolute convergence of that integral,
coefficient by coefficient, and continuity of its coefficients
in $x$.

Each $s_r(\boldsymbol u)$ has weighted degree $r$ when $u_K$
has weight $r(K)$. Hence $a_j,b_j$, and then $\mathcal R_j$,
have weighted degree $j$, by their defining recurrences.
The same holds for $\pi_q$, so its possible monomials are
indexed by the finite set $\mathcal M_q$.
For $\boldsymbol m\in\mathcal M_q$, provisionally set
\[
 \pi_{\boldsymbol m}(x)
    =[\boldsymbol u^{\boldsymbol m}]\pi_q(x;\boldsymbol u).
\]
We identify these coefficients with the limits
in~\eqref{kl:configuration-limit} after controlling all noncubic
contributions in~\S~\ref{kl:step-summation}.
Setting $\beta=0$ in the exact probability polynomial gives
\begin{equation}\label{kl:cubic-coefficient-probability}
 [\boldsymbol u^{\boldsymbol m}]
   h_{n,q}(x;\boldsymbol u,0)
  =\mathbb P(F_n\in\SAT,\ G_n,
                        \boldsymbol N_n=\boldsymbol m),
 \qquad \boldsymbol m\in\mathcal M_q.
\end{equation}
Coefficient extraction by Cauchy's formula on the finite unit
torus, together with~\eqref{kl:fixed-excess-transfer}, proves
that these probabilities converge to $\pi_{\boldsymbol m}$
locally uniformly. In particular, every
$\pi_{\boldsymbol m}$ is nonnegative.
This positivity comes from the exact probabilities, not from
the signed Airy integrands.
At $\boldsymbol u=\boldsymbol1$, the prescription reduces
term by term to the scalar prescription. Thus
\[
 \sum_{\boldsymbol m\in\mathcal M_q}
           \pi_{\boldsymbol m}(x)=\pi_q(x).
\]

The contribution of noncubic kernels at fixed excess is
\begin{equation}\label{kl:noncubic-fixed}
\begin{split}
 d_{n,q}(x)
  &:=\mathbb P(F_n\in\SAT,\ R=q,\ G_n^{\mathrm c})\\
  &=h_{n,q}(x;\boldsymbol1,1)
      -h_{n,q}(x;\boldsymbol1,0)
       \longrightarrow0,
\end{split}
\end{equation}
locally uniformly in $x$.
This difference consists entirely of terms with positive pole loss
before transfer, since the terms independent of $\beta$ cancel.

\subsubsection{Summing over the excess.}\label{kl:step-summation}
Fix $A>0$. The already proved bound~\eqref{eq:critical-finite-EM}
provides $\rho_A>1$, $C_A^{(0)}<\infty$ and $n_A$ such that
\begin{equation}\label{kl:unnormalized-em}
 \sup_{\substack{n\ge n_A\\|x|\le A}}
       \sum_{q\ge0}\rho_A^q p_{n,q}(x)\le C_A^{(0)}.
\end{equation}
We keep this $\rho_A$ fixed throughout the rest of the proof.
For $1\le\eta<\rho_A$ and every integer $L\ge0$,
\begin{equation}\label{kl:noncubic-truncation}
 \sup_{|x|\le A}\sum_{q\ge0}\eta^q d_{n,q}(x)
 \le\sum_{q=0}^{L}\eta^q
                  \sup_{|x|\le A}d_{n,q}(x)
      +C_A^{(0)}(\eta/\rho_A)^{L+1}.
\end{equation}
First let $n\to\infty$ using~\eqref{kl:noncubic-fixed}, then
$L\to\infty$. This proves that the left-hand side tends to zero.

Define the unnormalized masses on $\mathcal M$ by
\[
 \mu_{n,x}(\boldsymbol m)
   =\mathbb P(F_n\in\SAT,\boldsymbol N_n=\boldsymbol m),
 \qquad
 \mu^{\mathrm{cub}}_{n,x}(\boldsymbol m)
   =\mathbb P(F_n\in\SAT,G_n,
                         \boldsymbol N_n=\boldsymbol m).
\]
On each finite set $\mathcal M_q$, the masses
$\mu^{\mathrm{cub}}_{n,x}$ converge coefficientwise and locally
uniformly to $\pi_{\boldsymbol m}(x)$ by
\eqref{kl:cubic-coefficient-probability}.
Moreover,
\[
 \sum_{\boldsymbol m\in\mathcal M}
   \rho_A^{r(\boldsymbol m)}\mu^{\mathrm{cub}}_{n,x}(\boldsymbol m)
 \le C_A^{(0)}.
\]
Taking the limit on finitely many strata and then increasing
their number gives, by nonnegativity,
\begin{equation}\label{kl:limit-unnormalized-em}
 \sup_{|x|\le A}
 \sum_{\boldsymbol m\in\mathcal M}
       \rho_A^{r(\boldsymbol m)}\pi_{\boldsymbol m}(x)
 \le C_A^{(0)}.
\end{equation}
Thus, for every $1\le\eta<\rho_A$,
\begin{equation}\label{kl:cubic-l1-truncation}
\begin{split}
 &\sup_{|x|\le A}
  \sum_{\boldsymbol m\in\mathcal M}\eta^{r(\boldsymbol m)}
   |\mu^{\mathrm{cub}}_{n,x}(\boldsymbol m)
                         -\pi_{\boldsymbol m}(x)|\\
 &\quad\le
   \sum_{q=0}^{L}\eta^q
      \sum_{\boldsymbol m\in\mathcal M_q}
       \sup_{|x|\le A}
        |\mu^{\mathrm{cub}}_{n,x}(\boldsymbol m)
                            -\pi_{\boldsymbol m}(x)|
    +2C_A^{(0)}(\eta/\rho_A)^{L+1}.
\end{split}
\end{equation}
Again let $n\to\infty$ and then $L\to\infty$.
The difference $\mu_{n,x}-\mu^{\mathrm{cub}}_{n,x}$ is nonnegative,
and~\eqref{kl:excess-comparison} gives
\[
 \sum_{\boldsymbol m\in\mathcal M}\eta^{r(\boldsymbol m)}
   (\mu_{n,x}(\boldsymbol m)-\mu^{\mathrm{cub}}_{n,x}(\boldsymbol m))
 \le\sum_{q\ge0}\eta^q d_{n,q}(x).
\]
Combining this with~\eqref{kl:noncubic-truncation} and
\eqref{kl:cubic-l1-truncation} yields
\begin{equation}\label{kl:unnormalized-weighted-tv}
 \sup_{|x|\le A}
  \sum_{\boldsymbol m\in\mathcal M}\eta^{r(\boldsymbol m)}
   |\mu_{n,x}(\boldsymbol m)-\pi_{\boldsymbol m}(x)|
 \longrightarrow0.
\end{equation}
In particular, each mass $\mu_{n,x}(\boldsymbol m)$ converges
locally uniformly to $\pi_{\boldsymbol m}(x)$. This establishes
the limits announced in~\eqref{kl:configuration-limit} and
identifies the Airy coefficients with the probabilities used
in~\eqref{kl:marked-stratum-polynomial}.
The passage from fixed excess to all configurations is therefore
justified by Kim--PLA domination through
\eqref{kl:noncubic-truncation} and~\eqref{kl:cubic-l1-truncation}.

\subsubsection{Conditioning and the limiting law.}\label{kl:step-conditioning}
The scalar theorem gives
\[
 \sigma_n(x):=\mathbb P(F_n\in\SAT)\longrightarrow f(x)
\]
locally uniformly, with $f$ continuous and strictly positive.
Hence $f_A:=\min_{|x|\le A}f(x)>0$, and, after increasing $n_A$,
$\sigma_n(x)\ge f_A/2$ throughout this compact interval.
Also, by~\eqref{kl:marked-strata} and~\eqref{cw:f-excess-expansion},
\[
 \sum_{\boldsymbol m\in\mathcal M}\pi_{\boldsymbol m}(x)
    =\sum_{q\ge0}\pi_q(x)=f(x).
\]
The masses $\nu_x(\boldsymbol m)=\pi_{\boldsymbol m}(x)/f(x)$ therefore define a probability
measure on $\mathcal M$, and its random configuration has finite
support almost surely by the definition of $\mathcal M$.

Dividing~\eqref{kl:noncubic-truncation} by $\sigma_n(x)$ proves
\eqref{kl:noncubic-weighted}, and hence assertion
\textup{(\ref{it:kernel-cubic})} of
Theorem~\ref{thm:joint-kernel-refined}.
To condition~\eqref{kl:unnormalized-weighted-tv}, use
\begin{align*}
 &\sum_{\boldsymbol m\in\mathcal M}\eta^{r(\boldsymbol m)}
  \left|\frac{\mu_{n,x}(\boldsymbol m)}{\sigma_n(x)}
        -\frac{\pi_{\boldsymbol m}(x)}{f(x)}\right|\\
 &\quad\le\frac1{\sigma_n(x)}
   \sum_{\boldsymbol m\in\mathcal M}\eta^{r(\boldsymbol m)}
        |\mu_{n,x}(\boldsymbol m)-\pi_{\boldsymbol m}(x)|
  +\frac{|\sigma_n(x)-f(x)|}{\sigma_n(x)f(x)}
   \sum_{\boldsymbol m\in\mathcal M}\eta^{r(\boldsymbol m)}
                    \pi_{\boldsymbol m}(x).
\end{align*}
Both terms tend to zero uniformly on $|x|\le A$, by
\eqref{kl:limit-unnormalized-em} and
\eqref{kl:unnormalized-weighted-tv}.
This proves~\eqref{kl:weighted-tv}.
For the convention
$d_{\mathrm{TV}}(\mu,\nu)=\frac12\sum_{\boldsymbol m}
|\mu(\boldsymbol m)-\nu(\boldsymbol m)|$, its specialization
at $\eta=1$ gives the asserted total variation convergence.

Dividing~\eqref{kl:unnormalized-em} and
\eqref{kl:limit-unnormalized-em} by the same positive lower
bounds gives~\eqref{kl:conditional-em}, with, for instance,
$C_A=2C_A^{(0)}/f_A$.

\subsubsection{Generating functions and moments.}\label{kl:step-moments}
For $|u_K|\le\eta^{r(K)}$, every configuration satisfies
$|\boldsymbol u^{\boldsymbol m}|\le\eta^{r(\boldsymbol m)}$.
Consequently the expectation of
$\boldsymbol u^{\boldsymbol{\mathsf N}_x}$ is absolutely
summable, and grouping by $r(\boldsymbol m)=q$ proves
\eqref{kl:refined-pgf}.
The truncation after excess $L$ obeys
\begin{equation}\label{kl:pgf-tail}
 \sup_{\substack{|x|\le A\\|u_K|\le\eta^{r(K)}}}
 \frac1{f(x)}\sum_{q>L}|\pi_q(x;\boldsymbol u)|
 \le C_A(\eta/\rho_A)^{L+1}.
\end{equation}
This proves the claimed absolute and uniform convergence.
The difference of the finite and limiting conditional generating
functions is bounded by the weighted sum in
\eqref{kl:weighted-tv}, so it tends uniformly to zero on the
same set. This completes assertion
\textup{(\ref{it:kernel-joint})} of
Theorem~\ref{thm:joint-kernel-refined}.

For fixed $K_1,\ldots,K_\ell$ and $d_1,\ldots,d_\ell$, put
$D=\sum_i d_i$ and choose $1<\eta<\rho_A$.
Since $r(K)\ge1$, each coordinate $m_K\le r(\boldsymbol m)$.
Both the ordinary and factorial products in question have
absolute value at most
\[
 (1+r(\boldsymbol m))^D
       \le C_{D,\eta}\eta^{r(\boldsymbol m)}.
\]
Multiplying this bound by
$|\nu_{n,x}(\boldsymbol m)-\nu_x(\boldsymbol m)|$ and summing
proves~\eqref{kl:mixed-moments} and its factorial version,
locally uniformly in $x$.
Together with~\eqref{kl:conditional-em}, this establishes
assertion~\textup{(\ref{it:kernel-moments})} of
Theorem~\ref{thm:joint-kernel-refined} and completes its proof.
\end{proof}

\subsubsection{Deduction of Theorem~\ref{thm:joint-kernel-law}.}
\label{kl:step-deduction}
Assertion~\textup{(\ref{it:kernel-cubic})} of
Theorem~\ref{thm:joint-kernel-refined}, with $\eta=1$, proves
that all complex kernels are cubic with conditional probability
tending to one.
Assertion~\textup{(\ref{it:kernel-joint})}
gives convergence in total variation of the entire configuration
on $\mathcal M$. The event in Theorem~\ref{thm:joint-kernel-law}
also excludes noncubic complex SCCs, so it is
$\{\boldsymbol N_n=\boldsymbol m\}\cap G_n$. It differs from
$\{\boldsymbol N_n=\boldsymbol m\}$ by a subset of $G_n^{\mathrm c}$,
whose conditional probability tends to zero locally uniformly by
assertion~\textup{(\ref{it:kernel-cubic})}. This gives the joint
convergence announced in Theorem~\ref{thm:joint-kernel-law}.
Equations~\eqref{kl:marked-strata} and~\eqref{kl:refined-pgf}
give its marked Airy representation, including
$\pi_q(x;\boldsymbol1)=\pi_q(x)$.
Finally, assertion~\textup{(\ref{it:kernel-moments})} yields
\[
 \sup_{|x|\le A}
 \mathbb P\bigl(r(\boldsymbol{\mathsf N}_x)>L\bigr)
      \le C_A\rho_A^{-(L+1)},\qquad L\in\mathbb Z_{\ge0},
\]
which is the stated exponential tail.
This proves every assertion of Theorem~\ref{thm:joint-kernel-law}.

\subsection{Proof of Theorem~\ref{pc:global}: the complete critical core}
\label{proof:complete-core}

\begingroup
\tikzset{cwex/lit/.style={circle,draw=blue!65!black,fill=blue!4,
 minimum size=6mm,inner sep=1pt,font=\small},
 cwex/mirror/.style={cwex/lit,draw=red!65!black,fill=red!4},
 cwex/arc/.style={-{Stealth[length=2mm]},semithick},
 cwex/tag/.style={font=\small,align=center},
 cwex/box/.style={draw=green!45!black,dashed,rounded corners=4pt,inner sep=7pt}}

\subsubsection{The core and its metric coordinates}

Clauses use two distinct underlying variables and are not repeated.
Let $F_C$ be the terminal pure-literal core, obtained by repeatedly
deleting all clauses containing a pure literal. Put
\begin{equation}\label{pc:V-X}
 V(F)=|\operatorname{Var}(F_C)|,\qquad
 X(F)=|F_C|-V(F).
\end{equation}
Every occurring core variable occurs in both polarities, so $X\ge0$.
The letter $X$ denotes the excess of the \emph{whole pure-literal
core}; it is not the total positive internal SCC excess of the
Dirichlet light theorem.

A core variable with one positive and one negative occurrence has
type $(1,1)$. In a component containing a variable of larger degree,
resolve such a variable by replacing
\[
 (a\vee u)\wedge(\bar u\vee b)\quad\hbox{by}\quad(a\vee b).
\]
Keep clause slots and multiplicities. The new clause may be a loop,
a repeated clause, or a tautological clause; these are legal in the
\emph{reduced} kernel. Components consisting entirely of $(1,1)$
variables are isolated cycles and are recorded separately.
Degrees count clause incidences, including both ends of a loop.
The resulting clause kernel has minimum variable degree three and
both polarities at every variable. If $X=r$, it has at most $2r$
variables and $3r$ clauses; equality means that it is cubic.

For a cubic kernel $H$ of excess $r$, number its $3r$ clause slots.
Let $d_e$ be the number of internal variables on the chain replacing
slot $e$, and let $c_1\ge c_2\ge\cdots$ be the sizes of the isolated
cycle components. The implication paths in a clause slot have length
$d_e+1$ and are reversed complementary copies of each other. A cycle
component on $c_i$ variables similarly gives two mirror directed
cycles of length $c_i$. Each physical clause slot and cycle pair is
counted once. Thus
\begin{equation}\label{pc:length-identity}
 V=2r+\sum_{e=1}^{3r}d_e+\sum_i c_i,\qquad
 |F_C|=\sum_{e=1}^{3r}(d_e+1)+\sum_i c_i=V+r.
\end{equation}
For $r=0$ the kernel is empty and only the cycles occur.

\begin{lemma}[The core retains the connecting paths]\label{pc:paths}
Every directed cycle of the implication graph is contained in the
core. Every directed path between core literals lies entirely in
the core. Consequently the directed distances and reachability
between core literals are unchanged by restriction to $F_C$.
Resolution preserves directed distances between retained literals
if its clause slot is given the sum of the resolved clause lengths.
Satisfiability is preserved by both reductions.
\end{lemma}
\begin{proof}
The core is the largest subformula in which every occurring variable
occurs in both polarities. Adjoin the clauses of a directed cycle
to the core: each internal variable occurs once through an incoming
implication and once through an outgoing implication, hence with both
polarities. The same argument applies to a path whose ends are
already core literals. The maximality of the core proves the two
inclusion assertions, and therefore the distance assertion.

Resolving a $(1,1)$ variable suppresses its two literal vertices,
each with one incoming and one outgoing arc. It replaces the two
mirror paths by their concatenations. This preserves distances on
retained literals and preserves satisfiability by elementary
resolution. An all-$(1,1)$ cycle component is satisfiable: its
implication graph consists of two distinct mirror directed cycles.
Finally, a satisfying core assignment extends to the whole formula
by reversing the pure-literal deletion order.
\end{proof}

Kernel types are considered up to variable relabelling and independent
interchanges of a variable with its complement. This is the natural
unlabelled paired-literal convention. If desired, original polarity
labels can be restored by independent uniform sign choices. All
incidence slots remain distinguished until the end, also when two
implication arc slots have the same endpoints.

\subsubsection{A universal conditional-size theorem}

For $r\ge1$, give each of the variables $1,\ldots,2r$ three
distinguishable stubs, one positive and two negative. Let
$\mathfrak P_r$ be their $(6r-1)!!$ perfect matchings. Each matched
pair of stubs gives one clause, with its endpoint signs; denote the
resulting clause multigraph by $H(M)$ for $M\in\mathfrak P_r$.
For $r=0$ there is one empty matching and one empty kernel.

We use the two-parameter convention
$\operatorname{PD}(0,1/2)$: take independent
$U_i\sim\operatorname{Beta}(1,1/2)$, form
\begin{equation}\label{pc:GEM}
 Q_i^*=U_i\prod_{j<i}(1-U_j),
\end{equation}
and rank these masses in decreasing order to obtain
$\boldsymbol Q=(Q_i)_{i\ge1}$. They sum to one almost surely.
In particular this is the Ewens parameter $1/2$ partition, not
the stable partition with parameters $(1/2,0)$.

\begin{theorem}[Geometry conditional on the core size]\label{pc:conditional}
Let $n\to\infty$, $p_n\in(0,1)$, $w_n=p_n/(1-p_n)$, and let
$v_n\to\infty$ satisfy
\begin{equation}\label{pc:eta-regime}
 \eta_n=\sqrt{2w_nv_n^3}\longrightarrow\eta\in[0,\infty).
\end{equation}
Condition $F(n,p_n)$ on $V(F)=v_n$, whenever this event is possible.
Then its core kernel is cubic with probability tending to one.
The full kernel and normalized length coordinates converge jointly
to the following construction.
\begin{enumerate}[label=\arabic*.]
\item Sample $2\mathsf X$ with the Poisson distribution of parameter
$\eta$, conditioned to be even:
\begin{equation}\label{pc:even-Poisson}
 \mathbb P(\mathsf X=r)=\frac{\eta^{2r}}{(2r)!\cosh\eta},\qquad r\ge0.
\end{equation}
At $\eta=0$, set $\mathsf X=0$.
\item Given $\mathsf X=r$, sample $M$ uniformly from
$\mathfrak P_r$ and use the signed clause kernel $H(M)$.
\item Independently of $M$, sample
\begin{equation}\label{pc:Dirichlet}
 (D_1,\ldots,D_{3r},D_\circ)
   \sim\operatorname{Dirichlet}(1,\ldots,1,1/2),
 \qquad \boldsymbol Q\sim\operatorname{PD}(0,1/2),
\end{equation}
independently of each other. For $r=0$, set $D_\circ=1$.
\item Give clause slot $e$ the length $D_e$ and the isolated cycle
pairs the lengths $(D_\circ Q_i)_{i\ge1}$. Replace every clause
slot by its two reversed complementary implication paths of the
same length, retaining both slots even if their endpoints coincide.
Forget auxiliary labels and slot numberings.
\end{enumerate}
The prelimit coordinates divided by $v_n$ converge in the finite
kernel coordinates and in $\ell^1$ for the ranked cycle lengths.
Convergence of the discrete kernel is in total variation. The
statements are uniform when $\eta_n$ stays in a fixed compact set.
\end{theorem}

In the critical window $p_n=p_n(x)=(1+xn^{-1/3})/(2n)$ and
$v_n/n^{1/3}\to\ell>0$, the parameter is
\begin{equation}\label{pc:eta-critical}
 \eta=\ell^{3/2}.
\end{equation}
Multiplying every length in the theorem by $\ell$ therefore gives
the geometry in units of $n^{1/3}$. Conditional on this total size,
the geometric construction does not depend on $x$.

\paragraph{Why conditioning on the size gives a small graph model}

\begin{lemma}[Exact conditional core law]\label{pc:conditional-law}
On a fixed core variable set of size $v$, conditional on $V=v$, a
legal formula $C$ with every literal occurring has probability
proportional to $w^{|C|}$, where $w=p/(1-p)$. Equivalently it has
the law of $F(v,p)$ conditioned on every literal occurring.
\end{lemma}
\begin{proof}
Fix two such core formulas on the same variable set. Once this set
is protected, whether the exterior variables peel completely depends
only on the exterior clauses: both polarities of every protected
variable remain present, independently of the internal core clauses.
Thus the exterior probability is a function of $n,v,p$ only.
All other clauses entirely on the protected set must be absent.
The internal Bernoulli weight is consequently a constant times
$w^{|C|}$, proving the claim. This also proves the fixed-clause-count
uniformity of~\cite[Theorem~1.3]{Kim2008} directly for our legal-clause
convention.
\end{proof}

\paragraph{The Gaussian calculation and the even Poisson law}

Treat the $2v$ literal signs as distinct vertices. Consider a weighted
configuration model in which every literal has degree at least one.
For degrees $(d_a)_{a=1}^{2v}$ with $\sum_a d_a=2m$, its partition
weight, before imposing legality of clauses, is
\begin{equation}\label{pc:configuration-weight}
 \frac{(2m-1)!!\,w^m}{\prod_a d_a!}.
\end{equation}
Conditional on the degrees use a uniform matching of the stubs.
The resulting multigraph weight is its usual compensation. On the
event that every clause uses distinct variables and no clause is
repeated, that weight is exactly one per legal formula.
Conditioning on this event therefore gives exactly
Lemma~\ref{pc:conditional-law}, with no asymptotic contiguity step.

Let $K=\sum_a(d_a-1)=2(m-v)$, the number of extra literal incidences.
If $Z$ is a standard normal variable, its unnormalized generating
function is
\begin{equation}\label{pc:Gaussian-partition}
 Z_v(w;z)
 =z^{-2v}\mathbb E[(e^{z\sqrt w Z}-1)^{2v}]
 =\sum_{m\ge v}(2m-1)!!w^m z^{2(m-v)}
       [t^{2m}](e^t-1)^{2v}.
\end{equation}
The expression at $z=0$ is interpreted by continuity. All terms in
the last series are nonnegative for $z\ge0$. Gaussian integrability
justifies the expansion, or one can first use even power series.

\begin{lemma}[Uniform Gaussian limit]\label{pc:Gaussian-limit}
If $v\to\infty$ and $\sqrt{2wv^3}\to\eta$, then, uniformly for
$z\ge0$ in a fixed compact set,
\begin{equation}\label{pc:cosh-limit}
 \frac{Z_v(w;z)}{w^v(2v-1)!!}\longrightarrow\cosh(z\eta).
\end{equation}
Consequently $K$ converges to a Poisson variable of parameter
$\eta$ conditioned to be even, and has a uniformly bounded
exponential moment on compact $\eta$-sets.
\end{lemma}
\begin{proof}
Tilt the standard normal law by $Z^{2v}/(2v-1)!!$. Under the tilted
law, $Z=S R_v$, where $S$ is an independent uniform sign and
$R_v^2$ has the $\chi^2_{2v+1}$ distribution. The ratio on the
left of~\eqref{pc:cosh-limit} equals
\begin{equation}\label{pc:tilted-normal}
 \mathbb E\left[
    \cosh(vz\sqrt w R_v)
    \left\{\frac{\sinh(z\sqrt w R_v/2)}
                 {z\sqrt w R_v/2}\right\}^{2v}\right].
\end{equation}
Now $R_v/\sqrt{2v}\to1$ in probability,
$vz\sqrt w R_v\to z\eta$, and the second factor tends to one.
For domination, use
$\sinh(t)/t\le e^{t^2/2}$ for real $t$ and
$aR\le R^2/(16v)+4va^2$. With $a=vz\sqrt w$, the term $4va^2$
is bounded uniformly in the stated regime. Since $w=O(v^{-3})$,
the remaining exponent is at most a constant times $R_v^2/v$.
Its moments of some order greater than one are uniformly bounded,
by the gamma moment generating function. This gives uniform
integrability and the stated uniformity.

Taking the ratio at $z$ and at $1$ gives
$\cosh(z\eta)/\cosh\eta$, the claimed generating function.
Taking a fixed $z>1$ proves the exponential bound and tightness.
\end{proof}

Given $K=2r$ fixed, all extra incidences lie on distinct literal
vertices belonging to distinct variables, with probability tending
to one. Indeed the coefficient of degree $2r$ in
$((e^t-1)/t)^{2v}$ is dominated by choosing $2r$ distinct factors
with their linear term $t/2$. A repeated choice loses one power
of $v$, as does selecting both literal signs of one variable.
Thus precisely $2r$ variables have total degree three and all other
variables have type $(1,1)$. Normalize the minority sign at each
branch variable to be positive. Their stubs are then exactly those
of $\mathfrak P_r$.

\paragraph{Legality and the subdivisions}

\begin{lemma}[The legality correction]\label{pc:legality}
Conditional on $K=2r$ for a fixed $r$, the probability that the
configuration in~\eqref{pc:configuration-weight} is legal tends
to $e^{-1/2}$. The limit is independent of $r$. Apart from isolated
one-variable cycles, the probability of a legality violation tends
to zero. Conditioning on legality preserves the limit in
\eqref{pc:even-Poisson} and the vanishing of noncubic kernels.
\end{lemma}
\begin{proof}
On the typical degree pattern just proved, there are $v-2r$
variables with one stub of each sign. Pairing those two stubs gives
a forbidden one-variable cycle. For every fixed $j$, the factorial
moment of their number tends to
\[
 \frac{(v-2r)_j}
 {(2v+2r-1)(2v+2r-3)\cdots(2v+2r-2j+1)}
 \longrightarrow 2^{-j}.
\]
Their count therefore converges to $\operatorname{Poisson}(1/2)$.
Forbidden pairs at branch variables have probability $O_r(v^{-1})$.
Parallel copies of one clause require endpoints of degree at least
two, and their probability is $O_r(v^{-2})$; the finitely many
branch variables cause no additional limiting correction.
These observations prove the first two assertions.

The uniform exponential bound for $K$, and the positive limiting
legality probability, permit restriction to a fixed finite set of
values of $K$. On each value the correction is the same $e^{-1/2}$.
Removing that restriction proves the last assertion.
\end{proof}

Fix $r$ and the typical degree pattern. Contract all chains of
$(1,1)$ variables. Boundary-stub symmetry gives a uniform matching
$M\in\mathfrak P_r$. Before the negligible branch legality
corrections, it is independent of the chain allocations and the
isolated cycle partition. A path with $d$ internal variables has
$2^d$ stub orientations. A cycle on $j$ labelled internal variables
has $2^{j-1}(j-1)!$ configurations, also for $j=1,2$.
After extracting the common factor $2^{v-2r}$, the path factor is
$(1-t)^{-1}$ and the cycle factor, with one-variable cycles excluded,
is
\begin{equation}\label{pc:cycle-series}
 B(t)=\exp\left(\frac12\sum_{j\ge2}\frac{t^j}{j}\right)
     =e^{-t/2}(1-t)^{-1/2}
     =\sum_{c\ge0}b_ct^c.
\end{equation}
This is independent of $M$. If $E=3r$ and $N=v-2r$, the exact ideal
allocation weight of $(d_1,\ldots,d_E,c)$, with sum $N$, is
\begin{equation}\label{pc:allocation}
 \frac{b_c}{[t^N](1-t)^{-E}B(t)}.
\end{equation}
Conditioning further on the other legality requirements changes
this law by total variation $o(1)$.

\begin{lemma}[Allocation and ranked cycles]\label{pc:allocation-limit}
For fixed $E\ge1$, the allocation~\eqref{pc:allocation}, divided by
$N$, converges to $\operatorname{Dirichlet}(1,\ldots,1,1/2)$.
Given $c$, the normalized ranked cycle sizes converge in $\ell^1$
to $\operatorname{PD}(0,1/2)$ as $c\to\infty$. This limit is
independent of the allocation. For $E=0$ only the latter assertion
is needed.
\end{lemma}
\begin{proof}
Write $\theta=1/2$ and
$z_{E,N}=[t^N]e^{-\theta t}(1-t)^{-(E+\theta)}$.
For integers $k_1,\ldots,k_E,k_0\ge0$, coefficient differentiation
and the singular expansion at $t=1$ give
\begin{equation}\label{pc:Dirichlet-moments}
 \mathbb E\left[\prod_{e=1}^E(d_e/N)^{k_e}(c/N)^{k_0}\right]
 \longrightarrow
 \frac{\Gamma(E+\theta)}{\Gamma(E+\theta+\sum_{e=0}^E k_e)}
 (\theta)_{k_0}\prod_{e=1}^E k_e!.
\end{equation}
For example, use falling factorials before dividing by the powers
of $N$; ordinary powers have the same limit. The analytic factor
$e^{-\theta t}$ contributes $e^{-\theta}$ to both numerator and
denominator. These are the Dirichlet moments. Polynomial
approximation on the compact simplex proves weak convergence.

Here is a direct proof for the cycle partition which also treats
the exclusion of one-variable cycles. Its count weights are
$\prod_{j\ge2}(\theta/j)^{a_j}/a_j!$, conditioned on
$\sum ja_j=c$. Select a uniform label and let $J_c$ be its cycle
length. Then
\begin{equation}\label{pc:size-biased-cycle}
 \mathbb P(J_c=j)=\frac\theta c\frac{b_{c-j}}{b_c},\qquad 2\le j\le c.
\end{equation}
Since $b_m\sim e^{-\theta}m^{\theta-1}/\Gamma(\theta)$,
$J_c/c$ converges to $\operatorname{Beta}(1,\theta)$.
To justify the endpoint ranges in this Riemann sum, use
$b_m\le C(1+m)^{-1/2}$ and $b_c\ge c_0c^{-1/2}$ for large $c$.
The probability of $J_c\le\varepsilon c$ is $O(\varepsilon)$,
and that of $J_c\ge(1-\varepsilon)c$ is
$O(\sqrt\varepsilon)+o(1)$. The interior asymptotic therefore
determines the entire probability limit.
Deleting that cycle leaves the same cycle model on the remaining
labels. Iterating gives the independent stick fractions in
\eqref{pc:GEM}. After $k$ such selections the expected remaining
fraction tends to $(\theta/(1+\theta))^k$. Letting $k\to\infty$
controls the $\ell^1$ tail. Ranking is a contraction in $\ell^1$,
so the ranked sequence converges there as well.

In~\eqref{pc:allocation}, $c/N$ has a strictly positive limit.
Thus $c\to\infty$ in probability. Conditional on $c$, the cycle
model is independent of all path allocations, and its limit is
the same along every sequence $c\to\infty$. This proves joint
convergence and independence.
\end{proof}

Lemmas~\ref{pc:Gaussian-limit}--\ref{pc:allocation-limit} prove
Theorem~\ref{pc:conditional}. The finite set of matchings for each
$r$, together with the tightness of $K$, gives total variation
convergence of the discrete kernel. The length shift $d_e+1$ in
place of $d_e$ vanishes after division by $v$. All estimates apply
along convergent parameter sequences, proving the claimed uniformity.

\subsubsection{An explicit construction of the entire critical core}
\label{pc:airy}
\ifdefined\AcyclicContourClosureLoaded\else
\def\AcyclicContourClosureLoaded{1}
\providecommand{\Ai}{\operatorname{Ai}}
\paragraph{Uniform contour estimates for the acyclic quotient.}
\label{ac:contours}
\label{icb:step-contour}

The acyclic series needed for the entire pure-literal core are
\begin{equation}\label{ac:series}
 E_a(z)=\sum_{j\ge0}\frac{(-z)^j}{j!e^{a\binom j2}},
 \qquad J_a(z)=E_{2a}(z/2),\qquad a>0.
\end{equation}
They are the series denoted by $\mathsf E(z,w)$ and
$\mathsf J(z,w)$ when $a=\log(1+w)$. The exact Gaussian maps are
\begin{equation}\label{eq:icb-Gaussian-maps}
 E_a(z)=\Psi_0(ae^{a/2}z,a;0),\qquad
 J_a(z)=\Psi_0(ae^az,2a;0).
\end{equation}
Here $\Psi_0(v,h;0)=(2\pi h)^{-1/2}\int_{\mathbb R}
e^{-(t^2/2+ve^{-it})/h}\,dt$, as in~\eqref{cw:Psi}.
Thus the coefficient radius for this quotient is
\begin{equation}\label{eq:icb-radius}
 \rho(a)=\frac1{eae^a},\qquad z=\rho(a)e^{iu},\qquad
 v_N=e^{-1}e^{iu},\quad v_D=e^{-1-a/2}e^{iu}.
\end{equation}
In particular, the radius depends on $a$; a subscript $n$ is
appropriate only after substituting $a=a_n$.

\begin{proposition}[The shifted acyclic quotient]\label{ac:transfer}
Suppose $a=a_n>0$ and $2an\to1$. Fix $L,S<\infty$, and let
\[
 0\le v\le Ln^{1/3},\quad 0\le k\le v,\quad
 0\le s\le S,\quad \upsilon=e^{-s n^{-2/3}}.
\]
Write $\ell=v/n^{1/3}$, $\chi=k/n^{1/3}$,
$\beta=2^{-2/3}$, and $\zeta=-i2^{1/3}\theta$.
Define
\begin{equation}\label{ac:quotient}
 Q_{n,v,k,s}(z)=
 \frac{J_a(ze^{-2av})E_a(\upsilon ze^{-ak})}
 {E_a(\upsilon z)E_a(ze^{-ak})},\qquad
 C_a=2^{-1/6}e^{1/(4a)-1/2}.
\end{equation}
For all sufficiently large $n$, both denominators are nonzero
throughout $|z|\le\rho(a)$. On
$z=\rho(a)e^{i\theta a^{2/3}}$, uniformly for bounded $\theta$,
\begin{equation}\label{eq:icb-local-quotient}
 \frac{Q_{n,v,k,s}(z)}{C_ae^v}
 =e^{i\theta/(2a^{1/3})}
 \left[
 \Ai\bigl(\beta(\zeta+2\ell)\bigr)
 \frac{\Ai(\zeta+\chi+2s)}
 {\Ai(\zeta+\chi)\Ai(\zeta+2s)}+o(1)\right].
\end{equation}
There exist $u_0,c,C>0$ and $M<\infty$, depending only on
$L,S$, such that on $M\le|\theta|\le u_0a^{-2/3}$,
\begin{equation}\label{eq:icb-finite-envelope}
 \left|\frac{Q_{n,v,k,s}(z)}{C_ae^v}\right|
 \le C\exp\!\left(-c|\theta|^{3/2}
                          +C\sqrt{1+|\theta|}\right).
\end{equation}
On $u_0\le|\theta|a^{2/3}\le\pi$, the same modulus is at most
$Ce^{-c/a}$. On $|\theta|\le M$ it is bounded by a constant.
Consequently the entire normalized coefficient contour has
an integrable envelope, uniformly in the displayed parameter ranges.
\end{proposition}

\begin{proof}
\emph{A separated saddle and its inverse.}
Let $T=\mathcal T(v)$, $U=\mathcal T-\mathcal T^2/2$,
$D=1-T$ and $\kappa=1-|T|$. The tree function is defined by
$\mathcal T(v)=v e^{\mathcal T(v)}$ and $\mathcal T(0)=0$.
For $|v|\le e^{-1}$ and $|D|\le C_0\kappa$, the case
$\gamma=c=0$ of Lemma~\ref{cw:simple-saddle} is
\begin{equation}\label{ac:saddle}
 \Psi_0(v,h;0)=e^{-U(v)/h}D^{-1/2}
        \left(1+O(\sqrt{h/\kappa^3})\right).
\end{equation}
For completeness, on the shifted line $t=iT+y$ its phase is exactly
\[
 -t^2/2-ve^{-it}=-U(v)-y^2/2-T(e^{-iy}-1+iy).
\]
The real part of the centered phase is at most $-\kappa y^2/2$,
because its second real derivative is
$-1+\operatorname{Re}(Te^{-iy})\le-\kappa$.
On $|y|\le c_0\kappa$, the phase is $-Dy^2/2+O(|y|^3)$.
The integral of its error divided by the nonzero complex Gaussian
is $O(\sqrt{h/\kappa^3})$; the remaining tails are
$O(e^{-c\kappa^3/h})$ relative to that Gaussian.
The hypothesis $|D|\le C_0\kappa$ makes this division uniform.
In particular, when the relative error is at most $1/2$,
\eqref{ac:saddle} bounds both the factor and its inverse.

\emph{The zero-free disk.}
For $0\le z\le\rho(a)$ the argument of $E_a$ in
\eqref{eq:icb-Gaussian-maps} is real and at most $e^{-1-a/2}$.
If $1-\mathcal T(v)\ge K a^{1/3}$, choose $K$ large in
\eqref{ac:saddle}; the real value $E_a(z)$ is then positive.
The complementary range has $1-ev=O_K(a^{2/3})$.
Lemma~\ref{cw:local-lemma} gives a positive real prefactor times
$\Ai(\tau)+O(a^{1/3})$, with $\tau$ in a fixed compact subset
of $[0,\infty)$. Since $\Ai$ is positive there, $E_a(z)>0$
also in this range. At $z=0$ its value is one.

The reciprocal $1/E_a$ has nonnegative coefficients: it is the
graphical generating function of acyclic digraphs with arc
weight $e^a-1$. This identity also follows by inclusion--exclusion
over nonempty sets of sources. If $E_a$ had a zero of modulus
at most $\rho(a)$, Pringsheim's theorem applied to its reciprocal
would give a positive real singularity at or before that modulus,
hence a positive real zero of $E_a$. This contradicts the preceding
positivity. All denominator arguments in~\eqref{ac:quotient}
are inward radial shifts, so they stay inside the zero-free disk.

\emph{The compact Airy scale.}
Set $P_a(z)=\exp[-\log(z/\rho(a))/(2a)]$ on the central arc.
The local integral lemma gives
\begin{align*}
 J_a(ze^{-2av})
 &=C_N P_a(z)e^v
       \left[\Ai\bigl(\beta(\zeta+2\ell)\bigr)+o(1)\right],\\
 E_a(\upsilon ze^{-ak})
 &=C_D P_a(z)^2\upsilon^{-1/a}e^k
       \left[\Ai(\zeta+\chi+2s)+o(1)\right],
\end{align*}
where
\[
 C_N=\sqrt{2\pi}\,2^{1/3}(2a)^{-1/6}e^{-1/(4a)},\qquad
 C_D=\sqrt{2\pi}\,2^{1/3}a^{-1/6}e^{-1/(2a)+1/2}.
\]
Indeed the argument shifts are
\[
 2^{1/3}a^{-2/3}(2av)\to2\ell,\quad
 2^{1/3}a^{-2/3}ak\to\chi,\quad
 2^{1/3}a^{-2/3}(-\log\upsilon)\to2s.
\]
These limits and the error terms are uniform in the stated ranges.
Set $s=0$ or $k=0$ to obtain the other factors.
The factors $\upsilon^{-1/a}$ and $e^k$ cancel exactly;
$C_N/C_D=C_a$ and $P_a^{-1}=e^{i\theta/(2a^{1/3})}$.
The Airy denominators have nonnegative real argument parts and
no zeros there; see \cite[Section~9.9(i)]{DLMF}.
Their minima on each relevant compact set are therefore positive.
This proves uniform division and~\eqref{eq:icb-local-quotient}.

\emph{All shifted factors off the central arc.}
Put $v_0=e^{-1}e^{iu}$. The tree expansion at its unique
boundary singularity gives, uniformly for small $|u|$ and
$0\le\varepsilon\le C_{L,S}a^{2/3}$,
\begin{equation}\label{ac:separations}
 |1-\mathcal T(v_0e^{-\varepsilon})|
 \asymp1-|\mathcal T(v_0e^{-\varepsilon})|
 \asymp\sqrt{|u|+\varepsilon}.
\end{equation}
The point $u=\varepsilon=0$ is excluded in this assertion.
To see the uniformity, write $\delta=1-ev_0e^{-\varepsilon}$.
Then $1-\mathcal T=\sqrt{2\delta}+O(\delta)$, and
$\delta$ stays in the closed right half-plane. The principal
square root has real part comparable to its modulus.
For the denominator arguments add $a/2$ to $\varepsilon$.
On $|u|\ge Ma^{2/3}$, all four separations are comparable,
and $\kappa^3/a\ge cM^{3/2}$.
Choose $M=M(L,S)$ so that every relative error in
\eqref{ac:saddle} is at most $1/2$.
The product of saddle amplitudes is
\[
 D_N^{-1/2}D_{\sigma+ak}^{-1/2}
                 D_\sigma^{1/2}D_{ak}^{1/2},
 \qquad \sigma=-\log\upsilon,
\]
where the three $E$ separations include their common $a/2$ shift.
Their comparability bounds this product by a constant depending
only on $L,S$. Thus no inverse estimate has been inferred from
an upper estimate alone.

\emph{The exponential phases.}
The exact identity $dU/d\log v=\mathcal T(v)$ implies
\begin{equation}\label{eq:icb-radial-bound}
 U(ve^{-\varepsilon})=U(v)-\varepsilon+R(v,\varepsilon),
 \qquad R(v,\varepsilon)=\int_0^\varepsilon
             (1-\mathcal T(ve^{-t}))\,dt.
\end{equation}
On $|u|\le u_0$, \eqref{ac:separations} yields
\[
 |R(v,\varepsilon)|/a\le
 C_{L,S}\sqrt{1+|\theta|},\qquad u=\theta a^{2/3},
\]
for $v=v_N$ or $v_D$. The linear shifts from the three
$E$ factors cancel. That from $J_a(ze^{-2av})$ is exactly $v$.
The remaining unshifted phase, after normalization, is
\begin{equation}\label{ac:unshifted-phase}
 \frac{U(v_D)}a-\frac{U(v_N)}{2a}-\frac1{4a}+\frac12.
\end{equation}
Use
\[
 U(v)=\tfrac12-\delta+\tfrac{2^{3/2}}3\delta^{3/2}
             +O(\delta^2),\qquad \delta=1-ev.
\]
Since $U(v_D)=U(v_N)-a/2+
O(a\sqrt{|u|+a})$, the real part of~\eqref{ac:unshifted-phase}
is
\[
 -\frac{|u|^{3/2}}{3a}
       +O\left(\frac{u^2}{a}+\sqrt{|u|+a}\right)
 \le-c|\theta|^{3/2}
\]
after reducing $u_0$ and increasing $M$.
Together with~\eqref{eq:icb-radial-bound} and the bounded amplitude
ratio, this proves~\eqref{eq:icb-finite-envelope}.

Finally, on $u_0\le|u|\le\pi$, positivity of the coefficients
of $U$ gives
\[
 \operatorname{Re}U(e^{-1}e^{iu})<U(e^{-1})=\tfrac12.
\]
The inequality is strict uniformly on this compact arc; its
degree-one coefficient alone ensures strictness for $u\ne0$.
The phase in~\eqref{ac:unshifted-phase} therefore loses $c/a$.
All radial shifts together cost at most $C_{L,S}a^{-1/3}$,
by~\eqref{eq:icb-radial-bound} and boundedness of the tree function.
All saddle amplitudes are bounded above and below on this arc.
The shift cost is absorbed into $e^{-c/(2a)}$ for small $a$.
This proves the far-arc assertion and completes the contour bound.
\end{proof}

\paragraph{Use in the global core and backbone transfers.}
Proposition~\ref{ac:transfer} supplies the compact quotient limit,
uniform division, and the integrable angular envelope required
by both transfers. At each fixed core-excess stratum, first
restrict the core size to $\varepsilon n^{1/3}\le v\le Ln^{1/3}$.
Dominated convergence on the coefficient contour then applies.
The established core-size tail removes $L$, and the established
Kim--PLA excess domination removes the excess cutoff. These
last two removals use nonnegative probabilities, rather than
absolute summation of contour errors over all excesses.
\fi

Recall $h_x$ from~\eqref{pc:base-density} and put $\beta=2^{-2/3}$.
The following lemma supplies the analytic input for the global construction.

\begin{lemma}[The zero-excess core measure]\label{pc:zero-excess}
Using the acyclic-series contour estimates established in the
manuscript, locally uniformly in $x$,
\begin{equation}\label{pc:zero-excess-limit}
 \mathbb P\left(X(F_n)=0,\ V(F_n)/n^{1/3}\in\,\mathrm d\ell\right)
 \Longrightarrow h_x(\ell)\,\mathrm d\ell.
\end{equation}
The right side has no atom at zero, and $h_x$ is continuous and
nonnegative on $(0,\infty)$.
\end{lemma}

\begin{proof}
We give the reduction to the analytic estimates, fixing the
normalization. Write $w=p/(1-p)$, $a=\log(1+w)$ and
\begin{equation}\label{pc:E-J}
 \mathsf E(z,w)=\sum_{j\ge0}\frac{(-z)^j}{j!e^{a\binom j2}},\qquad
 \mathsf J(z,w)=\sum_{j\ge0}\frac{(-z)^j}{2^jj!e^{aj(j-1)}},\qquad
 \mathcal C_n(w)=2^nn!e^{-an(n-1)}.
\end{equation}
The implication series of extensions which peel completely outside
a protected set of $v$ variables is
$\mathsf J(z,w)/\mathsf E(e^{2av}z,w)$ when normalized on the
exterior variables. It follows by separating the consistent acyclic
set reaching the protected ports from the remaining acyclic formula;
equivalently it is the source cancellation for acyclic extensions.
After restoring the full implication normalization, the exact
probability for a fixed core size is
\begin{equation}\label{pc:exact-zero-core}
 \mathbb P(X=0,V=v)=\mathcal C_n(w)[z^n]
 \frac{\mathsf J(ze^{-2av},w)}{\mathsf E(z,w)}
       b_v(wz)^v e^{-av(v-1)},
\end{equation}
where $b_v$ is from~\eqref{pc:cycle-series}. This is the unmarked
specialization of the manuscript's exact complete-core decomposition.
All zero-excess cores are satisfiable, so no SAT restriction changes
this formula.

For clarity, the analytic estimates used here are precisely the
following ones for the acyclic series. The Gaussian Hadamard formula
gives
\[
 \mathsf E(z,w)=\Psi_0(ae^{a/2}z,a;0),\qquad
 \mathsf J(z,w)=\Psi_0(ae^az,2a;0).
\]
On $z=\rho_n e^{i\theta a^{2/3}}$, $\rho_n=(eae^a)^{-1}$,
$\mathsf E$ is zero-free on the coefficient disk and, uniformly
for bounded $\theta$ and $\ell=v/n^{1/3}$,
\begin{equation}\label{pc:local-ratio}
 \frac{\mathsf J(ze^{-2av},w)}{\mathsf E(z,w)}
 =2^{-1/6}e^{1/(4a)-1/2}e^v P_n(z)^{-1}
 \left\{\frac{\operatorname{Ai}(\beta(\zeta_\theta+2\ell))}
                  {\operatorname{Ai}(\zeta_\theta)}+o(1)\right\},
\end{equation}
where $P_n(z)=\exp(-\log(z/\rho_n)/(2a))$ and
$\zeta_\theta=-i2^{1/3}\theta$.
The established mixed-quotient bound after removal of the displayed
constant and $e^v$ is
\begin{equation}\label{pc:contour-envelope}
 C_L(1+|\theta|)^D
   \exp\{-c|\theta|^{3/2}+C_L(1+|\theta|)^{1/2}\}
\end{equation}
on the intermediate arc, for $v\le Ln^{1/3}$.
The far arc is exponentially small in $1/a$.
These estimates follow from Proposition~\ref{ac:transfer},
specialized to $k=0$ and $s=0$; see
\eqref{eq:icb-local-quotient}
and~\eqref{eq:icb-finite-envelope}.
Now $b_v\sim e^{-1/2}/\sqrt{\pi v}$, and the exponential factors
in the core term cancel:
\[
 (wz)^v e^v e^{-av(v-1)}
  =(w/a)^v e^{-av^2+i\theta a^{2/3}v}\longrightarrow1.
\]
Stirling's formula gives the remaining normalization
\begin{equation}\label{pc:normalization}
 \mathcal C_n(w)\rho_n^{-n}a^{2/3}n^{1/6}
           2^{-1/6}e^{1/(4a)-1}
 \longrightarrow 2^{-1/3}\sqrt\pi\,e^{-x^3/6}.
\end{equation}
Also $e^{-in\theta a^{2/3}}P_n(z)^{-1}$ tends to
$e^{-i\beta x\theta}$. With a continuous test function supported
in $\varepsilon\le\ell\le L$, the sum over $v$ in
\eqref{pc:exact-zero-core} is therefore a Riemann sum, with limit
density
\[
 \frac{2^{-1/3}e^{-x^3/6}}{2\pi}\ell^{-1/2}
 \int_{\mathbb R}e^{-i\beta x\theta}
       \frac{\operatorname{Ai}(\beta(\zeta_\theta+2\ell))}
            {\operatorname{Ai}(\zeta_\theta)}\,\mathrm d\theta.
\]
Changing $\zeta_\theta$ to a vertical variable gives the factor
$2^{-1/3}$ from its Jacobian and yields~\eqref{pc:base-density}.
The orientation is reversed once because increasing $\theta$
traverses the imaginary axis downwards.

The coefficient bound $b_v=O((1+v)^{-1/2})$ and
\eqref{pc:contour-envelope} bound the range $v<\varepsilon n^{1/3}$
by $O(\sqrt\varepsilon)+o(1)$; the empty core contributes
$O(n^{-1/6})$. The already established Kim-based core-size estimate
\begin{equation}\label{pc:core-tail-input}
 \sup_{|x|\le A}\mathbb P(V(F_n)>Ln^{1/3})
       \le C_Ae^{-c_AL^{3/2}}
\end{equation}
removes the large-size cutoff.
This unconditional estimate was proved in
Lemma~\ref{lem:spm-core-size};
see~\eqref{eq:spm-core-tail}.
This proves~\eqref{pc:zero-excess-limit} and the absence of an atom
at zero. Absolute contour domination gives continuity; convergence
of positive measures gives nonnegativity.
\end{proof}

\paragraph{Completion of the proof of Theorem~\ref{pc:global}.}

\begin{proof}
First restrict to $\varepsilon\le V/n^{1/3}\le L$.
By Theorem~\ref{pc:conditional}, uniformly on this range,
\begin{equation}\label{pc:zero-probability-given-V}
 \mathbb P(X=0\mid V=v)
   =\frac1{\cosh((v/n^{1/3})^{3/2})}+o(1).
\end{equation}
Indeed $2wv^3=(v/n^{1/3})^3+o(1)$ uniformly on the range.
Divide the zero-excess measure in Lemma~\ref{pc:zero-excess} by
this bounded positive conditional probability. This proves
convergence of the total-size measure on every such compact set
to~\eqref{pc:total-density}.

There is no missing mass near zero. For $v\le\varepsilon n^{1/3}$,
the Gaussian and legality estimates give a uniformly positive lower
bound on $\mathbb P(X=0\mid V=v)$ whenever $v$ is large. For bounded
$v\ge2$ this probability tends to one, since the minimum possible
clause count is $v$ and a legal zero-excess cycle core exists.
The case $v=1$ is impossible, and $v=0$ has $X=0$.
Consequently the small-size probability is bounded by a constant
times its zero-excess part, which tends to zero with $\varepsilon$.
The upper tail is controlled by~\eqref{pc:core-tail-input}.
This proves normalization of~\eqref{pc:total-density}.

On compact positive size ranges, Theorem~\ref{pc:conditional}
supplies the conditional geometric limit uniformly. Its exponential
bound for $K$ permits truncation to finitely many kernel sizes.
Integrating the conditional laws against the converging size measure
and then removing the size cutoffs proves the full assertion.
Multiplying~\eqref{pc:total-density} by~\eqref{pc:even-Poisson}
gives~\eqref{pc:joint-X-L}.

By Lemma~\ref{pc:paths}, satisfiability is exactly a property of
the finite reduced kernel; isolated cycle components are always
satisfiable. This is a discrete coordinate in the limiting state
space, so it converges jointly with the geometry. The limiting SAT
probability is positive because $\mathsf X=0$ has positive
probability. Conditioning is therefore legitimate. All estimates
are uniform on compact $x$-sets; the same proof along every
convergent sequence of window parameters gives local uniformity.
\end{proof}

\paragraph{A Poisson construction instead of stick breaking.}
Steps~3--4 of Theorem~\ref{pc:conditional} also have this equivalent
description. Independently sample $E_1,\ldots,E_{3r}$ with the
exponential distribution of mean one, and a Poisson point process
$(J_i)$ on $(0,\infty)$ with intensity
\begin{equation}\label{pc:gamma-PPP}
 \frac12 t^{-1}e^{-t}\,\mathrm d t.
\end{equation}
Its sum $G=\sum_iJ_i$ is finite almost surely and has the
$\operatorname{Gamma}(1/2,1)$ distribution. Normalize all these
lengths by $G+\sum_eE_e$, then multiply by $\mathsf L$.
The exponential lengths go to the clause slots; the ranked Poisson
lengths go to the isolated cycle pairs. This is the gamma-process
construction of the same Dirichlet and $\operatorname{PD}(0,1/2)$
variables; see~\cite{Pitman2006}. In particular it gives infinitely
many cycle pairs with a summable total length.

\paragraph{Where the factor $\cosh$ comes from.}
One can also see the cancellation directly in the compensated
kernel coefficients. The total matching weight at excess $r$ is
\[
 a_r=\frac{(6r-1)!!}{(2r)!}.
\]
The subdivision coefficient, relative to the zero-excess density,
is $2^{-3r}\Gamma(1/2)\ell^{3r}/\Gamma(3r+1/2)$. Since
$(6r-1)!!=2^{3r}\Gamma(3r+1/2)/\sqrt\pi$, their product is
exactly $\ell^{3r}/(2r)!$. Summing gives
$\sum_r\ell^{3r}/(2r)!=\cosh(\ell^{3/2})$.
The conditional-size Gaussian proof establishes this law without
having to interchange an unbounded series of contour estimates.

\subsubsection{What is added to the SCC Dirichlet law}

\paragraph{Two complex pairs joined by a directed path}

Consider the nine-clause cubic kernel on six variables
\begin{equation}\label{pc:bridge-kernel}
\begin{split}
 H_*={}&(\bar a\vee b)\wedge(\bar a\vee c)
 \wedge(\bar c\vee b)\wedge(\bar b\vee a)\\
 &\wedge(\bar d\vee e)\wedge(\bar d\vee f)
 \wedge(\bar f\vee e)\wedge(\bar e\vee d)
 \wedge(\bar c\vee f).
\end{split}
\end{equation}
Every variable has total degree three and occurs in both
polarities. The formula is satisfiable. Its nontrivial SCCs are
$C=\{a,b,c\}$, $D=\{d,e,f\}$ and their two mirrors.
There is one connecting clause slot, giving $c\to f$ and its
mirror $\bar f\to\bar c$. The complete core has excess $X=3$,
whereas the sum of the positive internal SCC excesses, counted
once per mirror pair, is only two.

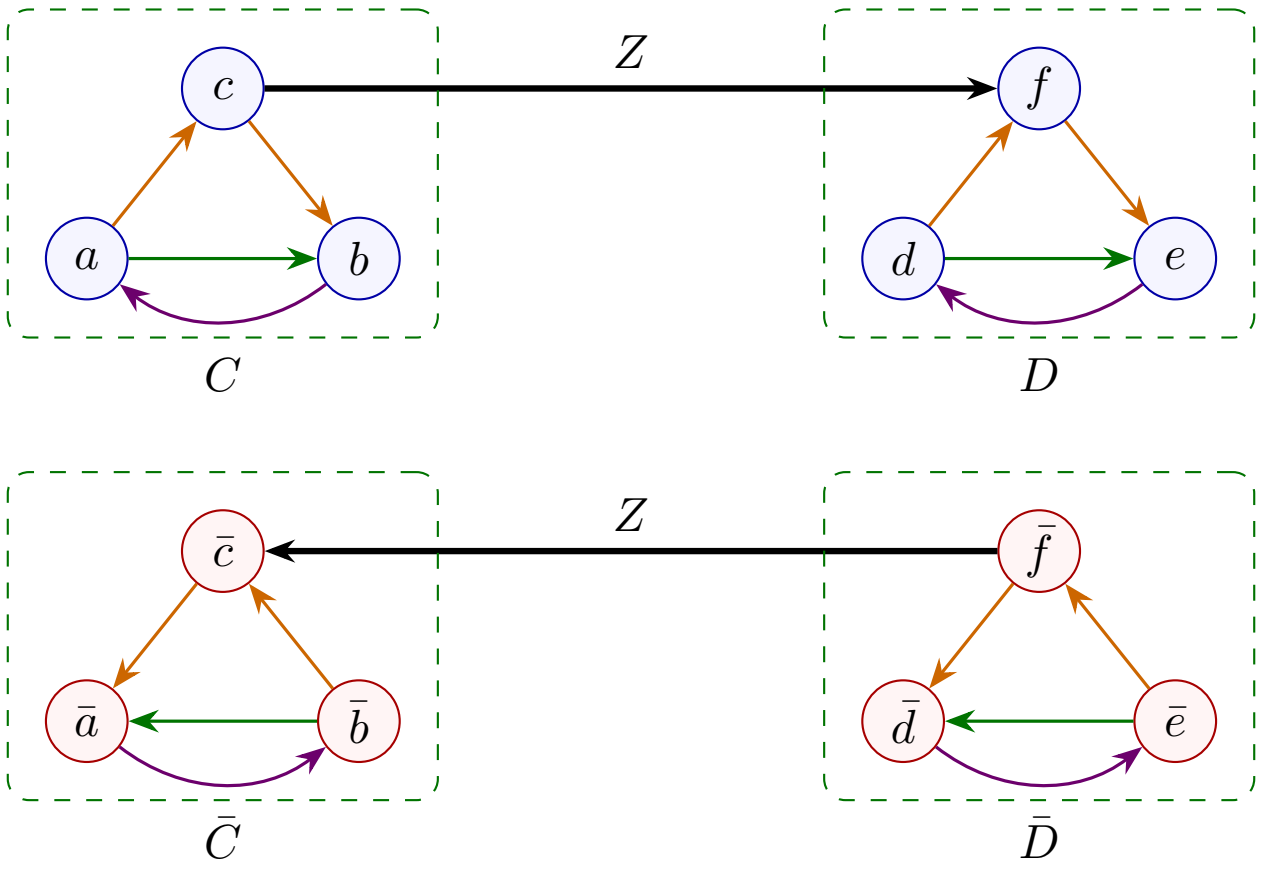
\begin{figure}[htbp]\centering
\begin{tikzpicture}[scale=.9,transform shape]
\node[cwex/lit](a) at (0,0){$a$};
\node[cwex/lit](b) at (2,0){$b$};
\node[cwex/lit](c) at (1,1.25){$c$};
\node[cwex/lit](d) at (6,0){$d$};
\node[cwex/lit](e) at (8,0){$e$};
\node[cwex/lit](f) at (7,1.25){$f$};
\draw[cwex/arc,green!45!black](a)--(b);
\draw[cwex/arc,orange!80!black](a)--(c);
\draw[cwex/arc,orange!80!black](c)--(b);
\draw[cwex/arc,violet!85!black](b) to[bend left=38](a);
\draw[cwex/arc,green!45!black](d)--(e);
\draw[cwex/arc,orange!80!black](d)--(f);
\draw[cwex/arc,orange!80!black](f)--(e);
\draw[cwex/arc,violet!85!black](e) to[bend left=38](d);
\draw[cwex/arc,very thick,black](c)--node[above,cwex/tag]{$Z$}(f);
\node[cwex/box,fit=(a)(b)(c)]{};
\node[cwex/box,fit=(d)(e)(f)]{};
\node[cwex/tag] at (1,-.85){$C$};
\node[cwex/tag] at (7,-.85){$D$};
\begin{scope}[yshift=-3.4cm]
\node[cwex/mirror](aa) at (0,0){$\bar a$};
\node[cwex/mirror](bb) at (2,0){$\bar b$};
\node[cwex/mirror](cc) at (1,1.25){$\bar c$};
\node[cwex/mirror](dd) at (6,0){$\bar d$};
\node[cwex/mirror](ee) at (8,0){$\bar e$};
\node[cwex/mirror](ff) at (7,1.25){$\bar f$};
\draw[cwex/arc,green!45!black](bb)--(aa);
\draw[cwex/arc,orange!80!black](cc)--(aa);
\draw[cwex/arc,orange!80!black](bb)--(cc);
\draw[cwex/arc,violet!85!black](aa) to[bend right=38](bb);
\draw[cwex/arc,green!45!black](ee)--(dd);
\draw[cwex/arc,orange!80!black](ff)--(dd);
\draw[cwex/arc,orange!80!black](ee)--(ff);
\draw[cwex/arc,violet!85!black](dd) to[bend right=38](ee);
\draw[cwex/arc,very thick,black](ff)--node[above,cwex/tag]{$Z$}(cc);
\node[cwex/box,fit=(aa)(bb)(cc)]{};
\node[cwex/box,fit=(dd)(ee)(ff)]{};
\node[cwex/tag] at (1,-.85){$\bar C$};
\node[cwex/tag] at (7,-.85){$\bar D$};
\end{scope}
\end{tikzpicture}
\caption[Connecting paths retained by the complete core]{A complete-core kernel retaining a connection between two
complex mirror pairs. Every arrow represents a path slot after
expansion. The black paths have the same length $Z$ and are mirror
copies. Suppressing $c$ and $f$ \emph{inside their individual SCCs}
loses the attachment positions; the complete-core kernel retains
them. Internal path labels are omitted.}
\label{pc:fig-bridge}
\end{figure}

Conditional on the limiting complete-core type $H_*$, let $Y_C,Y_D$
be the internal total lengths of the two SCC pairs, $Z$ the bridge
length, and $Y_\circ$ the total length of isolated cycle pairs.
Aggregation of~\eqref{pc:Dirichlet} gives
\begin{equation}\label{pc:bridge-Dirichlet}
 \frac1{\mathsf L}(Y_C,Y_D,Z,Y_\circ)
   \sim\operatorname{Dirichlet}(4,4,1,1/2).
\end{equation}
In particular,
\begin{equation}\label{pc:bridge-Beta}
 \frac Z{\mathsf L}\sim\operatorname{Beta}(1,17/2),\qquad
 \mathbb P(Z/\mathsf L>t\mid H_*)=(1-t)^{17/2},\quad0\le t\le1.
\end{equation}
The directed distance from $C$ to $D$ equals $Z$, and there is no
path from $D$ to $C$. By Lemma~\ref{pc:paths} these distances are
the same in the original formula as in its core. Thus this is a
limiting law for a distance \emph{between} SCCs.

There is also an explicit law of the attachment position. The path
$a\to c\to b$ uses two coordinates of the Dirichlet allocation
within $C$.
Given their sum, the fractional position of $c$ is uniform on
$[0,1]$; it is independent of the aggregated totals. The same holds
for $f$ on the path $d\to f\to e$. If the split paths are merged
to the three slots of the ordinary excess-one SCC kernel, the
proportions have parameters $(2,1,1)$, with parameter two on the
path carrying the bridge attachment. This is the expected length
bias from conditioning on an attachment to that path.

The type $H_*$ has positive limiting probability for every fixed
$x$: the total size is positive, every finite value of $\mathsf X$
has positive conditional probability, and every matching type has
positive probability at its finite excess. Since $H_*$ is
satisfiable, its conditional probability on the SAT side is also
positive. It is one type with $X=3$, not a condition on the internal
SCC excess alone.

\paragraph{The paired network and metric convergence}

The limiting state consists of a finite signed clause kernel with
positive clause-slot lengths, and a ranked summable sequence of
isolated-cycle lengths, modulo its finite symmetries. Use the
discrete topology on the kernel and the ordinary and $\ell^1$
topologies on the respective length coordinates. This specifies
the geometric convergence without an undefined continuum object.

It also gives a usual metric-space consequence. Replace each
implication arc by an interval and then forget the direction,
retaining parallel slots. Put half the length measure on every
interval, so the total mass is $\mathsf L$. In the finite model
give each arc length $n^{-1/3}$ and each core literal mass
$n^{-1/3}/2$. The resulting unordered families of compact metric
measure components converge in Gromov--Hausdorff--Prokhorov distance,
with summable component tails. More precisely use the infimum,
over matchings of component families, of the sum of their GHP
distances, allowing unmatched components to be paired with a
zero-mass point.

For a fixed finite kernel, the proof is the elementary correspondence
between a subdivided edge and its limiting interval: metric
distortion and the mass discrepancy tend to zero as the edge mesh
tends to zero. The ranked cycle coordinates give the same assertion
for every fixed number of circles. The GHP distance of a remaining
component to a zero-mass point is bounded by a constant times its
total arc length. The $\ell^1$ cycle convergence therefore removes
the tail cutoff. Directions, complement involutions and attachment
slots are retained in the stronger preceding coordinate description.

\subsubsection{Satisfiability as a finite-kernel condition}

Define
\begin{equation}\label{pc:q-r}
 q_r=\frac{\#\{M\in\mathfrak P_r:H(M)\in\SAT\}}{(6r-1)!!},
 \qquad q_0=1,
\end{equation}
and the entire function
\begin{equation}\label{pc:Psi-SAT}
 \mathcal Z_{\SAT}(\eta)=\sum_{r\ge0}q_r\frac{\eta^{2r}}{(2r)!}.
\end{equation}
The function $\mathcal Z_{\SAT}$ records satisfiable finite kernel
matchings and is distinct from the SCC generating series. Since $0\le q_r\le1$, $1\le\mathcal Z_{\SAT}(\eta)\le\cosh\eta$
for $\eta\ge0$.
The construction gives
\begin{equation}\label{pc:SAT-given-L}
 \mathbb P(H(M)\in\SAT\mid\mathsf L=\ell)
   =\frac{\mathcal Z_{\SAT}(\ell^{3/2})}{\cosh(\ell^{3/2})}.
\end{equation}
Thus, writing $f$ for the manuscript's scalar limit,
\begin{equation}\label{pc:f-core}
 f(x)=\int_0^\infty h_x(\ell)\mathcal Z_{\SAT}(\ell^{3/2})\,\mathrm d\ell.
\end{equation}
The same argument would establish this probability limit without
assuming the scalar limit in advance, once the analytic inputs in
Section~\ref{pc:airy} are available.

The Poisson law in~\eqref{pc:even-Poisson} is \emph{before}
conditioning on satisfiability. On the SAT side its conditional
weights, given $\mathsf L=\ell$, are instead
\begin{equation}\label{pc:SAT-X-given-L}
 \mathbb P(\mathsf X=r\mid\mathsf L=\ell,H(M)\in\SAT)
 =\frac{q_r\ell^{3r}/(2r)!}{\mathcal Z_{\SAT}(\ell^{3/2})}.
\end{equation}
Given $r$, the matching is uniform among its satisfiable matchings;
the length allocation and cycle partition are unchanged.
Exact matching enumeration gives
\begin{equation}\label{pc:q-small}
 q_1=\frac{14}{15},\qquad q_2=\frac{9\,060}{10\,395}=\frac{604}{693}.
\end{equation}
In particular these are the limiting satisfiability probabilities
conditional on $X=1$ and on $X=2$, respectively, for every fixed
window parameter. They concern whole-core excess, not SCC excess.

\paragraph{Scope of the geometric extension.}
The complete-core law retains the paths joining different SCCs,
the locations of their attachments, connections to their mirrors,
and all isolated cycle pairs. The bridge law
\eqref{pc:bridge-Beta} is one concrete additional observable.
The construction handles satisfiable and unsatisfiable kernels
jointly. It does not describe the external in- and out-basins on
the $n^{2/3}$ scale and does not prove a common intrinsic Brownian
exploration of those basins. Those remain separate limiting questions.

\endgroup

\subsection{Proof of Theorem~\ref{thm:light-dirichlet}: Dirichlet path lengths}
\label{proof:light-dirichlet}

The proof has two parts. Laplace marks on the substituted
paths determine the joint limiting law of the component totals.
Conditional on these totals and on the kernels, an exact
allocation of labelled vertices among path slots gives the
independent Dirichlet proportions. We then sum over the kernel
configurations using the excess bound already proved.
The component totals are kept joint throughout.

\subsubsection{Kernel configurations and path coordinates}
\label{dl:step-coordinates}

Fix $x\in\mathbb R$ throughout the proof, and put
$F_n=F(n,p_n(x))$, with $p_n(x)=(1+xn^{-1/3})/(2n)$.
We take $n$ large enough that $0<p_n(x)<1$.
Recall the space $\mathcal M$ of finite kernel configurations in
\eqref{kl:configuration-space}, whose elements are the
multiplicity vectors $\boldsymbol m=(m_K)_{K\in\mathfrak K}$.
The count $N_K(F_n)$ records unordered complex mirror pairs
of cubic type $K$. On satisfiable formulas, write
$\boldsymbol N_n=(N_K(F_n))_{K\in\mathfrak K}$, and let $G_n$
be the event that every complex SCC has a cubic kernel,
as in~\eqref{kl:cubic-event}.
We use the existing masses $\pi_{\boldsymbol m}(x)$ from
\eqref{kl:configuration-limit}. The joint kernel law gives
\begin{equation}\label{dl:configuration-mass}
 \mathbb P(F_n\in\SAT,G_n,\boldsymbol N_n=\boldsymbol m)
       \longrightarrow\pi_{\boldsymbol m}(x),
 \qquad
 \sum_{\boldsymbol m\in\mathcal M}\pi_{\boldsymbol m}(x)=f(x).
\end{equation}
The inclusion of $G_n$ does not change these limits, by
Theorem~\ref{thm:joint-kernel-refined}\textup{(\ref{it:kernel-cubic})}.

For each $K\in\mathfrak K$, fix a directed representative $H_K$
and number its $3r(K)$ arc slots, distinguishing parallel arcs.
For an observed mirror pair of type $K$, choose uniformly
among all identifications of either suppressed component
with $H_K$, including bijections of parallel arc slots.
For a type not isomorphic to its reversal, only one member
of the mirror pair admits such an identification.
The choices for distinct pairs are conditionally independent
given the formula. They introduce coordinates without changing
the unnumbered object.

Fix an order on $\mathfrak K$. For a configuration
$\boldsymbol m\in\mathcal M$, list its types as
$K_1,\ldots,K_k$ in this order, with repetitions, and set
\begin{equation}\label{dl:configuration-data}
 k=\sum_Km_K,\qquad
 r_j=r(K_j),\qquad e_j=3r_j,\qquad
 r(\boldsymbol m)=\sum_{j=1}^k r_j,\qquad
 \boldsymbol m!=\prod_Km_K!.
\end{equation}
Within each repeated type, order the observed mirror pairs
uniformly at random, independently of the other coordinate
choices. On $\{F_n\in\SAT,G_n,\boldsymbol N_n=\boldsymbol m\}$,
let $\ell_{n,j,h}$ be the number of implication arcs in the
path assigned to slot $h$ of pair $j$. Define
\begin{equation}\label{dl:finite-coordinates}
 \Lambda_{n,j}=\sum_{h=1}^{e_j}\ell_{n,j,h},\qquad
 Y_{n,j}=n^{-1/3}\Lambda_{n,j},\qquad
 P_{n,j,h}=\frac{\ell_{n,j,h}}{\Lambda_{n,j}}.
\end{equation}
For the representative SCC $C_j$,
$\Lambda_{n,j}=e(C_j)=v(C_j)+r_j$.
Collect these coordinates as
\[
 \boldsymbol Y_n=(Y_{n,1},\ldots,Y_{n,k}),\qquad
 \boldsymbol P_{n,j}=(P_{n,j,1},\ldots,P_{n,j,e_j}),\qquad
 \boldsymbol P_n=(\boldsymbol P_{n,1},\ldots,\boldsymbol P_{n,k}).
\]

For a Borel set $B\subseteq[0,\infty)^k$, define the finite
nonnegative measure
\begin{equation}\label{dl:finite-length-measure}
 \Xi_{n,x,\boldsymbol m}(B)
 =\mathbb P(F_n\in\SAT,G_n,\boldsymbol N_n=\boldsymbol m,\,
                         \boldsymbol Y_n\in B).
\end{equation}
Its mass includes the probability of satisfiability and of
the specified configuration; the lengths are not yet
conditioned on that event.
For nonnegative Laplace parameters
$\boldsymbol s=(s_1,\ldots,s_k)$, set
\begin{equation}\label{dl:finite-transform}
 \Phi_{n,\boldsymbol m}(x;\boldsymbol s)
   =\int_{[0,\infty)^k}e^{-\sum_{j=1}^k s_jy_j}
                         \Xi_{n,x,\boldsymbol m}(d\boldsymbol y).
\end{equation}
All probabilities include the auxiliary coordinate choices.
For $k=0$, coordinate lists are empty and the length space
is a single point.

\subsubsection{Exact Laplace marking of component lengths}
\label{dl:step-exact}
Fix $\boldsymbol m$, its list $K_1,\ldots,K_k$, and
$\boldsymbol s=(s_1,\ldots,s_k)\in[0,\infty)^k$.
Put $w=p_n(x)/(1-p_n(x))$, $\varepsilon_n=n^{-1/3}$, and
$\chi_{n,j}=e^{-s_j\varepsilon_n}$ for $1\le j\le k$.
One path with $b\ge0$ internal vertices has $b+1$ arcs.
Its length-marked generating function is therefore
\begin{equation}\label{dl:tilted-path}
 L_{n,j}(z,w)
  =\sum_{b\ge0}w^{b+1}z^b e^{-s_j\varepsilon_n(b+1)}
  =\frac{w\chi_{n,j}}{1-wz\chi_{n,j}}.
\end{equation}
In the exact kernel substitutions, a zero-internal-vertex path
has weight $w\chi_{n,j}$. Thus the simplicity corrections
of~\eqref{cw:simple-path-factors} still apply, with $L$ replaced
by $L_{n,j}$ and $w$ in the zero-internal-vertex term replaced by
$w\chi_{n,j}$.
Let $\mathcal S_{K_j}^{[s_j]}(z,w;n)$ denote the resulting SCC
series, summed over the directed isomorphism classes in $K_j$.
Equivalently,
\[
 \mathcal S_{K_j}^{[s_j]}(z,w;n)
       =\mathcal S_{K_j}(z,w\chi_{n,j}).
\]
Its extra weight is exactly $e^{-s_j\varepsilon_n e(C)}$.
Recall also the exact rational form
\begin{equation}\label{dl:marked-rational-block}
 \mathcal S_{K_j}^{[s_j]}(z,w;n)
 =\frac{w^{r_j}\chi_{n,j}^{r_j}
                    P_{K_j}(wz\chi_{n,j})}
              {(1-wz\chi_{n,j})^{e_j}},
 \qquad P_{K_j}(1)=\omega_{K_j},
\end{equation}
where $P_K$ is the polynomial in~\eqref{kl:individual-poles}
and $\omega_K$ is the compensated kernel weight
in~\eqref{eq:kernel-marked-weights}.

Introduce distinct formal colour markers
$\boldsymbol\xi=(\xi_1,\ldots,\xi_k)$ and define
\[
 \mathcal S^{(n)}(z,w;\boldsymbol\xi,\boldsymbol s)
   =\mathcal S_0(z,w)
      +\sum_{j=1}^k \xi_j\mathcal S_{K_j}^{[s_j]}(z,w;n).
\]
No other complex SCC types are allowed in this series.
With $I_0,D_0$ as in~\eqref{cw:empty-series} and
$\mathcal C_n(w)=2^nn!(1+w)^{-n(n-1)}$, the weighted source identity
\eqref{kl:exact-marked-quotient} gives the exact formula
\begin{equation}\label{dl:exact-transform}
\begin{split}
 \Phi_{n,\boldsymbol m}(x;\boldsymbol s)
 =\frac{\mathcal C_n(w)}{\boldsymbol m!}
 [z^n \xi_1\cdots\xi_k]
 \frac{
 e^{-\mathcal S^{(n)}(2z,w;\boldsymbol\xi,\boldsymbol s)/2}
           \od I_0(z,w)}{
 e^{-\mathcal S^{(n)}(z,w;\boldsymbol\xi,\boldsymbol s)}
           \od D_0(z,w)}.
\end{split}
\end{equation}
The Hadamard factors retain this model parameter $w$.
The coefficient requires every colour to be used exactly once.
For each type $K$ there are $m_K!$ bijections between its
components and its assigned colours. Dividing by
$\boldsymbol m!$ averages over exactly the random orderings
used in~\eqref{dl:finite-coordinates}.
The component total is mirror invariant, so its Laplace weight
is paid once per pair, not twice.

\subsubsection{The joint Airy--Laplace formula}
\label{dl:step-prescription}
For a subset $I\subseteq\{1,\ldots,k\}$, set
\[
 r_I=\sum_{j\in I}r_j,\qquad
 \omega_I=\prod_{j\in I}\omega_{K_j},
\]
where the compensated weights $\omega_K$ are those
of~\eqref{eq:kernel-marked-weights}.
Empty sums and products have their usual values.
For $\zeta\in\mathbb C$, $\gamma\in\{1/2,1\}$, and nonnegative shifts
$\boldsymbol b_I=(b_j)_{j\in I}$, define
\begin{equation}\label{dl:shifted-Airy}
 \mathcal B_{\gamma,I}(\zeta;\boldsymbol b_I)
  =\frac1{2\pi i}\int_{d-i\infty}^{d+i\infty}
       T^\gamma\prod_{j\in I}(T+b_j)^{-e_j}
               e^{T^3/3-\zeta T}\,dT,
 \qquad d>0.
\end{equation}
The power $T^\gamma$ uses the principal branch.
The factors $T+b_j$ have no zeros to the right of zero.
Gaussian decay on each such vertical line proves absolute
convergence, independence of $d>0$, and locally uniform
continuity in $\zeta$ and the nonnegative shifts.
In particular,
\begin{equation}\label{dl:zero-shifts}
 \mathcal B_{\gamma,I}(\zeta;\boldsymbol0)
    =\mathcal A_{\gamma-3r_I}(\zeta),
 \qquad
 \mathcal B_{\gamma,\varnothing}(\zeta)=\mathcal A_\gamma(\zeta).
\end{equation}
Here $\mathcal A_\alpha$ is the generalized Airy function
defined in~\eqref{cw:generalized-Airy}.

Define the subset-indexed numerator and denominator coefficients
by
\begin{equation}\label{dl:airy-blocks}
\begin{aligned}
 \mathcal N_I(\zeta;\boldsymbol s)
   &=(-1/2)^{|I|}4^{-r_I}\omega_I\,
     \mathcal B_{1/2,I}
       (2^{-2/3}\zeta;(2^{-1/3}s_j)_{j\in I}),\\
 \mathcal D_I(\zeta;\boldsymbol s)
   &=(-1)^{|I|}2^{-r_I}\omega_I\,
     \mathcal B_{1,I}(\zeta;(s_j)_{j\in I}).
\end{aligned}
\end{equation}
Wherever $\mathcal A_1(\zeta)\ne0$, define the quotient
coefficients recursively by
\begin{equation}\label{dl:subset-recursion}
\begin{aligned}
 \mathcal R_\varnothing(\zeta;\boldsymbol s)
   &=\frac{\mathcal A_{1/2}(2^{-2/3}\zeta)}{\mathcal A_1(\zeta)},\\
 \mathcal R_I(\zeta;\boldsymbol s)
   &=\frac{1}{\mathcal A_1(\zeta)}
       \left(\mathcal N_I(\zeta;\boldsymbol s)
          -\sum_{\varnothing\ne J\subseteq I}
             \mathcal D_J(\zeta;\boldsymbol s)
             \mathcal R_{I\setminus J}(\zeta;\boldsymbol s)
       \right),\qquad I\ne\varnothing.
\end{aligned}
\end{equation}
Define the candidate limiting transform by
\begin{equation}\label{dl:Laplace-formula}
 \Phi_{\boldsymbol m}(x;\boldsymbol s)
  =\frac{2^{-1/6}\sqrt\pi\,e^{-x^3/6}}{2\pi\,\boldsymbol m!}
     \int_{\mathbb R}e^{-i2^{-2/3}x\theta}
       \mathcal R_{\{1,\ldots,k\}}
          (-i2^{1/3}\theta;\boldsymbol s)\,d\theta.
\end{equation}
Only imaginary values of $\zeta$ occur in this outer integral;
there the Airy denominator does not vanish, as in
\eqref{kl:airy-recursion}.
For $k=0$,~\eqref{dl:Laplace-formula} reduces to $\pi_0(x)$.

\subsubsection{Transfer with the additional length marks}
\label{dl:step-transfer}
We justify~\eqref{dl:Laplace-formula}, including its constants.
Keep $x$ and $\boldsymbol m$ fixed, and fix $S<\infty$.
The Laplace parameters vary over $0\le s_j\le S$.
Extracting a squarefree colour monomial from either exponential
in~\eqref{dl:exact-transform} gives a product of the selected
SCC series, with coefficient $(-1/2)^{|I|}$ in the numerator
and $(-1)^{|I|}$ in the denominator.
Squarefree coefficients of the quotient obey the subset
recursion in~\eqref{dl:subset-recursion} before transfer as well.
There are only finitely many such terms for this fixed
configuration, and their denominator at colour degree zero
is the unchanged $B_0(z,w)$.
Lemma~\ref{cw:zero-free} therefore supplies the same coefficient
contour as in the scalar proof.

Write $a=\log(1+w)$. In the local integral of
Lemma~\ref{cw:local-lemma}, take $h=a$ for the denominator
and $h=2a$ for the numerator. The scalar Fourier argument is
$v=e^{-1}(1-\tau h^{2/3})$, where $\tau$ stays bounded on
each fixed central interval of the coefficient contour.
The local change of variable
$t=i-i(2h)^{1/3}T$ with $T=1+iu$, $u\in\mathbb R$,
gives the unmarked path argument
\[
 Z=ve^{-it}=(1-\tau h^{2/3})e^{-(2h)^{1/3}T}.
\]
For a length-marked denominator, uniformly on bounded local
contours and bounded $\boldsymbol s$,
\begin{equation}\label{dl:shift-calculation}
 \frac{1-\chi_{n,j}Z}{(2h)^{1/3}}
    =T+\frac{s_j\varepsilon_n}{(2h)^{1/3}}+o(1).
\end{equation}
The error is uniform on $|u|\le h^{-1/30}$ with a bound by
$O(h^{1/3}(1+|u|)^2)$; the small difference between $a$ and
$1/(2n)$ has the same uniform order in the shift.
Since $2na\to1$ for the fixed $x$,
\begin{equation}\label{dl:two-shift-scales}
 \frac{\varepsilon_n}{(2a)^{1/3}}\longrightarrow1,
 \qquad
 \frac{\varepsilon_n}{(4a)^{1/3}}\longrightarrow2^{-1/3}.
\end{equation}
Thus the denominator scale $h=a$ gives shifts $s_j$, while
the numerator scale $h=2a$ gives shifts $2^{-1/3}s_j$.
The factors $w^{r_I}(2h)^{-r_I}$ tend respectively to
$2^{-r_I}$ and $4^{-r_I}$.
By~\eqref{dl:marked-rational-block},
$\chi_{n,j}^{r_j}P_{K_j}(\chi_{n,j}Z)$ tends to
$P_{K_j}(1)=\omega_{K_j}$.
These observations give exactly~\eqref{dl:airy-blocks},
including the simplicity corrections.

For completeness, the local domination survives these marks.
On the shifted Fourier contour used in the local lemma,
$|Z|\le1-c_* h^{1/3}$ for a fixed positive constant $c_*$.
Because $0<\chi_{n,j}\le1$,
\[
 |1-\chi_{n,j}Z|\ge1-\chi_{n,j}|Z|
                         \ge1-|Z|\ge c_*h^{1/3}.
\]
After removal of their powers of $(2h)^{1/3}$, the inverse
path factors are therefore uniformly bounded.
On the local part, the limiting factors $T+b_j$ have real
part at least one, so~\eqref{dl:shift-calculation} permits their
expansion with a polynomially bounded error.
The Gaussian bounds~\eqref{cw:local-J-bound}--\eqref{cw:local-J0-bound}
integrate these errors and control the rest of the shifted line.
This proves the required local convergence uniformly in the
bounded length marks, without dividing by a possibly vanishing
Airy numerator.

On the separated-saddle contours, write
$T_0=\mathcal T(v)$, $\kappa=1-|T_0|$, and
$\mathcal U(v)=T_0-T_0^2/2$, as in
Lemma~\ref{cw:simple-saddle}.
Here $\mathcal T$ is the solution of $\mathcal T=ve^{\mathcal T}$
with $\mathcal T(0)=0$.
Parametrize the shifted line by $t=iT_0+\sigma$,
$\sigma\in\mathbb R$; then $Z=T_0e^{-i\sigma}$ and
\[
 |1-\chi_{n,j}T_0e^{-i\sigma}|\ge\kappa,\qquad
 |1-T_0e^{-i\sigma}|\le C\kappa+|\sigma|.
\]
The second inequality uses $|1-T_0|\le C\kappa$ on these
contours. Put $E_I=\sum_{j\in I}e_j=3r_I$.
The polynomials $P_{K_j}(\chi_{n,j}Z)$ are uniformly bounded
since $|\chi_{n,j}Z|\le1$.
For $\gamma\in\{1/2,1\}$ and bounded $h/\kappa^3$, the
Gaussian estimate~\eqref{cw:saddle-Gaussian-bound} gives
\[
 \frac{\kappa^{-E_I}}{\sqrt h}
 \int_{\mathbb R}e^{-\kappa\sigma^2/(2h)}
                         (C\kappa+|\sigma|)^\gamma\,d\sigma
 \le C_I\kappa^{\gamma-E_I-1/2}.
\]
Consequently the normalized Fourier integral for the product
of the SCC series indexed by $I$ is bounded in modulus by
\begin{equation}\label{dl:marked-saddle-bound}
 C_I w^{r_I}e^{-\operatorname{Re}\mathcal U(v)/h}
                       \kappa^{\gamma-E_I-1/2}.
\end{equation}
The bounded factor $e^{cZ}$ of the base Fourier integral
is absorbed in $C_I$. This is an absolute bound, valid
even where a polynomial amplitude vanishes.
Combining it with the unchanged lower bound for $B_0$
gives the same quotient bounds as in the scalar proof.
In each quotient term, the phase still cancels to the mixed
phase~\eqref{cw:mixed-phase}; length marks have altered only
the amplitude.
Consequently~\eqref{cw:envelope} supplies an integrable
normalized bound
\[
 C_{x,S,\boldsymbol m}(1+|\theta|)^{M_{\boldsymbol m}}
                   e^{-c_{\boldsymbol m}|\theta|^{3/2}}
\]
on the intermediate arc, and the far arc is exponentially
small. The constants may depend on $x,S,\boldsymbol m$, but not
on $n$ or the Laplace parameters in $[0,S]^k$.

The normalization~\eqref{cw:normalization-limits} is unchanged.
Integration on a fixed central interval, followed by control
of its complement with this bound, proves
\begin{equation}\label{dl:transform-convergence}
 \sup_{\boldsymbol s\in[0,S]^k}
 |\Phi_{n,\boldsymbol m}(x;\boldsymbol s)
             -\Phi_{\boldsymbol m}(x;\boldsymbol s)|
        \longrightarrow0.
\end{equation}
At $\boldsymbol s=\boldsymbol0$, the squarefree colour extraction
agrees with the kernel markers of the preceding theorem.
Indeed, replacing each $u_K$ by the sum of its assigned colours
multiplies the coefficient of $\boldsymbol u^{\boldsymbol m}$
by $\boldsymbol m!$.
Using~\eqref{dl:zero-shifts} therefore gives
\begin{equation}\label{dl:transform-mass}
 \Phi_{\boldsymbol m}(x;\boldsymbol0)
                     =\pi_{\boldsymbol m}(x).
\end{equation}

\subsubsection{A bound for all nonnegative Laplace parameters}
\label{dl:step-large-marks}
We also need to exclude a limiting total length of zero.
For this purpose we establish a bound on the limiting integrals
uniformly for all $s_j\ge0$.
For $\zeta$ on the imaginary axis with $|\zeta|\ge1$, move
the contour in~\eqref{dl:shifted-Airy} to the vertical line
through $T_0=\sqrt\zeta$, using the principal square root.
Its real part is positive and comparable to $|\zeta|^{1/2}$.
On $T=T_0+it$,
\[
 \frac{T^3}{3}-\zeta T
   =-\frac23\zeta^{3/2}-T_0t^2-\frac{i}{3}t^3.
\]
For every nonnegative $b$, $|T+b|\ge|T|$ on this line.
Writing $E_I=\sum_{j\in I}e_j$, Gaussian integration thus gives
\begin{equation}\label{dl:shifted-Airy-bound}
 |\mathcal B_{\gamma,I}(\zeta;\boldsymbol b_I)|
 \le C_I |\zeta|^{(\gamma-E_I)/2-1/4}
                  e^{-\frac23\operatorname{Re}\zeta^{3/2}},
 \qquad b_j\ge0,\quad |\zeta|\ge1.
\end{equation}
One obtains the displayed power by scaling
$t=|\zeta|^{-1/4}v$; for a negative algebraic exponent use
$|T|\ge\operatorname{Re}T_0$, and for a positive exponent use
$|T|\le|T_0|+|t|$ and Gaussian moments.
The contour move crosses neither a pole nor the principal
branch cut. On bounded imaginary intervals, the line
$\operatorname{Re}T=1$ gives a bound uniform in all shifts.

The classical Airy asymptotics used in~\eqref{cw:Airy-large}
also give a matching lower bound for $|\mathcal A_1(\zeta)|$
on the unbounded parts of this imaginary axis.
Expand~\eqref{dl:subset-recursion} into its finite quotient
terms. Each term has one numerator block, several denominator
blocks, and the corresponding power of $\mathcal A_1$ below
the fraction. Their exponential factors combine to
$\exp(\operatorname{Re}\zeta^{3/2}/3)$, exactly as in the
scalar quotient. It follows that, for fixed $\boldsymbol m$,
\begin{equation}\label{dl:uniform-Laplace-envelope}
 \left|\mathcal R_{\{1,\ldots,k\}}
             (-i2^{1/3}\theta;\boldsymbol s)\right|
 \le C_{\boldsymbol m}(1+|\theta|)^{M_{\boldsymbol m}}
                  e^{-c_{\boldsymbol m}|\theta|^{3/2}},
 \qquad \boldsymbol s\in[0,\infty)^k.
\end{equation}
This proves absolute convergence of~\eqref{dl:Laplace-formula}
and its continuity in the finite nonnegative Laplace
parameters, in particular at $\boldsymbol s=\boldsymbol0$.

Fix an index $j$. On a fixed vertical contour, any block
containing $j$ tends to zero as $s_j\to\infty$, by dominated
convergence in~\eqref{dl:shifted-Airy}.
Each term of the finite quotient expansion for the full set
contains that index in exactly one block.
Using~\eqref{dl:uniform-Laplace-envelope} in the outer integral
therefore shows
\begin{equation}\label{dl:no-zero-transform}
 \Phi_{\boldsymbol m}(x;t\boldsymbol e_j)
          \longrightarrow0\qquad(t\to\infty),
\end{equation}
where $\boldsymbol e_j$ is the $j$th coordinate unit vector.

\subsubsection{Existence of the joint law of positive total lengths}
\label{dl:step-length-law}

The transforms in~\eqref{dl:finite-transform} are those of
nonnegative measures of mass at most one. We first prove
tightness. For $t,B>0$,
\begin{equation}\label{dl:Laplace-tightness}
 \Xi_{n,x,\boldsymbol m}
       \{\boldsymbol y:\textstyle\sum_jy_j>B\}
 \le
 \frac{\Phi_{n,\boldsymbol m}(x;\boldsymbol0)
       -\Phi_{n,\boldsymbol m}(x;t\boldsymbol1)}
      {1-e^{-tB}},
\end{equation}
where $\boldsymbol1=(1,\ldots,1)\in\mathbb R^k$.
Indeed, on the event in the left-hand side,
$1-e^{-t\sum_jy_j}\ge1-e^{-tB}$.
By~\eqref{dl:transform-convergence} and continuity at zero,
choosing $t$ small makes the limiting numerator arbitrarily
small. With this $t$ fixed, choose $B$ so that the denominator
is at least $1/2$. This proves tightness.

Every subsequential weak limit has mass
$\pi_{\boldsymbol m}(x)$ by~\eqref{dl:transform-mass}, and
Laplace transform~\eqref{dl:Laplace-formula}.
This transform determines a finite measure uniquely.
Indeed, the change $y_j\mapsto e^{-y_j}$ sends it to a
measure on $[0,1]^k$ whose polynomial moments are its Laplace
transform values at nonnegative integer vectors.
Polynomials are uniformly dense in the continuous functions
on that compact cube. Thus the whole sequence converges to
a unique nonnegative measure $\Xi_{x,\boldsymbol m}$, with
\begin{equation}\label{dl:limit-transform-definition}
 \Phi_{\boldsymbol m}(x;\boldsymbol s)
  =\int_{[0,\infty)^k}e^{-\sum_{j=1}^ks_jy_j}
                           \Xi_{x,\boldsymbol m}(d\boldsymbol y).
\end{equation}
This also proves that the explicit Airy expression is the
Laplace transform of a nonnegative measure.

By bounded convergence in this limiting measure and
\eqref{dl:no-zero-transform},
\[
 \Xi_{x,\boldsymbol m}\{y_j=0\}
   =\lim_{t\to\infty}\Phi_{\boldsymbol m}(x;t\boldsymbol e_j)=0.
\]
Hence $\Xi_{x,\boldsymbol m}$ is supported on $(0,\infty)^k$
and has total mass $\pi_{\boldsymbol m}(x)$.
For $k=0$, it is the mass $\pi_{\boldsymbol0}(x)=\pi_0(x)$
at the empty tuple.

We also need that a finite-size total is rarely small on
the scale $n^{1/3}$. For $k\ge1$,
\begin{equation}\label{dl:small-totals}
 \lim_{\delta\downarrow0}\limsup_{n\to\infty}
 \mathbb P(F_n\in\SAT,G_n,\boldsymbol N_n=\boldsymbol m,\,
                           \min_jY_{n,j}\le\delta)=0.
\end{equation}
For a single coordinate, the probability is at most
$\exp(1)\Phi_{n,\boldsymbol m}(x;\delta^{-1}\boldsymbol e_j)$.
First use~\eqref{dl:transform-convergence} with that fixed
parameter, then~\eqref{dl:no-zero-transform}, and sum over
the $k$ coordinates. For $k=0$, there is no small-total event.

\subsubsection{Exact conditional allocation among path slots}
\label{dl:step-compositions}
Consider a representative kernel $H$ with $e$ numbered arc
slots. If its expanded SCC has total path
length $\Lambda$, it has
\[
 N=\Lambda-e
\]
internal path vertices. Write $b_h=\ell_h-1$ for the number
in slot $h$, where $\ell_h$ is that path's arc length.
The admissible vectors form
\begin{equation}\label{dl:admissible-compositions}
\begin{split}
 \mathcal C_H(N)=\{\boldsymbol b\in\mathbb Z_{\ge0}^e:
 &\ \sum_hb_h=N;\quad b_h\ge1\text{ on a loop slot};\\
 &\ \text{at most one }b_h=0\text{ in each parallel bundle}\}.
\end{split}
\end{equation}
These are exactly the simplicity restrictions of
\eqref{cw:simple-path-factors}.

Under $\{F_n\in\SAT,G_n,\boldsymbol N_n=\boldsymbol m\}$,
conditional on the ordered total lengths, the internal-vertex
vectors in different SCC pairs are independent and each is
uniform on
$\mathcal C_{H_{K_j}}(\Lambda_{n,j}-e_j)$.

First account for the auxiliary identifications.
If $m_{uv}(H)$ counts the arcs from $u$ to $v$ in $H$,
the number of identifications of an isomorphic directed kernel
with $H$, including parallel arc slots, is
\[
 |\operatorname{Aut}_V(H)|\prod_{u,v}m_{uv}(H)!.
\]
For a mirror pair, this number is doubled if $H$ is isomorphic
to its reversal, since either member may then be chosen; it is
unchanged otherwise. It depends only on $H$, even when an
expansion has fewer automorphisms than its kernel.
Thus every realization together with a specified identification
receives the same auxiliary factor.

To prove the composition claim, further fix the literal sets
of all SCCs, the chosen representative of each complex mirror
pair, and the literal labels assigned to the vertices of its
fixed kernel representative. Also fix all clauses other than
those internal to these complex pairs. In particular, this
fixes every clause whose implication arcs join distinct SCCs,
including clauses between the two members of a mirror pair.
For any admissible vector in one pair, distributing the $N$
distinct remaining labels into the numbered ordered paths
can be done in exactly $N!$ ways, independently of the vector.
The realization with its specified kernel identification
determines these label sequences uniquely; the simplicity
restrictions exclude indistinguishable unsubdivided parallel
paths.
The internal clause count is always $N+e$.
Each internal implication arc in the chosen representative
specifies one clause, with its mirror arc forced; hence all
these realizations have the same Bernoulli probability.
The number of absent possible internal clauses is constant
as well.

Changing these internal paths does not change the SCC
partition: each substituted kernel remains strongly connected,
and the condensation depends only on the fixed external arcs.
Consequently satisfiability, the event $G_n$ and the
configuration $\boldsymbol N_n=\boldsymbol m$ are also
unchanged, since they depend only on this partition, the
fixed literal sets and the kernel types.
The sets of underlying variables in distinct mirror pairs
are disjoint, so the label assignments and their counts
multiply across pairs.
The constant identification factors computed above ensure
that these symmetries do not bias the numbered path slots.
Thus every tuple of admissible vectors has the same conditional
weight, proving the claimed product law.
Since this product law depends on the additional conditioning
only through the kernel types and the totals, averaging over
that additional information preserves it.

\subsubsection{Dirichlet proportions and their independence}
\label{dl:step-Dirichlet}
Let
\[
 \Delta_{e-1}
  =\{(p_1,\ldots,p_e)\in[0,1]^e:\textstyle\sum_hp_h=1\},
 \qquad
 D_e=\operatorname{Dirichlet}
          (\underbrace{1,\ldots,1}_{e\text{ entries}}).
\]
Thus $D_e$ is the uniform probability law on the simplex
$\Delta_{e-1}$. Let $U_{e,N}$ be a random vector uniform on the unrestricted
weak compositions of $N$ into $e$ parts. There are
$\binom{N+e-1}{e-1}$ such compositions.
Writing $U_{e,N}=(b_1,\ldots,b_e)$, for any given slot
and any two distinct slots, respectively,
\[
 \mathbb P(b_h=0)=\frac{e-1}{N+e-1},\qquad
 \mathbb P(b_h=b_{h'}=0)
   =\frac{(e-1)(e-2)}{(N+e-1)(N+e-2)}.
\]
Here $e\ge3$ for the complex cubic kernels under consideration.
A union bound over loop slots and parallel-slot pairs gives
\begin{equation}\label{dl:simplicity-tv}
 d_{\mathrm{TV}}\bigl(
      \mathcal L(U_{e,N}),
      \mathcal L(U_{e,N}\mid U_{e,N}\in\mathcal C_H(N))\bigr)
  =\mathbb P(U_{e,N}\notin\mathcal C_H(N))
        \le\frac{C_H}{N+1},
\end{equation}
whenever $\mathcal C_H(N)$ is nonempty.
The constant $C_H$ depends only on $H$.

We also give a coupling proving convergence to the continuous
simplex law. Let $\boldsymbol U\sim D_e$ and, conditional
on $\boldsymbol U$, draw
$\boldsymbol B\sim\operatorname{Multinomial}(N,\boldsymbol U)$.
Here simplex integration uses the coordinates
$d\boldsymbol u=du_1\cdots du_{e-1}$, with
$u_e=1-\sum_{h<e}u_h$. Successive beta integrations give
\[
 \mathbb P(\boldsymbol B=\boldsymbol b)
 =\frac{N!}{\prod_hb_h!}(e-1)!
     \int_{\Delta_{e-1}}\prod_hu_h^{b_h}\,d\boldsymbol u
 =\frac{N!(e-1)!}{(N+e-1)!}.
\]
Thus $\boldsymbol B$ has the same law as $U_{e,N}$.
Write $\boldsymbol1_e=(1,\ldots,1)\in\mathbb R^e$.
For $N\ge1$, conditional variances and Cauchy--Schwarz yield
\[
 \mathbb E\|\boldsymbol B/N-\boldsymbol U\|_1
       \le\sqrt{e/N},\qquad
 \left\|\frac{\boldsymbol B+\boldsymbol1_e}{N+e}
                        -\frac{\boldsymbol B}{N}\right\|_1
       \le\frac{2e}{N+e}.
\]
Couple the admissible composition law to $U_{e,N}$ using
\eqref{dl:simplicity-tv}.
If $\widetilde{\boldsymbol B}$ is the admissible composition
in this coupling, its path-proportion vector is
$\boldsymbol P=(\widetilde{\boldsymbol B}+\boldsymbol1_e)/(N+e)$.
Since the simplex has $\ell^1$ diameter at most two,
the coupling to $\boldsymbol U\sim D_e$ satisfies, for $N\ge1$,
\begin{equation}\label{dl:Dirichlet-coupling}
 \mathbb E\|\boldsymbol P-\boldsymbol U\|_1
  \le\sqrt{e/N}+\frac{2e}{N+e}+\frac{2C_H}{N+1}
  \le\frac{C'_H}{\sqrt{N+1}}.
\end{equation}
The final bound includes $N=0$ after increasing $C'_H$;
the preceding expression is used only for $N\ge1$.

For a fixed configuration, apply this coupling independently
to the $k$ conditional composition laws.
The resulting Dirichlet vectors have their fixed product law
conditional on every vector of totals, so they are independent
of those totals.
On $\min_jY_{n,j}\ge\delta$, the number of internal vertices
in pair $j$ is
$\Lambda_{n,j}-e_j\ge\delta n^{1/3}-e_j$.
Hence the expected coupling error
tends uniformly to zero for each fixed $\delta>0$.
The complementary event is negligible by~\eqref{dl:small-totals}.
Together with the weak convergence of the totals, this proves
the following weak convergence of finite measures:
\begin{equation}\label{dl:factorized-stratum}
\begin{split}
 &\mathbb P(F_n\in\SAT,G_n,\boldsymbol N_n=\boldsymbol m,\,
                    (\boldsymbol Y_n,\boldsymbol P_n)\in\cdot)\\
 &\qquad\Longrightarrow
   \Xi_{x,\boldsymbol m}(d\boldsymbol y)
           \prod_{j=1}^kD_{e_j}(d\boldsymbol p_j).
\end{split}
\end{equation}
For example, for any bounded Lipschitz function $g$ of the
total lengths and all the proportions, compare its expectation
under the coupling, and then integrate
$\int g(\boldsymbol y,\boldsymbol p)\prod_jD_{e_j}(d\boldsymbol p_j)$
against the converging length measure.
In particular, if $\pi_{\boldsymbol m}(x)>0$, the joint
total-length law conditional on this configuration is
$\Xi_{x,\boldsymbol m}/\pi_{\boldsymbol m}(x)$, whose Laplace
transform is
$\Phi_{\boldsymbol m}(x;\boldsymbol s)/\pi_{\boldsymbol m}(x)$.
The proportions have the product law $\prod_jD_{e_j}$,
independently of all these totals. No factorization of
$\Xi_{x,\boldsymbol m}$ across its $k$ coordinates has been used.

\subsubsection{Mixing the configurations and recovering path lengths}
\label{dl:step-mixing}

To express joint convergence while retaining repeated
components, first keep the auxiliary orderings and numberings.
For each $\boldsymbol m$, use the coordinate space
\[
 \mathcal E_{\boldsymbol m}
   =[0,\infty)^k\times\prod_{j=1}^k\Delta_{e_j-1}.
\]
Take the countable disjoint union over $\boldsymbol m\in\mathcal M$.
Within each stratum use the sum of the coordinate
$\ell^1$ distances, truncated at one; put distinct strata at
distance one. The empty configuration is a single point.
This is a complete separable metric space; in particular,
bounded Lipschitz test functions determine weak convergence.

Define the candidate conditional limiting law on this space by
\begin{equation}\label{dl:full-limit-law}
 \frac1{f(x)}\,
   \Xi_{x,\boldsymbol m}(d\boldsymbol y)
       \prod_{j=1}^kD_{e_j}(d\boldsymbol p_j)
 \qquad\text{on the stratum }\boldsymbol m.
\end{equation}
Its total mass is one, since
\[
 \sum_{\boldsymbol m\in\mathcal M}
       \Xi_{x,\boldsymbol m}((0,\infty)^k)
   =\sum_{\boldsymbol m\in\mathcal M}\pi_{\boldsymbol m}(x)
   =f(x).
\]
Here the empty tuple has its mass when $k=0$.
The kernel marginal is $\pi_{\boldsymbol m}(x)/f(x)$,
exactly the law of Theorem~\ref{thm:joint-kernel-law}.

We justify passage from a fixed configuration to this mixture.
For an integer cutoff $Q\ge0$, there are only finitely many
configurations with $r(\boldsymbol m)\le Q$, by
\eqref{kl:configuration-strata}. Their convergence is
\eqref{dl:factorized-stratum}.
Choose $A>|x|$, and let $C_A<\infty$ and $\rho_A>1$ be the
constants in the previous excess bounds.
The omitted finite-size mass on satisfiable formulas is at most
\begin{equation}\label{dl:mixture-tail}
 \mathbb P(F_n\in\SAT,G_n^{\mathrm c})
       +\mathbb P(F_n\in\SAT,R>Q)
 \le o(1)+C_A\rho_A^{-(Q+1)}.
\end{equation}
The first term tends to zero by
Theorem~\ref{thm:joint-kernel-refined}\textup{(\ref{it:kernel-cubic})};
the second is bounded by~\eqref{eq:critical-finite-EM}.
The same excess-tail bound holds for the limiting masses
by~\eqref{kl:limit-unnormalized-em}.
For bounded Lipschitz test functions of modulus at most one,
first let $n\to\infty$
at fixed $Q$, then let $Q\to\infty$. Finally divide by
$\mathbb P(F_n\in\SAT)\to f(x)>0$.
This proves joint convergence, conditional on satisfiability,
of the cubic kernel counts, their total lengths and their
path proportions to~\eqref{dl:full-limit-law}.
Configurations of zero limiting mass play no role in this
mixture; no conditioning on such a configuration is needed.

For a fixed configuration, the map
\[
 (\boldsymbol y,\boldsymbol p)
       \longmapsto (y_jp_{j,h})_{1\le j\le k,\ 1\le h\le e_j}
\]
is continuous, and its finite-size coordinates are exactly
$n^{-1/3}\ell_{n,j,h}$ by~\eqref{dl:finite-coordinates}.
Forgetting the auxiliary choices amounts to taking the
quotient by the finite permutations of equal-type components,
kernel symmetries and mirror reversal. These quotient maps
are continuous on each stratum. Equivalently, the distance
between two such unnumbered configurations in a fixed stratum
can be taken as the minimum coordinate distance over these
finite identifications.
Repeated components retain their multiplicities under this
projection.

The limiting totals are strictly positive by
\eqref{dl:no-zero-transform} and
\eqref{dl:limit-transform-definition}. Each Dirichlet vector
has strictly positive coordinates almost surely, since its
uniform simplex law assigns zero mass to the boundary.
Consequently all limiting path lengths are strictly positive.
Conditional on the kernel configuration, they are generated
by sampling the joint total-length law
$\Xi_{x,\boldsymbol m}/\pi_{\boldsymbol m}(x)$ and independent
Dirichlet vectors, as asserted in the theorem.
The collection is almost surely finite because every
$\boldsymbol m\in\mathcal M$ has finite support and finite
multiplicities.

Finally, formulas with a noncubic complex kernel have
conditional probability tending to zero. Ignoring their
cubic coordinates in the intermediate measures
\eqref{dl:finite-length-measure} therefore does not change
the limit of the cubic collection in the statement.
This proves all assertions of Theorem~\ref{thm:light-dirichlet}.
\qed

\subsubsection{Dirichlet proportions in contradictory SCCs}
\label{sec:contradictory-dirichlet-proof}

The following argument concerns contradictory SCCs and does not
condition the formula on satisfiability. It applies both to the
independent-clause model and to the uniform model with distinct
legal clauses. All degrees used in constructing an SCC kernel are
internal to that SCC.

Fix a realizable cubic self-mirror directed kernel $K$ of physical
excess $q\ge1$. Its vertex and arc counts are $4q$ and $6q$.
The complement-reversal involution acts freely on its arc slots,
which form $d=3q$ orbits. Number these orbits and choose one arc
representative in each. For an expanded SCC $C$ of type $K$, let
$b_j$ count internal literal vertices on the representative path
in orbit $j$. The mirror path has the same number. Thus, writing
$N=\sum_{j=1}^d b_j$,
\begin{equation}\label{eq:contra-size-identities}
 |\operatorname{Var}(C)|=2q+N,\qquad
 v(C)=4q+2N,\qquad e(C)=6q+2N.
\end{equation}
Here $\operatorname{Var}(C)$ denotes the underlying variables of
its literals. The one-sided internal total is $N$; the one-sided
arc total is $N+d$.

The freeness on arc slots follows from realizability. The mirror
of a maximal path with internal type $(1,1)$ is another such path.
If the two paths shared an internal vertex, the uniqueness of its
internal predecessor and successor would make the paths coincide.
A path equal to its reversed complement would have either a
self-complementary middle vertex, which is impossible, or a middle
arc $u\to\bar u$, which comes from a forbidden one-variable clause.
Thus every internal variable contributes one literal to a chosen
representative path and its complement to the mirror path.

Choose kernel coordinates uniformly among the isomorphisms that
respect complement-reversal and the numbered arc slots. The number
of such isomorphisms depends only on $K$, not on the subdivisions.
This convention prevents automorphisms from biasing path coordinates.

\begin{lemma}[Uniform allocations in a contradictory SCC]
\label{lem:contra-uniform-allocations}
Fix the underlying variable set of $C$, its numbered kernel $K$,
and the assignment of literal labels to the kernel vertices.
Fix also every clause not internal to $C$ and the SCC partition.
Under either clause model, conditional on this information whenever
it has positive probability, $\boldsymbol b=(b_1,\ldots,b_d)$ is
uniform on a set $\mathcal A_K(N)$ of admissible weak compositions
of $N$. This set depends only on $K$ and $N$ and satisfies
\begin{equation}\label{eq:contra-composition-sandwich}
 \{\boldsymbol b\in\mathbb Z_{\ge1}^d:\textstyle\sum_j b_j=N\}
 \subseteq\mathcal A_K(N)
 \subseteq
 \{\boldsymbol b\in\mathbb Z_{\ge0}^d:\textstyle\sum_j b_j=N\}.
\end{equation}
Consequently, if $U_{d,N}$ is uniform on all weak compositions,
\begin{equation}\label{eq:contra-tv-compositions}
 d_{\rm TV}\bigl(\mathcal L(\boldsymbol b),U_{d,N}\bigr)
 \le \min\left\{1,\frac{d(d-1)}{N+d-1}\right\}.
\end{equation}
For several contradictory SCCs, these conditional allocation laws
form a product. Averaging over the exterior clauses, labels and
other SCC data preserves this product law, conditional on the
internal kernel types and totals. Selection of components may use
these data but must not depend on their internal proportions.
\end{lemma}

\begin{proof}
There are $N$ internal underlying variables after the $2q$ kernel
variables have been fixed. For a prescribed allocation vector,
assign the internal variables to the ordered representative paths.
There are $N!$ such assignments: order the variables, then cut the
order into the prescribed blocks. Each variable has two choices
of literal on its representative path, giving an additional factor
$2^N$. The mirror paths are then forced. Thus the number of
coordinate-decorated realizations is exactly
\begin{equation}\label{eq:contra-label-count}
 2^N N!,
\end{equation}
independently of the allocation vector, whenever the vector is legal.

Legality here means that the expanded physical clauses use distinct
variables and have no repetitions. If every $b_j\ge1$, each path
contains its own internal variables, disjoint from the kernel
variables and from all other path orbits. All such expansions are
legal. In particular a kernel loop, a kernel arc between complementary
literals, or parallel kernel arcs cause no violation after these
subdivisions. Possible violations therefore lie only on faces
where some $b_j=0$. This proves the sandwich.

All realizations have exactly $N+d$ internal clauses, namely half
of the directed arcs in~\eqref{eq:contra-size-identities}. Under
the independent-clause model their internal Bernoulli weights are
equal, including the factors for absent clauses. Under the uniform
model their weights are equal because the exterior clauses are
fixed and the internal clause count is constant.

The SCC condition introduces no further weight. Every expansion
of the strongly connected kernel is strongly connected on the
same literal set. The exterior arcs and the SCC condensation are
unchanged, since reachability between any two literals of $C$
is complete before and after the replacement. Hence no exterior
component can merge with $C$ in one expansion but not another.
Together with~\eqref{eq:contra-label-count}, this proves uniformity.
The fixed number of kernel identifications cancels in normalization.

The total number of weak compositions is $\binom{N+d-1}{d-1}$.
For a uniform weak composition,
$\mathbb P(b_j=0)=(d-1)/(N+d-1)$.
The inadmissible set is contained in the union of these $d$ faces.
Since the admissible law is the uniform weak-composition law
conditioned to be admissible, its total variation distance from
that law equals the probability of the inadmissible set. The union
bound proves~\eqref{eq:contra-tv-compositions}.

Distinct contradictory SCCs have disjoint underlying variable
sets. Their assignment counts multiply, and changing any of their
internal expansions preserves the same condensation. This proves
the product statement. Its factors depend on the conditioning
information only through the internal kernel types and totals;
therefore averaging over the remaining information preserves it.
\end{proof}

\begin{corollary}[Contradictory Dirichlet proportions]
\label{cor:contradictory-dirichlet}
In either clause model, consider a contradictory SCC with fixed
cubic kernel $K$ and internal total $N$. As $N\to\infty$,
\begin{equation}\label{eq:contra-Dirichlet}
 \mathcal L\left(\frac{b_1}{N},\ldots,\frac{b_d}{N}
                  \,\middle|\,K,N\right)
 \Longrightarrow \operatorname{Dirichlet}(1^d),\qquad d=3q.
\end{equation}
The convergence is uniform over the ambient formula size and the
exterior conditioning allowed in
Lemma~\ref{lem:contra-uniform-allocations}.
The same conclusion holds for arc proportions
$((b_j+1)/(N+d))_{j=1}^d$.

Consequently, in a joint critical limit with positive rescaled
component totals, the proportion vectors of finitely many selected
contradictory SCCs are independent, conditional on their internal
kernels, and independent of the entire vector of component totals.
Each component of physical excess $q$ has the law in
\eqref{eq:contra-Dirichlet}, irrespective of its kernel type.
The complete-core limit of Theorem~\ref{pc:global} supplies these
positive totals in the independent-clause model, conditional on
any realizable fixed cubic contradictory type being present.
\end{corollary}

\begin{proof}
For $\boldsymbol B\sim U_{d,N}$, nonnegative integers $k_j$, and
$k=\sum_jk_j$, differentiation of $(1-z)^{-d}$ gives
\[
 \mathbb E\prod_{j=1}^d(B_j)_{k_j}
 =(N)_k\frac{\prod_{j=1}^d k_j!}{(d)_k},
\]
where $(B_j)_{k_j}$ and $(N)_k$ are falling factorials, whereas
$(d)_k=d(d+1)\cdots(d+k-1)$ is rising. Dividing by $N^k$
gives in the limit the moments
\[
 \frac{\Gamma(d)}{\Gamma(d+k)}\prod_{j=1}^d\Gamma(k_j+1)
\]
of $\operatorname{Dirichlet}(1^d)$. Polynomial approximation on
the compact simplex identifies the weak limit. The total variation
bound transfers it to the admissible allocations.
Also
\[
 \sum_{j=1}^d\left|\frac{b_j+1}{N+d}-\frac{b_j}{N}\right|
 \le\frac{2d}{N+d},
\]
so arc and internal-vertex proportions have the same limit.
All bounds depend on $d,N$ only.

For random totals tending to infinity, first restrict all totals
to be at least $A$, apply the uniform conditional convergence,
then let $A\to\infty$. The product statement in the lemma gives
independent Dirichlet vectors. Their conditional limiting law does
not depend on the totals, which proves independence from the entire
vector of totals. This argument also proves independence from any
other retained conditioning data for which the lemma applies.

For the last assertion, the whole-core limit has an almost surely
finite clause kernel and strictly positive slot lengths. A
contradictory SCC in this kernel expands using a nonempty set of
these slots. After suppressing its internal type $(1,1)$ vertices,
its total internal length therefore has a strictly positive limit.
Any fixed realizable $K$ occurs with positive limiting probability:
its physical clause kernel is a possible matching at excess $q$,
and that matching has positive conditional probability in
Theorem~\ref{pc:global}. On this event it is the only complex SCC;
isolated cycle components do not create further contradictions.
Convergence of the finite kernel and positive slot lengths makes
selection of such components stable. The preceding conditional
argument applies.
\end{proof}

\paragraph{Pooling components and the distribution plotted in Figure~\ref{fig:contradictory-dirichlet}.}
The same conclusion applies when each observed component is given
one unit of weight, rather than each formula. At fixed $q$, there
are finitely many cubic kernel types and all have $d=3q$ orbits.
Their angular limits are identical, so mixing their types does not
change the Dirichlet law. Mixing window parameters likewise does
not change this law, provided the selected internal totals tend to
infinity. This requirement can be imposed directly by conditioning
on the totals; it does not require a new Airy calculation.

For completeness, under either critical clause model, for every
fixed $A$,
\begin{equation}\label{eq:contra-small-count}
 \mathbb E\#\{C:\ C\text{ contradictory of physical excess }q,
                       \ K(C)\text{ cubic},\ N(C)\le A\}
 =O_{q,A}(n^{-q}).
\end{equation}
Indeed an SCC on $v=2q+N$ underlying variables contains $v+q$
internal clauses. For bounded $v$, a union bound over variable sets
and clause sets is $O(n^v n^{-(v+q)})$. In the fixed-size model,
the probability of including any prescribed $v+q$ clauses is
$(m)_{v+q}/(2n(n-1))_{v+q}=O(n^{-(v+q)})$.
Thus component-weighted pooling also has totals tending to infinity
whenever the expected number of target components is bounded away
from zero. The whole-core theorem guarantees this nondegeneracy in
the independent-clause model. The exact conditional allocation
lemma itself applies to the fixed-size simulations as well.

If $M$ is the largest proportion and $d=3q$, its limiting CDF is
\begin{equation}\label{eq:contra-largest-cdf-explicit}
 \mathbb P(M\le t)
 =\sum_{j=0}^d(-1)^j\binom dj(1-jt)_+^{d-1},\qquad0\le t\le1.
\end{equation}
Inclusion--exclusion proves this formula: for any $j$ specified
coordinates of a uniform simplex point, the probability that all
exceed $t$ is $(1-jt)_+^{d-1}$, by translation and simplex-volume
scaling. This is the theoretical curve used for $q=1$ and $q=4$.

\paragraph{What is, and is not, held fixed.}
The conditioning retains the internal SCC kernels and their totals.
It does not retain the complete-core kernel or the positions of
exterior attachments along the internal SCC paths. Fixing those
additional data can split one internal path into several slots,
and Dirichlet aggregation then adds their parameters. The direct
allocation argument above averages over these positions and proves
the unit parameters without assuming that aggregation alone
preserves them. Nor does it assert an exactly continuous Dirichlet
law at finite $N$: the exact finite-size law is a uniform admissible
lattice composition.

\subsection{The limiting MAX2SAT deficit}
\label{proof:max2sat-deficit}
\subsubsection{The MAX2SAT deficit from the complete core}
\label{sec:max2sat-core-deficit}

For a clause multiset $G$, let $\Delta(G)$ be its minimum number
of unsatisfied clause occurrences over all truth assignments.
Equivalently, it is the minimum number of clause occurrences whose
deletion makes $G$ satisfiable. This extends the definition for the
original legal formula to the reduced clause kernel. A repeated
clause retains its multiplicity, a unit clause is represented by
$(a\vee a)$, and a tautological clause contributes no deficit.

\begin{lemma}[The reductions preserve the deficit]
\label{lem:deficit-core-invariance}
Let $F_C$ be the pure literal core of $F$, and let $H(F)$ be its
finite clause kernel, with slots and multiplicities retained and
isolated all-$(1,1)$ cycle components removed. Then
\begin{equation}\label{eq:deficit-core-invariance}
 \Delta(F)=\Delta(F_C)=\Delta(H(F)).
\end{equation}
\end{lemma}

\begin{proof}
First delete all clauses containing a pure literal. Every assignment
of the remaining variables extends by setting that literal true,
which satisfies all deleted clauses. Conversely, restriction of any
assignment cannot increase its number of satisfied deleted clauses
beyond their total count. The minimum number of violations is
therefore unchanged. Iterate to obtain the first equality.

Now suppose $u$ occurs once positively and once negatively, in two
distinct clause occurrences $(a\vee u)$ and $(\bar u\vee b)$.
Neither $a$ nor $b$ uses the variable $u$. For every fixed assignment
$s$ of the other variables,
\begin{equation}\label{eq:deficit-resolution-identity}
 \min_{u\in\{0,1\}}
 \left(\mathbf1_{\{s\not\models a\vee u\}}
       +\mathbf1_{\{s\not\models\bar u\vee b\}}\right)
 =\mathbf1_{\{s\not\models a\vee b\}}.
\end{equation}
If either $a$ or $b$ is true, both clauses can be satisfied; if both
are false, exactly one violation is unavoidable. All other clause
occurrences are unaffected. Minimizing over $s$ proves preservation
of the deficit by resolution. The identity includes the cases
$a=b$ and $a=\bar b$, giving a unit or tautological resolvent.
Any resolvent identical to an existing clause must remain a separate
clause occurrence.

An isolated component in which every variable occurs once in each
polarity is satisfiable. For example, its variable--clause incidence
multigraph is $2$-regular and has a perfect matching. Set each
variable to satisfy its matched clause; all clauses are satisfied.
This also covers an isolated tautological one-variable component.
Such components contribute zero deficit and can be removed. Repeated
resolution and their removal prove the second equality.
\end{proof}

For $r\ge0$, let $M_r$ be uniform on the perfect matchings
$\mathfrak P_r$ used in Theorem~\ref{pc:global}, and put
\begin{equation}\label{eq:deficit-kernel-probabilities}
 a_{r,k}=\mathbb P\bigl(\Delta(H(M_r))=k\bigr),\qquad k\ge0.
\end{equation}
For $r=0$, use the empty kernel, so $a_{0,0}=1$.
These are rational numbers determined by finite enumeration:
\begin{equation}\label{eq:deficit-kernel-enumeration}
 a_{r,k}=
 \frac{\#\{M\in\mathfrak P_r:\Delta(H(M))=k\}}
      {(6r-1)!!},
 \qquad (-1)!!=1.
\end{equation}
Here $r$ is the excess of the whole pure literal core, not the
internal excess of an individual SCC or the total SAT excess $R$.

For these cubic kernels, $\Delta(H(M_r))\le r$. Indeed the matching
model gives each variable one positive and two negative incidence
slots. Setting all variables false can violate only clauses joining
two positive slots. There are $2r$ positive slots, so at most $r$
such clauses. Hence $a_{r,k}=0$ for $k>r$ and
$\sum_{k=0}^r a_{r,k}=1$.

Define the excess weights
\begin{equation}\label{eq:deficit-excess-weights}
 w_r(x)=\int_0^\infty
             h_x(\ell)\frac{\ell^{3r}}{(2r)!}\,\mathrm d\ell.
\end{equation}
They are nonnegative and sum to one by
\eqref{pc:joint-X-L} and Theorem~\ref{pc:global}.

\begin{theorem}[Limiting MAX2SAT deficit]
\label{thm:max2sat-deficit-law}
For every fixed real $x$, in both clause models,
\begin{equation}\label{eq:deficit-weak-law}
 \Delta(F_n(x))\Longrightarrow\mathsf D_x,
\end{equation}
where $\mathsf D_x$ is a nonnegative integer-valued variable with
\begin{equation}\label{eq:deficit-limiting-masses}
 d_k(x):=\mathbb P(\mathsf D_x=k)
   =\sum_{r\ge0}w_r(x)a_{r,k}
   =\int_0^\infty h_x(\ell)
          \sum_{r\ge k}a_{r,k}\frac{\ell^{3r}}{(2r)!}
        \,\mathrm d\ell.
\end{equation}
The series and integral are nonnegative and convergent.
The functions $d_k$ are continuous, and the finite-size
probabilities of each fixed deficit converge locally uniformly
in $x$. In particular,
\begin{equation}\label{eq:deficit-zero-mass}
 d_0(x)=f(x).
\end{equation}
For every excess cutoff $R$ and every $k$,
\begin{equation}\label{eq:deficit-truncation-bound}
 0\le d_k(x)-\sum_{r=0}^R w_r(x)a_{r,k}
       \le\sum_{r>R}w_r(x).
\end{equation}
Thus finite enumeration of the signed cubic kernels determines
successive approximations to the entire limiting law, with the
omitted mass controlled by the core-excess tail. No efficient
algorithm for the finite kernel optimizations is asserted.
\end{theorem}

\begin{proof}
In the independent-clause model, Theorem~\ref{pc:global} gives joint
convergence of the finite clause kernel and its geometric marks.
The kernel is a discrete coordinate. The deficit depends only on
that coordinate, by Lemma~\ref{lem:deficit-core-invariance}, and is
unchanged by relabelling or polarity normalization. The continuous
mapping theorem therefore gives~\eqref{eq:deficit-weak-law}.
The limit kernel is $H(M_r)$ with excess weight $w_r(x)$; conditional
on $r$, its matching is uniform and independent of the total length.
This proves the first equality in~\eqref{eq:deficit-limiting-masses}.
Tonelli's theorem proves the integral expression. Since the weights
sum to one and $\Delta(H(M_r))$ is finite, the masses $d_k$ sum to
one. The deficit is zero exactly on satisfiable formulas, yielding
\eqref{eq:deficit-zero-mass}. The tail bound follows from
$0\le a_{r,k}\le1$.

We give the continuity and fixed-size transfer explicitly.
Write $p_x(\ell)=h_x(\ell)\cosh(\ell^{3/2})$ for the total-length
density from~\eqref{pc:total-density}. The absolutely convergent
contour defining $h_x$ makes $p_x(\ell)$ continuous in $x$ for each
$\ell>0$: on the vertical line of integration the modulus of
$e^{xz/2}$ is constant in the imaginary coordinate and locally
bounded in $x$. Since these nonnegative densities all integrate
to one, Scheffe's lemma gives
$\|p_{x_j}-p_x\|_1\to0$ whenever $x_j\to x$.
The function
\[
 B_k(\ell)=\frac{1}{\cosh(\ell^{3/2})}
       \sum_{r\ge0}a_{r,k}\frac{\ell^{3r}}{(2r)!}
\]
is independent of $x$ and lies in $[0,1]$. Thus
$d_k(x)=\int p_x(\ell)B_k(\ell)\,\mathrm d\ell$ is continuous.
The same is true of $A_k(x)=\sum_{j=0}^k d_j(x)$.

Adding clauses cannot decrease the deficit. Consequently the
finite-size probabilities of deficit at most $k$ in the binomial
model are nonincreasing functions of $x$. Their pointwise limits
$A_k$ are continuous; a finite-grid monotonicity argument therefore
makes their convergence locally uniform in $x$.

Let $m_n(x)=n+xn^{2/3}+O(1)$, uniformly on compact $x$-intervals,
and set $\varepsilon_n=n^{-1/12}$.
Let $Z_\pm$ have binomial distributions with parameters
$2n(n-1)$ and $p_n(x\pm\varepsilon_n)$.
Their means are
\[
 \mathbb E Z_\pm
 =n+(x\pm\varepsilon_n)n^{2/3}+O(1),
 \qquad \operatorname{Var}(Z_\pm)=O(n),
\]
uniformly on compact $x$-intervals. Since
$\varepsilon_n n^{2/3}=n^{7/12}$, Chebyshev's inequality gives
\[
 \mathbb P(Z_->m_n(x))+\mathbb P(Z_+<m_n(x))=O(n^{-1/6}).
\]
Use a uniform random clause ordering, independently of the counts,
and compare its prefixes. If $A_{n,k}^{\rm bin}(x)$ and
$A_{n,k}^{\rm fix}(x)$ denote the respective probabilities of
deficit at most $k$, monotonicity gives
\[
 A_{n,k}^{\rm bin}(x+\varepsilon_n)-o(1)
 \le A_{n,k}^{\rm fix}(x)
 \le A_{n,k}^{\rm bin}(x-\varepsilon_n)+o(1).
\]
Continuity and the locally uniform binomial convergence prove the
fixed-size limit, also locally uniformly. Taking differences of
successive CDF values yields convergence for each fixed deficit.
\end{proof}

\paragraph{First exact kernel probabilities.}
The first rows, obtained by enumerating all distinguishable-stub
matchings and minimizing over all $2^{2r}$ assignments, are
\[
\begin{array}{c|r|ccc}
 r & |\mathfrak P_r| & a_{r,0} & a_{r,1} & a_{r,2}\\ \hline
 0 & 1 & 1 & 0 & 0\\
 1 & 15 & 14/15 & 1/15 & 0\\
 2 & 10\,395 & 9\,060/10\,395 & 1\,332/10\,395 &3/10\,395
\end{array}
\]
The matching enumeration is exact integer arithmetic; these are
coefficients of the limiting mixture, not Monte Carlo estimates.
Higher excesses are included by the same finite prescription.

In particular, the scalar profile has the alternative representation
\begin{equation}\label{eq:sat-core-mixture}
 f(x)=\int_0^\infty h_x(\ell)
           \sum_{r\ge0}a_{r,0}\frac{\ell^{3r}}{(2r)!}
       \,\mathrm d\ell.
\end{equation}
It follows from the complete-core law and the exact deficit
invariance; it is not an additional independent analytic input.

\newpage
\section{Appendix}

\paragraph{Topology of metric kernels.}
A directed metric kernel is a finite directed multigraph \(K\)
equipped with strictly positive edge lengths
\(\boldsymbol\ell=(\ell_e)_{e\in E(K)}\).
Following the componentwise construction of
Goldschmidt and Stephenson~\cite{GoldschmidtStephenson2023},
define
\[
 d_{\mathrm{ker}}\bigl((K,\boldsymbol\ell),
                       (K',\boldsymbol\ell')\bigr)
 =
 \min\left\{1,\
 \inf_{\varphi:K\cong K'}
 \max_{e\in E(K)}
       |\ell_e-\ell'_{\varphi(e)}|
 \right\}.
\]
The infimum is over directed multigraph isomorphisms,
including their induced edge bijections.
An empty infimum is \(+\infty\).
Thus different directed kernel types have distance one,
while for a fixed type convergence means convergence of
all edge lengths modulo kernel symmetries.

Write \(X^{\mathrm{rev}}\) for the metric kernel obtained
by reversing every arc of \(X\), with lengths unchanged.
Since either SCC in a mirror pair may serve as its representative,
we use the quotient metric
\[
 d_{\mathrm{orb}}([X],[X'])
 =
 \min\bigl\{
 d_{\mathrm{ker}}(X,X'),
 d_{\mathrm{ker}}(X,(X')^{\mathrm{rev}})
 \bigr\}.
\]
A finite configuration is an unordered collection of such
reversal classes, with multiplicities retained.
For configurations
\(\mathcal X=\{[X_1],\ldots,[X_k]\}\) and
\(\mathcal X'=\{[X'_1],\ldots,[X'_{k'}]\}\), set
\[
 d_{\mathrm{conf}}(\mathcal X,\mathcal X')
 =
 \begin{cases}
  1, & k\ne k',\\
  \displaystyle
  \min_{\sigma\in\mathfrak S_k}
       \max_{1\le j\le k}
       d_{\mathrm{orb}}([X_j],[X'_{\sigma(j)}]),
       & k=k'\ge1,\\
  0, & k=k'=0.
 \end{cases}
\]
In particular, convergence preserves the number and types
of components locally and matches all their edge lengths.
This is the topology used for the finite marked configurations below.
For ranked configurations, we use the corresponding topology
on finite ordered lists.
Ranking by total length is continuous at configurations
whose component totals are distinct.

After forgetting orientation, each metric kernel is realized
as a compact metric graph with its shortest-path distance
and length measure.
For these measured realizations we use the
Gromov--Hausdorff--Prokhorov topology for finite measures
\cite{AbrahamDelmasHoscheit2013}.

\begin{theorem}[Airy--Dirichlet critical geometry]
\label{thm:main-metric-process}
Fix \(x\in\mathbb R\) and let \(F_n=F(n,p_n(x))\) be the
independent-clause model.
Conditional on satisfiability, the finite point process of all
complex SCC mirror orbits, marked by their excess, directed
kernel, and complete vector of rescaled path lengths
\[
 \ell_e^{(n)}=n^{-1/3}N_e,\qquad e\in E(K),
\]
converges in distribution, in the configuration topology
\(d_{\mathrm{conf}}\), to a finite random point process \(\Xi_x\).
Here \(N_e\) is the number of implication arcs in the path
replacing kernel arc \(e\).
Almost surely every kernel occurring in $\Xi_x$ is cubic and all its
edge lengths are strictly positive.  If a limiting kernel $K$ has
excess $r$, then
\[
|V(K)|=2r,
\qquad
|E(K)|=3r.
\]
Conditional on $K$ and on its total metric length
\[
L=\sum_{e\in E(K)}\ell_e,
\]
the complete edge-length vector satisfies
\[
(\ell_e)_{e\in E(K)}
\ \stackrel{d}{=}\
L(D_e)_{e\in E(K)},
\qquad
(D_e)_{e\in E(K)}
   \sim\operatorname{Dirichlet}(1,\ldots,1),
\]
and the Dirichlet vector is independent of $L$.

The distribution of $L$, the relative weights of the possible cubic
kernels, and the joint laws for several components are given by explicit
shifted-pole Airy-quotient integrals.
\end{theorem}

\begin{proof}
This is the unordered marked-component formulation of
Theorem~\ref{thm:light-dirichlet}.
Its convergence includes the kernel configuration and all
rescaled path lengths, with repeated components retained.
The limiting collection is almost surely finite.
The conditional Dirichlet factorization and the joint
Airy--Laplace description of the totals are precisely those
of that theorem.
\end{proof}

The theorem therefore splits the critical geometry into two parts:
a model-specific \emph{Airy radial law} and a universal
\emph{Dirichlet angular law}.  In particular, the Dirichlet law is
independent of both the window coordinate $x$ and the total length $L$.

The connection with the critical directed-graph limit of
Goldschmidt and Stephenson~\cite{GoldschmidtStephenson2023}
extends beyond the common \(n^{1/3}\) length scale.
Both descriptions involve cubic directed kernels expanded into
long paths.
The fixed-kernel enumeration in
\cite[Lemma~3.12]{DPRRW2024} also reveals a common subdivision
mechanism: conditional on the kernel and the total number of
internal vertices, admissible allocations among its edges are
uniform, up to the restrictions ensuring simplicity.
For a fixed kernel, these restrictions affect a vanishing
fraction of allocations as the total tends to infinity.
The normalized allocations therefore converge to
\(\operatorname{Dirichlet}(1,\ldots,1)\).
This gives the corresponding conditional angular law for complex
SCCs in the independent-arc model, by the same composition argument
used here.

The distinction lies in the joint distribution of the component
configuration and its total lengths.
In random \(2\)-SAT, implication arcs occur in mirror-correlated
pairs, and the present theorem additionally conditions on
satisfiability.
The resulting radial and configuration laws must therefore be
identified for this model; they cannot be imported from the
independent-arc directed graph.

\begin{theorem}[Directed metric and measured GHP limits]
\label{thm:main-ghp}
Fix \(x\in\mathbb R\) and let \(F_n=F(n,p_n(x))\) be the
independent-clause model.
Conditional on satisfiability, rank its complex SCC mirror orbits
by their total rescaled path length.
With every kernel path assigned length
$n^{-1/3}N_e$, where $N_e$ is the number of implication arcs
in that path,
the resulting ranked finite sequence converges jointly in the
ordered configuration topology defined above, modulo kernel
symmetries and reversal of each SCC representative.

After forgetting orientation, equip every discrete complex SCC $C$
with graph distance scaled by $n^{-1/3}$ and counting measure
\[
\mu_C^{(n)}
   =n^{-1/3}\sum_{v\in V(C)}\delta_v .
\]
Then the finite point measure of these unoriented SCC representatives
converges in distribution, in the weak topology on finite point measures
over the space of compact metric-measure spaces equipped with the
finite-measure Gromov--Hausdorff--Prokhorov topology, to the corresponding
finite point measure of metric kernels equipped with length measure.
 
Consequently, the ranked SCC sizes, directed and undirected diameters,
directed girths, distances between kernel branch vertices, and lengths
of all simple kernel cycles converge jointly in distribution.
Conditional on any limiting kernel configuration of positive probability,
and using the auxiliary coordinates of Theorem~\ref{thm:light-dirichlet},
every fixed mixed moment of the rescaled edge lengths also converges.
\end{theorem}

\begin{proof}
On each fixed kernel configuration, convergence of all positive
edge lengths follows from Theorem~\ref{thm:light-dirichlet}.
This is precisely convergence in the configuration topology
defined above, modulo kernel symmetries and reversal.

Realization as an undirected metric graph is continuous in
these length coordinates.
To compare the discrete SCC with its metric realization, put
$\varepsilon_n=n^{-1/3}$.
A path containing $N_e$ arcs becomes an interval of length
$\varepsilon_nN_e$, with mesh $\varepsilon_n$.
Spread the mass $\varepsilon_n$ of each internal vertex over
an adjacent mesh interval.
The transport distance is at most $\varepsilon_n$, and the
unmatched length on each edge is at most $\varepsilon_n$.
The branch vertices contribute total mass
$\varepsilon_n|V(K)|$.
For a fixed kernel, both the transport distance and the
unmatched mass therefore tend to zero.
Together with convergence of the edge lengths, this proves
convergence in the finite-measure
Gromov--Hausdorff--Prokhorov topology.
The continuous mapping theorem gives convergence of the
corresponding finite point measures on each fixed configuration.
The vanishing probability of noncubic kernels and the excess-tail
bound then remove the restriction to a finite set of configurations.

Ranking by total length is almost surely continuous.
Indeed, conditional on the finite complete-core kernel and its
positive total length, distinct complex mirror pairs use
disjoint nonempty sets of clause slots.
By the Dirichlet allocation in Theorem~\ref{pc:global},
equality of two such totals is a nontrivial linear constraint
on a vector with a density on its simplex, and hence has
probability zero.
Conditioning on satisfiability preserves this conclusion.
The ordered configuration convergence follows.

On a fixed strongly connected kernel with positive lengths,
directed and undirected diameters, directed girth, distances
between branch vertices, and lengths of all simple kernel
cycles are continuous functions of the length coordinates.
The rescaled SCC vertex count has the same limit as its total
path length, since their difference is
$\varepsilon_n r(K)$.
This proves the asserted joint convergence of these observables.

Finally, the sum of the path lengths over the selected SCC
representatives is bounded by
$2\varepsilon_n m_C(F_n)$.
Lemma~\ref{lem:spm-core-size}, together with
Lemma~\ref{cw:X-tail}, bounds every fixed moment of this quantity
uniformly in $n$.
Taking a higher moment gives uniform integrability of every
fixed mixed edge-length moment.
Since the satisfiability probabilities tend to $f(x)>0$,
these bounds remain valid conditional on satisfiability.
They also remain valid after conditioning on any kernel
configuration whose limiting conditional probability is positive.
Combined with Theorem~\ref{thm:light-dirichlet}, they prove
the claimed conditional moment convergence.
\end{proof}

The last statement is genuinely metric.  Knowing only the sizes of the
critical components would not determine their diameters, cycle lengths,
branch distances, or measured metric-space structure.  The full
edge-length vector is the object from which all of these scalar
observables descend.

\clearpage
\clearpage
\phantomsection
\addcontentsline{toc}{section}{References}
\label{biblio}

\section{AI methodology}\label{ai:disclosure}
\subsection{Research history and the pre-AI framework}
This paper completes a programme begun around 2010.
It started with random $2$-XORSAT, with
Daud\'e~\cite{DaudeRavelomanana}, continued with directed graphs,
in work by Dovgal, de Panafieu, Ralaivaosaona, Rasendrahasina and
Wagner~\cite{DPRRW2024}, three of whom are former PhD students of
the author, and with the exact enumeration of satisfiable $2$-SAT
formulas~\cite{DPR2023}. It reaches the critical window here,
moving from more accessible models towards the additional
difficulties of satisfiability.
Philippe Flajolet, among others, had encouraged the author to
determine what happens inside the critical window, although the
difficulty of an explicit description led some colleagues to
advise against the attempt.
The exact enumerative framework used here, from~\cite{DPR2023}
and~\cite{DPRRW2024}, predates the use of AI tools;
the next subsection describes what these tools added to it.

\subsection{Role of AI tools}
The general ideas, intuitions and overall
strategy are the author's. 
With the assistance of ChatGPT~6 Astra (OpenAI), the author developed and refined the 
theorems and their proofs. Without this assistance, the author would have obtained 
the generating functions and the first limiting results, while knowing
that more could be achieved. A natural route to limiting laws would
have been moment pumping, through differentiation of generating
functions and coefficient extraction; it yields limit laws for
numerical parameters, but not metric scaling limits. The author
suggested instead exploiting two parallels between enumerative and
probabilistic descriptions of critical random structures: Janson, Knuth, {\L}uczak and
Pittel~\cite{JKLP93} with Aldous~\cite{Aldous1997}, and
Dovgal, de Panafieu, Ralaivaosaona, Rasendrahasina and Wagner~\cite{DPRRW2024} with Goldschmidt and
Stephenson~\cite{GoldschmidtStephenson2023}.
The first parallel is classical (see Spencer~\cite{Spencer1997}, Janson~\cite{Janson} or Pal~\cite{Pal2012}) and
the second is recent; to the author's knowledge, the two had not
previously been used together.
While writing down the details, the author used ChatGPT to simplify the proofs of some of the
results—including the Airy analysis, the backbone and spine arguments, the geometric limit proofs, and
the MAX2SAT deficit analysis—as well as to write and debug simulation code, run computational checks,
evaluate the theoretical profiles numerically, analyse simulation output, and produce and revise figures.
Finally, the author used Claude Opus~5.5 and, to a lesser extent, Claude Fable~5.1 (Anthropic),
to redesign Figure~\ref{cw:fig-inner-contours} and to redraw
Figures~\ref{fig:critical-window}--\ref{fig:contradictory-dirichlet} from the computed data.

The author checked all mathematical arguments and takes full responsibility for the
accuracy, originality and integrity of the submission, including all
mathematical claims, proofs, computations, references and
interpretations.

\end{document}